\documentclass[PAPER, atlasdraft=false, texlive=2025, UKenglish, cernpreprint, texmf, orcidlogo]{atlasdoc}

\usepackage[subcaption]{atlaspackage}
\usepackage{multirow}
\usepackage{listings}
\usepackage{atlasbiblatex}

\usepackage[hepprocess=true,hepparticle=true]{atlasphysics}

\graphicspath{{logos/}{figures/}}

\usepackage{ANA-MUON-2023-01-PAPER-defs}

\AtlasTitle{Muon measurement performance of the ATLAS experiment with $\sqrt{s}$=13.6~TeV $pp$ collisions collected in 2022, 2023, and 2024 at the LHC}

\AtlasAbstract{%
This article presents the muon measurement performance of the ATLAS experiment using Run~3 $pp$ collision data at $\sqrt{s}=13.6$~TeV, collected at the LHC between 2022 and 2024, corresponding to an integrated luminosity of $166~\mathrm{fb}^{-1}$. Measurements of the muon reconstruction, identification, and isolation efficiencies are performed using $J/\psi\to\mu^+\mu^-$ and $Z\to\mu^+\mu^-$ events. The same resonances are also used to determine the momentum scale and resolution of the muon measurement. The overall muon performance is found to be broadly comparable to that achieved during Run~2, despite the more challenging operating conditions of Run~3. The muon reconstruction and identification efficiencies are measured with a precision of a few per mille for $p_{\text{T}} \geq 15$~GeV using $Z\to\mu^+\mu^-$ events, and with percent-level uncertainties at lower transverse momentum using $J/\psi\to\mu^+\mu^-$ events.
The single muon momentum scale and resolution are determined in $Z\to\mu^+\mu^-$ ($J/\psi\to\mu^+\mu^-$) events with a precision of approximately 0.1\% (0.2\%) and 4\% (5\%), respectively, over most of the kinematic phase space. Data-to-simulation correction factors are derived to ensure an accurate description of the muon performance in Monte Carlo samples.
}

\AtlasRefCode{MUON-2023-01}

\PreprintIdNumber{CERN-EP-2026-315}

\AtlasJournal{EPJC}
\hypersetup{pdftitle={ATLAS document},pdfauthor={The ATLAS Collaboration}}

\begin{document}

\maketitle

\tableofcontents

\section{Introduction}
\label{sec:intro}
%

This article presents, for the first time, studies on the muon measurement performance of the ATLAS experiment~\cite{PERF-2007-01,GENR-2019-02} on $\sqrt{s}=13.6$~\TeV{} $pp$ collision data collected during the years 2022 to 2024 in the \runthree campaign of the Large Hadron Collider (LHC)~\cite{Evans:2008zzb}.

A data sample corresponding to an integrated luminosity of 166~\ifb{}, collected using a set of muon trigger algorithms~\cite{TRIG-2022-01},
is analysed to determine the muon reconstruction, identification, and isolation efficiency,
and the performance of the muon momentum measurement. These studies are of particular relevance to fully qualify the muon performance of the ATLAS detector for the new \runthree data-taking campaign, at a new energy scale, and with a muon detector that was significantly upgraded, most notably with the installation of the New Small Wheels (NSWs) in the forward region of the Muon Spectrometer~\cite{GENR-2019-02}. The reconstruction of tracks in the Inner Detector and Muon Spectrometer has also been significantly updated for \runthree~\cite{IDTR-2022-04}.

The publications~\cite{MUON-2018-03} and~\cite{MUON-2022-01} present a full summary of the muon efficiency and momentum performance, respectively, on the \runtwo\ data sample of $pp$ collisions at $\sqrt{s}=$13~\TeV{} collected by the ATLAS detector during the years 2015 to 2018. In the present article, similar methodologies are used to assess the muon performance during \runthree. A set of identification and isolation Working Points (WPs) was developed for this data-taking period, updating those described in Ref.~\cite{MUON-2018-03}.
Samples of $\Jmm$ and $\Zmm$ events are selected from data and used to measure the efficiency of these WPs and the muon momentum calibration performance, which are compared with the results obtained from simulated data.

The paper  is structured as follows:  \refS{sec:detector} presents the ATLAS detector; the real and simulated data samples used for the measurements are presented in \refS{sec:datasets}; \refS{sec:muonreco} briefly introduces the muon reconstruction, identification, and isolation algorithms, while in \refS{sec:eff} the relevant efficiency measurements are discussed;
\refS{sec:momentum} presents the muon momentum performance;
\refS{sec:implementation} describes the impact of the measured muon performance on some benchmark analyses, and final conclusions are provided in \refS{sec:conclusion}.


%
\section{ATLAS detector}
\label{sec:detector}
%

\newcommand{\AtlasCoordFootnote}{%
ATLAS uses a right-handed coordinate system with its origin at the nominal interaction point (IP)
in the centre of the detector and the \(z\)-axis along the beampipe.
The \(x\)-axis points from the IP to the centre of the LHC ring,
and the \(y\)-axis points upwards.
Cylindrical coordinates \((r,\phi)\) are used in the transverse plane,
\(\phi\) being the azimuthal angle around the \(z\)-axis.
The pseudorapidity is defined in terms of the polar angle \(\theta\) as \(\eta = -\ln \tan(\theta/2)\) and is equal to the rapidity
$ y = \frac{1}{2} \ln \left( \frac{E + p_z}{E - p_z} \right) $ in the relativistic limit.
Angular distance is measured in units of \(\Delta R \equiv \sqrt{(\Delta \eta)^{2} + (\Delta\phi)^{2}}\).
The transverse momentum, \pt, is defined as the magnitude of the component of a particle's momentum perpendicular to the beam axis.
}

The ATLAS detector at the LHC covers nearly the entire solid angle around the collision point.\footnote{\AtlasCoordFootnote}
It consists of an inner tracking detector surrounded by a thin superconducting solenoid, electromagnetic and hadronic calorimeters,
and a muon spectrometer incorporating three large superconducting air-core toroidal magnets.

The inner-detector system (ID) is immersed in a \qty{2}{\tesla} axial magnetic field
and provides charged-particle tracking for \(|\eta| < 2.5\).
The high-granularity silicon pixel detector covers the interaction region and typically provides four measurements per track,
the first hit generally being in the insertable B-layer (IBL). %
It is followed by the SemiConductor Tracker (SCT), which usually provides eight measurements per track.
These silicon detectors are complemented by the transition radiation tracker (TRT),
which enables radially extended track reconstruction up to \(|\eta| = 2.0\).
The TRT also provides electron identification information
based on the fraction of hits (typically 30 in total) above a higher energy-deposit threshold corresponding to transition radiation.

The calorimeter system covers the pseudorapidity range \(|\eta| < 4.9\).
Within the region \(|\eta|< 3.2\), electromagnetic calorimetry is provided by barrel and
endcap high-granularity lead/liquid-argon (LAr) calorimeters,
with an additional thin LAr presampler covering \(|\eta| < 1.8\)
to correct for energy loss in material upstream of the calorimeters.
Hadronic calorimetry is provided by the steel/scintillator-tile calorimeter,
segmented into three barrel structures within \(|\eta| < 1.7\), and two copper/LAr hadronic endcap calorimeters.
The solid angle coverage is completed with forward copper/LAr and tungsten/LAr calorimeter modules
optimised for electromagnetic and hadronic energy measurements, respectively.

The muon spectrometer (MS) comprises separate trigger and high-precision tracking chambers measuring the deflection of muons in a magnetic field generated by the superconducting air-core toroidal magnets. The MS is segmented in the azimuthal direction into 16 sectors, comprising eight large and eight small sectors. The field integral of the toroids ranges between \num{2.0} and \qty{6.0}{\tesla\metre} across most of the detector. Three layers (inner-middle-outer) of precision chambers, each consisting of layers of Monitored Drift Tubes (MDT), cover the region \(|\eta| < 2.7\), except for the innermost layer in the endcap region, where small-strip Thin-Gap Chambers (sTGC) and Micromegas (MM) chambers provide precision tracking in the region \(1.3 < |\eta| < 2.7\). The muon trigger system covers the range \(|\eta| < 2.4\): in the barrel it is based on Resistive-Plate Chambers (RPC) installed in the middle and outer layers, while in the endcap it is based on Thin-Gap Chambers (TGC), with sTGC and MM chambers included in the NSWs providing the trigger in the innermost endcap layer. In the region $|\eta| < 0.1$, the MS has reduced geometric acceptance due to the presence of detector services. In the barrel--endcap transition region (\(1.05 < |\eta| < 1.3\)), muons are detected in the endcap middle layer, complemented by additional endcap--extra (EE) chambers. In the innermost layer, detection is performed either by MDT chambers in the inner endcap layer (in large sectors) or by dedicated barrel-inner small-sector chambers (in small sectors). The latter incorporate small-diameter MDT (sMDT) chambers paired with additional RPCs to reinforce the barrel Level-1 trigger via coincidence with the inner barrel trigger layer, including the BIS78 chambers installed in the region $1.0 < \eta < 1.3$ during the \runtwo upgrade. Finally, the barrel--endcap--extra (BEE) chambers provide an additional precision measurement in regions where the magnetic-field integral is small, thereby improving the robustness of the momentum determination.

The luminosity is measured mainly by the LUCID--2 detector that records Cherenkov light produced in the quartz windows of photomultipliers located close to the beampipe.

Events are selected by the first-level trigger system implemented in custom hardware,
followed by selections made by algorithms implemented in software in the high-level trigger~\cite{TRIG-2022-01}.
The first-level trigger accepts events from the \qty{40}{\MHz} bunch crossings at a rate close to \qty{100}{\kHz},
which the high-level trigger further reduces to record complete events to disk at an average rate of about \qty{3}{\kHz}.

The \runthree detector configuration benefits from several upgrades compared with that of \runtwo, to maintain high detector performance at the higher \pileup levels. The improvements include the NSWs, a new innermost layer of the muon spectrometer in each endcap region, which provide higher redundancy and a large reduction in fake muon triggers. The trigger system also benefits from new LAr digital electronics with significantly increased granularity. Other updates and further details are provided in Ref.~\cite{GENR-2019-02}.

A software suite~\cite{SOFT-2022-02} is used in data simulation, in the reconstruction
and analysis of real and simulated data, in detector operations, and in the trigger and data acquisition systems of the experiment.


%
\section{Data and Monte Carlo samples}
\label{sec:datasets}

This section provides an overview of the real and simulated data samples used in the measurements.

\subsection{Data sample}
\label{sec:datasample}

Measurements presented in this article are performed with a data sample of $pp$ collisions at $\sqrt{s}=$13.6~\TeV{} collected by the ATLAS detector during the years 2022 to 2024. The peak instantaneous luminosity during this period reached $2.4 \times 10^{34}~\mathrm{cm^{-2} s^{-1}}$.
Only events recorded in stable beams conditions and with all relevant ATLAS subsystems fully operational are considered~\cite{DAPR-2018-01}.
During 2022, the NSWs operated at reduced efficiency while their commissioning following installation was still ongoing. Their integration into the ATLAS data taking progressed throughout the year, reaching full inclusion from 2023 onwards. This evolution is reflected in the muon reconstruction and identification efficiencies discussed in Section~\ref{sec:eff}.

The data were collected with a combination of single-muon trigger algorithms for $\Zmm$ events and di-muon trigger algorithms for $\Jmm$ topologies~\cite{TRIG-2022-01}.
In the latter case, dedicated trigger algorithms using MS (ID) information only on one of the two legs are exploited for MS (ID) efficiency measurements.
Part of the $\Jmm$ trigger menu was used through a dedicated data acquisition stream for $B$-physics and low-mass final states, with delayed reconstruction when processing resources were limited.
After the application of the data-quality requirements, the data sample used for the measurements presented in this article corresponds to an integrated luminosity of 166~\ifb (29~\ifb in 2022, 28~\ifb in 2023, and 109~\ifb in 2024). The average number of $pp$ collisions per bunch crossing ranged from 50 in 2022 to 62 in 2024.

\subsection{Simulated event samples}
\label{sec:simulation}

Samples of Monte Carlo (MC) simulated events are used to optimise the analyses presented in this article and to compare performance measured in data with the expectation.
The $\Jmm$
simulated events were generated with \PYTHIA[8.186]~\cite{Sjostrand:2007gs} for both the matrix element (ME) calculations, performed at leading-order (LO), and for the parton shower (PS) modelling. The \CTEQ[6L1]~\cite{Pumplin:2002vw} parton density function (PDF) set, the A14~\cite{ATL-PHYS-PUB-2014-021} set of tuned generator parameters, and the \PHOTOSpp{}~\cite{Golonka:2005pn,Davidson:2010ew} generator for the modelling of quantum electrodynamics (QED) final-state radiation were used.

Samples of $\Zmm$, $\Ztautau$, $\Wmunu$, and \mbox{$Z^{*}/\gamma^{*}(\rightarrow\mu^{+}\mu^{-})$} events were simulated at next-to-leading-order (NLO) accuracy in perturbative quantum chromodynamics (QCD) using \POWHEGBOX[v1]~\cite{Nason:2004rx,Frixione:2007vw,Alioli:2010xd,Alioli:2008gx}, with the \CT[10nlo] PDF set~\cite{Lai:2010vv}, interfaced to \PYTHIA[8.186] for the parton showering, using in this case the \CTEQ[6L1] PDF set and applying the \AZNLO \cite{STDM-2012-23} set of tuned generator parameters. \PHOTOSpp{} was used for simulating the QED final-state radiation, and \EVTGEN[1.2.0]~\cite{Lange:2001uf} to model the decay of bottom and charm hadrons.
Diboson events \mbox{$(ZZ, WZ, WW$)} were simulated with a similar configuration, using \POWHEGBOX[v2] and \PYTHIA[8.210]~\cite{Sjostrand:2014zea} in this case.
A sample of $\Zmm$ events was simulated with \SHERPA[2.2.14]~\cite{Bothmann:2019yzt} using NLO ME for up to two partons and LO ME
for up to five partons, calculated with Comix~\cite{Gleisberg:2008fv} and \OPENLOOPS~\cite{Buccioni:2019sur,Cascioli:2011va,Denner:2016kdg}, and is used as an alternative signal sample. For this sample, the \SHERPA parton shower~\cite{Schumann:2007mg} was used.
The \NNPDF[3.0nnlo] PDF set~\cite{Ball:2014uwa} was applied.

\ttbar events were simulated with \POWHEGBOX[v2]~\cite{Frixione:2007nw,Nason:2004rx,Frixione:2007vw,Alioli:2010xd}, using the \NNPDF[3.0nlo]~\cite{Ball:2014uwa} PDF set and the \hdamp parameter set to 1.5 \mtop~\cite{ATL-PHYS-PUB-2016-020}, at NLO, interfaced to \PYTHIA[8.230] for the modelling of the parton shower, using the A14 set of tuned generator parameters and the \NNPDF[2.3lo] PDF set~\cite{Ball:2012cx}. \EVTGEN[1.6.0]~\cite{Lange:2001uf} was used in this case to model the decay of bottom and charm hadrons. The contribution from single-top production to the measurements presented in the present article is negligible and is therefore omitted.

To account for additional $pp$  interactions in the same and
neighbouring bunch crossings (pile-up), inelastic events were simulated
using a mix of EPOS 2.0.1.4~\cite{Werner:2005jf} with the EPOS LHC
tune~\cite{Pierog:2013ria} and Pythia 8.308~\cite{Bierlich:2022pfr}
with the A3 tune~\cite{ATL-PHYS-PUB-2016-017} and the \NNPDF[2.3lo] PDF
set~\cite{Ball:2012cx}, and overlaid~\cite{SIMU-2020-01} on the hard-scattering events.
A reweighting is applied to MC events to obtain a \pileup\ distribution reproducing that observed in data.

The \GEANT{} toolkit~\cite{Agostinelli:2002hh} was used to simulate the detector response for MC samples; ideal alignment is assumed for the ID and MS subdetectors in the simulation.
Simulated events are then reconstructed using the same strategy and algorithms used for real data~\cite{SOFT-2010-01}.


\FloatBarrier
\section{Muon reconstruction, identification, isolation}
\label{sec:muonreco}

This section summarises the muon reconstruction algorithms and the identification and isolation working points used to select high-quality muons candidates.

\subsection{Muon reconstruction}
\label{sec:muon_types}

Muon reconstruction in ATLAS exploits the characteristic signatures of muons in the ID, calorimeters, and MS\@. The reconstruction workflow combines information from these subdetectors to identify muon candidates and measure their kinematic properties with high precision.

As muons traverse the detector, their trajectories are affected by multiple scattering and energy loss in detector material, with most of the energy loss occurring in the calorimeters. The muon momentum is measured from its trajectory curvature by the solenoidal field in the ID and the toroidal field in the MS\@. In the MS, the coordinate measured in the bending direction is referred to as the \emph{precision coordinate}, reflecting the finer intrinsic measurement resolution in that direction, while the coordinate along the non-bending direction is the \emph{non-precision coordinate}. The magnetic field also affects the detector response, for example by altering drift paths and making Lorentz-angle corrections necessary.

Muon reconstruction in the MS must operate in a large readout system comprising $\mathcal{O}(10^6)$ channels. In the forward region (high $|\eta|$), hit occupancy is increased by collision-induced activity, including both muon and non-muon hits correlated in time with the $pp$ interactions, and by radiation backgrounds arising mainly from neutrons and photons produced in secondary interactions~\cite{ATLAS-TDR-10}, which are not time-correlated. In this environment, background hit rates up to $\sim10\,\mathrm{kHz\,cm^{-2}}$ are observed in \runthree data at an instantaneous luminosity of about $2\times10^{34}\,\mathrm{cm^{-2}s^{-1}}$~\cite{Francescato:2921229}. Pattern recognition then becomes rapidly combinatorial, as many unrelated hits can be compatible with a given candidate. Therefore, fast preselection and filtering are applied early to suppress unlikely hit patterns before more expensive reconstruction steps.

Muon reconstruction proceeds through several algorithmic steps:

\begin{enumerate}
\item \textbf{Data preparation:} Raw signals from the MS are calibrated and clustered. In drift-tube detectors (MDTs, sMDTs), the calibrated drift time is converted into a drift radius, defining a drift circle for each recorded hit. In strip-based detectors (Micromegas, sTGC), clusters are formed from adjacent channels that register signal above the noise threshold. The precision coordinate is primarily measured using MDTs, sMDTs, Micromegas, and sTGC strips, while the non-precision coordinate is provided by trigger detectors, i.e. RPCs, TGCs, and sTGCs wire and pad readout.

\item \textbf{Pattern finding:} A coarse, high-efficiency pattern recognition step identifies groups of hits consistent with a muon trajectory in the MS\@. Candidate patterns are formed using an approach based on the Hough transform~\cite{ILLINGWORTH198887} and are parameterised in a Hough space (e.g. defined by a track angle and an offset parameter), where hits originating from a common trajectory form localised accumulations, enabling fast rejection of accidental hit combinations before the subsequent reconstruction stages.

\item \textbf{Segment finding:} Within each MS chamber, hits associated with a pattern are combined into straight-line segments fitted assuming locally linear trajectories. MDT segments typically require at least three hits. In the NSW, a dedicated multi-step algorithm combines Micromegas and sTGC information to reconstruct segments that include both precision and non-precision coordinates. In $pp$ collision data-taking, the segment fit is constrained by adding the beamspot as a pseudo-measurement, improving the rejection of non-collision backgrounds such as cosmic-ray muons and beam-induced backgrounds, which arise from beam--gas interactions or from beam-halo protons impacting limiting apertures (e.g. collimators)~\cite{DAPR-2021-02}.

\item \textbf{MS Track finding:} MS tracks are built by linking muon segments that are consistent in position and direction across spectrometer stations, with the track-building seeded by MDT segments. The measurements associated with the segments are collected and refit in a global track fit that accounts for magnetic-field variations, energy loss, multiple scattering, and alignment corrections. The track is then refined by recovering additional MS measurements consistent with the candidate trajectory beyond those in the original segments and by recording holes where the extrapolated track crosses an active detector region but no compatible measurement is found, which enter the track summary and penalise incomplete candidates. Ambiguities from overlapping candidates are resolved to form the final MS-track collection.

\end{enumerate}

Muon reconstruction is limited by detector geometry and reconstruction coverage. The MS provides tracking up to $|\eta|=2.7$, while the ID provides precise measurements and enables track matching up to $|\eta|<2.5$~\cite{IDTR-2022-04}. Within these acceptance limits, muon candidates are classified into distinct reconstruction types, depending on how information from the MS, ID, and calorimeters is combined.

\begin{itemize}
\item \textbf{Combined (CB) muons}: Tracks formed using an \emph{outside-in} approach, where standalone MS tracks are extrapolated inward toward the beamline and matched to ID tracks. Candidate matches are evaluated through a combined fit to the ID and MS measurements, with quality requirements including checks of the momentum balance and the consistency between the combined and ID momentum measurements. This method features robust, unbiased seeding in the MS, yielding high-quality momentum measurements with excellent rejection of background muon candidates (Section~\ref{subsec:pid}).

Beyond the nominal ID tracking acceptance of \(|\eta|=2.5\), muons may still traverse part of the pixel detector, allowing the reconstruction of short track segments. Standalone MS tracks combined with such segments form a subset of combined muons referred to as \textbf{silicon-associated forward (SiF) muons}~\cite{IDTR-2022-04}.

\item \textbf{Inside-out combined (IO) muons}: Reconstruction begins from an ID track, which is extrapolated outward to the MS to search for compatible segments or hits. Segment finding in the MS is re-initiated using the ID track parameters as a seed, enabling recovery of muons not reconstructed by the outside-in approach, particularly in regions with limited MS coverage or at low \pt. IO muons have a combined track obtained from a global fit to the ID and MS measurements. A separate extrapolated MS track is also obtained, where possible, by refitting the MS measurements with a vertex or perigee position constraint, without using the ID hits. The IO muon is retained even if this additional fit fails. While this method improves efficiency, it is more susceptible to background compared with the outside-in CB approach.

\item \textbf{Segment-tagged (ST) muons}: These are ID tracks that are matched to a single MS segment through track extrapolation without performing a combined ID–MS track fit. Starting from the ID track, the algorithm extrapolates into the MS and searches for nearby segments. A multi-step matching procedure then evaluates the spatial and angular agreement between the extrapolated track and each MS segment. If at least one segment satisfies the matching criteria, the ID track is tagged as a muon candidate. This category is especially useful in regions with limited MS instrumentation.

\item \textbf{Calorimeter-tagged (CT) muons}: These are ID tracks identified as muon candidates based on their calorimetric energy deposits. Tagging is performed using two independent methods: a cut-based algorithm assessing the consistency of the calorimetric energy deposits with a minimum-ionising-particle (MIP) signature, and a convolutional-neural-network-based muon score (\caloscore), described below. An ID track satisfying either method is accepted as a calorimeter-tagged muon candidate. As with ST muons, the ID track defines the candidate, while the calorimeter information serves only to provide the muon-tagging information.

\caloscore is an algorithm introduced in \runthree that evaluates a score computed by extrapolating the ID track to the calorimeter, associating calorimeter cells within a cone of $\Delta R=0.2$ around the extrapolated $(\eta,\phi)$ position, and constructing the network input as a $30\times30$ binned energy map in $(\Delta\eta,\Delta\phi)$ with seven channels corresponding to specific calorimeter layers (samplings). Cell positions are expressed relative to the median cell position (with $\phi$ unwrapped across the $\pm\pi$ boundary), and only cells within $|\Delta\eta|<0.25$ and $|\Delta\phi|<0.25$ are retained. The network output is a single scalar in $[0,1]$ quantifying the consistency of the calorimeter response with a MIP signature. The score is provided for tracks with $|\eta|<1.0$, corresponding to the detector region covered by the available training/validation. The score is used for the definition of identification WPs in the $|\eta|<0.1$ region, and for the efficiency measurements described in the next section in the whole $|\eta|<1.0$ region.

\item \textbf{Standalone (SA) muons}: Standalone MS tracks are extrapolated to the beamline without requiring an associated ID track. The extrapolation accounts for energy loss in the calorimeters, and the refit applies a beam-spot perigee constraint through a pseudo-measurement constraining the impact parameters $d_0$ and $z_0$ (see Section~\ref{subsec:ttva}). As no ID track is available, ID-based vertex association requirements are not applicable. These muons extend coverage beyond the ID acceptance and are mainly used in forward regions ($|\eta| > 2.5$).
\end{itemize}

IO and ST muons are reconstructed starting from ID tracks that are not already used in CB muon reconstruction. Similarly, SA muons correspond to MS tracks that have not been matched to any ID track in the CB procedure. Each muon candidate is assigned a single reconstruction type, also referred to as the muon type, based on a predefined ranking that favours higher-quality methods, in the following order: CB, IO, ST, CT, and lastly SA\@. This ensures mutually exclusive categories and avoids duplication. Compared with the \runtwo reconstruction~\cite{MUON-2018-03}, the \runthree muon reconstruction introduced several algorithmic and detector-driven updates~\cite{IDTR-2022-04}. In addition to the reorganisation of the reconstruction chains described above, the main changes include a more selective choice of ID tracks used as inputs to the muon reconstruction, the adaptation of the endcap reconstruction to include NSW information, and the introduction of a dedicated muon reconstruction chain for displaced tracks (see \refS{subsec:LRTreco}). Together, these developments reduce the CPU time by more than a factor of two, even with the inclusion of the new chain, while maintaining the reconstruction inefficiency at the sub-percent level.

For some use cases muons spatially associated with hadronic jets are used. Jets are reconstructed using the \antikt\  algorithm~\cite{Cacciari:2008gp} as implemented in FastJet~\cite{Fastjet} with a jet radius parameter R = 0.4. The inputs to this algorithm are particle-flow objects~\cite{PERF-2015-09}, which combine measurements from the ATLAS inner detector and calorimeters~\cite{PERF-2014-07} to improve the jet energy resolution and increase the jet reconstruction efficiency, especially at low jet \pt.

\subsection{Muon spectrometer alignment}
\label{subsec:ali}

The MS features a large and complex geometry, requiring a precise alignment system to ensure accurate curvature (and thus momentum) measurements. The optical alignment system comprises 5800 sensors in the barrel~\cite{PUB:barrel-alignment} and 6600 sensors in the endcaps~\cite{PUB:endcap-alignment}. Most of the optical lines are Rasniks~\cite{Rasnik_Paper_Harry} and BCAMs~\cite{PUB:BCAM}, both operating as three-point straightness monitors. They use illuminated targets monitored through image sensors, with a lens positioned between the target and the sensor. The recorded image is used to determine deviations from a straight line between the three elements (target, lens, sensor), which are sensitive to relative displacements and distortions of the muon chambers and reference structures. A dedicated calibration campaign during construction provides the response models that relate the measured image shifts to these geometrical changes. Alignment reconstruction software then uses the optical measurements in a global $\chi^2$ minimisation to extract the corresponding alignment constants.

Using the optical system alone is insufficient to reconstruct the MS alignment to the precision required to achieve the target momentum resolution at high \pt~\cite{MUON-2010-01}. The optical system data are therefore combined with track information from special toroid-off calibration runs, during which the toroid magnets are switched off so that muon trajectories follow approximately straight lines affected primarily by multiple scattering in the MS\@. The solenoid magnetic field remains active in these runs, enabling precise momentum measurements with the ID\@. Track and optical information are combined in a global fit to define a set of alignment constants -- referred to as the \emph{reference geometry} -- that serves as the alignment baseline, while measurements from the optical alignment system track subsequent changes in the chamber positions during physics data taking.

The alignment performance is evaluated using dedicated toroid-off calibration data, in which the muon trajectory in the MS is expected to be approximately straight. The \emph{sagitta} $s$ is defined for tracks measured by three muon chambers within the same sector, each providing precision-coordinate measurements. For each track $i$ crossing a triplet of muon chambers, the measured sagitta $s_i$ is the displacement of the middle-chamber measurement from the straight line connecting the measurements in the inner and outer chambers.

For each chamber triplet, consisting of three muon chambers along the track trajectory, the expected sagitta deviation $\mu$ is described by a linear parameterisation with three parameters accounting for a constant offset and first-order variations with the track-direction angles:

\begin{equation}
\label{eq:sagdevparams}
\mu(\theta,\phi) \;=\; \mu_0
\;+\; \mu_\theta \,\frac{\theta-\langle\theta\rangle}{\mathrm{rms}(\theta)}
\;+\; \mu_\phi \,\frac{\phi-\langle\phi\rangle}{\mathrm{rms}(\phi)}\,,
\end{equation}

where $\mu_0$ describes a constant offset, while $\mu_\theta$ and $\mu_\phi$ describe the leading (first-order) dependence on the track-direction angles $\theta$ and $\phi$. The mean and root-mean-square (rms) values of $\theta$ and $\phi$ are evaluated for the selected tracks crossing the triplet.

The three parameters are determined by fitting the measured sagittae $s_i$ of these tracks: for each track, the likelihood compares $s_i$ with the mean $\mu(\theta_i,\phi_i)$ predicted by the model. The width of the per-track likelihood is based on the estimated sagitta resolution $\sigma_{\mathrm{sag},i}$, derived from the ID momentum and the material traversed and dominated by multiple scattering in toroid-off data. This width is allowed to vary within a small range to account for uncertainty in the resolution estimate. The likelihood is normalised over the sagitta range imposed by the track selection. The fit returns $\mu_0$, $\mu_\theta$, and $\mu_\phi$ for each triplet, together with their statistical uncertainties.

To summarise the residual alignment impact, an alignment-related contribution to the sagitta uncertainty $\sigma_{\mathrm{ali}}(\mu_j)$ is derived for each component $\mu_j$ ($j\in\{0,\theta,\phi\}$) by requiring that the ensemble of fitted $\mu_j$ values across $K$ triplets is statistically compatible with zero once this additional uncertainty is included. This is achieved by minimising
\begin{equation}
-2\log\mathcal{L}=\sum_{k=1}^{K}-2\log g\!\left(\mu_j^k;0,\sigma_{\mathrm{stat}}(\mu_j^k)\oplus\sigma_{\mathrm{ali}}(\mu_j)\right),
\label{eq:sigma_ali_likelihood}
\end{equation}
where $g$ is a Gaussian distribution and $\oplus$ denotes addition in quadrature.
The total alignment-related contribution is then defined as
\begin{equation}
\sigma_{\mathrm{ali}}(\mathrm{total}) \;=\;
\sqrt{\sigma_{\mathrm{ali}}(\mu_0)^2+\sigma_{\mathrm{ali}}(\mu_\theta)^2+\sigma_{\mathrm{ali}}(\mu_\phi)^2}\,.
\end{equation}

For early \runthree analyses, the endcap alignment relied primarily on the optical system in the absence of a track-based reference geometry, while the barrel alignment used a \runtwo reference geometry that was not optimal for \runthree conditions. In a subsequent reprocessing, new reference geometries derived from the 2022--2023 toroid-off collision and cosmic-ray runs were introduced, extending the track-based constraints to the NSW region and improving the endcap description. The resulting alignment-related contributions to the sagitta uncertainty are summarised in Table~\ref{tab:ms_align_sagitta} and Ref.~\cite{MDET-2024-03}. The alignment performance in the barrel region is close to the target performance and is also compatible with, or slightly better than, that achieved in \runtwo. In the endcap region the alignment is measured with lower precision.
Residual charge-dependent effects are further mitigated by the momentum scale calibration described in Section~\ref{sec:sag}.

\begin{table}[t]
\centering
\caption{Alignment-related contributions to the sagitta uncertainty (in $\mu$m) in the MS\@. The decomposition separates a constant term ($\mu_0$) and two angular terms ($\mu_\theta$ and $\mu_\phi$) describing the dependence on the track direction; the total is the sum in quadrature. The regions correspond to the barrel (BA), endcap (EC), endcap--extra (EE), and barrel--endcap--extra (BEE) stations, split where applicable into large and small sectors.}
\label{tab:ms_align_sagitta}
\begin{tabular}{|c||c||c||c||c|}
\toprule
$[\unit{\micro\meter}]$ & $\sigma_{\mathrm{ali}}(\mu_0)$ & $\sigma_{\mathrm{ali}}(\mu_\theta)$ & $\sigma_{\mathrm{ali}}(\mu_\phi)$  & $\sigma_{\mathrm{ali}}(\mathrm{total})$ \\
\midrule
BA large & $25 \pm 2$ & $9 \pm 1$ & $10 \pm 1$ & $29 \pm 2$ \\
BA small & $25 \pm 4$ & $19 \pm 3$ & $21 \pm 4$ & $38 \pm 4$ \\
EC large & $69 \pm 3$ & $20 \pm 1$ & $28 \pm 2$ & $77 \pm 2$ \\
EC small & $95 \pm 4$ & $28 \pm 2$ & $26 \pm 2$ & $103 \pm 3$ \\
EE large & $106 \pm 10$ & $22 \pm 3$ & $52 \pm 6$ & $121 \pm 9$ \\
EE small & $66 \pm 9$ & $36 \pm 9$ & $58 \pm 8$ & $94 \pm 9$ \\
BEE      & $59 \pm 8$ & $50 \pm 7$ & $33 \pm 6$ & $84 \pm 7$ \\
\bottomrule
\end{tabular}
\end{table}

\subsection{Identification criteria}
\label{subsec:pid}

Reconstructed muon candidates are characterised using predefined identification and isolation WPs, together with vertex-association requirements, to retain prompt muons while suppressing non-prompt muons and fake candidates. Prompt muons are produced at the primary vertex\footnote{Collision vertices are reconstructed from ID tracks with $\pt > 0.5$~\GeV, and the primary vertex is chosen as the vertex with the largest $\sum \pt^2$ of its associated tracks.}, either in the primary interaction or via prompt decays of short-lived particles (e.g. $W/Z/H$ bosons, prompt $\tau\to\mu\nu\nu$ decays, or new-physics resonant states). Experimentally, they are expected to have track parameters consistent with the primary vertex, although muons from $\tau$-lepton decays show slightly broader impact-parameter distributions due to the non-zero $\tau$-lepton lifetime ($c\tau \approx 87~\mu\mathrm{m}$). Non-prompt muons arise from secondary vertices corresponding to decays of heavy-flavour (HF) hadrons or from in-flight decays of light-flavour (LF) hadrons. Fake muon candidates arise from several sources: hadrons misreconstructed as muons; spurious tracks formed from random hit combinations; and calorimeter activity mimicking a muon signal. The modelling of fake-muon backgrounds in simulation is inherently approximate; in practice, analyses validate and, where needed, constrain the relevant background components using data-driven techniques.

Identification WPs are primarily designed to suppress fake muon candidates and muons from in-flight decays of LF hadrons through reconstruction-quality requirements. The latter often lead to lower-quality tracks characterised by a decay-induced kink in the trajectory, with hits contributed by both the parent hadron and the decay muon. Backgrounds from HF hadron decays, in contrast, are mainly addressed using vertex-association and isolation information, discussed in Sections~\ref{subsec:ttva} and~\ref{subsec:iso}, respectively.

Each identification WP applies to multiple muon types, defined in Section~\ref{sec:muon_types}, with requirements tailored to the specific characteristics of each type. These requirements typically include conditions on the number of hits in the ID subdetectors and MS stations, the quality of the track fit, and the consistency between the ID and MS track measurements.

\subsubsection{Definition and Optimisation of Muon Identification Working Points}

The selection efficiency and light-hadron rejection in simulation are key metrics used to optimise the requirements defining each  WP\@. Specifically, the \emph{prompt-muon efficiency} of a WP quantifies the probability that a prompt muon traversing the detector is successfully reconstructed as a muon and satisfies the WP criteria. The fraction of light hadrons rejected by the muon reconstruction and WP selection chain is used here as an indicator of the relative purity of the WPs. It is not a direct measure of sample purity, which also depends on the signal and background composition and their respective selection efficiencies.

Three standard selection WPs are defined to meet the needs of most physics analyses. In order of increasing purity and decreasing efficiency, these are the \loose, \medium, and \tight\ WPs. The selections are nested, with \tight\ being a subset of \medium\ and \medium\ a subset of \loose; equivalently, any muon that satisfies the \tight\ (\medium) WP also satisfies the \medium\ (\loose) requirements.

The \medium\ WP provides a balanced compromise between efficiency and purity, making it suitable for a wide range of analyses while maintaining systematic uncertainties in prompt-muon efficiency and background rejection at an acceptable level. The \loose\ WP is typically used in analyses such as Higgs boson decays into four leptons, where the small signal yield motivates high muon efficiency, while the relatively large signal-to-background ratio allows some loss of purity. This reduced purity arises from the inclusion of muons with fewer associated hits or less stringent matching criteria, and of additional muon types such as CT muons, which are more susceptible to backgrounds. The \tight\ WP prioritises maximum purity by applying more stringent requirements designed to reject muons from in-flight decays of light hadrons, thereby improving the overall background rejection at the cost of a few percent efficiency loss for prompt muons relative to \medium. The implementation of a Machine Learning (ML) based version of the \tight\ WP, \tightNN, is introduced in Section~\ref{ssec:tightNNWP}.

Two additional WPs are designed for analyses targeting extreme phase-space regions. The \highPt\ WP ensures optimal momentum measurement for muons with $\pt$ above $300~\GeV$. It improves momentum resolution by rejecting poorly measured tracks, which can cause large uncertainties at high $\pt$. These stricter requirements reduce the prompt-muon efficiency relative to the Medium WP, while also reducing the light-hadron misidentification rate, as shown in Table~\ref{tab:MCrates}.
This is particularly important in searches for high-mass resonances predicted by theories beyond the Standard Model and decaying into final states containing muons. The \lowPt\ WP is designed for the lowest-$\pt$ muons, typically below about $10~\GeV$, which are less likely to be reconstructed as full tracks in the MS, requiring identification based on MS segments. For these muons, background from non-prompt sources can be significant, and the \lowPt\ WP leverages a set of variables that enhance separation between prompt muons and light-hadron decays, achieving optimal background rejection while maintaining high efficiency. Analyses that typically benefit from the \lowPt\ WP include measurements of Standard Model parameters in the quark-mixing sector and searches for supersymmetry with compressed mass spectra.

\subsubsection{Selection Variables and Baseline Track Requirements}
\label{subsec:pid_vars}

The definitions below introduce concepts, selection quantities, and baseline track requirements referenced throughout the remainder of this section.

The number of \emph{precision stations} of a muon is defined as the number of MS stations associated with its MS track that meet the following hit requirements:
\begin{itemize}
\item For MDT-instrumented stations (excluding the NSWs), at least three MDT hits.
\item In the inner endcap (NSWs) region, at least four Micromegas-strip hits or at least four sTGC-strip hits.
\end{itemize}

A \emph{precision hole station} is defined as a station where the muon has fewer than the required hits and is missing at least three (barrel, middle, and outer endcap) or four (inner endcap) hits expected given its trajectory and the detector layout and operational status.

For CB and IO muons with an MS track, two additional variables are used in the definition of certain identification WPs. The first is the $q/p$ compatibility, which quantifies the agreement between the charge-over-momentum measurements in the ID and MS, and is defined as:
\begin{equation}
q/p~\mathrm{compatibility} = \frac{|q/p_\mathrm{ID} - q/p_\mathrm{MS}|}{\sqrt{\sigma^2(q/p_\mathrm{ID}) + \sigma^2(q/p_\mathrm{MS})}},
\label{eq:qOverPCompatibility}
\end{equation}
where $q/p_\mathrm{ID}$ and $q/p_\mathrm{MS}$ are ID track and standalone MS track parameters and $\sigma(q/p_\mathrm{ID})$ and $\sigma(q/p_\mathrm{MS})$ are the associated uncertainties. The standalone MS track parameters are extrapolated to the beamline using the extrapolation and refit procedure described in Section~\ref{sec:muon_types}; the ID track parameters are evaluated there as well. The second variable is $\rho^\prime$, which quantifies the relative difference between the transverse momentum measurements in the ID and MS, and is defined as:
\begin{equation}
\rho^\prime = \frac{|p_{\mathrm{T,ID}} - p_{\mathrm{T,MS}}|}{p_{\mathrm{T,CB}}},
\label{eq:rhoPrime}
\end{equation}
where $p_{\mathrm{T,ID}}$ and $p_{\mathrm{T,MS}}$ are the muon transverse momenta from the ID track and the standalone MS track, respectively, and $p_{\mathrm{T,CB}}$ is the result of the combined track fit.

Finally, all CB, IO, ST, and CT muons are subject to a common set of requirements on the associated ID track for all identification WPs. The track must include at least one hit in the pixel detector and at least five hits in the SCT\@. In addition, no more than two missing hits are allowed in total across the pixel and SCT detectors. A missing hit is defined as a case where the muon trajectory intersects an active sensor that does not register a signal.
An exception applies to SiF muons, for which the requirements are imposed already at the reconstruction stage. These muons must have at least three pixel hits, and up to one missing hit is allowed either in the pixel or SCT detector.

\subsubsection{The \loose, \medium, and \tight\ selection working points}
\label{ssec:LowMediumTight}

Within the ID acceptance region of $|\eta| < 2.5$, the \medium\ WP includes only CB and IO muons. These muons are required to have at least two precision stations, with an exception in the central region $|\eta| < 0.1$, where muons with only one precision station are accepted if they have at most one precision hole station. A loose consistency between the ID and MS momentum measurements is enforced by requiring the $q/p$ compatibility to be less than seven. Beyond the ID coverage, in the range $2.5 < |\eta| < 2.7$, SA and SiF muons are included if they have at least three precision stations.

The \loose\ selection WP builds on the \medium\ requirements and, in the central region ($|\eta|<0.1$), additionally accepts ST and CT muons. For CT muons in this region, a requirement on the \caloscore (see Section~\ref{sec:muon_types}) is applied using a $p_\mathrm{T}$-dependent threshold, tuned to yield approximately uniform fake-muon rejection versus $p_\mathrm{T}$. Furthermore, to increase the efficiency for low-$\pt$ muons, the \loose\ WP accepts IO muons with $\pt < 7~\GeV$ and at least one precision station for $|\eta| < 1.3$, provided these muons are also independently reconstructed as ST muons, which significantly improves their purity.

The composition of candidates satisfying the \loose\ WP by reconstruction type is shown in Figure~\ref{fig:loose_reco_type_composition} as a function of $\eta$, separately for prompt muons and muons from HF or LF hadron decays. The three categories are defined using generator-level information in \ttbar simulated events.

\begin{figure}[htbp]
\centering
\begin{subfigure}[t]{0.47\textwidth}
\centering
\includegraphics[width=\textwidth]{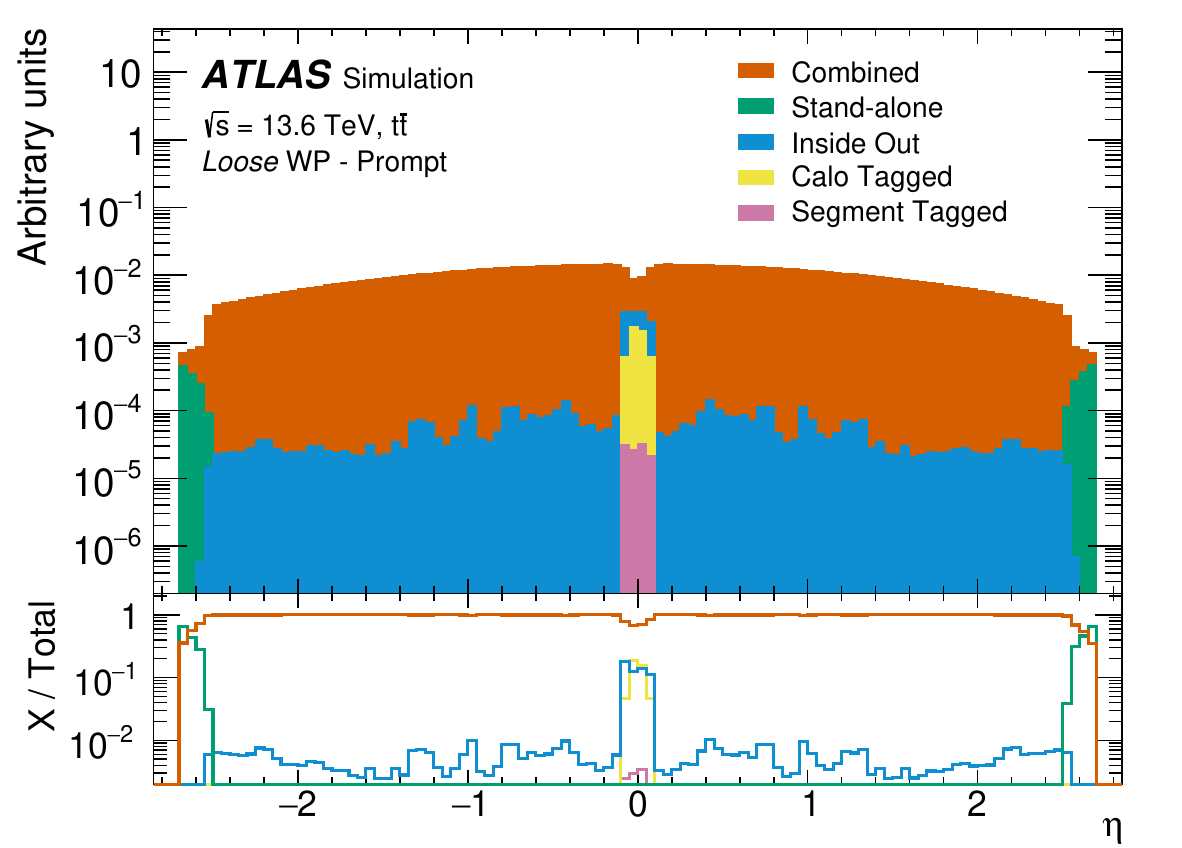}
\caption{}
\label{fig:loose_reco_type_composition:prompt}
\end{subfigure}
\hfill
\begin{subfigure}[t]{0.47\textwidth}
\centering
\includegraphics[width=\textwidth]{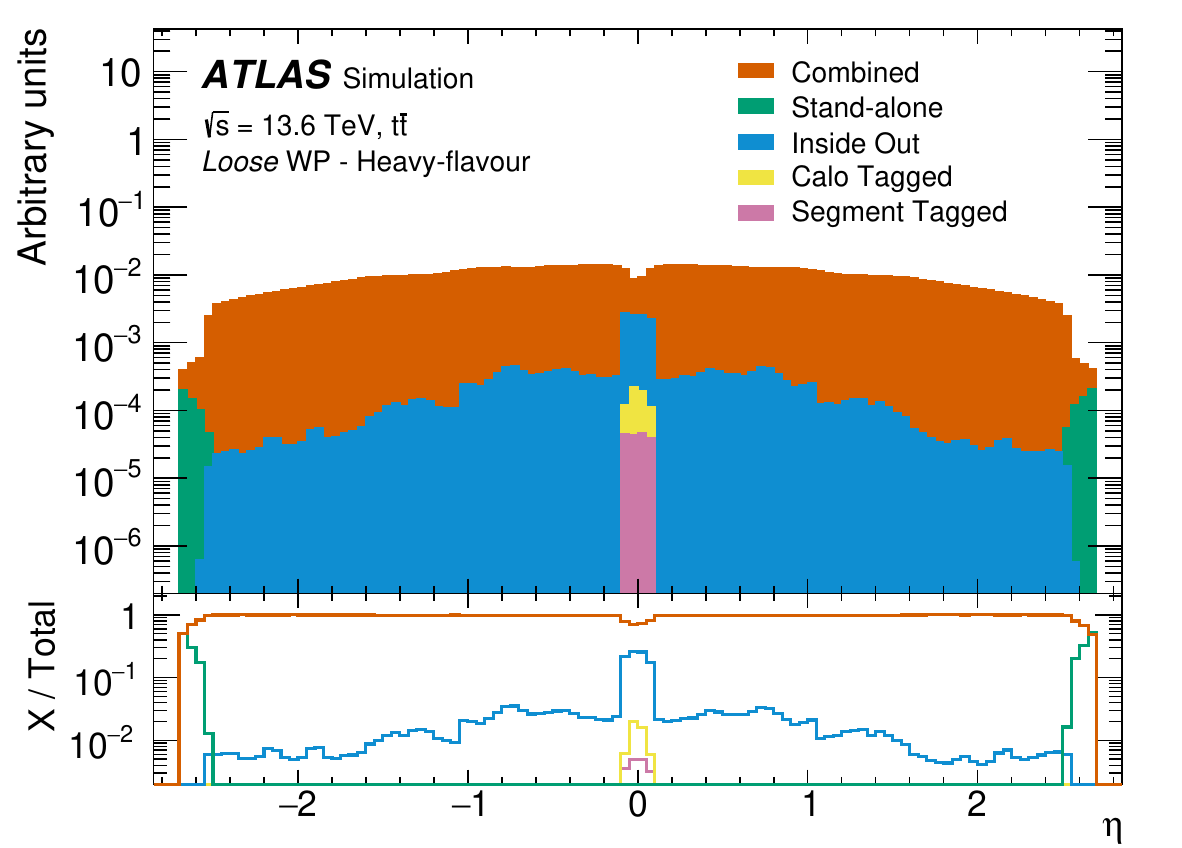}
\caption{}
\label{fig:loose_reco_type_composition:hf}
\end{subfigure}\\
\begin{subfigure}[t]{0.47\textwidth}
\centering
\includegraphics[width=\textwidth]{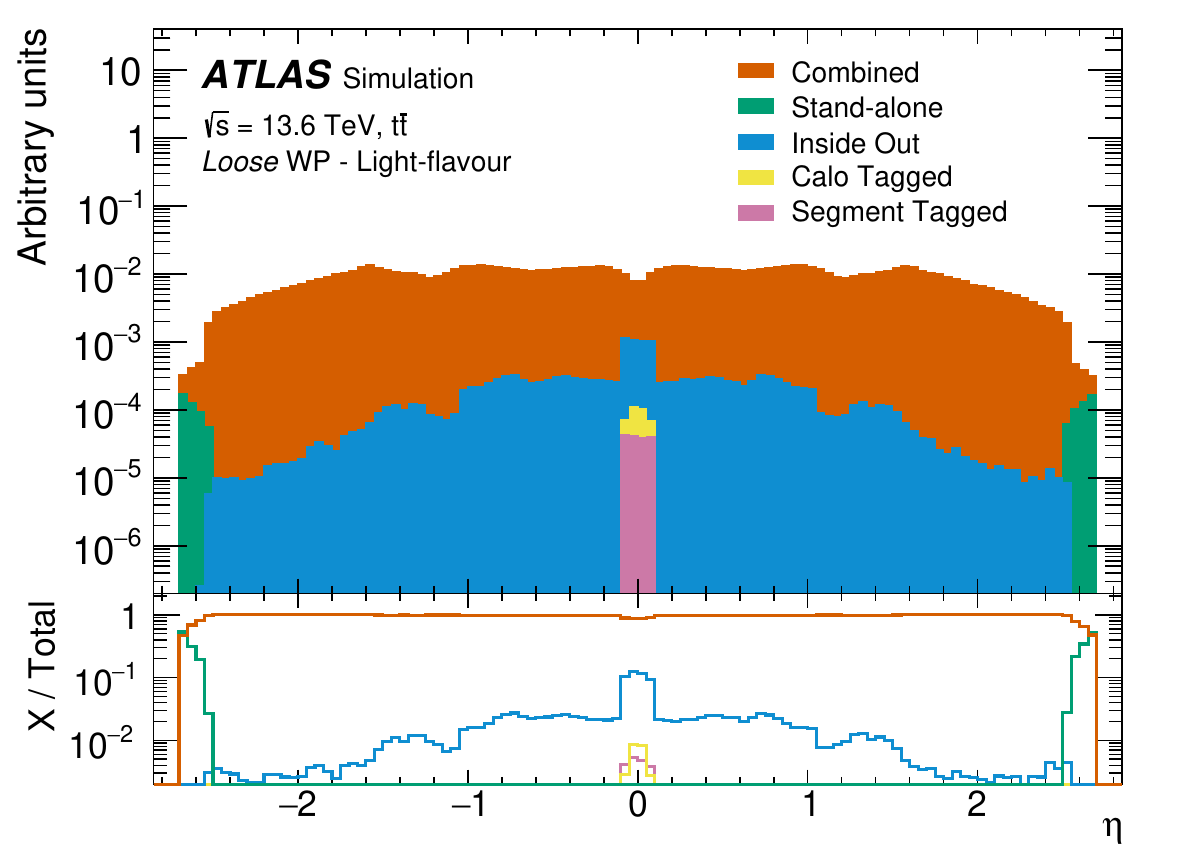}
\caption{}
\label{fig:loose_reco_type_composition:lf}
\end{subfigure}

\caption{
Composition of muon candidates satisfying the \loose\ WP by reconstruction type, shown as a function of $\eta$ in simulation for \subref{fig:loose_reco_type_composition:prompt} prompt muons, \subref{fig:loose_reco_type_composition:hf} muons from heavy-flavour decays, and \subref{fig:loose_reco_type_composition:lf} muons from light-flavour decays, as defined using generator-level information. In each subfigure, the upper panel shows the distribution of selected muons in arbitrary units, while the lower panel shows the contribution of each reconstruction type as a fraction of the total number of selected muons in the corresponding $\eta$ bin.
}
\label{fig:loose_reco_type_composition}
\end{figure}

Among the muon candidates satisfying the \medium\ selection WP, only CB and IO candidates with at least two precision stations are accepted for the \tight\ WP\@, thus excluding single-precision-station candidates in the central region (\(|\eta|<0.1\)) and SA and SiF muons beyond the ID acceptance. To improve the rejection of background tracks arising from in-flight decays of light hadrons, the normalised \(\chi^2\) of the combined track fit -- defined as the \(\chi^2\) divided by the number of degrees of freedom -- is required to be less than eight. Additional requirements are imposed on the \(q/p\) compatibility and \(\rho^\prime\) variables, with thresholds that depend on the muon's \(\pt\) and \(|\eta|\). These thresholds were jointly optimised in simulated \ttbar\ events to maximise the rejection of background muons while maintaining a predefined signal efficiency in each \pt\ bin. The modelling of the selection variables was checked by comparing their distributions in $Z\to\mu\mu$ data and simulation.

\subsubsection{The \highPt\ selection working point}

In the reconstruction of very high-\(\pt\) muons with nearly straight trajectories, i.e. $\pt\gtrsim300$~\gev, the primary limitations arise from the intrinsic resolution of individual detector measurements along the track and the accuracy of the alignment corrections applied to the detector model. The stand-alone momentum measurements in the MS requires muons to have hits in at least three precision stations. For muons with only two precision stations, the stand-alone momentum resolution degrades significantly; however, some of this loss can be mitigated by the combined track fit, which incorporates hits from both the MS and the ID.

Only CB and IO muons that satisfy the \medium\ WP requirements are considered for the \highPt\ WP\@. Muons in the barrel--endcap overlap region $1.0 < |\eta| < 1.1$, where the relative alignment between traversed chambers is not sufficiently well known, are excluded. At least three precision stations are required, consisting of an inner, a middle, and either an outer or an extended station, all within the same sector type (small or large) to avoid alignment mismodelling. The following exceptions apply:
\begin{itemize}
\item Muons traversing the $B$-field inversion zones, which are instrumented with additional chambers, must have at least four precision stations due to the complex trajectory induced in these regions.
\item Muons with exactly two precision stations (outside the $B$-field inversion zones) are accepted if these stations consist of a middle and either an outer or extended station, while muons with hits in both small and large MS sectors are explicitly vetoed to avoid topologies sensitive to alignment mismodelling. In the forward region ($|\eta| > 1.2$), the two precision stations are required to consist of a middle and an extended station specifically, due to the limited ID--MS alignment precision.
\end{itemize}

\paragraph*{Momentum resolution-based veto for high-\pt\ muons.}
To further enhance the reliability of high-\pt\ muon momentum measurements, an additional selection -- commonly referred to as the \emph{BadMuonVeto} -- is applied~\cite{MUON-2018-03}. This selection rejects muon candidates whose combined track fit yields an anomalously large momentum uncertainty, indicating potentially suboptimal momentum reconstruction.

For a given muon, the expected relative resolution of $q/p$ is estimated as a function of its transverse momentum $\pt$ using a functional form,
\begin{equation}
\sigma_\mathrm{rel}^\mathrm{exp}(q/p) = \frac{a}{\pt} \oplus b \oplus c \cdot \pt,
\label{eq:highpt_res}
\end{equation}
where $\oplus$ denotes addition in quadrature and the coefficients $a$, $b$, and $c$ are obtained from fits to simulated samples. These samples include a realistic model of relative misalignments between MS chambers and between the ID and MS\@. The resolution is evaluated in bins of $|\eta|$, separately for muons with two and at least three precision stations. For each $|\eta|$ interval, the coefficients are extracted by fitting the function defined in Equation~\ref{eq:highpt_res} to the resolution measured at several $\pt$ values, based on Gaussian function fits to the core of the distribution of relative residuals:
\begin{equation}
\frac{(q/p)_\mathrm{reco} - (q/p)_\mathrm{gen}}{(q/p)_\mathrm{gen}},
\end{equation}
where $(q/p)_\mathrm{reco}$ and $(q/p)_\mathrm{gen}$ are the reconstructed and generator-level charge-over-momentum values, respectively. For a given muon, the expected $q/p$ relative resolution is used to define a threshold on the relative uncertainty of the combined track fit:
\begin{equation}
\frac{\sigma(q/p)}{|q/p|} < c_\mathrm{cut}(\pt) \cdot \sigma_\mathrm{rel}^\mathrm{exp}(q/p;\pt,|\eta|),
\end{equation}
where $c_\mathrm{cut}(\pt)$ is a coefficient that depends on $\pt$. The coefficient is set to 3.0 for $\pt \leq 1~\TeV$ and decreases linearly to 1.6 at $\pt = 5~\TeV$. Muons failing this requirement are classified as bad.

\subsubsection{The \lowPt\ selection working point}
\label{sssec:LowPt}

Only CB and IO muons are considered in the \lowPt\ selection WP\@. On average, muons lose approximately $3~\GeV$ of energy while traversing the calorimeters. As a result, at very low transverse momentum, a muon may not reach the middle station of the MS -- or even the MS itself -- resulting in reduced reconstruction efficiency for stand-alone MS tracks. For this reason, a substantial fraction of muons with transverse momenta of a few GeV are reconstructed only by the IO algorithm. These muons are required to be independently reconstructed also as ST muons to enhance purity. Furthermore, at least one precision station is required, except in the region $1.3 < |\eta| < 1.55$, where muons with $\pt > 3~\GeV$ generally have enough energy to reach the second station; in this case, at least two precision stations are required. Finally, the \lowPt\ WP transitions to the \medium\ WP above $\pt = 18~\GeV$, as the efficiency gain over \medium\ becomes marginal (already noticeable above $\pt = 10~\GeV$).

Further selection requirements are imposed to reject muons originating from light-hadron decays in flight. These decays typically produce a characteristic \emph{kink} in the trajectory reconstructed in the ID, due to the in-flight decay and the momentum carried away by the undetected neutrino; this kink provides an effective handle to reject non-prompt muons at low transverse momentum.

The \lowPt\ WP uses three variables, all designed to measure the presence of a kink along the ID track: the Momentum Balance Significance (MBS), the Scattering Neighbour Significance (SNS), and the Scattering Curvature Significance (SCS). MBS is defined as:
\begin{equation}
\mathrm{MBS} = \frac{\left|p_\mathrm{ID}-\hat{p}_\mathrm{MS}-E_\mathrm{loss}\right|}{\sigma(E_\mathrm{loss})},
\label{eq:MBS}
\end{equation}
where $p_\mathrm{ID}$ is the ID-track momentum at the beamline, and $\hat{p}_\mathrm{MS}$ is the momentum from the corresponding standalone MS track. The hat denotes that the MS momentum is evaluated at the entrance of the MS (i.e. after calorimeter traversal), rather than at the beamline. The energy deposited in the calorimeter is indicated by $E_\mathrm{loss}$, and $\sigma(E_\mathrm{loss})$ is its estimated uncertainty. The energy loss is estimated from a parameterisation of the expected energy loss in the traversed material. For unusually large energy losses, the estimate instead uses the calorimeter measurement when this is deemed reliable. If no MS momentum measurement is available, MBS is set to zero.

SNS and SCS are track-based estimators of trajectory kinks, computed by hypothesising a decay vertex between each pair of adjacent hits. They use the scattering angles and their uncertainties obtained from the track fit at scattering centres representing detector material. SNS is designed to identify groups of consecutive scattering centres along the track that together indicate a significant deviation, as expected from a decay in flight. It evaluates the cumulative effect of such scatterers, taking into account their spatial distribution and individual \emph{scattering angle significance}, defined as \(q\delta\phi / \sigma_{\delta\phi}\), where \(q\) is the charge of the track, \(\delta\phi\) is the scattering angle in the bending plane and \(\sigma_{\delta\phi}\) its uncertainty. SNS is evaluated for groups of neighbouring scattering centres delimited by successive track measurements. For each group containing at least two scattering centres, the signed scattering-angle significances are summed and divided by $\sqrt{N_{\mathrm{group}}}$, where $N_{\mathrm{group}}$ is the number of scattering centres in the group. The value with the largest absolute magnitude is retained:
\begin{equation}
\mathrm{SNS} = \max_{\text{groups}} \left| \frac{1}{\sqrt{N_{\mathrm{group}}}} \sum_{i=1}^{N_{\mathrm{group}}} q \frac{\delta\phi_i}{\sigma_{\delta\phi_i}} \right|\,.
\end{equation}

SCS quantifies the most pronounced change in the track's bending along its trajectory, which can indicate a decay in flight. It is calculated by considering each scattering centre along the track as a possible kink position, indexed by $s$, and evaluating the difference between the sums of scattering-angle significances before and from that position onwards. SCS is defined as the maximum absolute difference, normalised by the square root of the total number of scattering measurements $N$ considered:

\begin{equation}
\mathrm{SCS} = \frac{1}{\sqrt{N}} \max_s \left| \sum_{i=1}^{s-1} q\,\frac{\delta\phi_i}{\sigma_{\delta\phi_i}} - \sum_{i=s}^{N} q\,\frac{\delta\phi_i}{\sigma_{\delta\phi_i}} \right|\,.
\end{equation}

For each candidate split point, the two sums include all selected scattering centres before and after that point, respectively. Here, $N$ is the total number of scattering centres considered, which are restricted to the ID track or extend up to the calorimeter boundary according to the reconstruction configuration.

For the cut-based \lowPt\ WP, the values of MBS, SNS, and SCS are each required to be below three. Additionally, in the region $|\eta| > 1.55$, where the \medium\ WP already provides high efficiency at low $\pt$, its requirements are also applied to further suppress backgrounds from fake muons.

\subsubsection{Efficiencies and misidentification rates}

The efficiencies for prompt muons and muons from light-flavour hadron decays, evaluated in simulation for different identification WPs in the region $|\eta|<2.5$, are summarised in Table~\ref{tab:MCrates}. Since generator-level information for muons from light-flavour hadron decays is not available in the simulated samples, ID tracks are used as reference objects for the efficiency measurements. For each WP, the efficiency is calculated as the fraction of ID tracks associated with the corresponding generator-level muon category that are matched to a reconstructed muon satisfying the WP requirements. This quantity provides a good approximation of the combined reconstruction and identification efficiency, since the ID track reconstruction efficiency in simulation is close to unity (see Section~\ref{sec:eff}). The efficiencies are evaluated in a $\ttbar$ MC sample, separately for prompt muons from $W$ boson decays and muons from light-flavour hadron decays. Figure~\ref{fig:WP_eff_pt_eta_MC23ade} shows these efficiencies as functions of $\pt$ and $\eta$ for the various WPs.

As expected, the highest prompt-muon efficiency is achieved with the \loose\ WP, while the \tight\ WP yields the lowest misidentification rate. For $\pt>7$~\GeV, the \loose\ and \medium\ WPs are only different in the $|\eta|<0.1$ region. In the $3~\GeV < \pt < 5~\GeV$ range, the \lowPt\ WP offers efficiencies close to that of \loose, with significantly reduced misidentification rates. The \highPt\ WP exhibits substantially lower efficiency across all $\pt$ regions due to its stringent requirements, which are optimised for high-precision momentum reconstruction.

Misidentification rates are further reduced~-- typically by an order of magnitude or more~-- after the application of vertex association and isolation requirements, which are discussed in the following sections.

\begin{table}[t]
\centering
\caption{Reconstruction and identification efficiencies for prompt muons ($\epsilon_\mu$) and muons from light-flavour hadron decays ($\epsilon_\mathrm{LF}$) with $|\eta|<2.5$, evaluated using the procedure described in the text, for different identification WPs and $\pt$ regions in simulated events. The \tight\ WP selects no muons with $\pt<4~\GeV$. The statistical uncertainties are at least one order of magnitude smaller than the precision of the reported values.}
\begin{small}
\resizebox{\textwidth}{!}{%
\begin{tabular}{|c||c|c||c|c||c|c||c|c|}
\hline
& \multicolumn{2}{c||}{$3<\pt/\gev<5$} & \multicolumn{2}{c||}{$5<\pt/\gev<20$} & \multicolumn{2}{c||}{$20<\pt/\gev<100$} & \multicolumn{2}{c|}{$\pt>100~\GeV$} \\ \hline
Selection WP     & $\epsilon_\mu$ [\%] & $\epsilon_\mathrm{LF}$ [\%] & $\epsilon_\mu$ [\%] & $\epsilon_\mathrm{LF}$ [\%]
& $\epsilon_\mu$ [\%] & $\epsilon_\mathrm{LF}$ [\%]  & $\epsilon_\mu$ [\%] & $\epsilon_\mathrm{LF}$ [\%] \\
\hline\hline
\multicolumn{1}{|c||}{\loose} & 88.3 & 0.460 & 97.9 & 0.326 & 98.5 & 0.101 & 98.5 & 0.105 \\
\hline
\multicolumn{1}{|c||}{\medium} & 77.5 & 0.275 & 96.6 & 0.263 & 96.7 & 0.0829 & 96.5 & 0.0573 \\
\hline
\multicolumn{1}{|c||}{\tight} & 39.0 & 0.0565 & 90.6 & 0.0996 & 93.6 & 0.0375 & 93.3 & 0.0215 \\
\hline
\multicolumn{1}{|c||}{\lowPt} & 85.5 & 0.339 & 95.1 & 0.249 & 96.7 & 0.0816 & 96.5 & 0.0573 \\
\hline
\multicolumn{1}{|c||}{\highPt} & 49.2 & 0.141 & 82.2 & 0.186 & 83.8 & 0.0609 & 82.9 & 0.0358 \\
\hline
\end{tabular}%
}
\end{small}
\label{tab:MCrates}
\end{table}

\begin{figure}[tbp]
\centering

\begin{subfigure}[t]{0.49\textwidth}
\centering
\includegraphics[width=\linewidth]{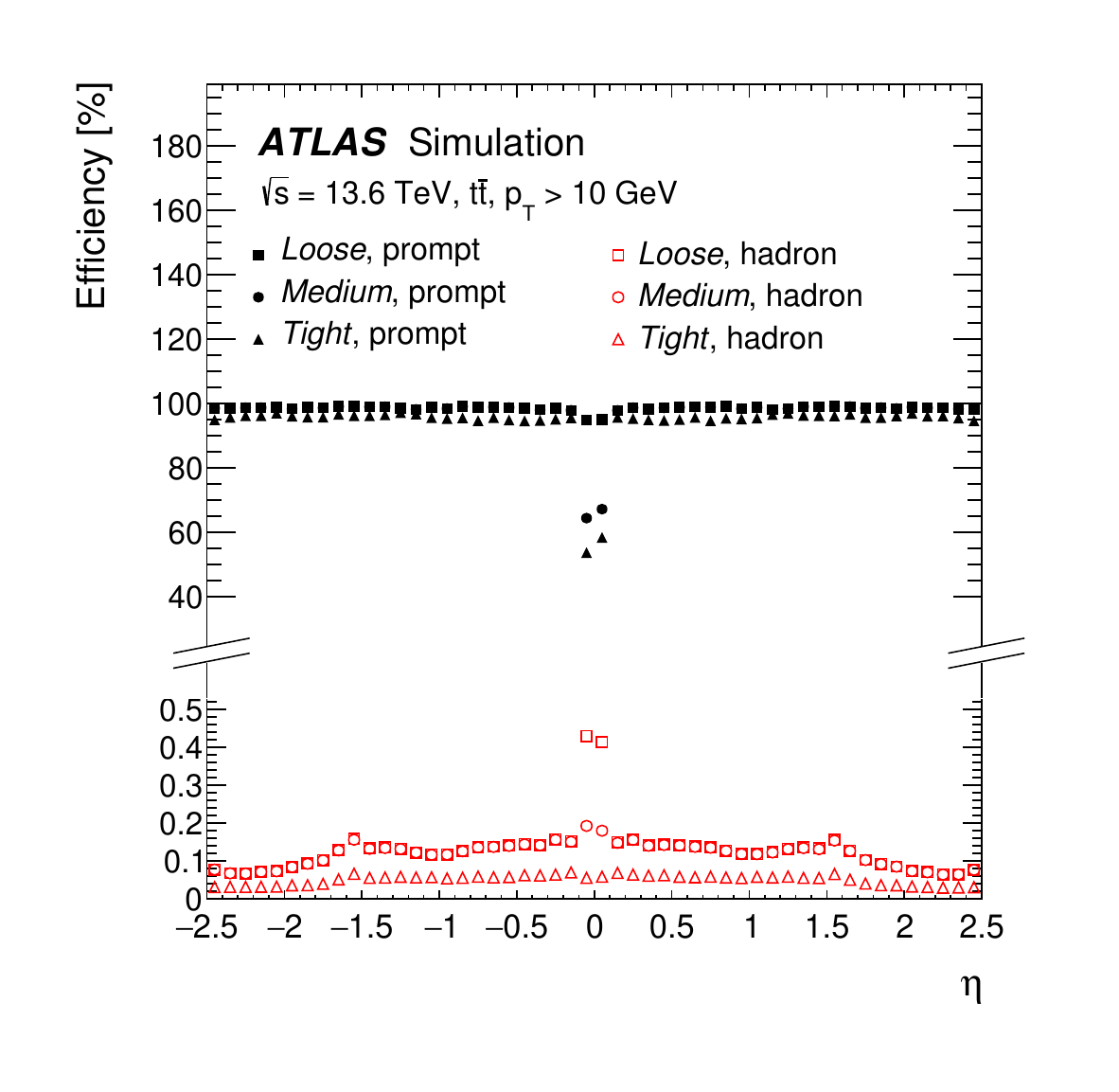}
\caption{}
\label{fig:WP_eff_pt_eta_MC23ade_1}
\end{subfigure}\hfill
\begin{subfigure}[t]{0.49\textwidth}
\centering
\includegraphics[width=\linewidth]{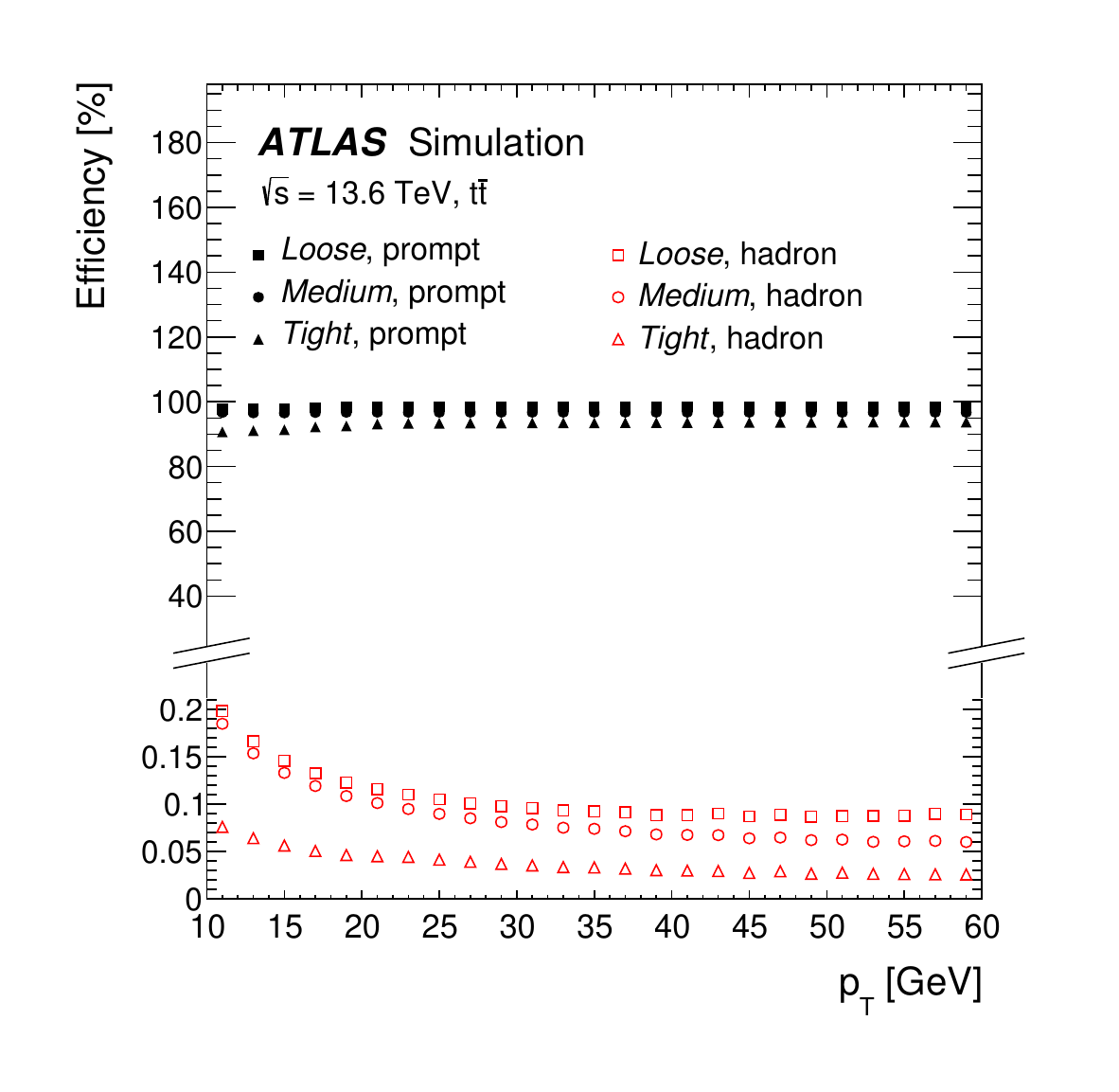}
\caption{}
\label{fig:WP_eff_pt_eta_MC23ade_2}
\end{subfigure}

\vspace{1ex}

\begin{subfigure}[t]{0.49\textwidth}
\centering
\includegraphics[width=\linewidth]{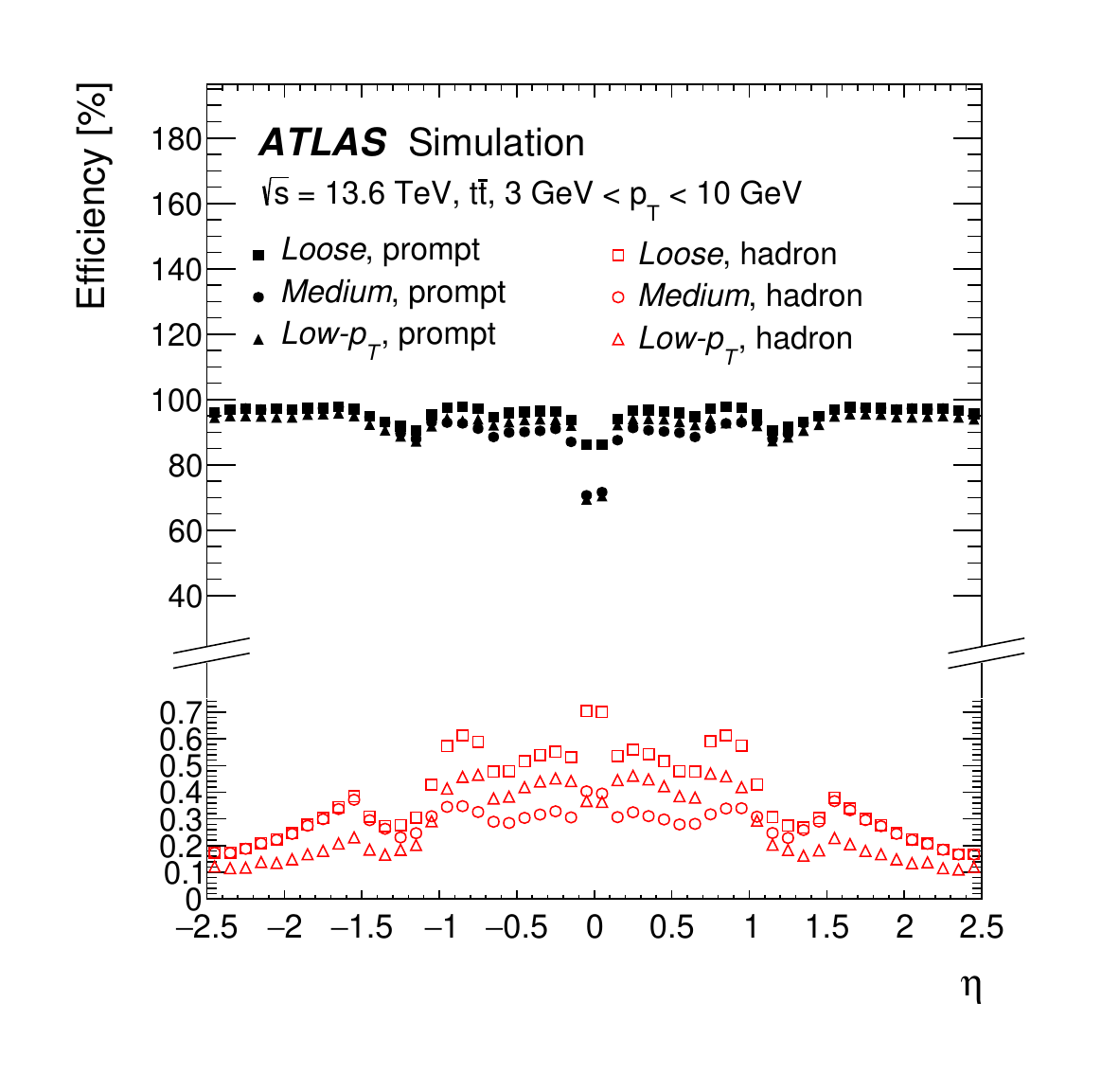}
\caption{}
\label{fig:WP_eff_pt_eta_MC23ade_3}
\end{subfigure}\hfill
\begin{subfigure}[t]{0.49\textwidth}
\centering
\includegraphics[width=\linewidth]{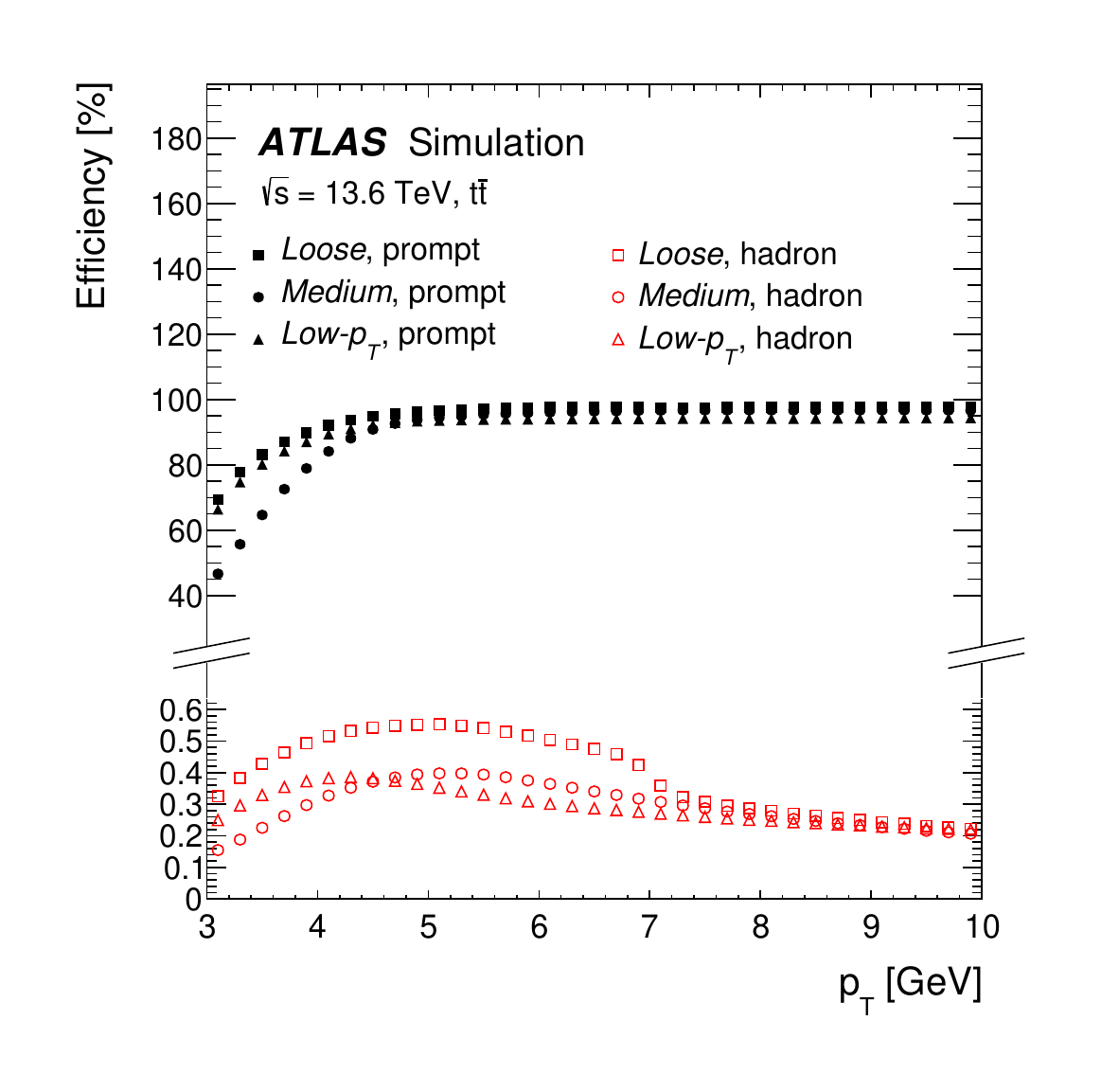}
\caption{}
\label{fig:WP_eff_pt_eta_MC23ade_4}
\end{subfigure}

\caption{Reconstruction and identification efficiency for prompt muons (filled markers) and muons from light-flavour hadron decays (open markers) as a function of $\eta$ (\subref{fig:WP_eff_pt_eta_MC23ade_1}, \subref{fig:WP_eff_pt_eta_MC23ade_3}) and $\pt$ (\subref{fig:WP_eff_pt_eta_MC23ade_2}, \subref{fig:WP_eff_pt_eta_MC23ade_4}) in simulated $\ttbar$ events, evaluated using the procedure described in the text. The top row shows the \loose, \medium, and \tight WPs for $\pt>10~\GeV$, while the bottom row compares the \lowPt, \loose, and \medium WPs for $3<\pt<10~\GeV$.}

\label{fig:WP_eff_pt_eta_MC23ade}
\end{figure}

\subsection{Vertex association criteria}
\label{subsec:ttva}

Selection requirements are applied to the impact parameters of muon tracks to suppress contributions from muons originating from hadron decays in flight and from other non-prompt sources, such as pile-up interactions or cosmic rays. These criteria, referred to as Track-to-Vertex Association (\ttva)~\cite{MUON-2018-03}, can be applied to muon candidates that have an ID track.

The transverse and longitudinal impact parameters are defined at the point of closest approach of the muon track to the beamline~\cite{IDTR-2022-04}. The former, $d_0$, is the distance in the plane perpendicular to the beamline at this point and is defined relative to the actual beamline axis rather than the reconstructed primary vertex, since the beam width is smaller than the typical uncertainty in the transverse position of the reconstructed primary vertex. The latter, $z_0$, is the coordinate along the beamline of this point of closest approach, this time defined relative to the reconstructed primary vertex position. The shortest distance of the muon track to the primary vertex (assumed to lie exactly on the beamline axis in the transverse plane) is then given by $|z_0|\sin\theta$, where $\theta$ is the polar angle of the track.

For tracks with $\pt > 10$~\GeV, the impact parameter resolution reaches approximately $10~\mu\mathrm{m}$ in the transverse plane and $50~\mu\mathrm{m}$ in the longitudinal direction. At lower $\pt$, the resolution degrades due to increased multiple scattering in detector material. The transverse impact parameter selection requirement is therefore defined in terms of $d_0$ significance, $|d_0|/\sigma(d_0)$. Here, $\sigma(d_0)$ accounts for both the estimated uncertainty from the track fit and the beam width, which is not negligible compared with the track-fit uncertainty for muons with intermediate to high \pt. The $d_0$ significance is required to be less than three. Finally, the muon track is required to satisfy $|z_0|\sin\theta < 0.5~\mathrm{mm}$ to ensure consistency with the reconstructed primary vertex.

The \ttva criteria efficiency for muons originating from $Z$ boson decays and satisfying the \loose\ identification WP is typically between 98\% and 99.5\% depending on their transverse momentum.

\subsection{Isolation requirements}
\label{subsec:iso}

Muon isolation provides an effective handle to distinguish prompt muons, as defined in Section~\ref{subsec:pid}, from muons originating from hadron decays by quantifying nearby activity around the muon. Isolation requirements are built using information from ID tracks~\cite{ATL-PHYS-PUB-2015-018}, clusters of energy in the calorimeters
~\cite{PERF-2014-07,JETM-2023-01}, or their combination through the particle-flow algorithm~\cite{PERF-2015-09}. In contrast, contributions from light-hadron decays or hadrons misidentified as muons are typically suppressed by the selection requirements described in Sections~\ref{subsec:pid} and~\ref{subsec:ttva}. Isolation WPs are defined to balance prompt-muon acceptance, rejection of non-prompt muons, and robustness in the presence of nearby activity.

Track-based isolation is defined as the scalar sum of the transverse momentum of ID tracks associated with the primary vertex, within an $\eta$--$\phi$ cone of radius $\Delta R$ around the muon, excluding the muon track itself. All isolation WPs use the variable cone size \ptvarcone[30], defined as $\Delta R = \min(10~\GeV/\pT^{\mu},\, 0.3)$, which improves background rejection in dense environments while maintaining high efficiency for energetic muons. The minimum track \pT threshold is either 500~\MeV\ or 1~\GeV, depending on the isolation WP: lower thresholds increase sensitivity to soft activity but also to pile-up, while higher thresholds offer better robustness. Pile-up mitigation is achieved by discarding tracks that fail to satisfy quality criteria based on hit requirements and tracks that are incompatible with the primary vertex, using a dedicated association algorithm. This algorithm first checks whether the track is most likely associated with the primary vertex based on vertex fit weights; if no such association is found, the track is accepted only if it satisfies loose vertex-association constraints~\cite{IDTR-2022-04}.

Calorimeter-based isolation, labelled as \topoetcone[20], is defined as the sum of the transverse energy of topological clusters~\cite{PERF-2014-07,JETM-2023-01} in a cone of size $\Delta R = 0.2$ around the muon's extrapolated position in the calorimeters, after subtracting the expected contribution from the muon's own energy deposit. Pile-up and underlying-event contributions are estimated by using an ambient energy-density technique and corrected on an event-by-event basis~\cite{Cacciari:2007fd}. This correction follows the same principles used in ATLAS jet calibration~\cite{PERF-2014-03}. Although effective on average, this correction introduces large fluctuations on an event-by-event basis, which degrade the resolution of calorimeter isolation variables. As a result, calorimeter-based isolation tends to have greater dependence on pile-up than track-based isolation. For this reason, isolation WPs that include calorimeter information also apply stricter requirements on the accompanying track-based isolation variable to ensure robust performance in high-pile-up environments.

Combining track-based and calorimeter-based isolation selections improves overall performance, as the two provide complementary sensitivity to hadronic activity. Track-based isolation offers superior resolution and lower pile-up dependence, owing to the precision of the ID and the rejection of pile-up tracks. It also benefits from better transverse momentum resolution for soft charged particles. Conversely, calorimeter-based isolation captures neutral particles and charged particles below the ID track \pT threshold, which are not accounted for by track-based methods.  However, since charged particles are measured by both the ID and the calorimeter systems, the two isolation types contain partially redundant information. The particle-flow algorithm reduces this redundancy by removing the calorimeter contributions associated with charged particles already accounted for by the track-based isolation, allowing a more effective combination of the complementary information provided by the two observables.

The particle-flow-based isolation variable combines a track-based isolation term, defined using \ptvarcone[30], with the transverse energy of neutral particle-flow objects within a cone of size $\Delta R = 0.2$ around the muon, \pflowiso[20]. The neutral component is corrected for the muon's own energy deposit and for pile-up, and is scaled by a weighting factor $w = 0.4$, which is optimised to enhance the rejection of non-prompt muons from hadron decays while preserving high efficiency for prompt muons. Pile-up and underlying-event contributions are estimated by using the ambient energy-density method and corrected for on an event-by-event basis. While this correction reduces the average pile-up bias, it introduces event-by-event fluctuations that degrade the resolution. However, because charged-particle contributions are removed before computing the neutral particle-flow isolation, the residual pile-up contamination is significantly lower than in calorimeter-based isolation, resulting in improved robustness in high-pile-up environments.

The definitions of the isolation WPs for muons are summarised in Table~\ref{tab:iso_wp_def}. Two loose WPs combine track isolation with either calorimeter or neutral particle-flow isolation, providing high efficiency for prompt muons. Two tight WPs use the same combinations but with tighter requirements, targeting stronger rejection of non-prompt muons. Their efficiencies are shown in Figure~\ref{fig:iso_eff_pt_eta_MC23ade}: loose (tight) WPs select prompt muons with efficiencies at the level of 90\% (80\%) with rejection fractions of about 90\% (95\%) for muons originating from HF hadron decays. The change in trend of the efficiency of particle-flow-based isolation WPs for muon momenta above 40~\GeV arises from the track selection criteria applied by the algorithm, which remove tracks with $\pt>40$~\GeV from particle-flow reconstruction~\cite{PERF-2015-09}. Table~\ref{tab:MCrates_iso} summarises the isolation efficiencies for prompt muons, $\epsilon_\mu$, and for HF-originated muons, $\epsilon_\mathrm{HF}$, estimated from simulated $\ttbar$ events, for muons satisfying the \medium\ identification WP and vertex-association selections in different \pt regions.

The choice of isolation WP depends on the analysis requirements: looser selections can be suitable for high-purity or multilepton final states, while tighter selections are often preferred in single-lepton analyses requiring stronger rejection of non-prompt muons. The choice should also account for the isolation requirements of the trigger algorithms used by the analysis, with offline selections typically required to be tighter than those applied at trigger level. Both particle-flow-based and conventional calorimeter-based WPs are provided to accommodate different analysis strategies and maintain compatibility with previously established isolation selections.
In addition to these cut-based working points, a muon isolation working point based on a transformer neural network was recently developed. Its definition, performance and calibration are presented in Ref.~\cite{MUON-2024-01}.

\begin{table}[htbp]
\setlength\extrarowheight{7pt}
\centering
\small
\caption{Muon isolation WP definitions used in \runthree. Each WP uses track isolation combined with either calorimeter or neutral particle-flow isolation.}
\begin{tabular}{|c||c||c|}
\hline
Isolation WP & Definition & Track \pT threshold \\
\hline
\isoPfLoose & $(\ptvarcone[30] + 0.4 \cdot \pflowiso[20]) < 0.16 \cdot \pT^{\mu}$  & \multirow{2}{*}{$\pT > 500$~\MeV} \\
\isoPfTight & $(\ptvarcone[30] + 0.4 \cdot \pflowiso[20]) < 0.045 \cdot \pT^{\mu}$ & \\
\hline
\isoLoose & $\ptvarcone[30] < 0.15 \cdot \pT^{\mu}$, $\topoetcone[20] < 0.3 \cdot \pT^{\mu}$  & \multirow{2}{*}{$\pT > 1$~\GeV} \\
\isoTight & $\ptvarcone[30] < 0.04 \cdot \pT^{\mu}$, $\topoetcone[20] < 0.15 \cdot \pT^{\mu}$ & \\
\hline
\end{tabular}
\label{tab:iso_wp_def}
\end{table}

\begin{table}[htbp]
\centering
\small
\caption{Isolation efficiencies for prompt muons ($\epsilon_\mu$) and muons from heavy-flavour hadron decays ($\epsilon_\mathrm{HF}$) in simulated $\ttbar$ events. Results are shown in four $\pt$ intervals for muons satisfying the \medium\ identification WP and vertex-association criteria. Statistical uncertainties are at least one order of magnitude smaller than the last digit.}
\begin{tabular}{|c||c|c||c|c||c|c||c|c|}
\hline
\multirow{2}{*}{Isolation WP} & \multicolumn{2}{c||}{$3 < \pt/\gev < 5$} & \multicolumn{2}{c||}{$5 < \pt/\gev < 20$} & \multicolumn{2}{c||}{$20 < \pt/\gev < 100$} & \multicolumn{2}{c|}{$\pt > 100$~\GeV} \\
\cline{2-9}
& $\epsilon_\mu$ [\%] & $\epsilon_{\text{HF}}$ [\%] & $\epsilon_\mu$ [\%] & $\epsilon_{\text{HF}}$ [\%] & $\epsilon_\mu$ [\%] & $\epsilon_{\text{HF}}$ [\%] & $\epsilon_\mu$ [\%] & $\epsilon_{\text{HF}}$ [\%] \\
\hline
\isoLoose & 59.6 & 11.5 & 80.4 & 6.09 & 95.2 & 5.83 & 99.3 & 17.2 \\
\isoTight & 50.4 & 9.48 & 64 & 3.8 & 86.9 & 1.14 & 98.4 & 3.61 \\
\isoPfLoose & 57.8 & 10 & 81 & 6.18 & 95.2 & 5.65 & 99.4 & 13.1 \\
\isoPfTight & 45.4 & 7.48 & 57.6 & 3.07 & 84.4 & 1.25 & 98 & 2.41 \\
\hline
\end{tabular}
\label{tab:MCrates_iso}
\end{table}

\begin{figure}[tbp]
\centering

\begin{subfigure}[t]{0.49\textwidth}
\centering
\includegraphics[width=\linewidth]{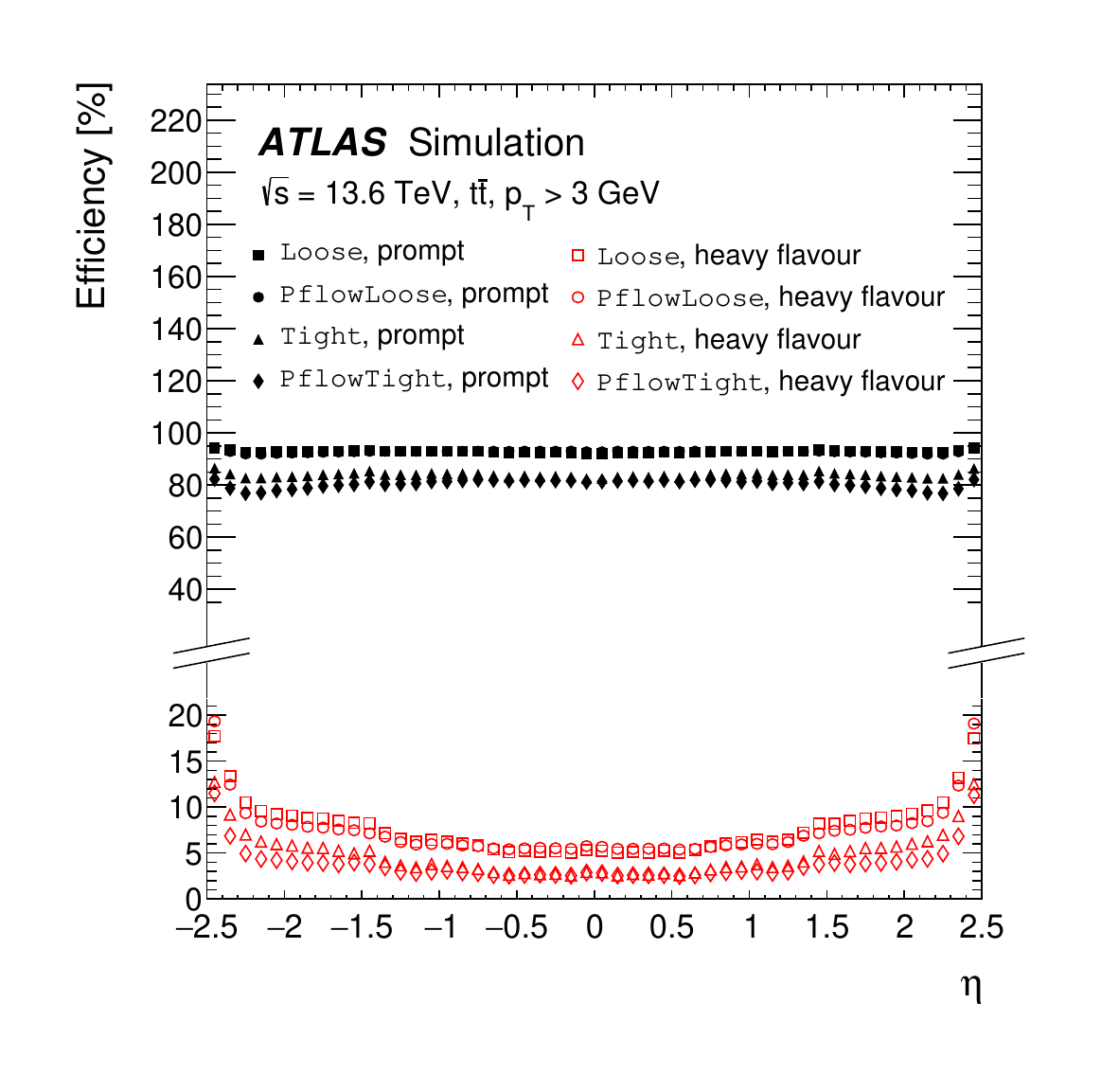}
\caption{}
\label{fig:iso_eff_eta}
\end{subfigure}\hfill
\begin{subfigure}[t]{0.49\textwidth}
\centering
\includegraphics[width=\linewidth]{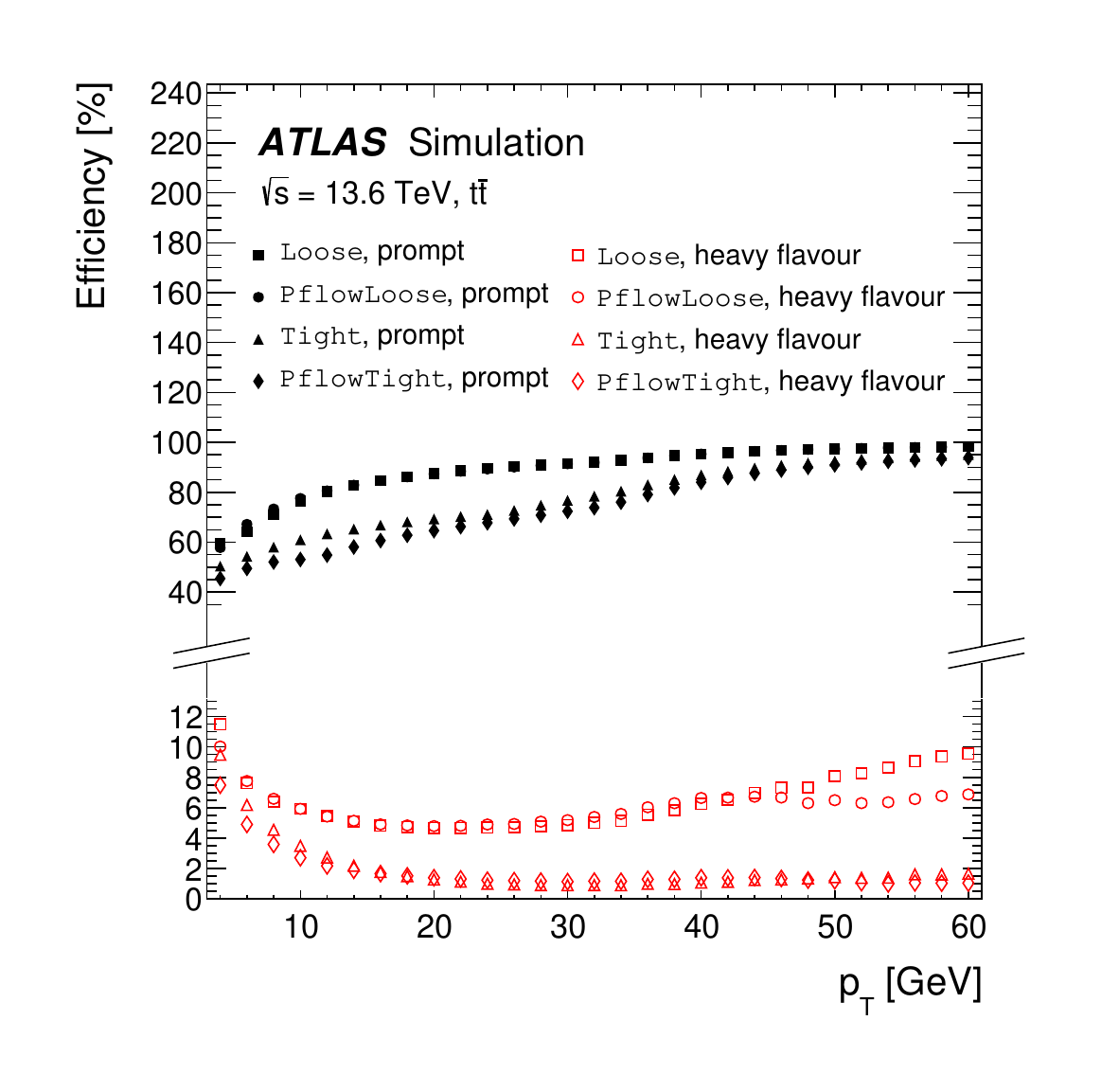}
\caption{}
\label{fig:iso_eff_pt}
\end{subfigure}

\caption{Isolation efficiency for prompt muons (filled markers) and muons originating from heavy-flavour decays (open markers) versus $\eta$ \subref{fig:iso_eff_eta} and $\pt$ \subref{fig:iso_eff_pt} in simulated $\ttbar$ events. All muons are requested to satisfy the \textit{Medium} WP and the \ttva selection.}

\label{fig:iso_eff_pt_eta_MC23ade}
\end{figure}

\subsection{Large Radius Tracking muons}
\label{subsec:LRTreco}

Displaced muons are a characteristic signature of long-lived particle scenarios, in which the muon production vertex is significantly displaced from the primary $pp$ interaction point~\cite{Alimena_2020}. In these topologies, the associated ID tracks can have large $|d_0|$ and $|z_0|$, so the standard (prompt) tracking, which is optimised for tracks originating near the interaction point, loses sensitivity. To recover these tracks, ATLAS employs a dedicated large-radius tracking (LRT) step in the ID, executed after the standard tracking iterations using detector hits not assigned to primary tracks, thereby providing an independent LRT track collection~\cite{IDTR-2021-03}. Complementary to the offline reconstruction, \runthree includes dedicated LRT-based triggers for displaced tracks/leptons, which enhance acceptance for large-impact-parameter signatures at the trigger level~\cite{TRIG-2022-01}.

The LRT configuration relaxes the pointing requirements (up to $|d_0|=300$ mm and $|z_0|=500$ mm), extends the tracking acceptance to $|\eta|<3.0$, and uses a higher minimum track $p_\mathrm{T}$ threshold while applying tighter track-quality selections to control the fake-track rate. Muon candidates can be formed by combining MS tracks with LRT tracks in the ID, thereby extending the reconstruction to muons with large impact parameters. LRT-based muons are selected using the \medium\ WP within $|\eta|<2.5$, which is defined by applying the standard \medium\ criteria and tested and validated for this topology. To avoid double counting, standard and LRT muon candidates sharing the same MS track are subject to overlap removal. Preference is given to a candidate satisfying the \loose identification criteria, then to a combined muon and, if both candidates are combined muons, to the one with the smaller $\Delta\eta$ between the ID and MS tracks. Any remaining tie is resolved in favour of the standard muon.

\subsection{Development of a Machine Learning based \tight WP}
\label{ssec:tightNNWP}

The \tight\ WP provides a clean sample of muons for analyses that are significantly affected by backgrounds from fake muon tracks and in-flight decays of LF hadrons. However, these backgrounds can remain significant in the very low \pt regime.  This is particularly relevant for analyses targeting muons originating from HF hadron decays, for example when identifying hadronic jets containing HF hadrons using muon-based information~\cite{PERF-2012-04,TOPQ-2017-17}.
The \tightNN WP is designed to improve the discrimination between muons originating from HF hadron decays and those originating from LF hadron ones. Muons are first required to satisfy the \medium\ WP\@. A Deep Neural Network (DNN), implemented using the Keras API~\cite{chollet2015keras} within the TensorFlow framework~\cite{tensorflow2015-whitepaper}, is then applied. Depending on the chosen DNN score requirement, the improved discrimination can be exploited either to enhance background rejection at a given signal efficiency or to increase signal efficiency at a given background rejection level. The benchmark operating point considered in this study is chosen to improve background rejection while maintaining a signal efficiency comparable to that of the cut-based \tight WP.

The DNN uses 24 input variables as discriminating features, including the track quality variables introduced in Sections~\ref{ssec:LowMediumTight} and~\ref{sssec:LowPt} and the number of hits in the different stations of the MS included in the reconstructed muon track. A permutation-based feature-importance study identifies $q/p~\mathrm{compatibility}$ (see Equation~\ref{eq:qOverPCompatibility}), MBS (see Equation \ref{eq:MBS}), $\rho^\prime$ (see Equation~\ref{eq:rhoPrime}), and the normalised $\chi^2$ of the combined track fit as the most important ones.
The model is trained on a sample of $t\bar{t}$ events, selecting muons with a transverse momentum of at least 4~\GeV that are spatially matched to hadronic jets and that satisfy the \medium WP. The sample is divided into three independent samples: 60\% for training, 20\% for validation, and 20\% for testing. No evidence of overtraining is observed, with compatible performance on the three samples.
The DNN assigns each muon a score between zero and one, with larger values corresponding to signal candidates. A benchmark operating point for the \tightNN WP is defined by requiring the score to be greater than 0.80. This requirement provides a signal efficiency comparable to that of the cut-based \tight\ WP in the simulated sample considered, while achieving significantly better background rejection, by up to a factor of two at low \pt. The Receiver Operating Characteristic (ROC) curve of the DNN classifier is shown in Figure~\ref{fig:SMTAUC}. The areas under the curve (AUCs) are 0.903 and 0.902 for the validation and test samples, respectively. The close agreement between the two curves indicates that the discrimination performance observed in the validation sample is retained in the independent test sample.
The performance of the \tightNN WP on signal and background events studied in simulated events is presented in more detail in Section~\ref{sec7:SMT}.

\begin{figure*}[th]
\centering
\includegraphics[width=0.80\linewidth]{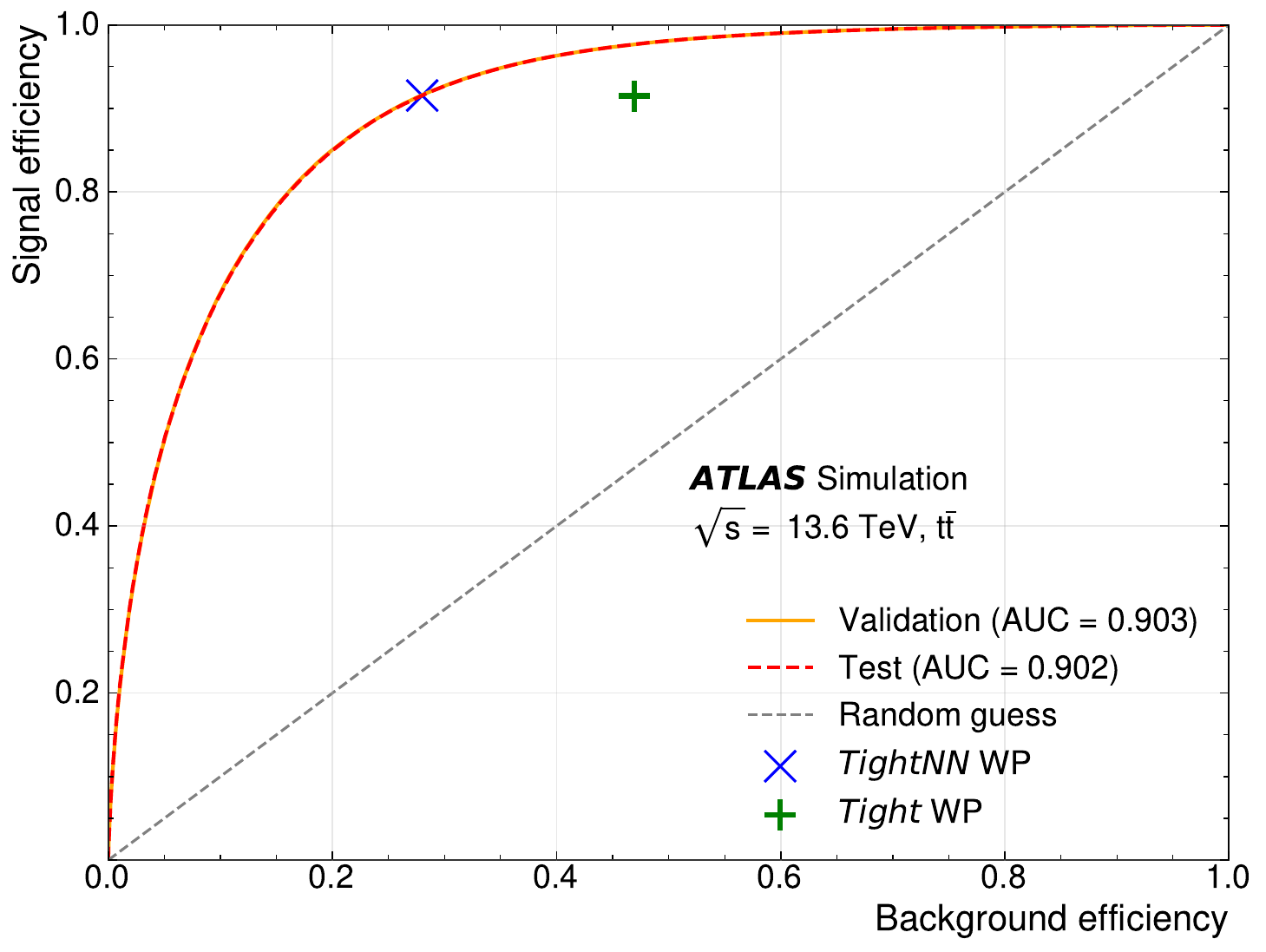}
\caption{
ROC curve for the \tightNN WP, obtained scanning different cuts on the score resulting from the algorithm in simulated \ttbar events. The signal and background efficiencies are evaluated for muons from heavy-flavour and light-flavour hadron decays, respectively, spatially associated with hadronic jets and satisfying the \medium WP, as described in the text.
The curve is plotted for the validation and test samples, and compared for reference with the performance of a fully random selection algorithm. The validation and test curves overlap, showing that performance on the two samples are equivalent. The corresponding areas under the curve are, respectively, 0.903 and 0.902. The crosses indicate the benchmark operating point corresponding to a score requirement of 0.80 and the performance of the cut-based \tight WP, shown for comparison.
}
\label{fig:SMTAUC}
\end{figure*}


\FloatBarrier
\section{Muon efficiency measurements}
\label{sec:eff}


Measurements of the reconstruction and identification efficiency of the different WPs introduced in the previous section, of \ttva, and of the isolation for muons are performed following the methodologies described in Ref.~\cite{MUON-2018-03}, which are updated, as described below, to improve the robustness and precision of the measurements.
Samples of \Zmm and \Jmm events are selected from real and simulated data samples described in Section~\ref{sec:datasets}. The \textit{tag-and-probe} method is used: a set of stringent quality cuts is applied on one leg of the di-muon decay, called the \textit{tag}, while a looser set of cuts is applied to the second leg, the \textit{probe}. With these selections, relatively pure samples of \Zmm and \Jmm events can be obtained. Significant background contributions to the measurements are subtracted using data-driven techniques or estimated by using MC simulations. Then, the efficiency of a given set of cuts $X$ is measured as the fraction of probes that satisfy the $X$ criterion. The procedure requires a definition of the probe selection that avoids possible biases to the efficiency measurements, or that corrects for them, as detailed below; hence different criteria $X$ will require an appropriate probe definition.
Efficiencies are typically measured differentially as a function of one or two variables, since higher-dimensional approaches would be limited by the available sample size, reducing the stability of the measurements.
The efficiencies in data and MC simulation for a given quality criterion $X$ are used to calculate the efficiency scale factors defined as:

\begin{equation}
SF_X(\vec{x})=\frac{\epsilon^{\mathrm{data}}_{X}(\vec{x})}{\epsilon^{\mathrm{MC}}_{X}(\vec{x})}~,
\end{equation}

where $\vec{x}$ represents the quantities in which the measurement is performed differentially. The scale factors can finally be applied as multiplicative weights to simulated events to obtain an accurate simulation of the muon performance measured in real data.

Although the analysis was performed using data for all three data-taking periods (2022, 2023, and 2024), and all results are publicly available, only the results obtained using the 2024 data are presented here for most WPs. As discussed in Section~\ref{sec:datasample}, the commissioning activities of the NSWs in 2022 led to a lower efficiency of the muon spectrometer endcaps during that data-taking period. For most WPs the impact of the NSWs commissioning in 2022 is at the level of a few percent, with a slightly larger effect at low \pt, as shown in Sections~\ref{ssec:effZresults} and~\ref{ssec:effJPSIresults}. For WPs relying on muon reconstruction in all three layers of the muon spectrometer, the resulting drop in efficiency can reach up to 40\%, as illustrated for example in Section~\ref{ssec:highetaEff}.

\subsection{Probe definitions}
\label{ssec:ProbesDef}

Using the different reconstruction algorithms discussed in Section~\ref{sec:muonreco}, several definitions of muon probes are possible, depending on the quality criterion $X$ that must be calibrated or for the determination of uncertainties associated with the measurement:

\begin{itemize}
\item ID probes: inner detector tracks;
\item MS probes: muon spectrometer extrapolated tracks;
\item CT probes: inner detector tracks that also satisfy the calorimeter muon reconstruction;
\item ST probes: inner detector tracks satisfying the segment tagged reconstruction;
\item two-track probes: muon spectrometer tracks within $\Delta R<0.05$ from an inner detector track;
\item generator-level muon probes, useful for closure uncertainty measurements;
\item loose probes: muon candidates satisfying the \loose WP\@.
\end{itemize}

The $\Delta R<0.05$ requirement is chosen to retain nearly all genuine ID--MS track matches, given the typical $\Delta R$ resolution of 0.005--0.01, while suppressing combinatorial associations.

\subsection{Reconstruction and identification efficiency measurement in \Zmm events within $|\eta|<$2.5}
\label{ssec:recoEff}

The efficiency of reconstructing muon tracks in the inner detector can be measured using MS probes, exploiting the independent reconstruction in the inner detector and the muon spectrometer:

\begin{equation}
\effi{\text{ID}}\approx\effi{\text{ID}|\text{MS}}.
\label{eq:effID}
\end{equation}

Within the ID acceptance, all identification WPs require an ID track. The efficiency of a working point (X) can therefore be factorised into the ID reconstruction efficiency and the conditional efficiency of satisfying (X) given an ID track:

\begin{equation}
\effi{\text{X}} = \effi{\text{X} | \text{ID}}\effi{\text{ID}}.
\label{eq:effX1}
\end{equation}

The \loose and \medium WPs also accept muons without an ID track beyond the ID acceptance; their efficiency calibration is discussed separately in \refS{ssec:highetaEff}. Using the approximation in Equation \ref{eq:effID}, the efficiency within the ID acceptance can be written as:

\begin{equation}
\effi{\text{X}} \approx \effi{\text{X} | \text{ID}}\effi{\text{ID}|\text{MS}}.
\label{eq:effX2}
\end{equation}

The measurement of the second term is straightforward using MS probes, which are extremely pure. The first term could be measured with ID probes, but these are typically affected by a percent-level background contamination, mostly combinatorial, arising from the high multiplicity of tracks in proton–proton collisions. To reduce this background contribution and improve the precision of the measurement, the efficiency is further decomposed as follows:

\begin{equation}
\begin{split}
\effi{\text{X}} &\approx
\left[
\effi{\text{X} \land \text{MS} | \text{ID}}
+ \effi{\text{X} \land \neg \text{MS} | \text{ID}}
\right]\effi{\text{ID} | \text{MS}} \\
&=
\left[
\effi{\text{X} | \text{ID} \land \text{MS}}
\effi{\text{MS} | \text{ID}}
+ \effi{\text{X} \land \neg \text{MS} | \text{ID}}
\right]\effi{\text{ID} | \text{MS}}.
\end{split}
\label{eq:effX4}
\end{equation}

Finally, the following approximation is applied:

\begin{equation}
\effi{\text{MS}|\text{ID}}\approx\effi{\text{MS}|\text{CT}}
\label{eq:effX5}
\end{equation}

because CT probes are affected by a much lower level of background. This approximation is valid at the per-mille level, and its impact is evaluated through the method-bias uncertainty discussed in \refS{ssec:ZEffUnc}. The final expression used for the measurement is thus:

\begin{equation}
\effi{\text{X}} = [\effi{\text{X} | \text{ID} \land \text{MS}}\effi{\text{MS}|\text{CT}}+\effi{\text{X}\land \neg \text{MS}| \text{CT}}]\effi{\text{ID}|\text{MS}}
\label{eq:effX6}
\end{equation}

where the individual terms are measured using:

\begin{itemize}
\item $\effi{\text{X} | \text{ID} \land \text{MS}}$: two-track probes;
\item $\effi{\text{MS}|\text{CT}}$: CT probes;
\item $\effi{\text{X}\land \neg \text{MS}| \text{CT}}$: CT probes; this term represents the contribution of muons with no track in the spectrometer to the $X$ WP (which may or may not be 0, depending on the actual WP);
\item $\effi{\text{ID}|\text{MS}}$: MS probes.
\end{itemize}

Now all the terms can be measured with a very low level of background, allowing for a very precise measurement. This technique, introduced in Ref.~\cite{MUON-2018-03}, significantly reduces measurement uncertainties associated with the method, which are described in the following.

\subsubsection{Selection}
\label{ssec:ZEffSel}

Events are selected using a single muon trigger that requires an isolated muon with $\pt>26$~\gev~\cite{TRIG-2022-01}. The tag muon is requested to satisfy the following cuts:
\begin{itemize}
\item $\pt>27.3$~\gev to lie in the trigger efficiency plateau, and $|\eta|<$2.5;
\item satisfy the \medium WP;
\item  \ttva cuts $|\frac{d_0}{\sigma(d_0)}|<3$, $|z_0 \sin\theta|<0.5$~mm;
\item isolation: the \isoTight isolation WP introduced in Section~\ref{subsec:iso} is applied.
\end{itemize}

The tag muon is explicitly requested to be matched with the trigger selecting the event, to avoid biases due to events satisfying the trigger selection only due to the probe side of the decay.

For the \Zmm measurement CT, two-track and MS probes, as defined in Section~\ref{ssec:ProbesDef}, are used for the measurement and are required to satisfy the following cuts:

\begin{itemize}
\item  \pt$>$10~\gev and $|\eta|<2.5$;
\item isolation cuts $\ptvarcone[20]/\pt<0.06$ and $\topoetcone[20]/\pt<0.1$.
\end{itemize}

CT and two-track probes are also requested to satisfy the \ttva cuts $|d_{0}/\sigma(d_{0})|<3$ and $|z_{0}\sin\theta|<0.5$~mm.

Tag and probe pairs are selected if they have opposite charge and if their invariant mass is between 61 and 119~\gev. The relatively wide invariant mass window is chosen to include regions away from the $Z$-boson peak, providing additional constraints on the background contribution in the signal extraction fit. Multiple pairs of tag and probes in the same event are all taken into account.

After selecting a tag and probe pair, the previously introduced efficiency terms are measured as the fraction of probes that are matched with a muon satisfying the appropriate criterion within $\Delta R<0.05$. For example, $\effi{\text{X} | \text{ID} \land \text{MS}}$ is measured as the fraction of two-track probes that are angularly matched with a muon candidate satisfying the WP $X$. In real data, this requires a background subtraction strategy, which is discussed in the following.

\subsubsection{Background estimate}

All processes resulting in a pair of prompt muons with opposite charges (e.g. \ttbar or \Ztautau with subsequent $\tau \to \mu \nu$ decays) are modelled using simulation and are taken into account as signal. Reducible backgrounds, i.e. processes in which the selected probe is misidentified as a muon, such as QCD multijet production, are estimated by using a data-driven technique.
This background is described using the following functional form:

\begin{equation}
f(m_{\mathrm{TP}})= (1-\frac{m_{\mathrm{TP}}}{\Lambda})^{p1}(\frac{m_{\mathrm{TP}}}{\Lambda})^{p2},
\label{eq:TPbkg}
\end{equation}

$m_{\mathrm{TP}}$ being the invariant mass of the tag and probe pair. The $\Lambda$ parameter is set to 2.5 times the upper limit of the invariant-mass window of 119~\gev. The $p1$ and $p2$ parameters are measured in a data control region defined by events where tag and probe pairs have the same charge; the small contribution due to prompt muons (e.g., from diboson production or due to charge-flip) in this control region is estimated in simulation and subtracted. The assumption that the invariant mass distributions of the reducible background have compatible shapes in same-charge and opposite-charge events is validated using simulation. Having fixed the shape of the background, its normalisation is extracted in the signal region by fitting the data, using the functional form of Equation~\ref{eq:TPbkg} to describe the background and a template produced in simulation for signal events, as shown in Figure~\ref{fig:Zfit}. It must be noted that uncalibrated muon momenta are used for this measurement; validation tests performed by applying the muon momentum calibration showed an impact on efficiency results much smaller than their associated uncertainties. Thus, it is preferred to keep the efficiency and momentum calibrations independent. This procedure is performed separately on the total probe and on the matched probe distributions, which define the denominator and numerator, respectively, for the efficiency measurement.

\begin{figure*}[th]
\centering
\begin{subfigure}[b]{0.49\linewidth}
\includegraphics[width=\linewidth]{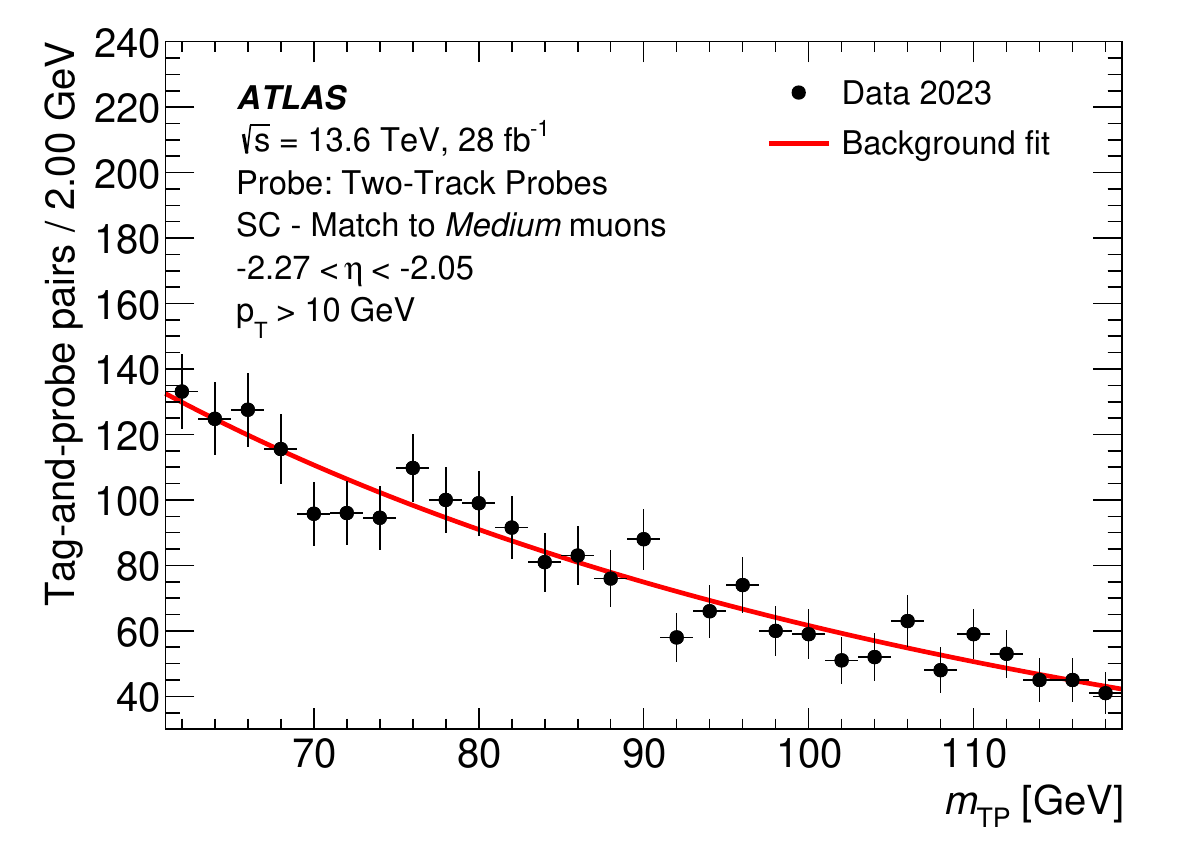}
\caption{}
\label{fig:recoeff:scfit}
\end{subfigure}
\begin{subfigure}[b]{0.49\linewidth}
\includegraphics[width=\linewidth]{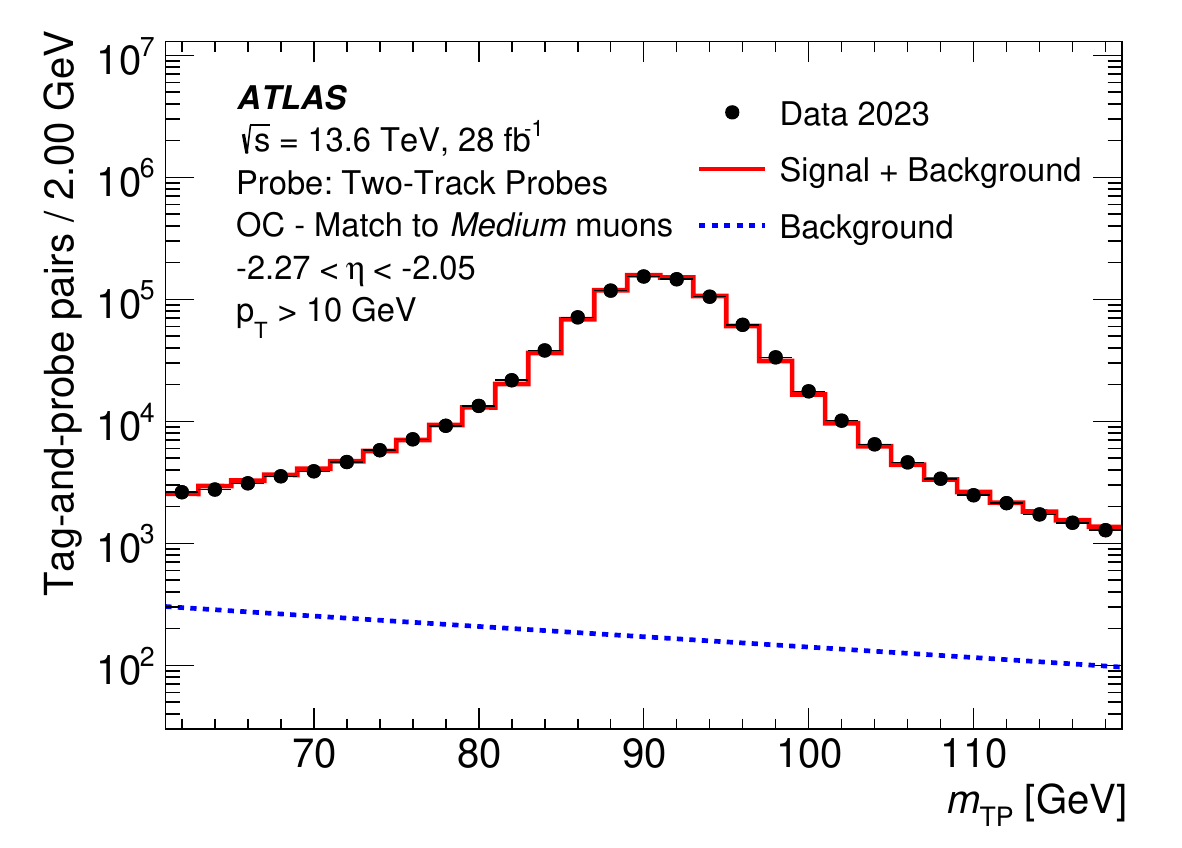}
\caption{}
\label{fig:recoeff:ocfit}
\end{subfigure}
\caption{
Fit performed on the 2023 data sample \subref{fig:recoeff:scfit} on same-charge (SC), and \subref{fig:recoeff:ocfit} on opposite-charge (OC) tag-and-probe pairs using the background fit from the SC data sample as the background template,
and the shape of the signal MC simulation as the signal component of the fit, for two-track probes in
the kinematic range of \pt$>$\SI{10}{\GeV}, $-2.27<\eta<-2.05$.
}
\label{fig:Zfit}
\end{figure*}

\subsubsection{Uncertainties}
\label{ssec:ZEffUnc}

The following sources of uncertainty are considered in the measurement:
\begin{itemize}
\item the statistical uncertainty in data is typically below the per-mille level over most of the phase space, with the possible exception of poorly instrumented detector regions with reduced acceptance;
\item the statistical uncertainty in simulation is of a similar size or smaller;
\item method uncertainty is measured by performing a generator-level closure test on simulation using generator-level probes; the non-closure observed in simulation, expected due to the approximations applied in Equation~\ref{eq:effX6} (dominated by that of Equation~\ref{eq:effX5}), is assigned as an uncertainty and represents the dominant effect in most of the phase space of the measurement;
\item background template shape is evaluated by varying the fitted $p1$ and $p2$ parameters in Equation~\ref{eq:TPbkg} by their uncertainties, usually resulting in a sub-per-mille impact;
\item background normalisation is measured by changing the background fitted in the signal region by its uncertainty, which results in an extremely small uncertainty;
\item the choice of $\Lambda$ in Equation~\ref{eq:TPbkg} is measured by varying its nominal value by $\pm20\%$, resulting in an effect at the sub-per-mille level;
\item probe matching, where applicable, is evaluated by changing the matching criterion from the default angular matching to a criterion explicitly requiring that the probe track is selected by the algorithm that reconstructed the matching track; the impact is at the sub-per-mille level;
\item the luminosity used for the normalisation of simulated contributions subtracted from the same charge control region is varied by its uncertainty, with negligible effects on the measurement;
\item the cross-sections of the MC samples used to derive the signal template are varied within their uncertainties, with negligible effects on the measurement.
\end{itemize}

Statistical uncertainties in the data and simulated efficiencies are evaluated using the normal approximation for weighted yields.
A dedicated treatment based on 68\% Wilson intervals~\cite{Wilson1927} is applied when the matched-probe yield has a relative uncertainty above 10\%, while Clopper--Pearson intervals~\cite{ClopperPearson1934} are used for possible cases where $\epsilon=1$.

For analyses using the \emph{BadMuonVeto} selection, an additional systematic uncertainty is provided on the muon identification efficiency scale factors. Since the available $Z\to\mu\mu$ samples are limited in the relevant very high-\pt\ regime, the uncertainty is derived from an inclusive sample of high-\pt\ muon candidates, requiring the \highPt\ WP except for the \emph{BadMuonVeto} itself. The fraction of muon candidates satisfying the veto is compared between data and Drell--Yan MC samples with dilepton invariant masses up to several \TeV. The observed discrepancy is assigned as the systematic uncertainty, which reaches approximately $55\%$ for $\pt > 3~\TeV$ in the region $|\eta| < 1.3$~\cite{MUON-2018-03}.

\subsection{\ttva efficiency measurement in \Zmm events}

The efficiency of \ttva cuts introduced in Section~\ref{subsec:ttva} is measured in data and simulation using \Zmm events with a tag-and-probe approach similar to that introduced in Section~\ref{ssec:recoEff}. The same selection is applied on the tag side, while in this case loose probes can be used, i.e. fully reconstructed muon candidates satisfying the \loose WP\@. Probes with $\pt>3$~\GeV and $|\eta| \leq 2.7$ are selected. For this measurement, there is no need for a decomposition into several terms, and the efficiency can be measured as the fraction of probes satisfying the \ttva cuts. Background contributions are estimated following the same strategy as Section~\ref{ssec:recoEff}. The same systematic uncertainty model is considered, except the method uncertainty and probe matching, which are not relevant for this measurement considering that the same muon WP is used for probes and match definitions. The statistical uncertainty in data is the dominant source of uncertainty at low \pt, while the uncertainty in the data-driven background estimate dominates at high \pt.

\subsection{Isolation efficiency measurement in \Zmm events}

The efficiency of isolation WPs introduced in Section~\ref{subsec:iso} is measured using the same methodology described for the \ttva efficiency measurement. Probes are requested to satisfy tight requirements on the \ttva, namely $|d_0/\sigma(d_0)|<$3 and $|z_0\sin\theta|<$0.5~mm. The tag and probe pairs are also required to have an angular distance $\Delta R>0.3$ to avoid having the tag inside the isolation cone of the probe. The invariant mass of the tag and probe pair is required to be between 81 and 101 \gev. The narrower mass window is chosen to account for the different background composition of the isolation measurement, for which isolation requirements cannot be imposed on the probes. The systematic model of the \ttva measurement is applied here as well, but additional sources of uncertainty are considered:

\begin{itemize}
\item mass window: the tag-and-probe invariant-mass selection is changed to 86--96~\gev and 71--101~\gev, resulting in a sub-percent-level uncertainty, except in the very low \pt region;
\item modelling uncertainty: a conservative uncertainty is assigned to the isolation scale factors to account for their dependence on the choice of MC generator, by comparing results obtained with the nominal \POWHEGBOX[v1]+\PYTHIA[8.186] and alternative \SHERPA[2.2.14] \Zmm samples. This is the dominant uncertainty over most of the phase space of the measurement and accounts for possible process-dependent variations in the scale factors arising from differences in the level of hadronic activity.
\end{itemize}

\subsection{Efficiency measurement in \Jmm events}

To study the muon reconstruction and identification efficiency at low \pt, \Jmm events are used. A tag-and-probe method similar to that discussed for \Zmm events is employed, but with a modified strategy optimised for the higher level of background present in this case. Furthermore, CT probes are only available for $\pt>5$~\gev, and below that threshold, ST probes need to be used. Using the assumptions discussed in \refS{ssec:recoEff}, the efficiency is further decomposed using ST probes as follows:

\begin{equation}
\begin{split}
\effi{\text{X}} \approx \effi{\text{\text{X}} | \text{ID}}\effi{\text{ID}|\text{MS}} =  \frac{\effi{\text{\text{X}} | \text{ST}}}{\effi{\text{\text{ST}} | \text{X}}}\effi{\text{\text{ST}} | \text{ID}}\effi{\text{ID}|\text{MS}} \approx
\\
\frac{\effi{\text{\text{X}} | \text{ST}}}{\effi{\text{\text{ST}} | \text{X}}}\effi{\text{\text{ST}} | \text{ID}~\text{if}~\pt< 5~\gev,~\text{CT}~\text{if}~\pt \geq 5~\gev}\effi{\text{ID}|\text{MS}}
\end{split}
\label{eq:effJP}
\end{equation}

To measure the $\epsilon(ST|ID\ or\ CT)$ efficiency term, ID probes are used below $5~\GeV$, while at higher \pt, CT probes are used. This term is close to unity in most of the phase-space and only has a weak \pt dependency. The main identification efficiency, $\epsilon(X\mid\mathrm{ST})$, is measured with ST probes, which have less background than ID probes. The bias term $\epsilon(\mathrm{ST}\mid X)$ is neglected because the ST requirement is looser than the identification criteria considered. The use of ID or CT probes for the main efficiency term ($\effi{\text{\text{X}} | \text{ST}}$) was also tested, but this resulted in less stable fits and larger generator-level closure uncertainties.

\subsubsection{Selection}

Events selected by single-muon triggers and those selected by special triggers dedicated to the \Jmm topology are collected into different data streams for the 2022 and 2023 data-taking periods, as detailed in Ref.~\cite{TRIG-2022-01}: the \textit{Main} stream for the former and the \textit{BPhys delayed} stream for the latter. In the first case, two trigger algorithms are used in logical OR: one requiring an isolated muon with $\pt>26$~\gev, the second one (prescaled) requiring a muon with $\pt>6$~\gev and not applying any requirements on tracking. For the second stream, events satisfying the triggers used in the first case are vetoed to avoid any overlap, and a trigger algorithm is used that requires a muon with $\pt>10$~\gev and an additional track, with an invariant mass reconstructed for the muon-track pair between 2.5 and 3.5~\gev.
In the 2024 data taking period all the trigger algorithms are included in the \textit{Main} stream.

Muon candidates satisfying the \tight WP and with $\pt>6$~\gev, $|\eta|<2.4$ are selected as tag muons. They are also required to be matched with the trigger selecting the event, to avoid biasing the measurement.
The measurement of the different elements of Equation~\ref{eq:effJP} uses CT, ST, and MS probes with \pt$>$~5 \gev and $|\eta| \leq 2.5$. For the \lowPt WP, the threshold is lowered to \pt$>$~3.5 \gev,  using ID probes below 5~\gev.
The longitudinal impact parameter $z_0$ of the tag and the probe is requested to be consistent within 5~mm. The tag and probe pair is requested to be oppositely charged and to have an invariant mass between 2.7 and 3.5~\gev. Once a pair is selected, probes are matched with a muon candidate satisfying a given criterion \textit{X} as described in Section~\ref{ssec:ZEffSel}.

\subsubsection{Background estimate}

Backgrounds for all probes and for matched probes are measured simultaneously with a maximal likelihood fit, which uses a Crystal Ball function~\cite{Crystal} for the signal description. For the background contributions, first, second, and third order polynomial functions are considered, selecting the one resulting in the best $\chi^{2}/NDOF$ for the fit. An example of the fit is shown in Figure~\ref{fig:recoeff:jpsifit}.

\begin{figure*}[th]
\centering
\begin{subfigure}[b]{0.49\linewidth}
\includegraphics[width=\linewidth]{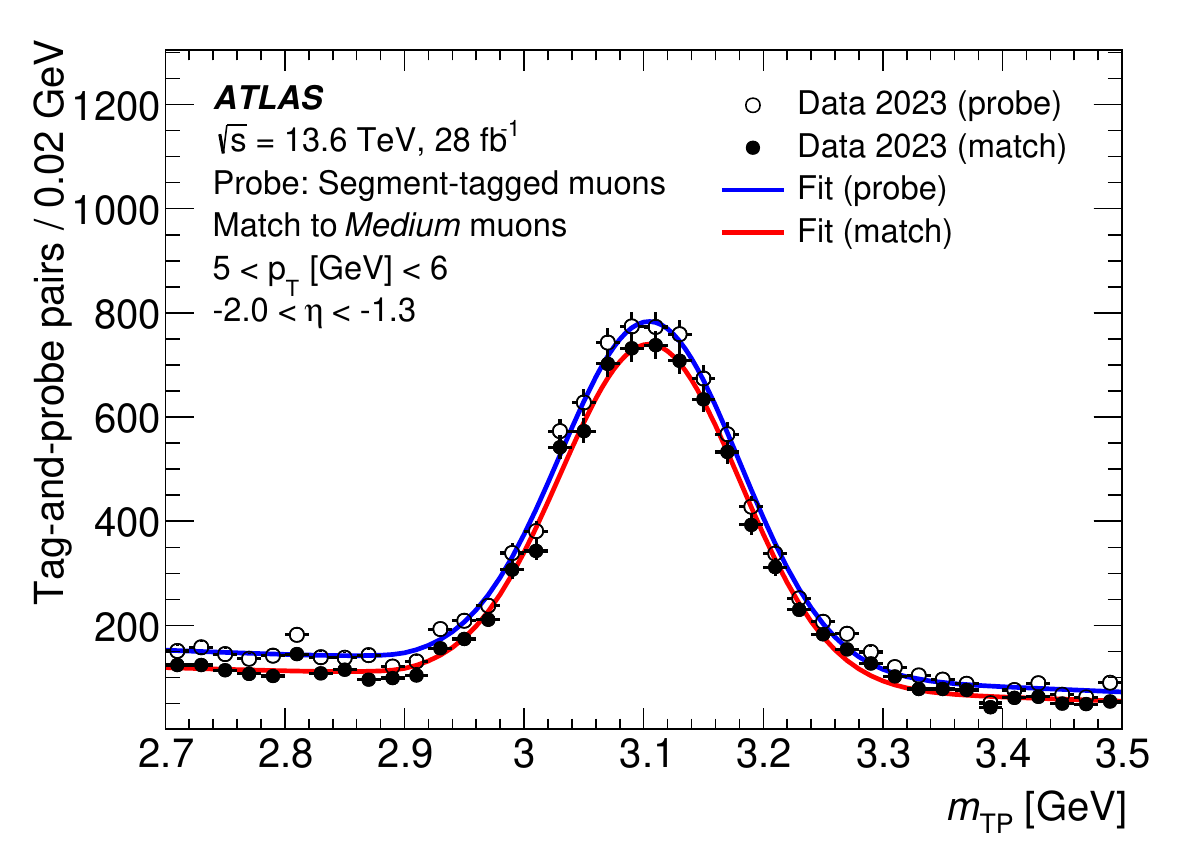}
\caption{}
\label{fig:recoeff:jpsifitcombined}
\end{subfigure}
\begin{subfigure}[b]{0.49\linewidth}
\includegraphics[width=\linewidth]{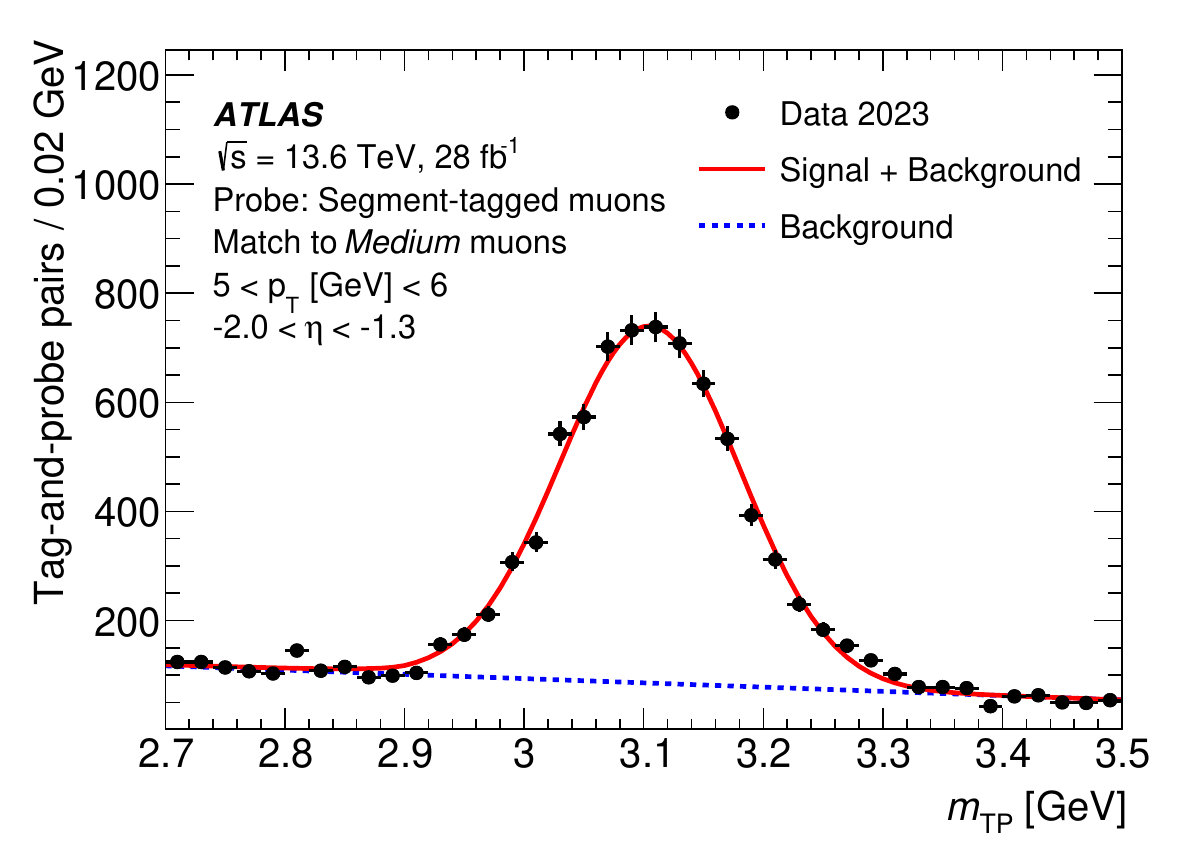}
\caption{}
\label{fig:recoeff:jpsifitmatch}
\end{subfigure}
\caption{
\subref{fig:recoeff:jpsifitcombined} Invariant-mass distribution for the 2023 data sample, for probe (empty circles) and matched (full circles) tracks with
$-2.0<\eta<-1.3$ and \SI{5}{\GeV}$<\pt<$\SI{6}{\GeV} considering the \medium working point. Fit PDFs are shown as continuous lines. \subref{fig:recoeff:jpsifitmatch} Decomposition of the matched probes fit into the background and signal plus background components.
}
\label{fig:recoeff:jpsifit}
\end{figure*}

\subsubsection{Uncertainties}

The following sources of uncertainties are considered in the \Jmm measurement:

\begin{itemize}
\item the statistical uncertainty in data is a dominant contribution, typically at the 1--2\% level, with a larger impact in specific regions (e.g. $|\eta|<0.1$);
\item the statistical uncertainty in simulation is typically small, at the per-mille level;
\item method uncertainty, measured with a generator-level closure test analogous to the one described in Section~\ref{ssec:ZEffUnc}, is another dominant uncertainty typically at the percent level;
\item probe matching, measured by changing the matching criterion as described in Section~\ref{ssec:ZEffUnc};
\item fit model, evaluated generating pseudo-data based on the background fit in data, adding the pseudo-data to the \Jmm MC template, and fitting the resulting distribution with the same method used on data; the results are compared with those of the nominal measurement, and define one of the dominant uncertainties at low \pt, where this effect can have an impact of up to 10\%.

\end{itemize}

Statistical errors are treated as discussed in Section~\ref{ssec:ZEffUnc}.

\subsection{Reconstruction and identification results}

The results of the efficiency measurements for the identification WPs introduced in Section~\ref{subsec:pid} are described below.

\subsubsection{\Zmm results}
\label{ssec:effZresults}

Figure~\ref{fig:eff_Z_IDTracksMSProbes} presents the results of the Inner Detector efficiency measurement. The efficiency is at least 99\% in most of the detector, with per-mille-level differences between data and MC, except in the central $\eta$ region, where the differences reach the percent level. The bin-to-bin variations, also visible in simulation, reflect the dependence of the efficiency on the detector region.

\begin{figure*}[th]
\centering
\begin{subfigure}[b]
{0.49\linewidth}

\includegraphics[width=\linewidth]{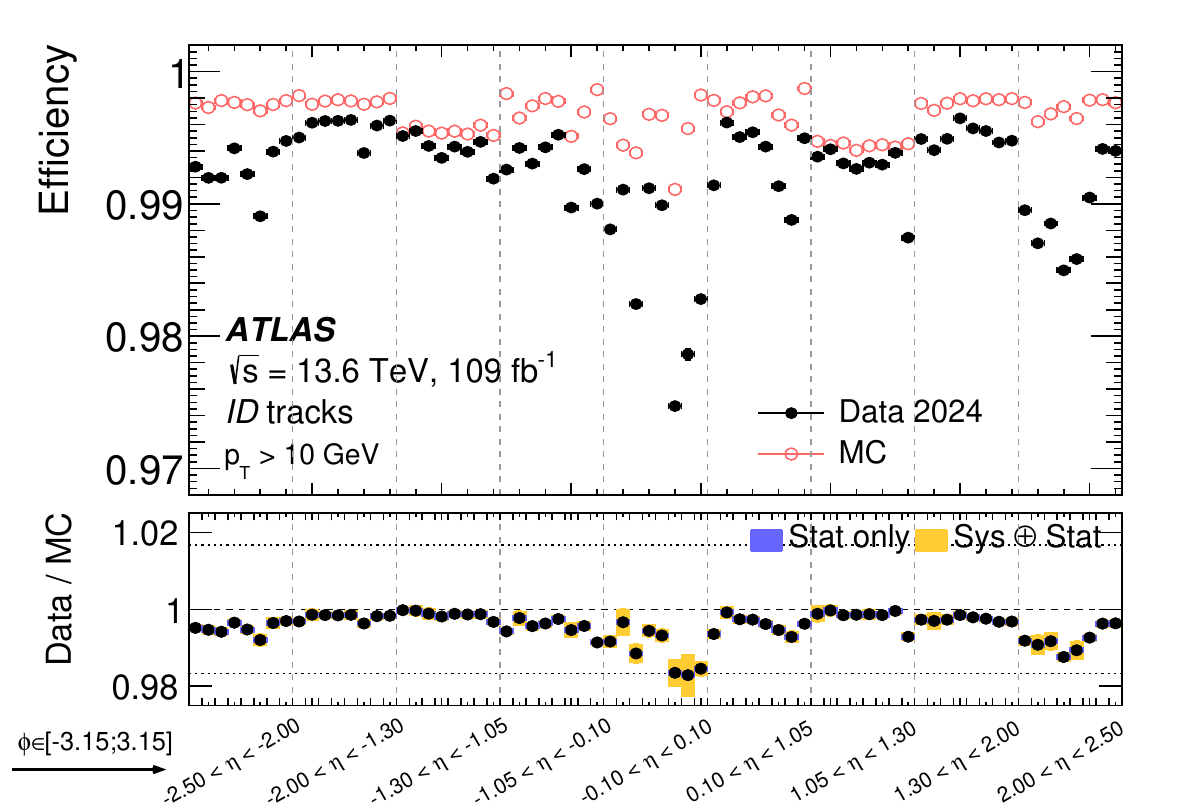}
\caption{}

\label{fig:recoeff:Ideff}
\end{subfigure}
\begin{subfigure}[b]
{0.49\linewidth}

\includegraphics[width=\linewidth]{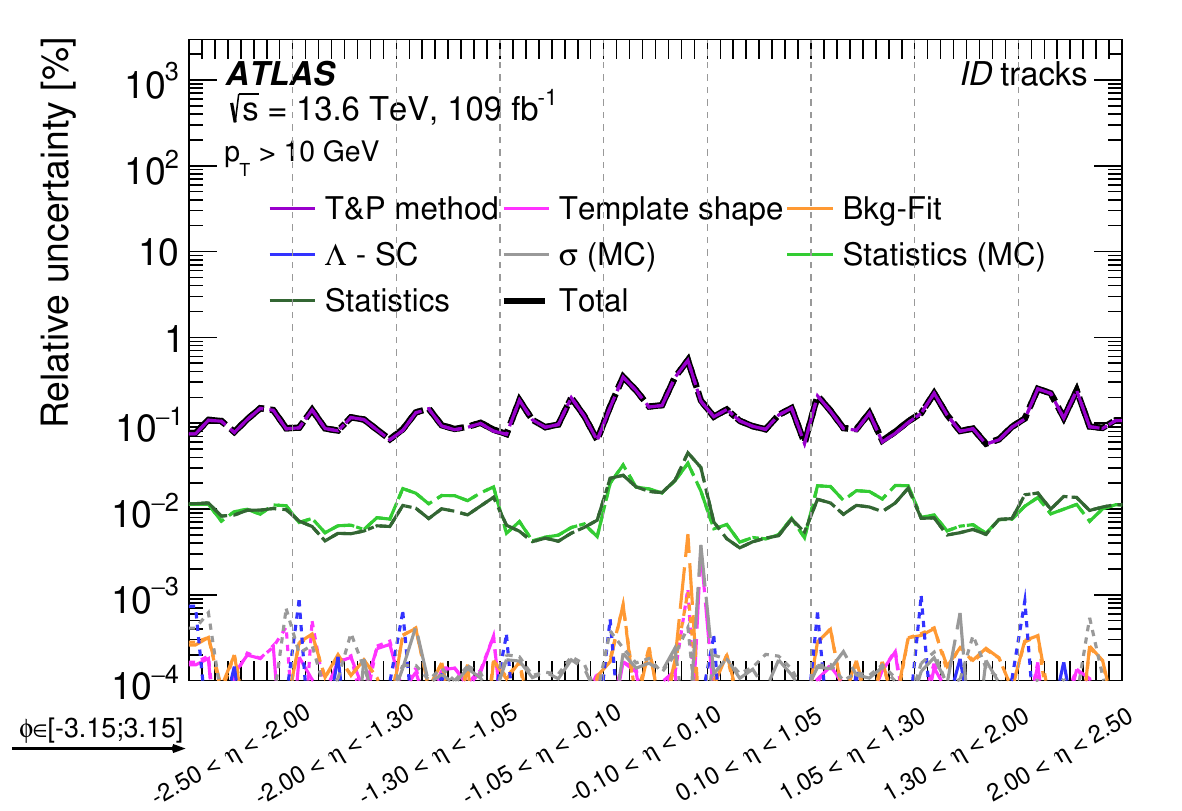}
\caption{}
\label{fig:recoeff:Ideffsys}
\end{subfigure}
\caption{
Reconstruction and identification efficiency for an ID track given a MS track \subref{fig:recoeff:Ideff} and decomposition of the associated uncertainties \subref{fig:recoeff:Ideffsys}, for transverse momentum \pt$>$\SI{10}{\GeV}, measured in \Zmm events as a function of the $\eta$ and $\phi$ of the ID tracks, with data collected in 2024.
Filled markers indicate the efficiency measured in data while open markers indicate the prediction by the simulation. The errors on the efficiencies are statistical. The bottom panels show the ratio of the result in data and simulation, with statistical and the combination of statistical and systematic uncertainties. The lines connecting the points in the plots on the right are drawn to guide the eye only and do not represent an interpolation between bins. The solid/dashed lines are the up/down variations. The luminosity uncertainty falls below the displayed vertical-axis range in the right panel and is therefore not visible.
}
\label{fig:eff_Z_IDTracksMSProbes}
\end{figure*}

Figure~\ref{fig:eff_Z_MediumWP} shows the results for the \medium WP, with reconstruction and identification efficiencies typically above 95\% outside the poorly instrumented central region of the spectrometer, and agreement between data and MC at the percent level. Uncertainties in the scale factors are at the level of a few per-mille in most of the phase-space. For all identification working points, the reconstruction and identification efficiencies measured in 2022 show significant differences compared with those measured in 2023 and 2024 in the endcap regions. These differences arise from the commissioning of the NSW during 2022, which is not accounted for in the simulation. The efficiencies improve significantly in 2023 following the full integration of the NSW into data taking. Furthermore, the efficiency decrease visible in $1.05<|\eta|<1.30$ for a limited region in $\phi$ is due to a region with a limited acceptance of the muon spectrometer not taken into account in simulation.
Figure~\ref{fig:eff_Z_LooseTight} presents the results for four WPs, namely  \loose,  \tight, \lowPt and \highPt. The results for the \loose WP exclude CT muons, which are part of this WP in the $|\eta|<0.1$ region. Separate scale factors are derived for CT muons (Section~\ref{ssec:cteff}), since their relative contribution depends on the specific event sample selected for analyses.
The \loose WP significantly recovers efficiency relative to the \medium WP in the $|\eta|<0.1$ region. The \tight WP has a slightly lower efficiency than the \medium WP, while the performance of the \lowPt WP in the kinematic regime considered here is similar to that of the \medium WP\@. The highly selective \highPt WP has a significantly lower efficiency than the \medium WP, particularly in the $1.05<|\eta|<1.30$ region. For all four WPs, the measurement uncertainties and the level of agreement between real and simulated data are comparable to those obtained for the \medium WP\@.

\begin{figure*}[th]
\centering
\includegraphics[width=0.49\linewidth]{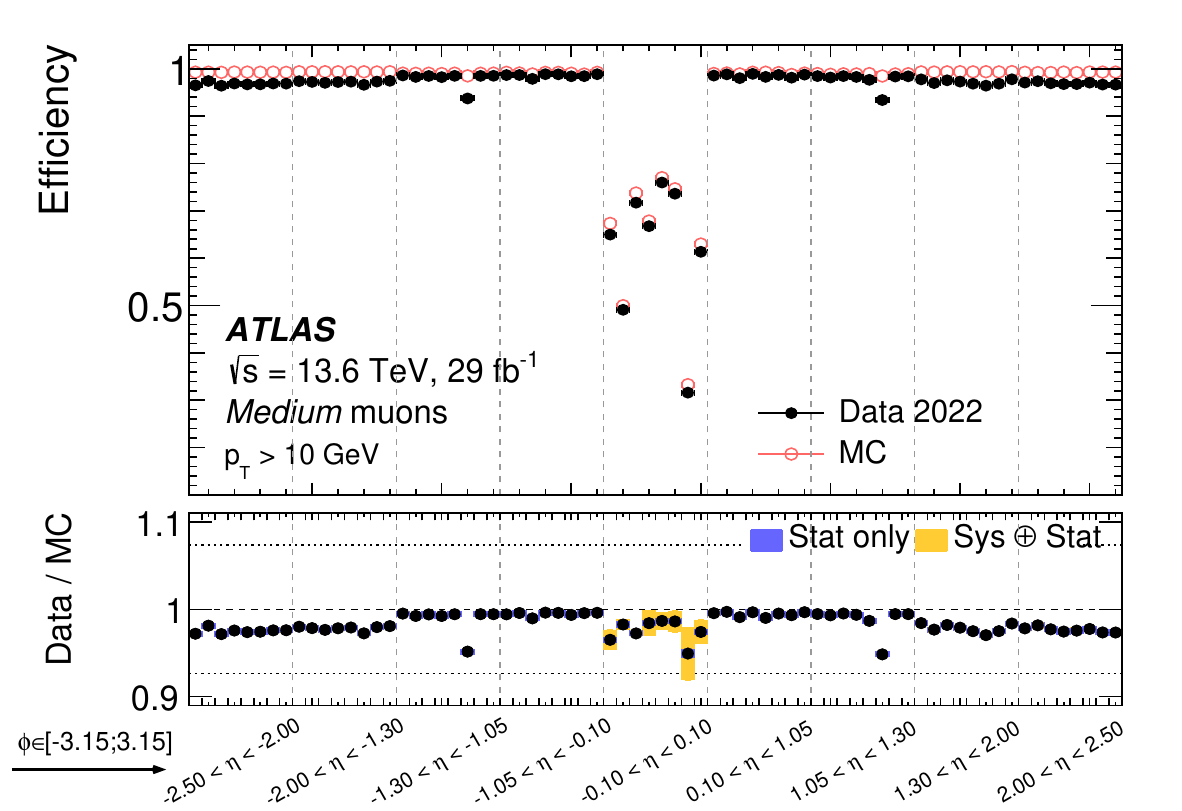}
\includegraphics[width=0.49\linewidth]{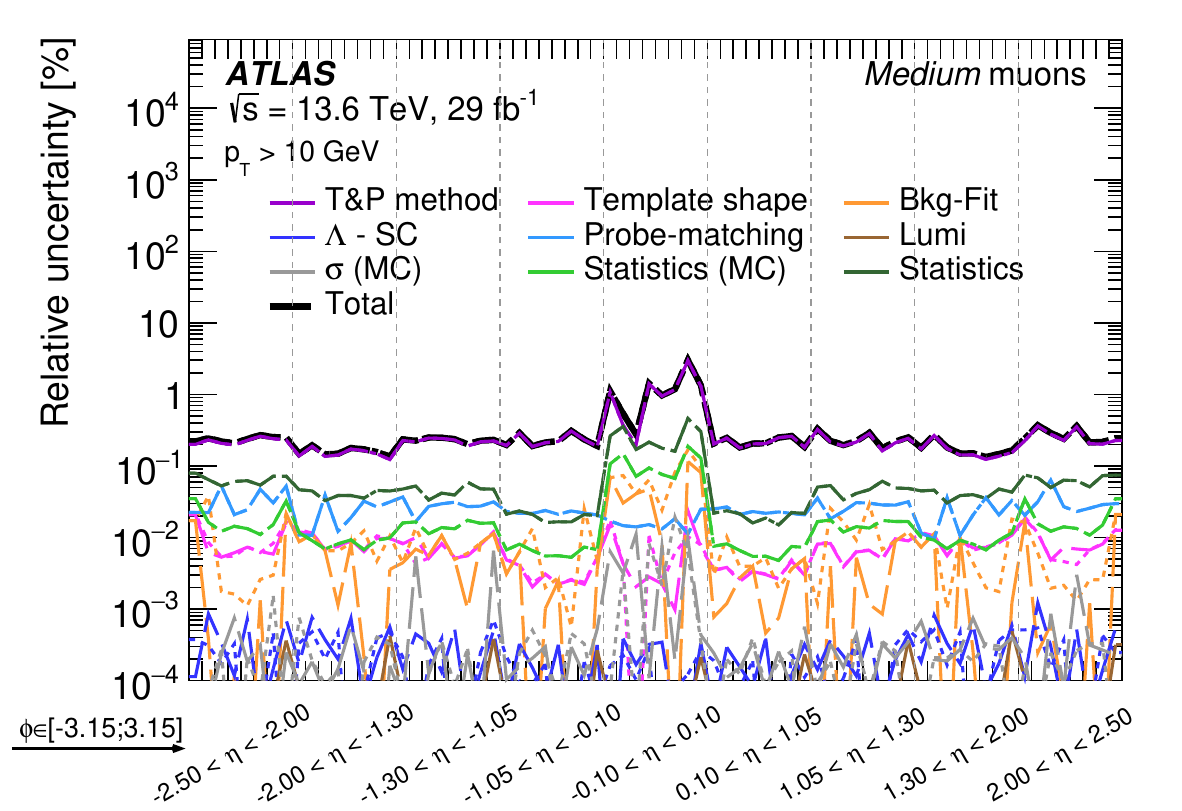}\\

\includegraphics[width=0.49\linewidth]{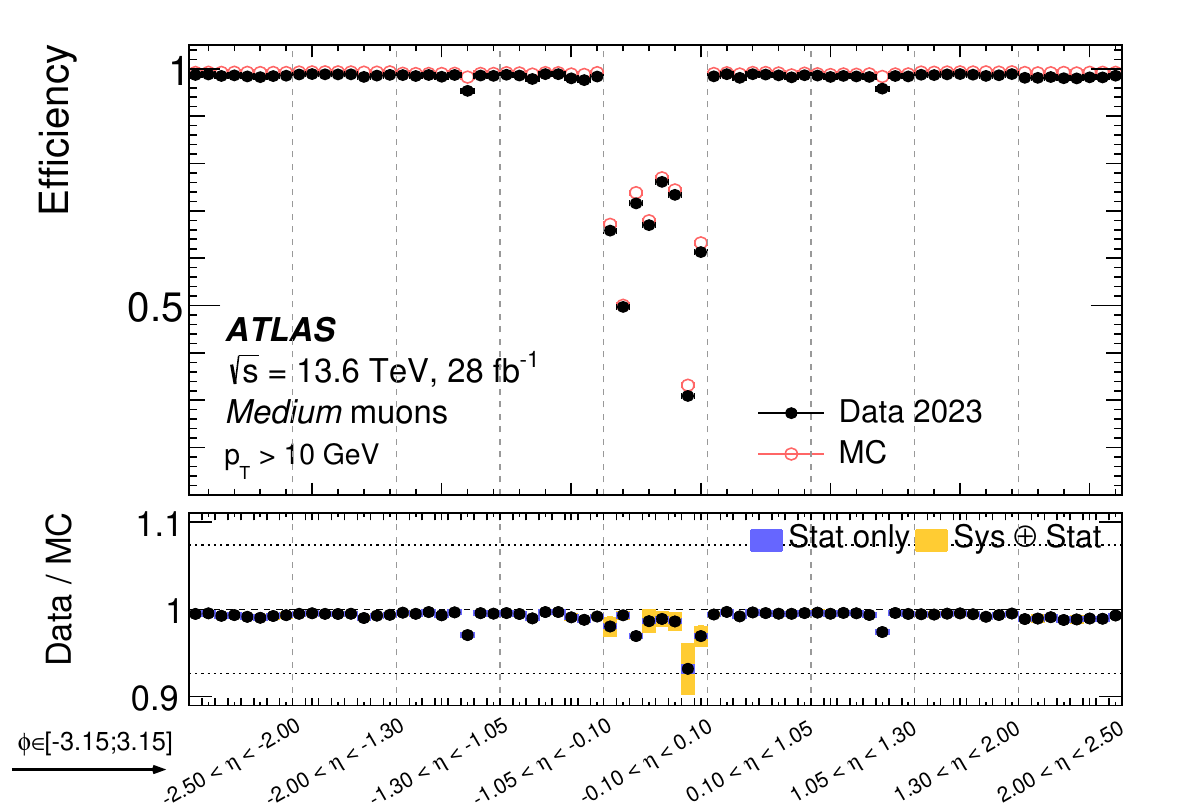}
\includegraphics[width=0.49\linewidth]{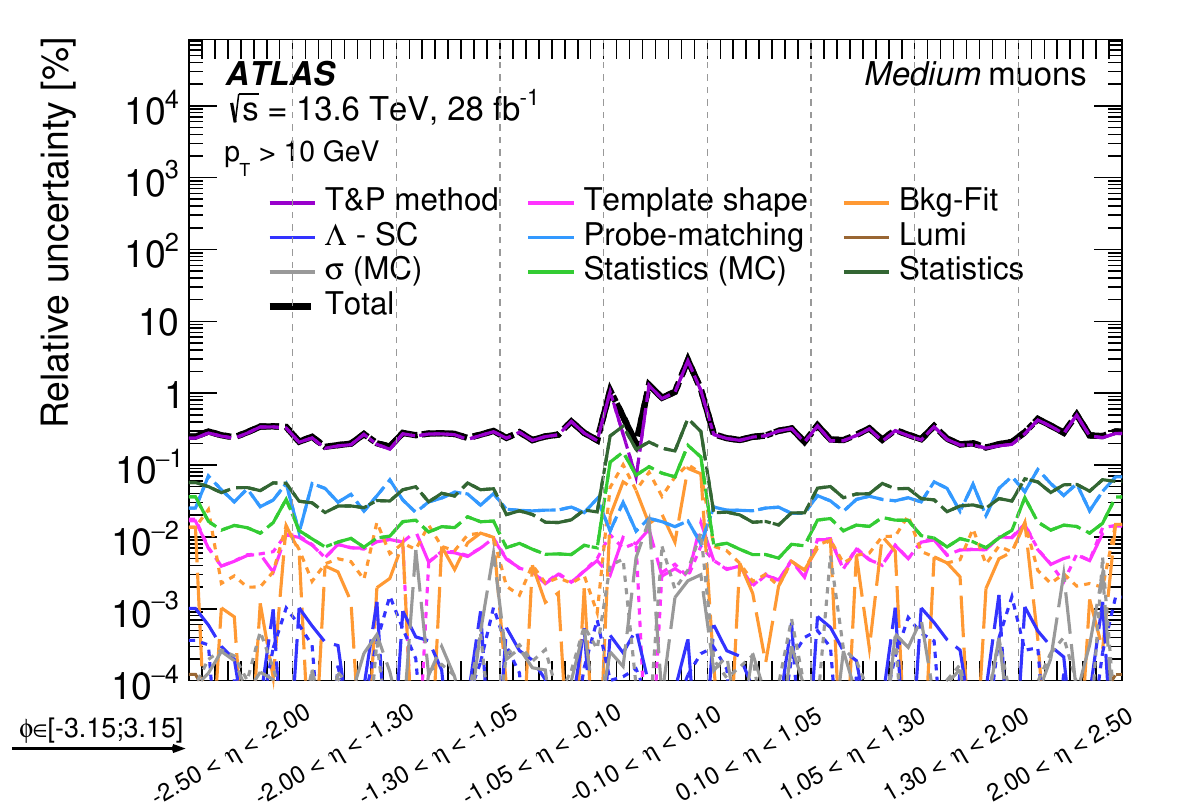}\\

\includegraphics[width=0.49\linewidth]{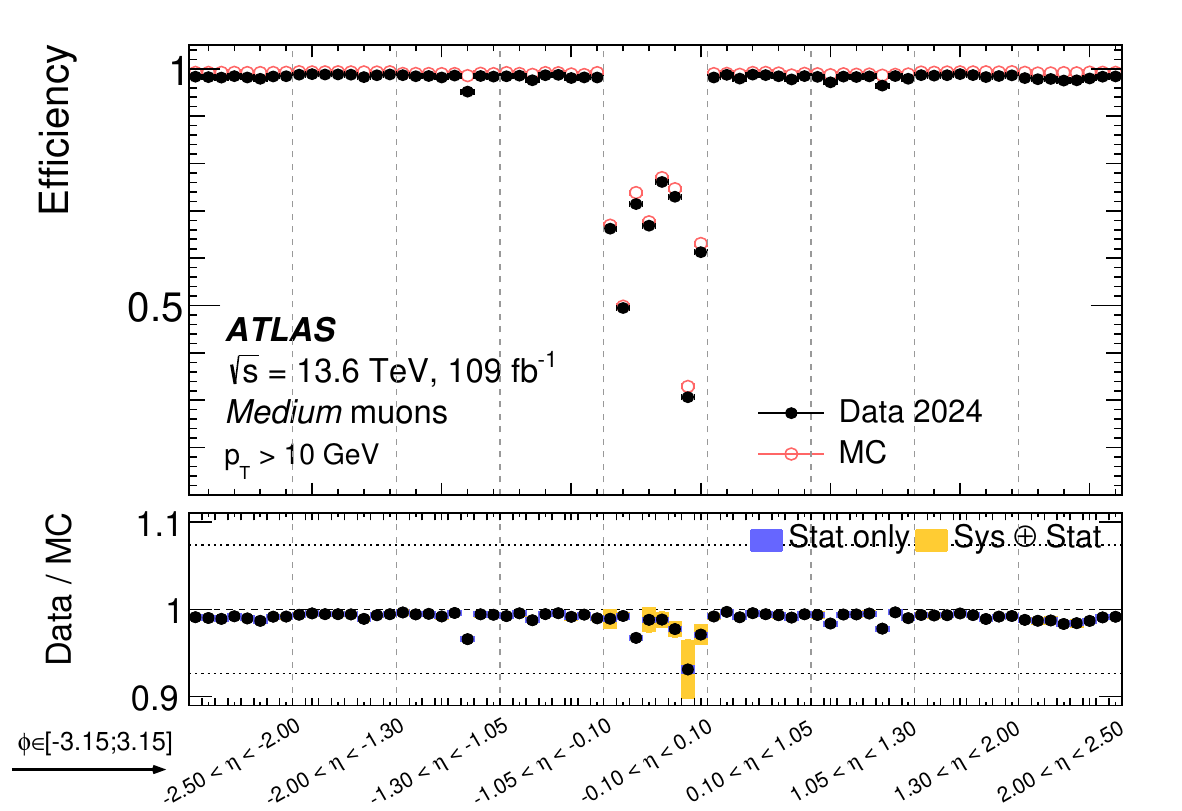}
\includegraphics[width=0.49\linewidth]{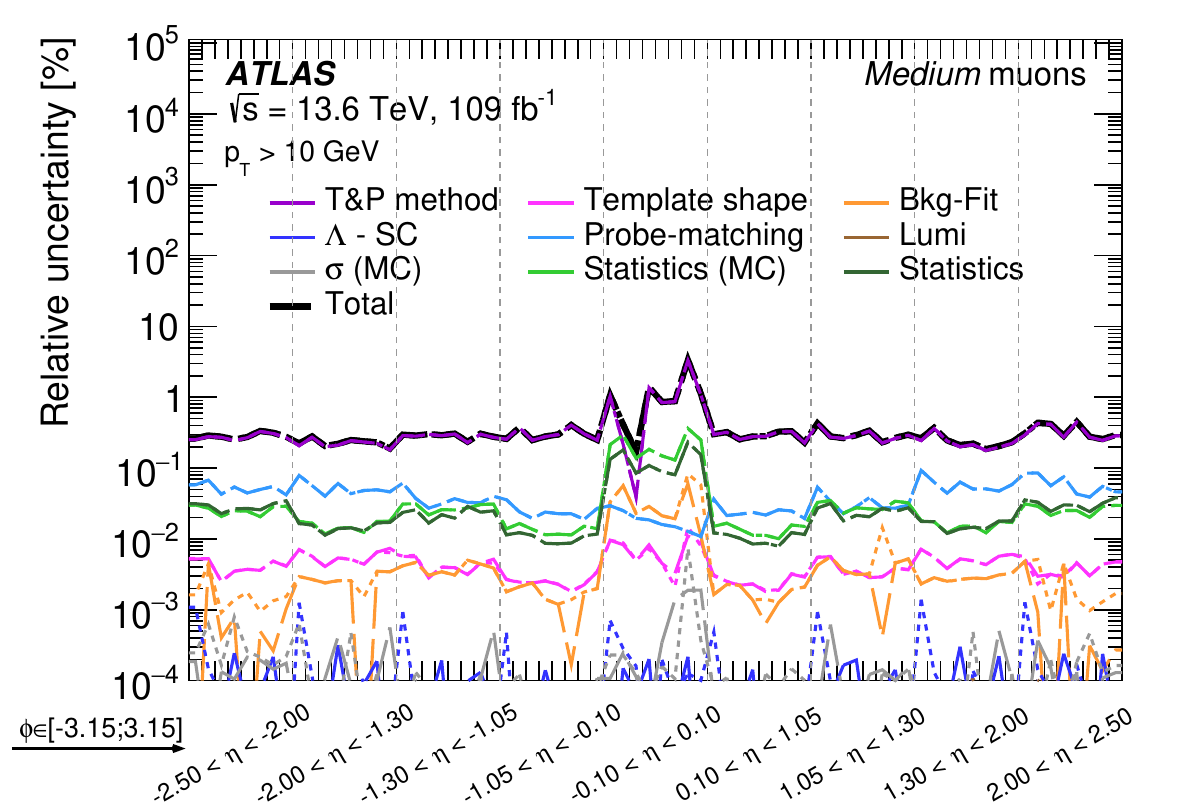}\\
\caption{
Reconstruction and identification efficiency for muons with transverse momentum \pt$>$\SI{10}{\GeV} satisfying the \medium WP (left), and decomposition of the associated uncertainties (right), measured in \Zmm events as a function of the $\eta$ and $\phi$ of the muons, with data collected in 2022 (top), 2023 (middle), and 2024 (bottom). Filled markers indicate the efficiency measured in data while open markers indicate the prediction by the simulation. The errors on the efficiencies are statistical. The bottom panels show the ratio of the result in data and simulation, with statistical and the combination of statistical and systematic uncertainties.
The efficiency decrease visible in the $1.05<|\eta|<1.30$ regions for a limited region in $\phi$ is due to a region with a limited acceptance of the muon spectrometer not taken into account in simulation. The lines connecting the points in the plots on the right are drawn to guide the eye only and do not represent an interpolation between bins. The solid/dashed lines are the up/down variations.
}
\label{fig:eff_Z_MediumWP}
\end{figure*}

\begin{figure*}[th]
\centering

\begin{subfigure}[b]{0.49\linewidth}
\includegraphics[width=\linewidth]{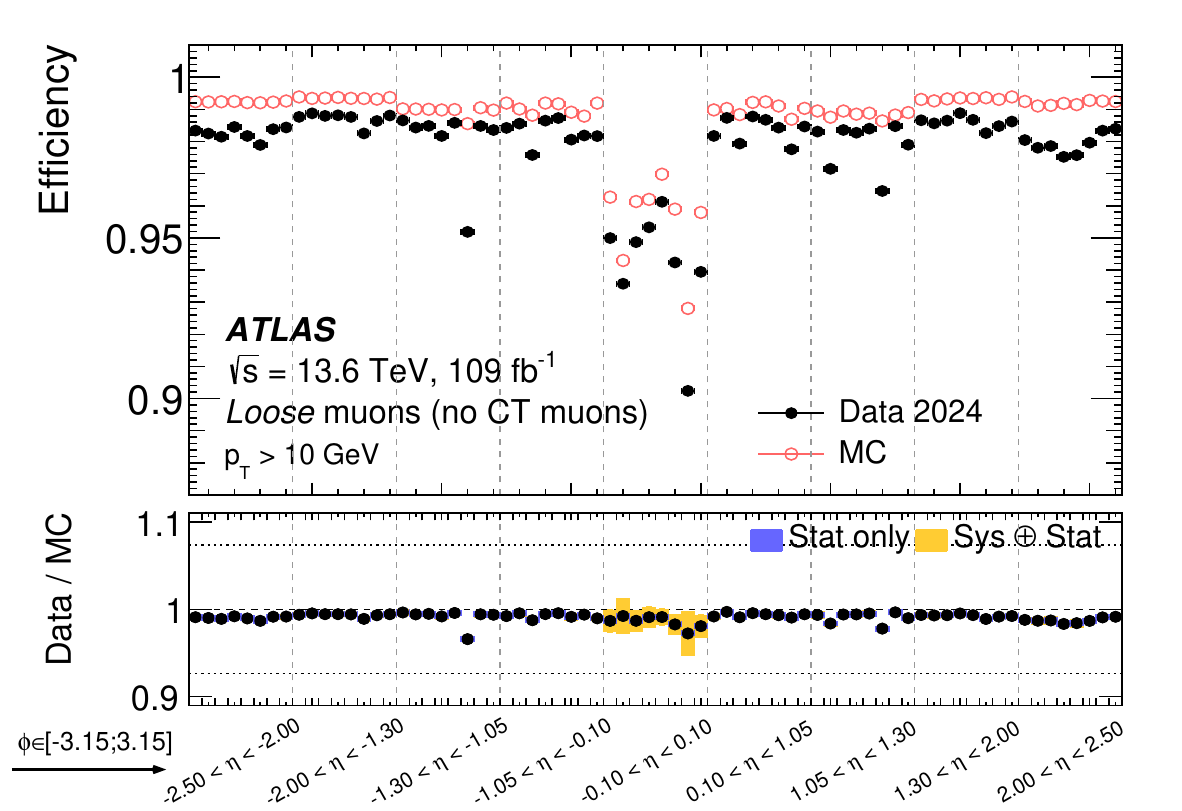}
\caption{}
\label{fig:Loose}
\end{subfigure}
\begin{subfigure}[b]{0.49\linewidth}
\includegraphics[width=\linewidth]{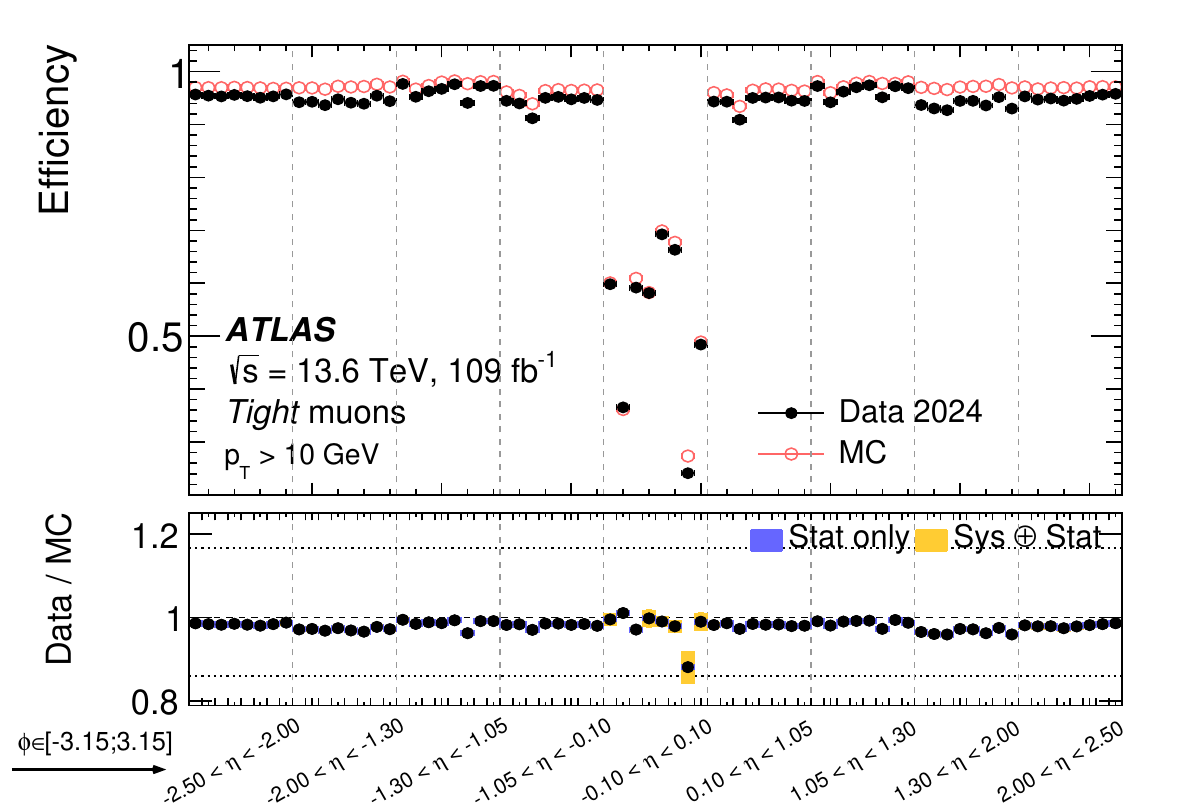}
\caption{}
\label{fig:Tight}
\end{subfigure}
\begin{subfigure}[b]{0.49\linewidth}
\includegraphics[width=\linewidth]{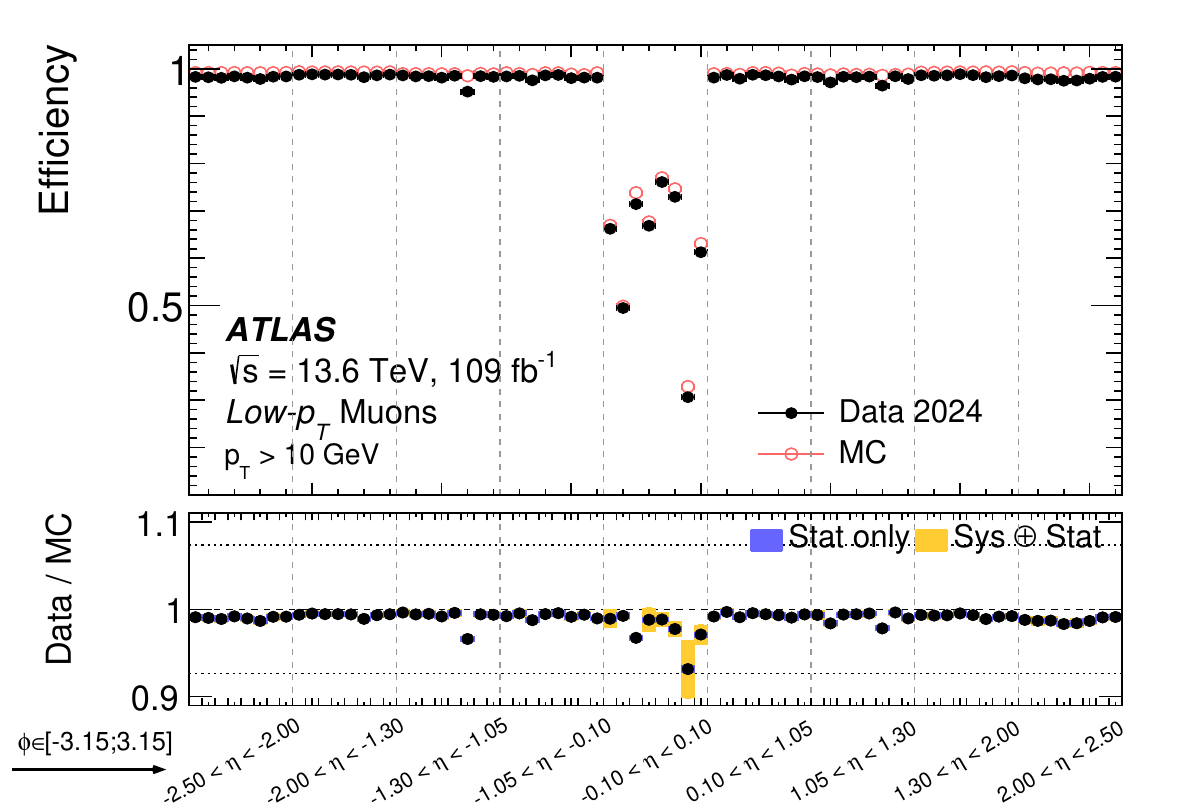}
\caption{}
\label{fig:lowPt}
\end{subfigure}
\begin{subfigure}[b]{0.49\linewidth}
\includegraphics[width=\linewidth]{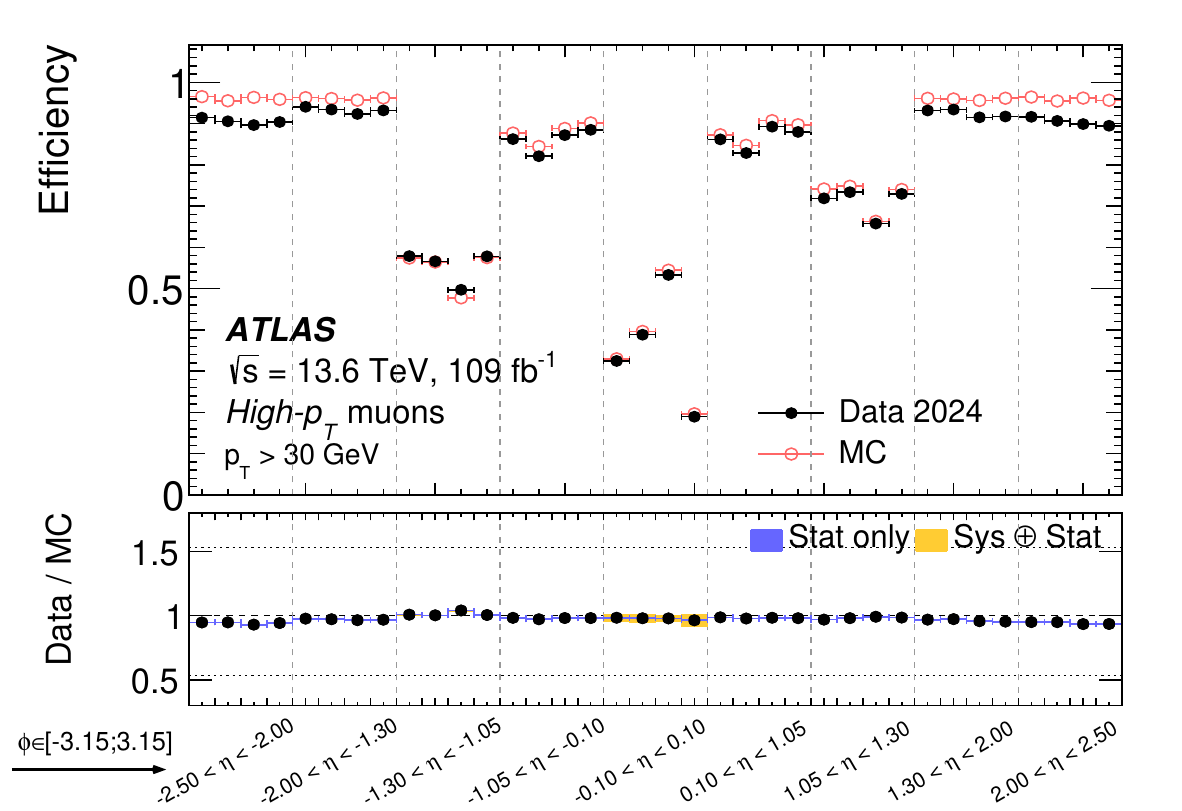}
\caption{}
\label{fig:highPt}
\end{subfigure}
\caption{Reconstruction and identification efficiency for muons with transverse momentum \pt$>$\SI{10}{\GeV} satisfying the \loose \subref{fig:Loose}, \tight \subref{fig:Tight}, \lowPt \subref{fig:lowPt} WPs and muons with transverse momentum \pt$>$\SI{30}{\GeV} satisfying the \highPt \subref{fig:highPt} WP, measured in \Zmm events as a function of the $\eta$ and $\phi$ of the muons, with data collected in 2024. Filled markers indicate the efficiency measured in data while open markers indicate the prediction by the simulation. The errors on the efficiencies are statistical. The bottom panels show the ratio of the result in data and simulation, with statistical and the combination of statistical and systematic uncertainties.
The efficiency decrease visible in the $1.05<|\eta|<1.30$ regions for a limited region in $\phi$ is due to a region with a limited acceptance of the muon spectrometer not taken into account in simulation.
The \loose WP efficiencies do not include calorimeter-tagged muons in these figures, since they are evaluated separately as discussed in the text.
}
\label{fig:eff_Z_LooseTight}
\end{figure*}

\FloatBarrier

\subsubsection{\Jmm results}
\label{ssec:effJPSIresults}

Results for the \medium WP obtained with the \Jmm analysis for \pt between 5 and 15~\gev are shown in Figure~\ref{fig:eff_JP_Medium} as a function of the \pt and $\eta$ of the muon. Similar conclusions as for the \Zmm results can be drawn, with the impact of the full integration of the NSW in 2023 being even more pronounced at low \pt. The efficiency increases with \pt, from approximately 90\% at low \pt to above 95\% at higher \pt, outside the poorly instrumented central region of the spectrometer. The uncertainties in the corresponding scale factors are typically at the percent level. Results for the \loose and \tight WPs are shown in Figure~\ref{fig:eff_JP_LooseTight}, with data collected in 2024. The figures for the \loose WP do not include CT muons, which are used in the $|\eta|<0.1$ region for this WP, because they require a dedicated measurement, discussed in Section~\ref{ssec:cteff}. The \loose WP shows trends similar to the \medium WP, with a slightly higher efficiency, while the efficiency for the \tight WP is significantly lower at low \pt. The performance of the \lowPt WP between $3.5$ and $15$~\gev is shown in Figure~\ref{fig:eff_JP_LowPt}, demonstrating good agreement between data and MC, even in the very low \pt region.

The measurements obtained from \Jmm\ and \Zmm\ events agree within uncertainties in the overlapping kinematic region between 10 and 20~\gev. For use in physics analyses, the reconstruction and identification scale factors and their associated uncertainties are taken from the \Jmm\ measurement below 15~\gev and from the \Zmm\ measurement at and above 15~\gev.

\begin{figure*}[th]
\centering
\includegraphics[width=0.49\linewidth]{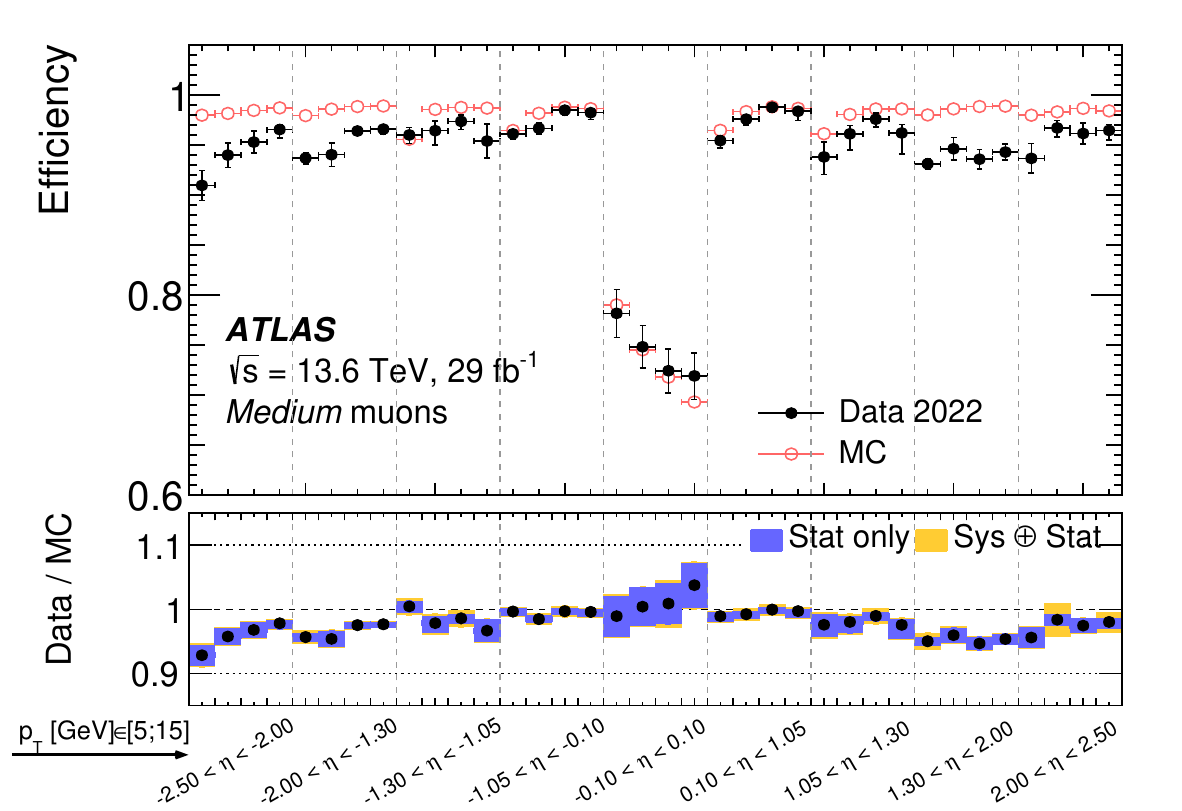}
\includegraphics[width=0.49\linewidth]{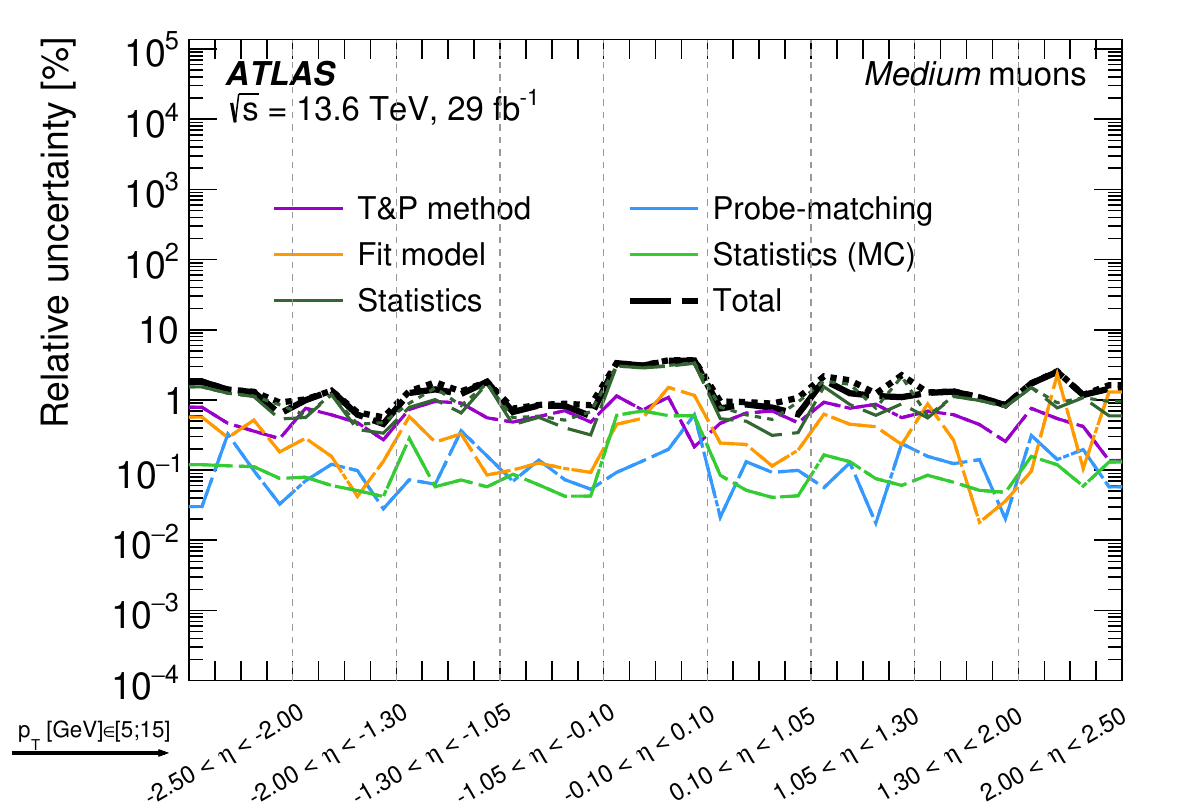}\\

\includegraphics[width=0.49\linewidth]{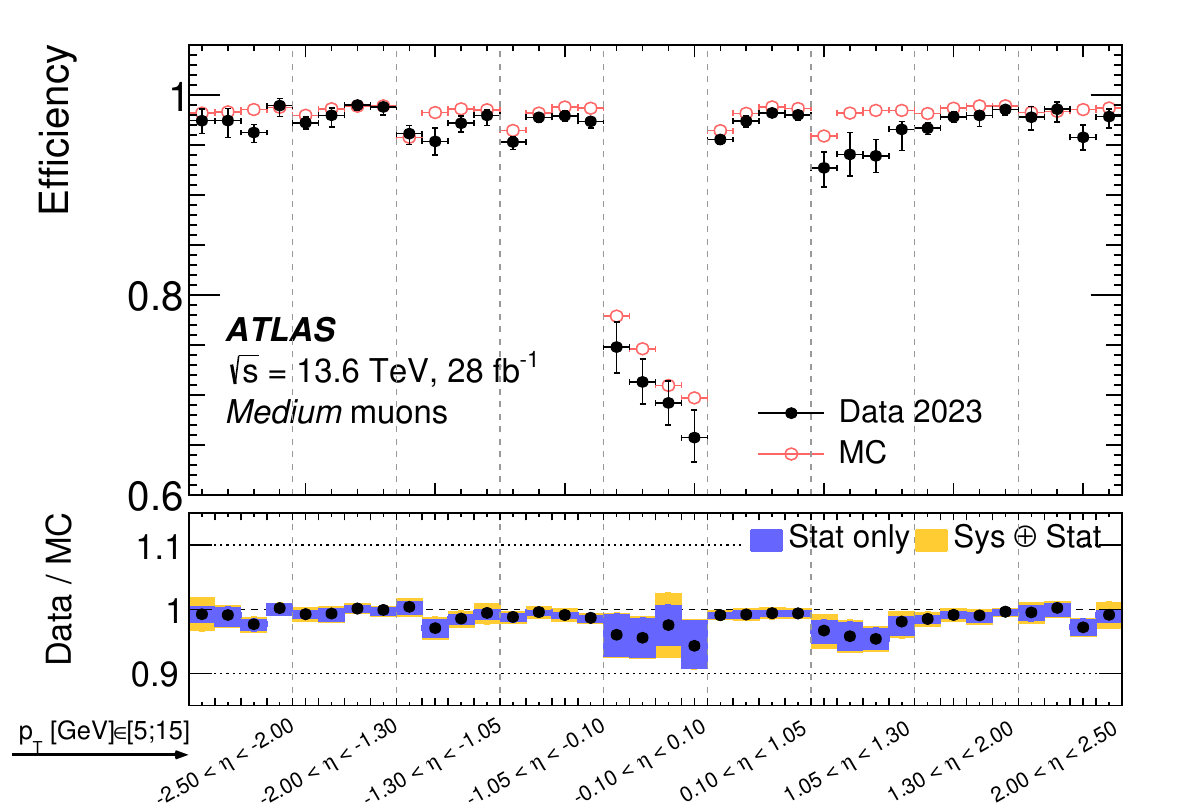}
\includegraphics[width=0.49\linewidth]{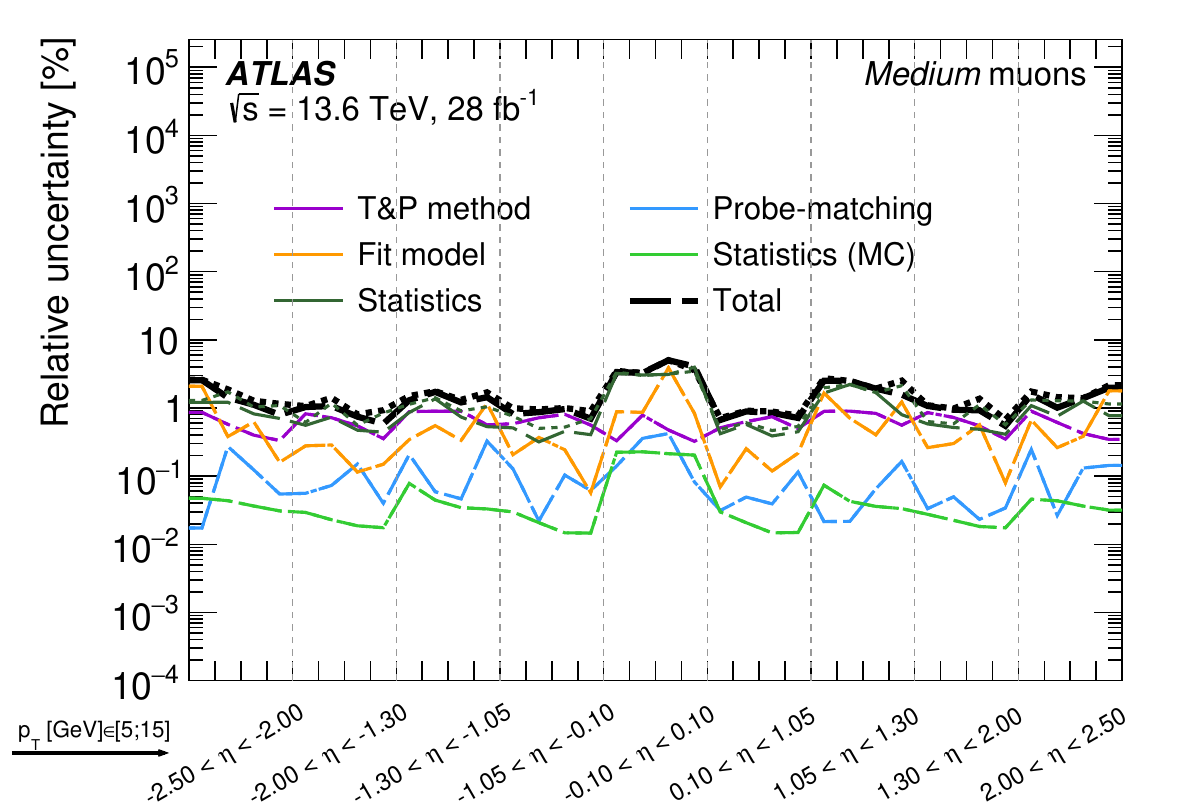}\\

\includegraphics[width=0.49\linewidth]{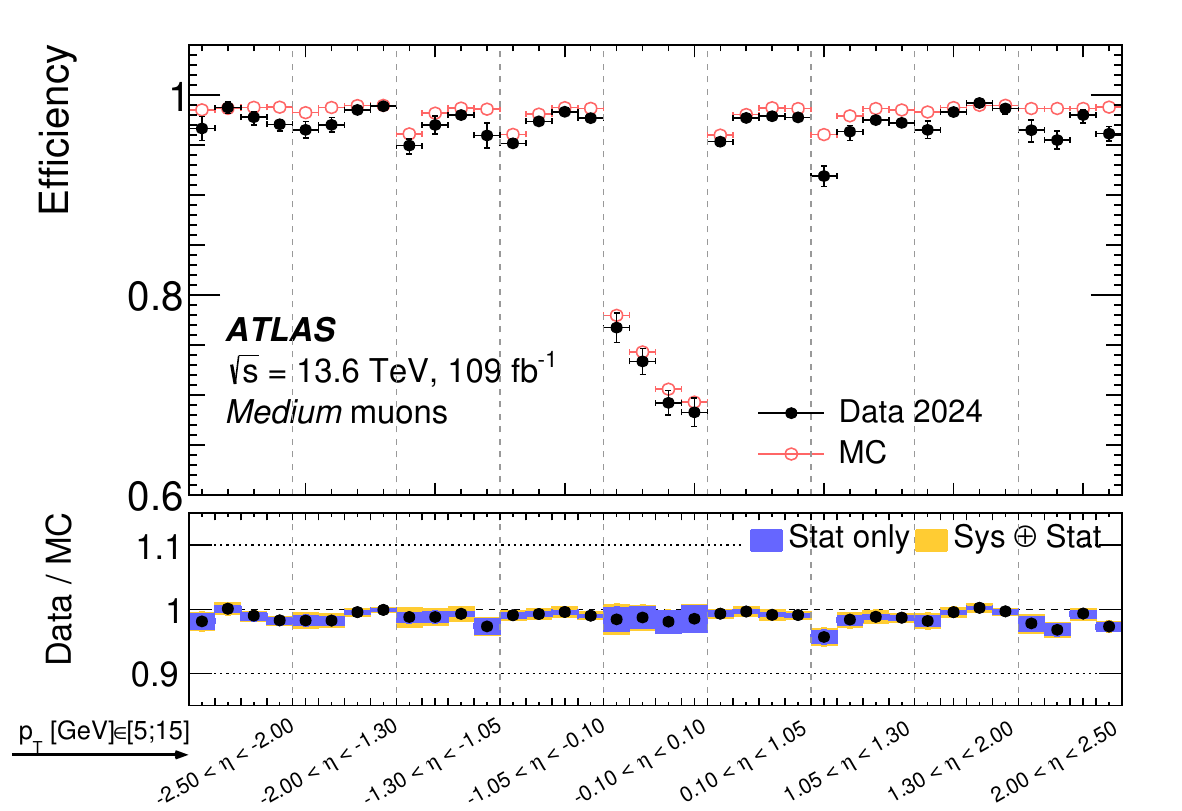}
\includegraphics[width=0.49\linewidth]{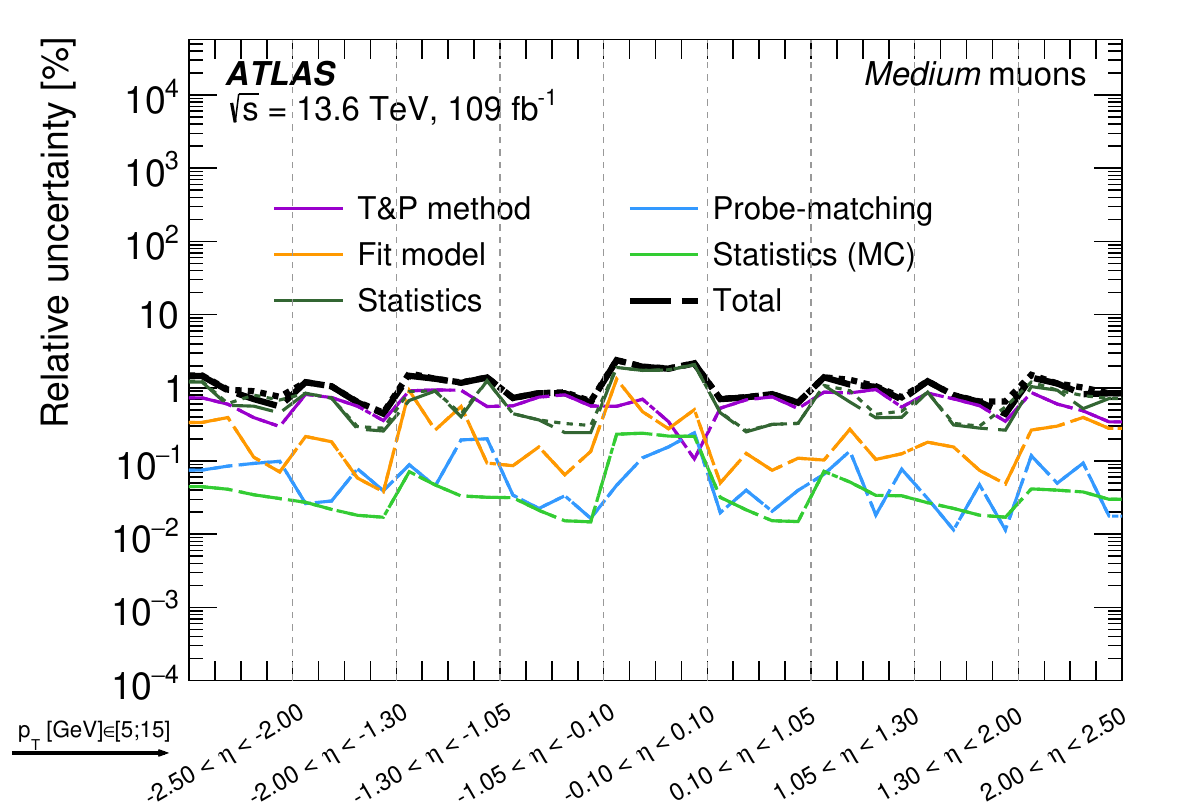}\\
\caption{
Reconstruction and identification efficiency for muons with transverse momentum \pt$>$\SI{5}{\GeV} satisfying the \medium quality criterion (left), and decomposition of the associated uncertainties (right), measured in \Jmm events as a function of the $\pt$ and $\eta$ of the muons, with data collected in 2022 (top), 2023 (middle), and 2024 (bottom). Filled markers indicate the efficiency measured in data while open markers indicate the prediction by the simulation. The errors on the efficiencies are statistical. The bottom panels show the ratio of the result in data and simulation, with statistical and the combination of statistical and systematic uncertainties.
The lines connecting the points in the plots on the right are drawn to guide the eye only and do not represent an interpolation between bins. The solid/dashed lines are the up/down variations.
}
\label{fig:eff_JP_Medium}
\end{figure*}

\begin{figure*}[th]
\centering
\begin{subfigure}[b]
{0.49\linewidth}

\includegraphics[width=\linewidth]{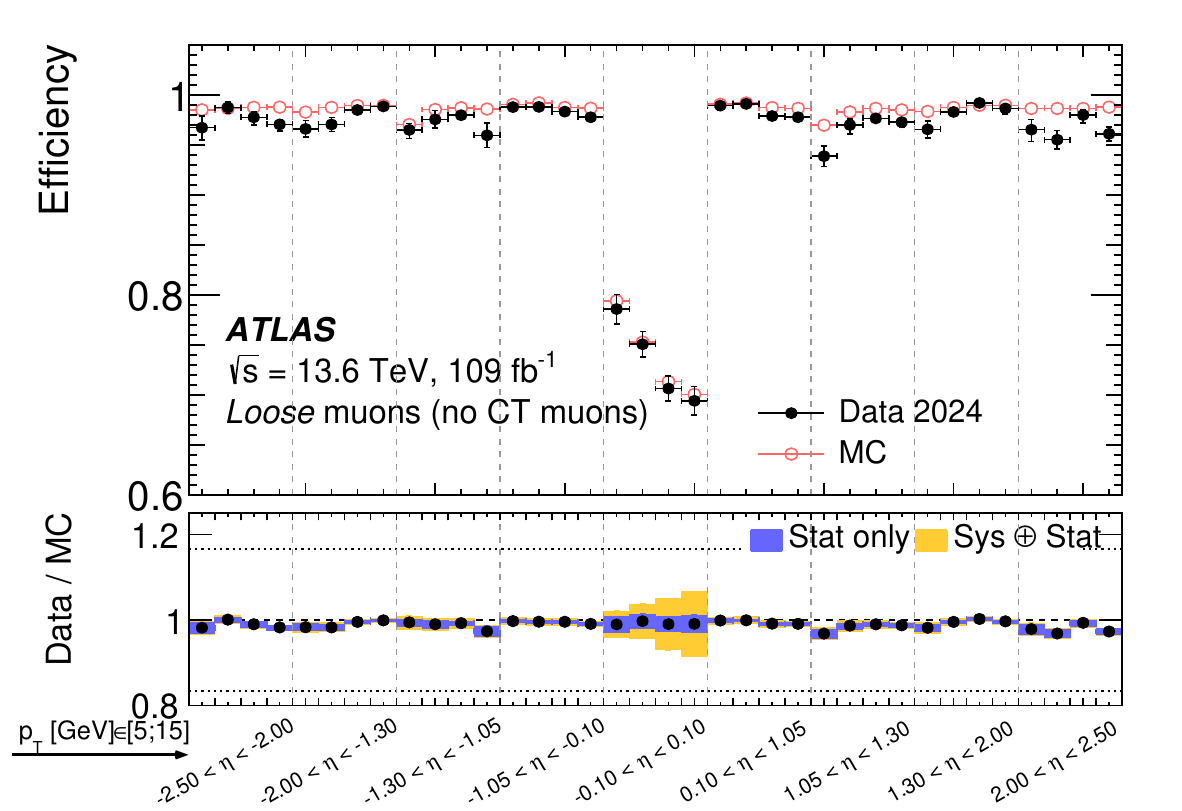}
\caption{}
\label{fig:recoeff:jpsiLoose}
\end{subfigure}
\begin{subfigure}[b]{0.49\linewidth}

\includegraphics[width=\linewidth]{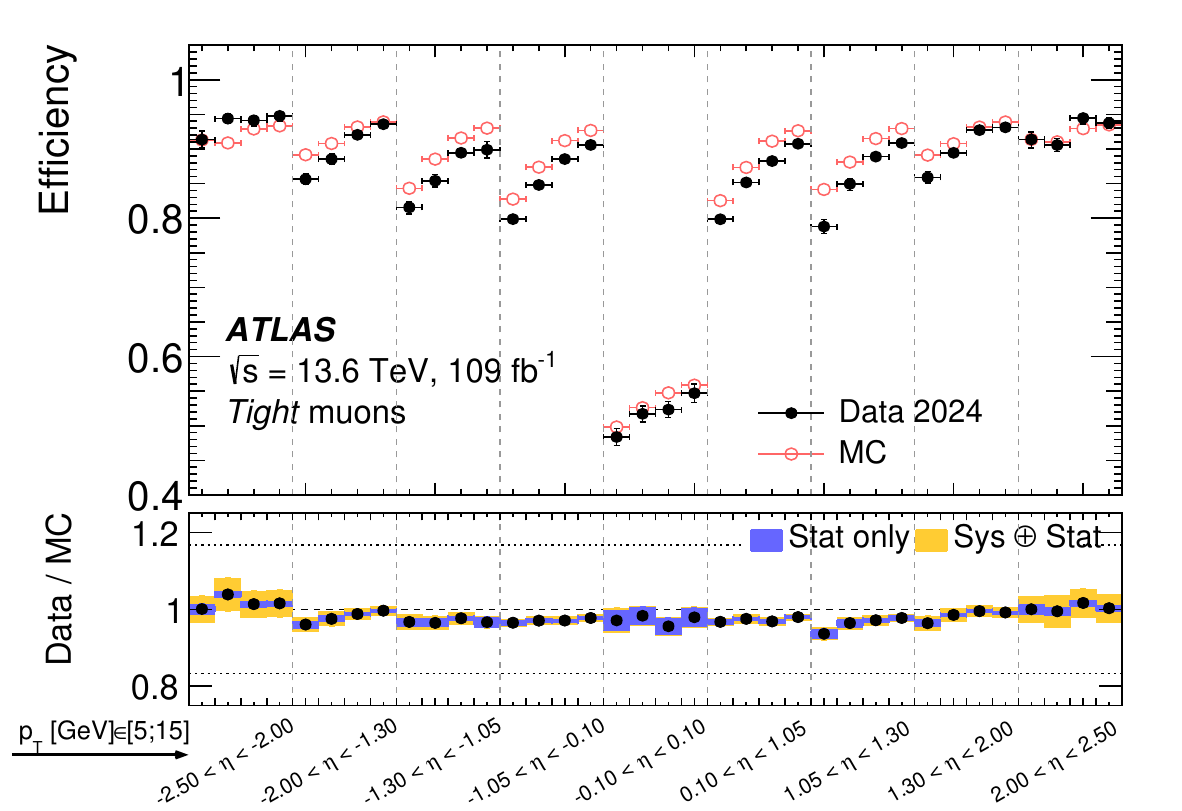}
\caption{}
\label{fig:recoeff:jpsiTight}
\end{subfigure}
\caption{
Reconstruction and identification efficiency for muons with transverse momentum \pt$>$\SI{5}{\GeV} satisfying the \loose \subref{fig:recoeff:jpsiLoose} and \tight \subref{fig:recoeff:jpsiTight} WPs, measured in \Jmm events as a function of the $\pt$ and $\eta$ of the muons, with data collected in 2024. Filled markers indicate the efficiency measured in data while open markers indicate the prediction by the simulation. The errors on the efficiencies are statistical. The bottom panels show the ratio of the result in data and simulation, with statistical and the combination of statistical and systematic uncertainties.
The \loose WP efficiencies do not include calorimeter-tagged muons in these figures, since they are evaluated separately as discussed in the text.
}
\label{fig:eff_JP_LooseTight}
\end{figure*}

\begin{figure*}[th]
\centering
\begin{subfigure}[b]
{0.49\linewidth}

\includegraphics[width=\linewidth]{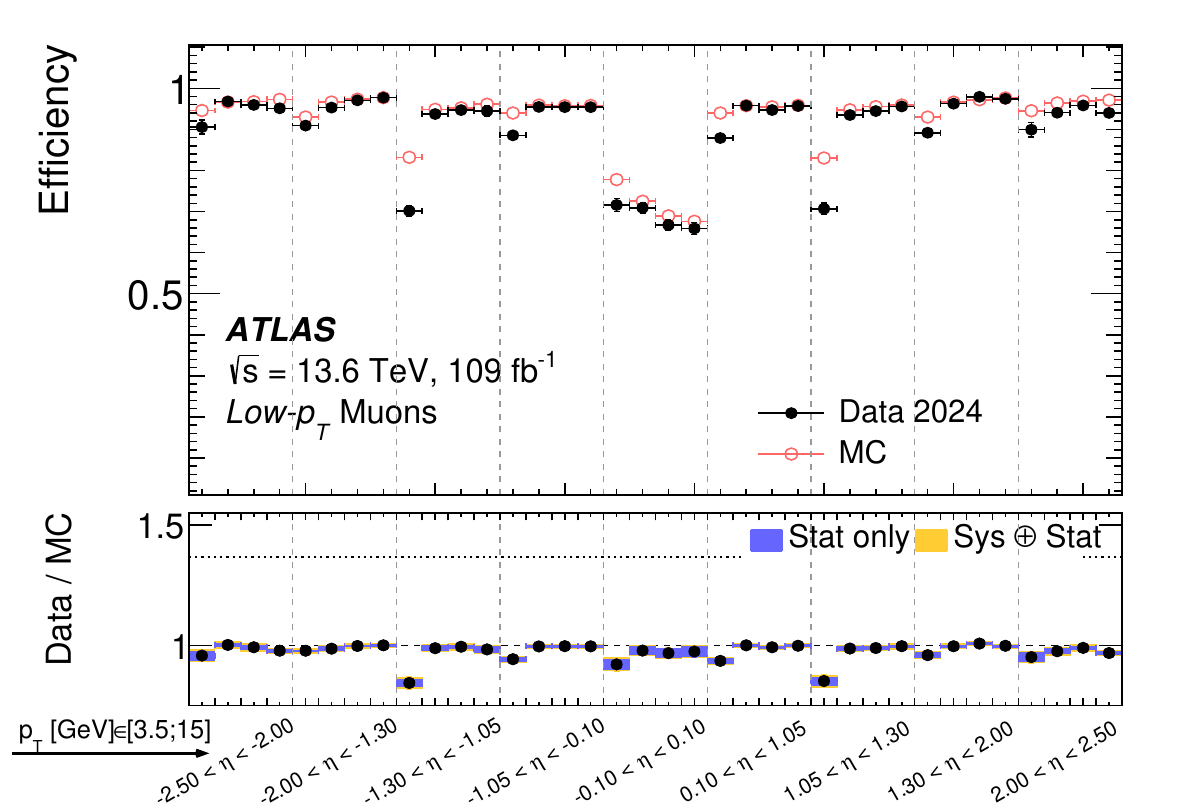}
\caption{}
\label{fig:recoeff:jpsiLowpt}
\end{subfigure}
\begin{subfigure}[b]
{0.49\linewidth}

\includegraphics[width=\linewidth]{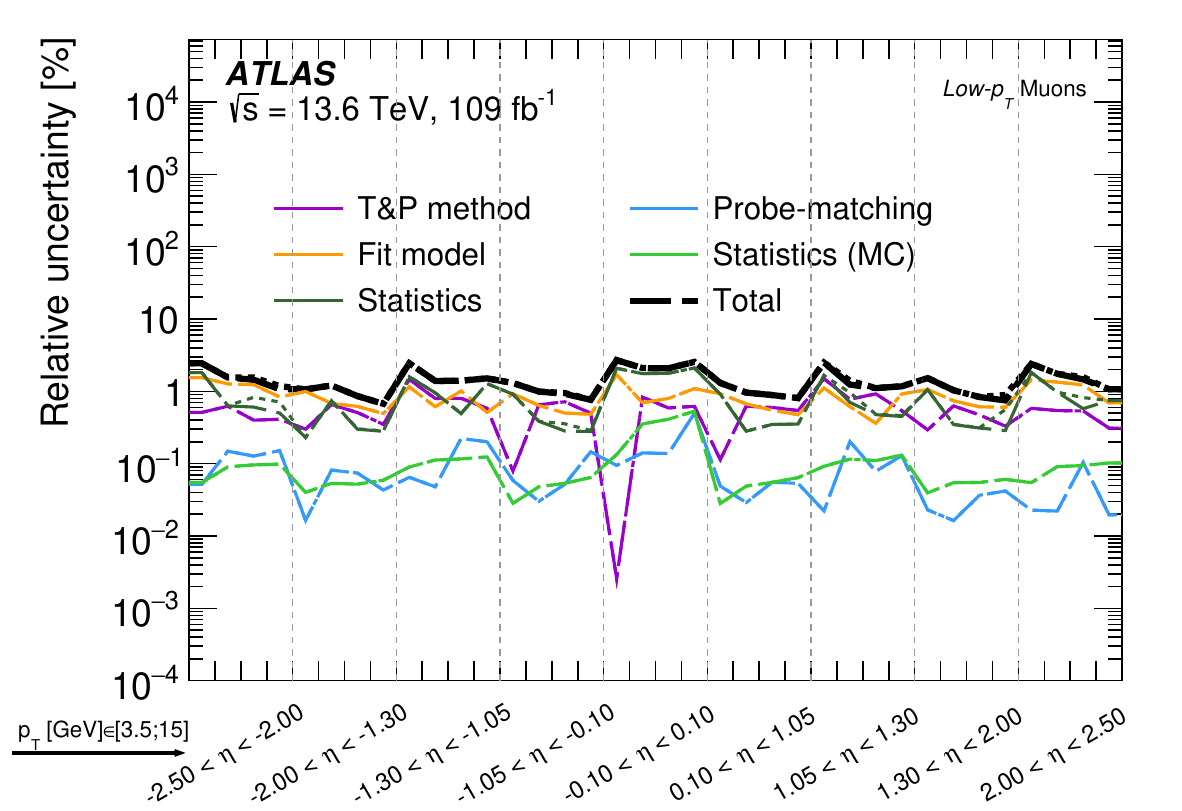}
\caption{}
\label{fig:recoeff:jpsiLowptsys}
\end{subfigure}
\caption{
Reconstruction and identification efficiency for muons with transverse momentum \pt$>$\SI{3.5}{\GeV} satisfying the \lowPt WP \subref{fig:recoeff:jpsiLowpt}, and decomposition of the associated uncertainties \subref{fig:recoeff:jpsiLowptsys} , measured in \Jmm events as a function of the $\pt$ and $\eta$ of the muons, with data collected in 2024. Filled markers indicate the efficiency measured in data while open markers indicate the prediction by the simulation. The errors on the efficiencies are statistical. The bottom panels show the ratio of the result in data and simulation, with statistical and the combination of statistical and systematic uncertainties.
The lines connecting the points in the plots on the right are drawn to guide the eye only and do not represent an interpolation between bins. The solid/dashed lines are the up/down variations.
}
\label{fig:eff_JP_LowPt}
\end{figure*}

\FloatBarrier

\subsubsection{Calorimeter-tagged muon results}
\label{ssec:cteff}

The \loose WP includes \caloscore CT muons in the $|\eta|<0.1$ region, to improve the muon acceptance in this poorly instrumented region of the MS\@. Efficiency and scale factors (SFs) must be determined using a different strategy for these muons, as the baseline strategy based on CT probes cannot be applied in this case. The results shown in Figure~\ref{fig:eff_calomuons}, with data collected in 2024, are obtained  as:

\begin{equation}
\effi{\text{CT}}\approx\effi{\text{CT}|\text{MS}}~.
\label{eq:effCT}
\end{equation}

This approach exploits the MS probe sample available in this region, whose size is limited but sufficient for the measurement, and the weak correlation between CT and MS reconstruction. Any potential biases are covered by the method uncertainties discussed above.

These results are obtained using \Zmm events  for \caloscore CT muons with $\pt>5$~\GeV included in the \loose WP; efficiencies between 80\% and 95\% are measured with a precision at percent level or better.

\begin{figure*}[th]
\centering
\begin{subfigure}[b]{0.49\linewidth}

\includegraphics[width=\linewidth]{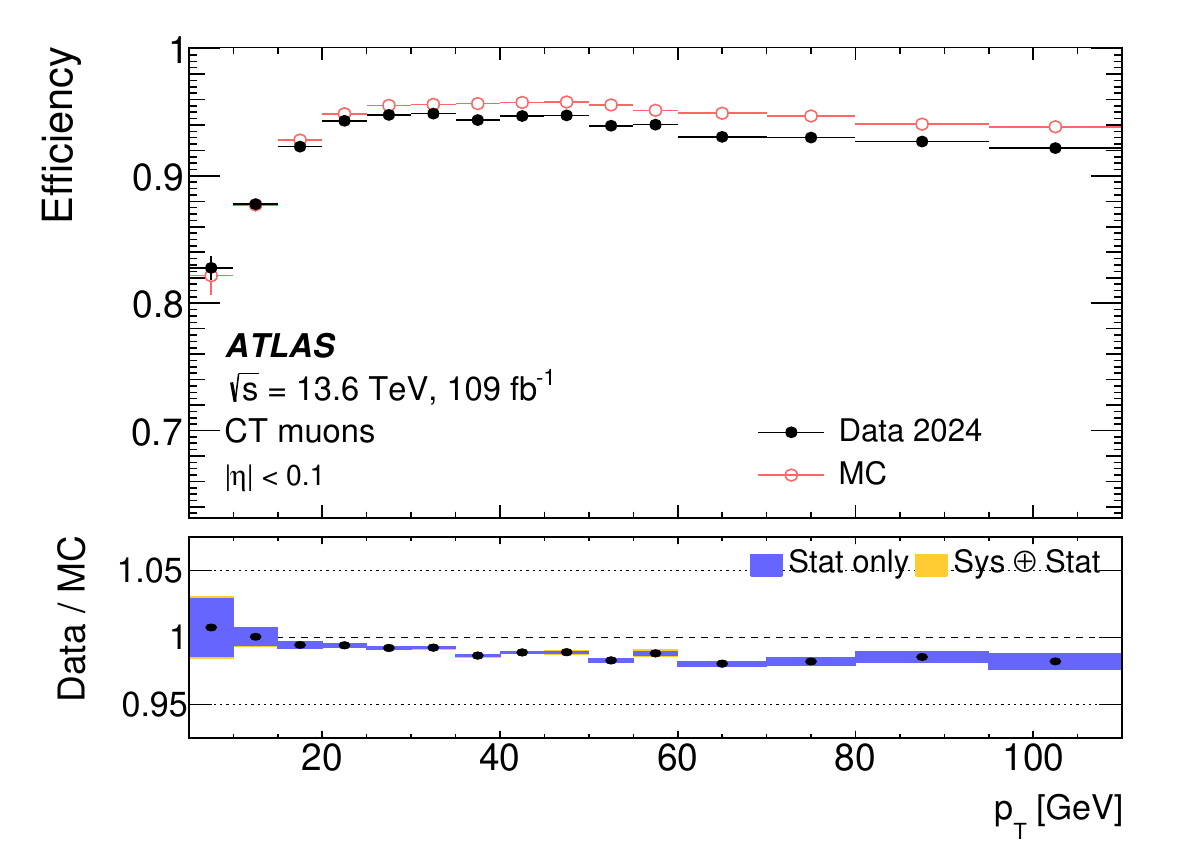}
\caption{}
\label{fig:recoeff:CaloTageff}
\end{subfigure}
\begin{subfigure}[b]{0.49\linewidth}
\includegraphics[width=\linewidth]{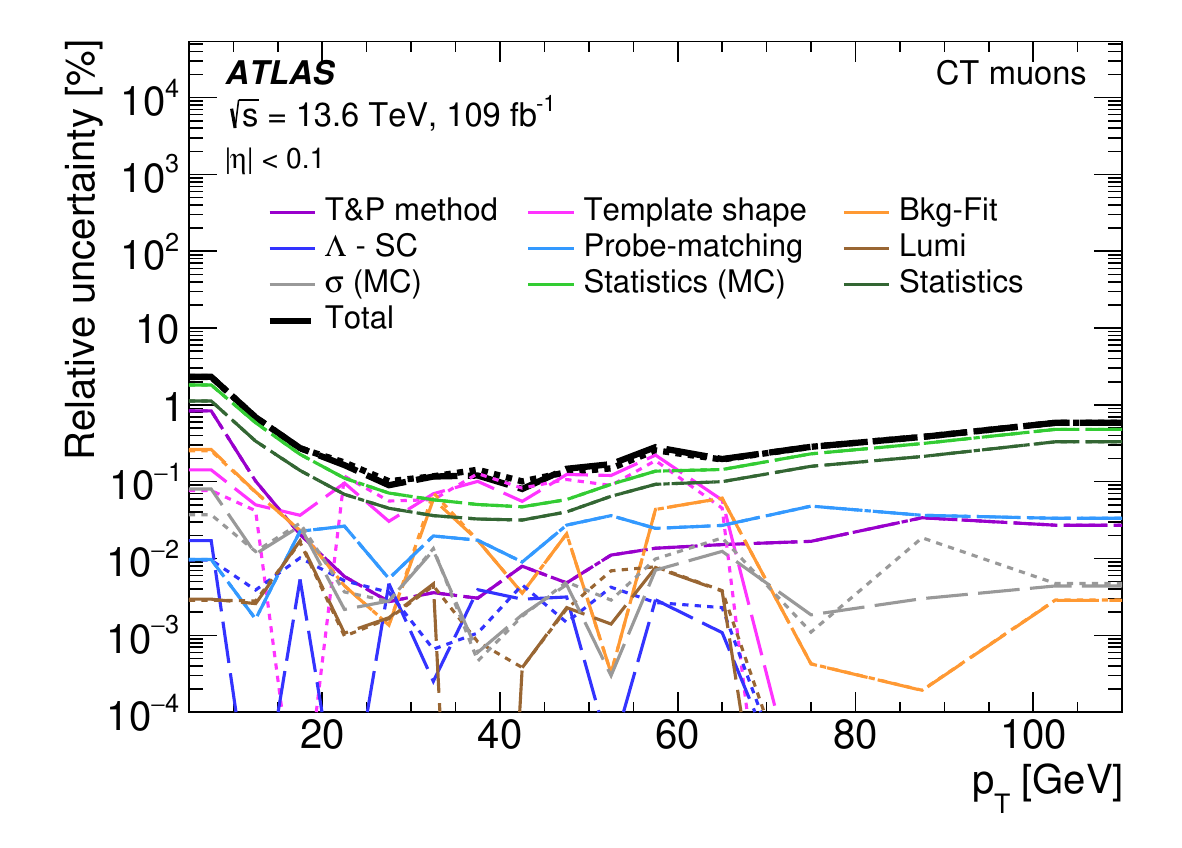}
\caption{}
\label{fig:recoeff:CaloTageffsys}
\end{subfigure}

\caption{Reconstruction and identification efficiency measured in \Zmm events \subref{fig:recoeff:CaloTageff}  and decomposition of the associated uncertainties \subref{fig:recoeff:CaloTageffsys} as a function of the muon \pt, for calorimeter-tagged muons selected in the \loose WP, with data collected in 2024. Filled markers indicate the efficiency measured in data while open markers indicate the prediction by the simulation. The errors on the efficiencies are statistical. The bottom panels show the ratio of the result in data and simulation, with statistical and the combination of statistical and systematic uncertainties. The lines connecting the points in the plot on the right are drawn to guide the eye only and do not represent an interpolation between bins. The solid/dashed lines are the up/down variations.}
\label{fig:eff_calomuons}
\end{figure*}

\FloatBarrier

\subsection{\ttva and isolation results}

Figure~\ref{fig:eff_Zmm_TTVA} shows the efficiency of the \ttva criteria measured in \Zmm events. Data and simulation generally agree at the sub-percent level, with differences of about 1--2\% in the bin $1.15<|\eta|<1.35$, where the efficiency is higher in data than in simulation at low \pt and lower at high \pt. This bin lies in the barrel--endcap transition region, where alignment-related differences may affect the impact-parameter resolution and, consequently, the \ttva efficiency. The reduced efficiency in the region $2.5<|\eta|<2.7$ reflects the poorer impact-parameter resolution outside the standard ID tracking acceptance.

\begin{figure*}[th]
\centering
\begin{subfigure}[b]{0.49\linewidth}

\includegraphics[width=\linewidth]{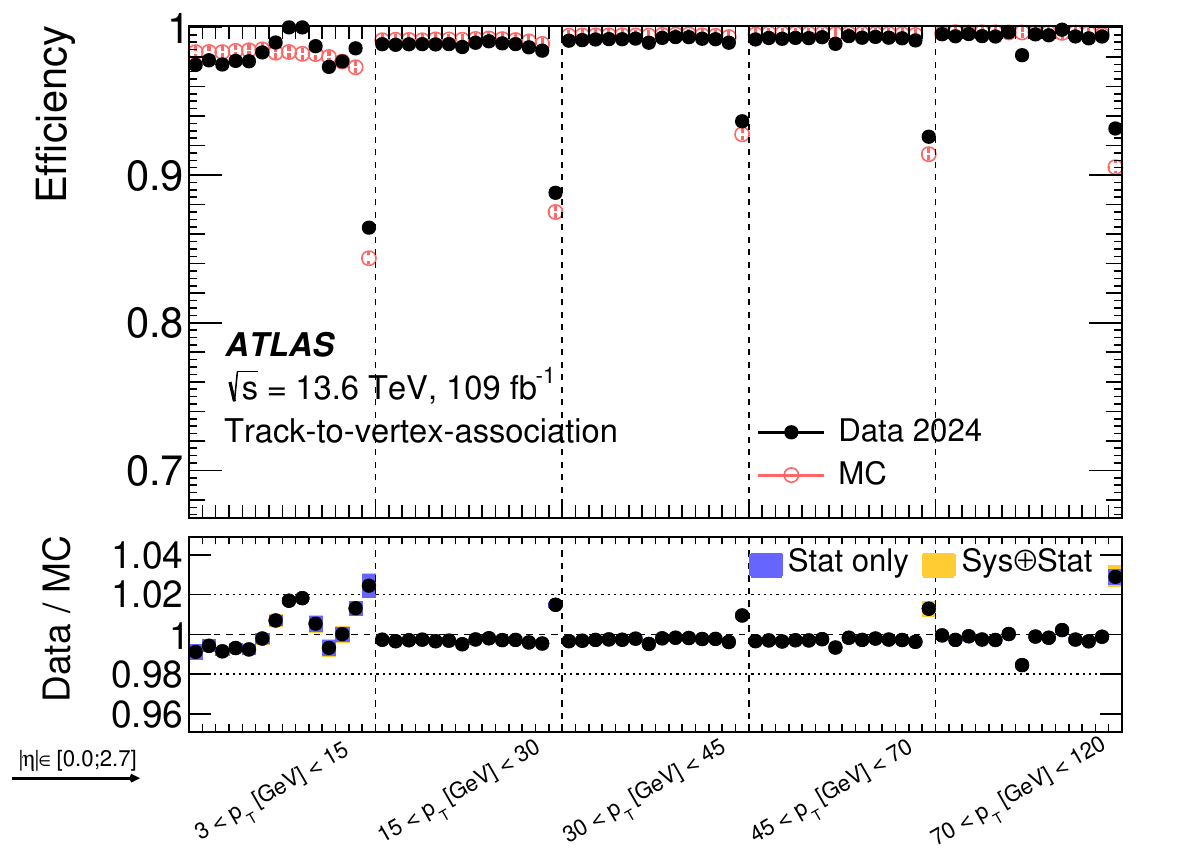}
\caption{}
\label{fig:recoeff:ttvaeff}
\end{subfigure}
\begin{subfigure}[b]{0.49\linewidth}

\includegraphics[width=\linewidth]{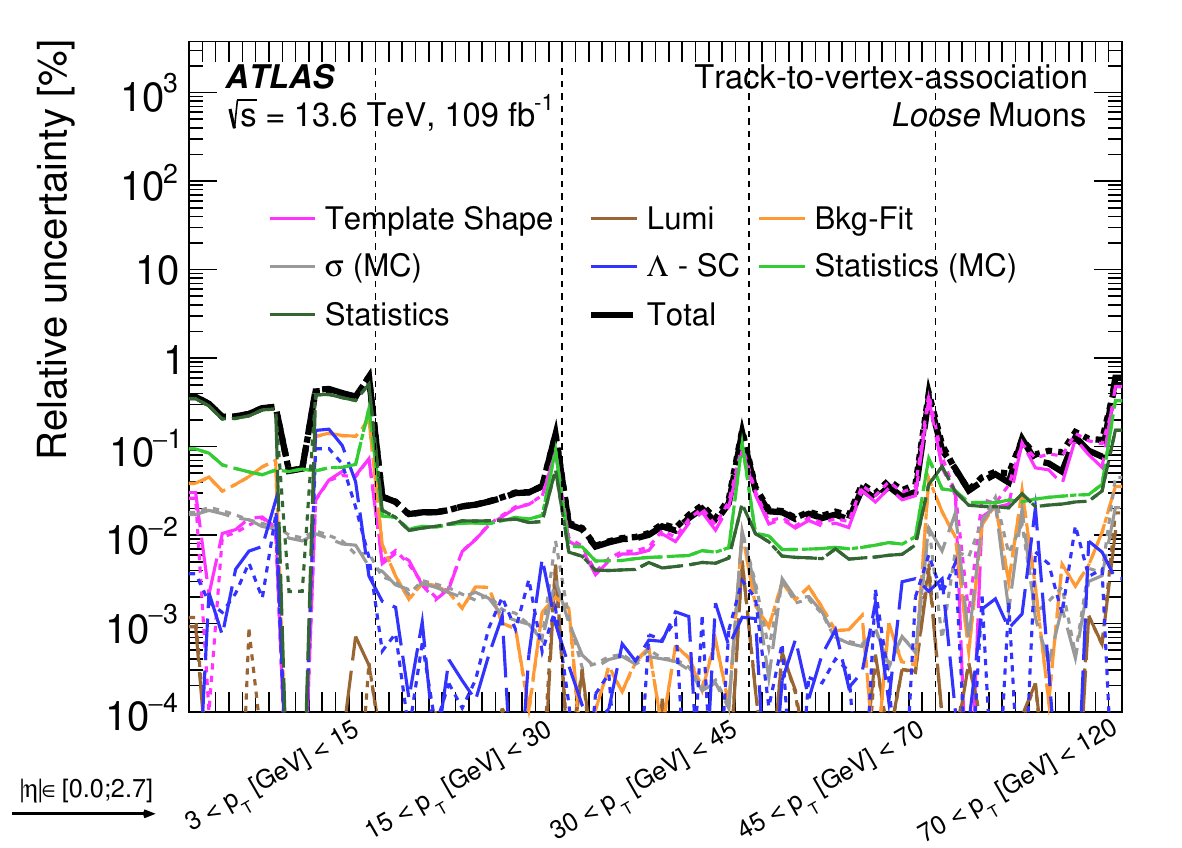}
\caption{}
\label{fig:recoeff:ttvaeffsys}
\end{subfigure}

\caption{
Efficiency of \ttva criteria for muons with \pt above \SI{3}{\GeV} \subref{fig:recoeff:ttvaeff} and decomposition of the associated uncertainties \subref{fig:recoeff:ttvaeffsys}, measured in \Zmm events as a function of the $|\eta|$ and \pt of the muons, with data collected in 2024.
Filled markers indicate the efficiency measured in data while open markers indicate the prediction by the simulation. The errors on the efficiencies are statistical.
The bottom panels show the ratio of the result in data and simulation, with statistical and the combination of statistical and systematic uncertainties. The lines connecting the points in the plots on the right are drawn to guide the eye only and do not represent an interpolation between bins. The solid/dashed lines are the up/down variations. The data/MC discrepancy for $1.15<|\eta|<1.35$ is due to detector conditions not modelled by simulation.
}
\label{fig:eff_Zmm_TTVA}
\end{figure*}

Figure~\ref{fig:eff_iso:pflowloose_tight} presents the results for the efficiency measurement for the \isoPfLoose and \isoPfTight isolation criteria as a function of the muon \pt, using \Zmm events. The isolation efficiencies significantly increase with the muon \pt, and range from 50--60\% for the two WPs at very low \pt, where the background due to non-isolated muons is more significant and the WP need to be more selective, to almost 100\% at very high \pt. Similar results are found for the \isoLoose and \isoTight WPs. The systematic uncertainties in the isolation scale factors, dominated by the modelling uncertainty, are particularly relevant at low \pt. Figure~\ref{fig:PU_iso_2} shows a measurement of the isolation efficiency as a function of the \pileup in simulated and real data. The efficiency is relatively stable as a function of the \pileup for the \isoPfLoose WP, but it shows a significant decrease for the \isoPfTight WP at higher \pileup levels, which is however well described by simulation.

\begin{figure*}[th]
\centering

\begin{subfigure}[b]{0.45\linewidth}
\includegraphics[width=\linewidth]{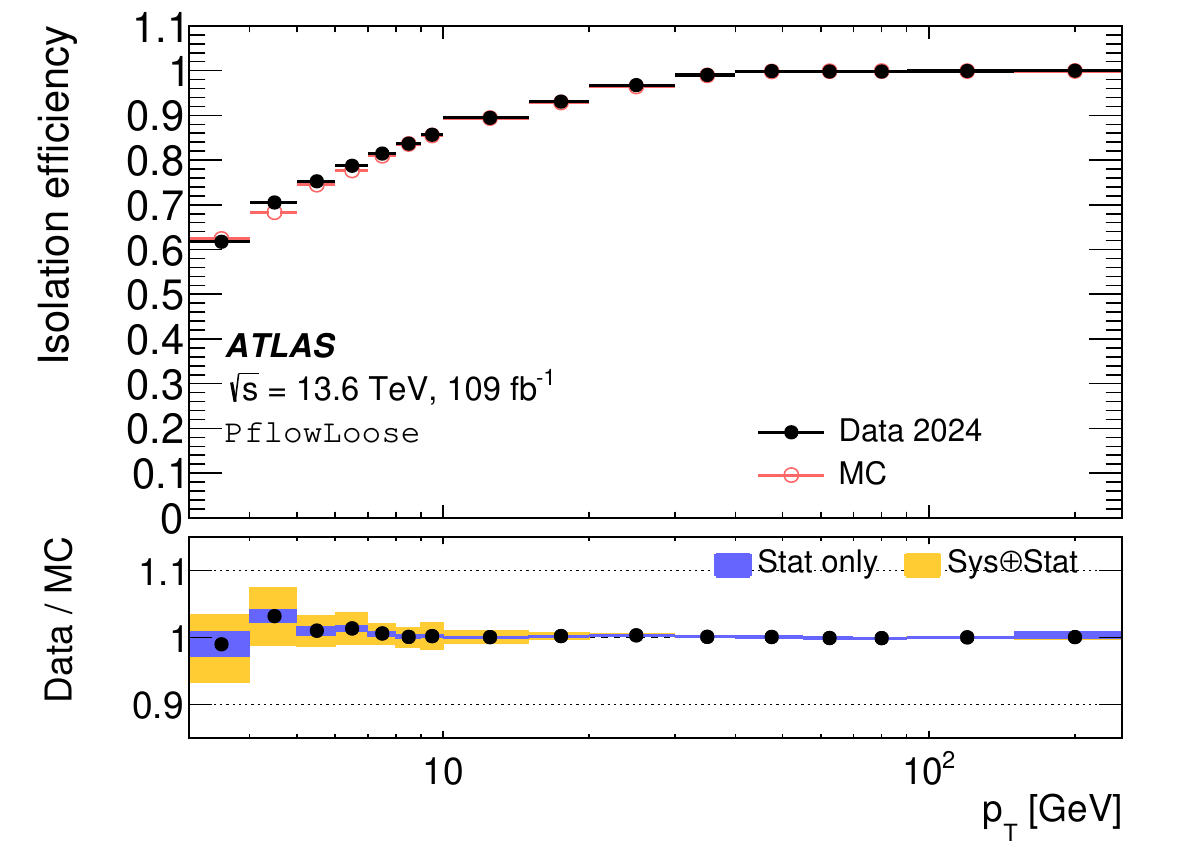}
\caption{}
\label{fig:isopfloose}
\end{subfigure}
\begin{subfigure}[b]{0.45\linewidth}
\includegraphics[width=\linewidth]{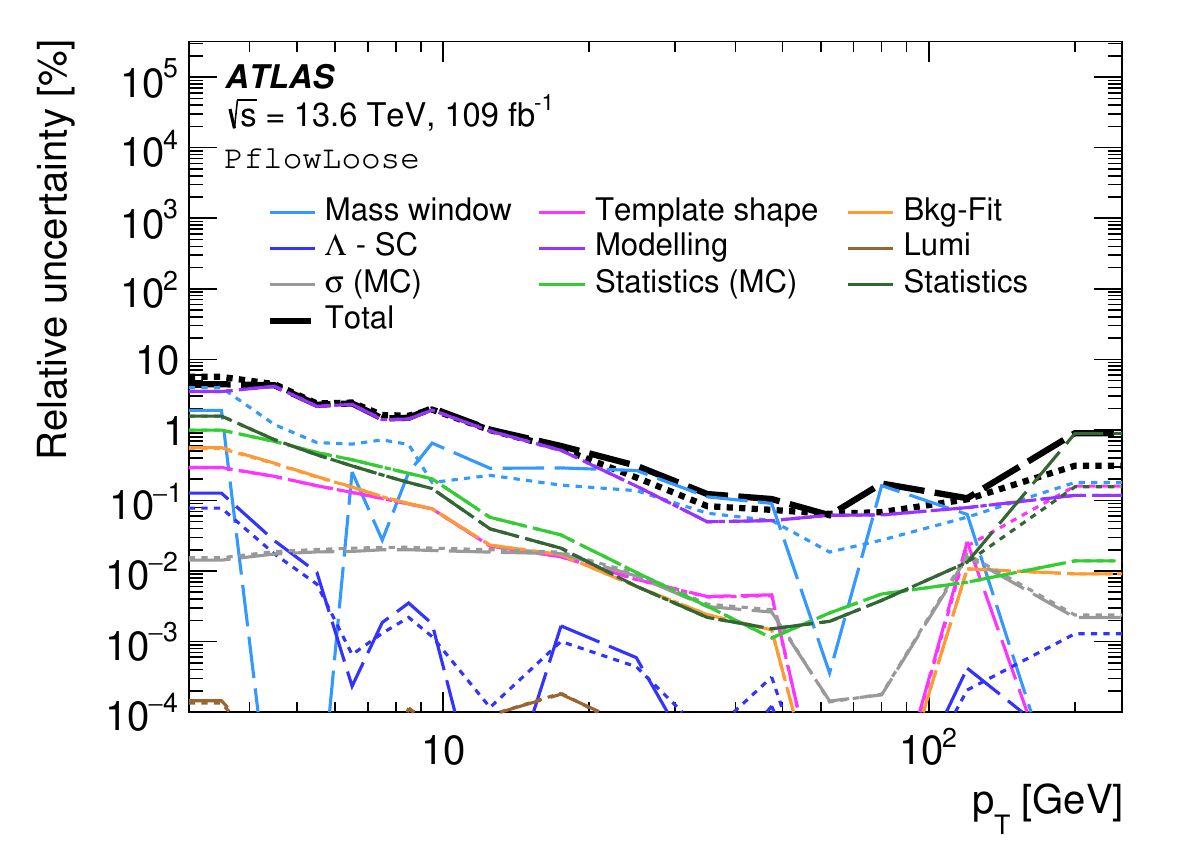}
\caption{}
\label{fig:isopfloosesys}
\end{subfigure}
\begin{subfigure}[b]{0.45\linewidth}
\includegraphics[width=\linewidth]{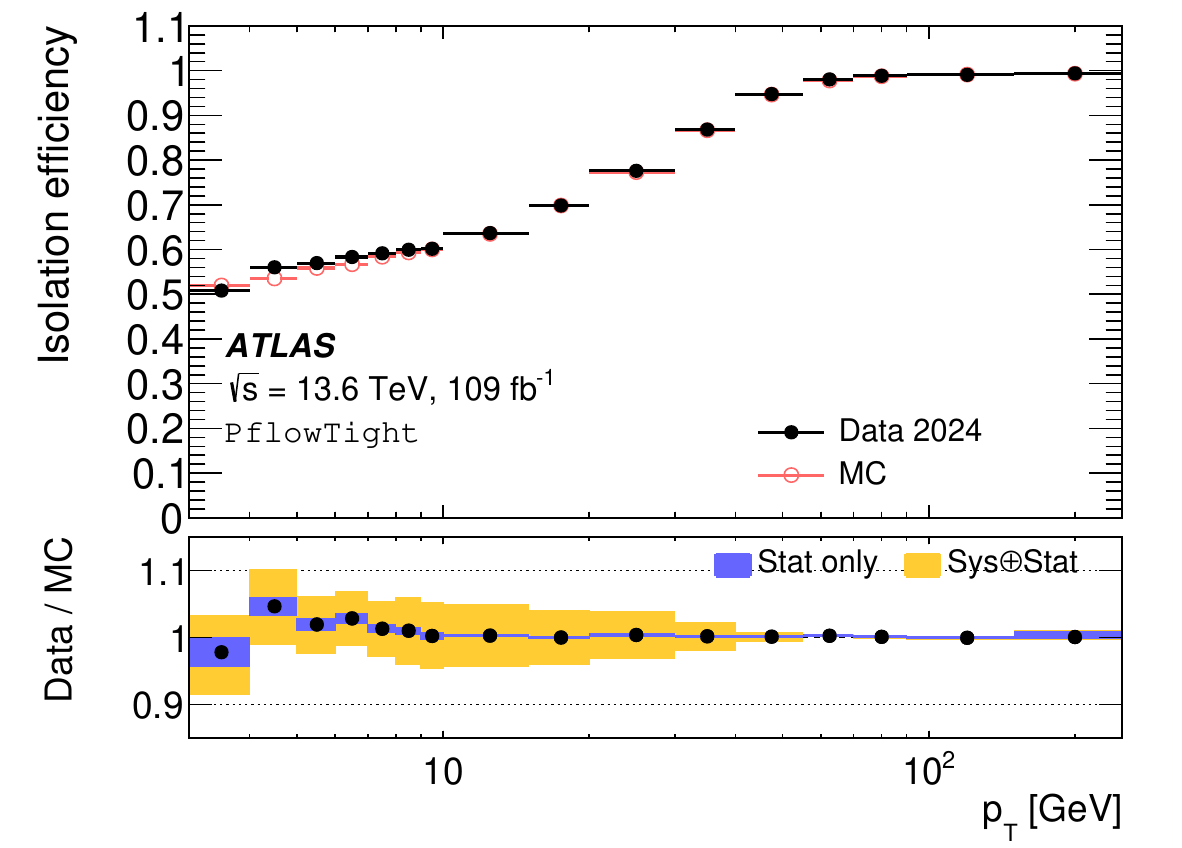}
\caption{}
\label{fig:isopftight}
\end{subfigure}
\begin{subfigure}[b]{0.45\linewidth}
\includegraphics[width=\linewidth]{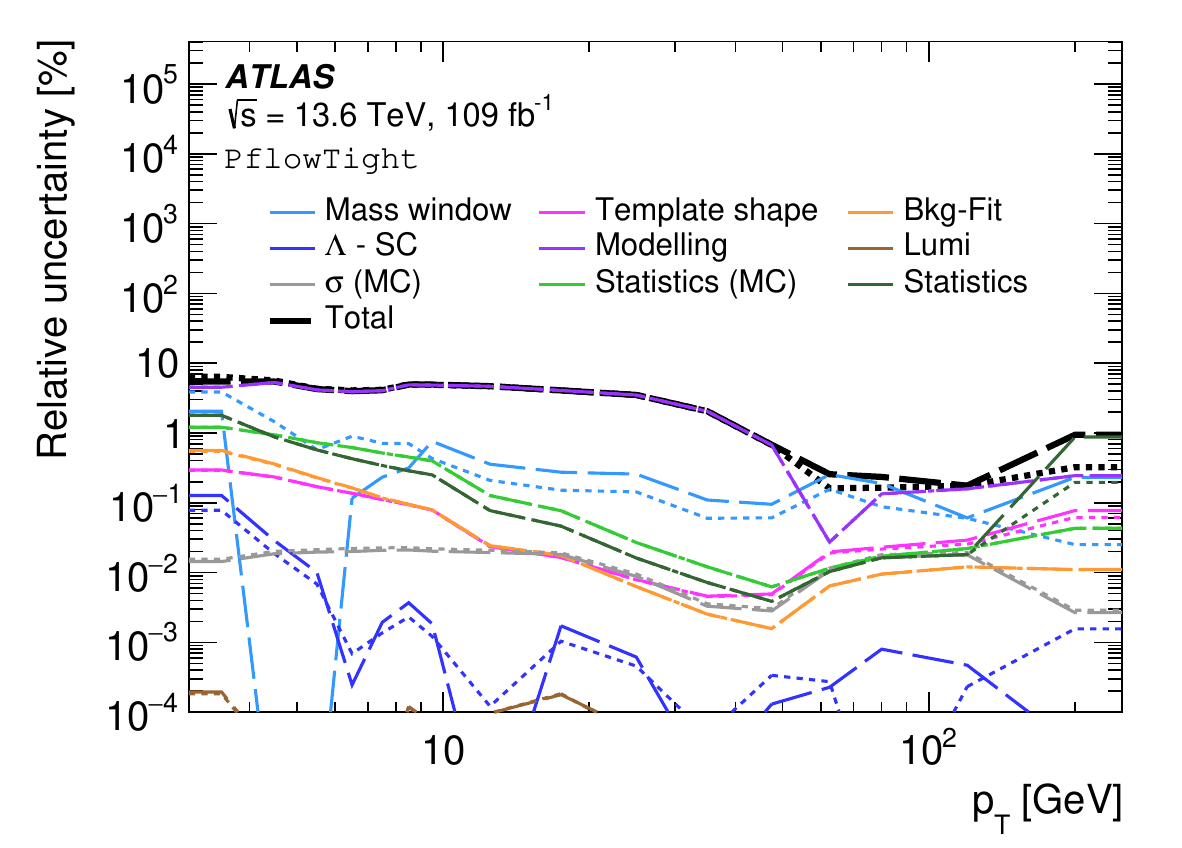}
\caption{}
\label{fig:isopftightsys}
\end{subfigure}
\caption{Isolation efficiency for muons satisfying the \isoPfLoose \subref{fig:isopfloose} and \isoPfTight \subref{fig:isopftight}   isolation criteria  and decomposition of the uncertainties \subref{fig:isopfloosesys} and \subref{fig:isopftightsys} measured in \Zmm events as a function of the \pt{} of the muons with data collected in 2024.
Filled markers indicate the efficiency measured in data while open markers indicate the prediction by the simulation. The errors on the efficiencies are statistical.
The bottom panels show the ratio of the result in data and simulation, with statistical and the combination of statistical and systematic uncertainties. The lines connecting the points in the plots on the right are drawn to guide the eye only and do not represent an interpolation between bins. The solid/dashed lines are the up/down variations; the modelling uncertainty is symmetrised.}
\label{fig:eff_iso:pflowloose_tight}
\end{figure*}

\begin{figure*}[]
\centering
\begin{subfigure}[b]{0.49\linewidth}
\includegraphics[width=\linewidth]{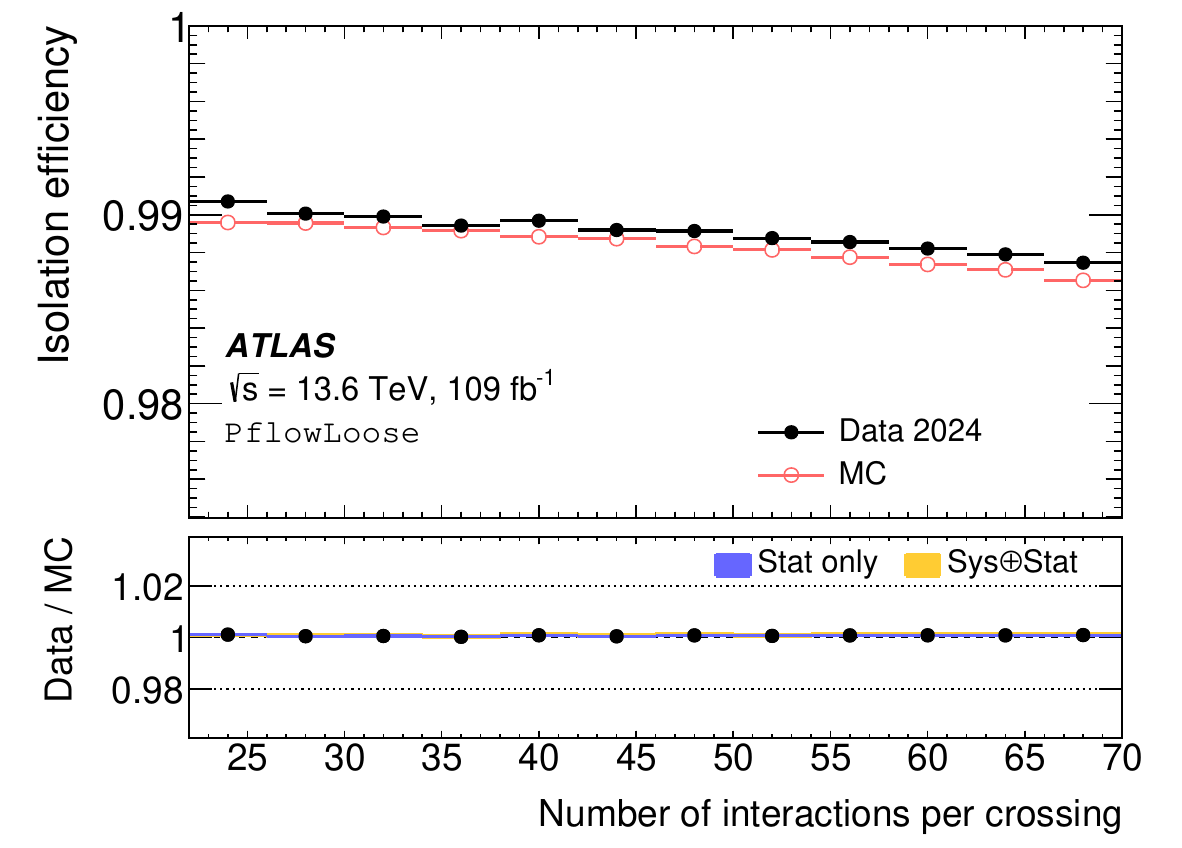}
\caption{}
\label{fig:isopflowloose}
\end{subfigure}
\begin{subfigure}[b] {0.49\linewidth}      \includegraphics[width=\linewidth]{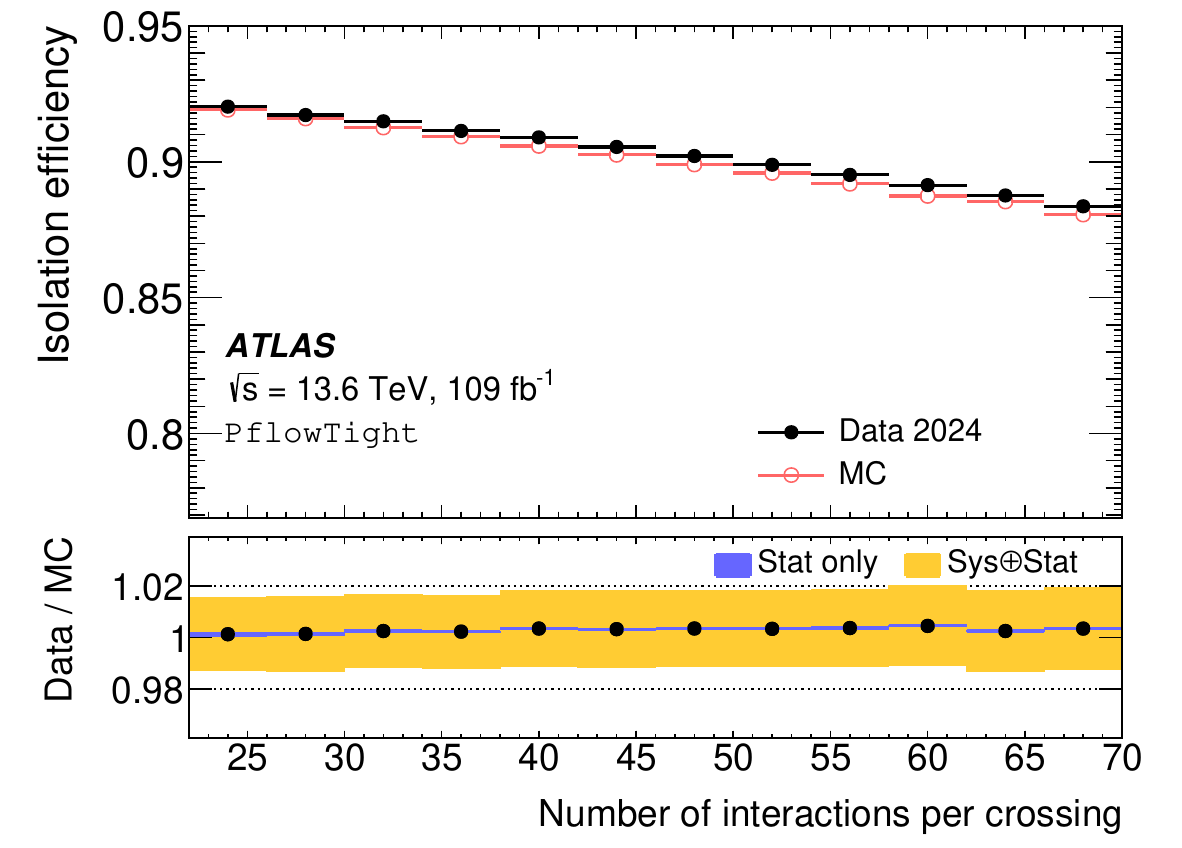}
\caption{}
\label{fig:isopflowtight}
\end{subfigure}
\caption{Isolation efficiency for muons satisfying the \isoPfLoose \subref{fig:isopflowloose} and \isoPfTight \subref{fig:isopflowtight} isolation criteria,
measured in \Zmm events as a function of the \pileup with data recorded in  2024.
Filled markers indicate the efficiency measured in data while open markers indicate the prediction by the simulation.
The errors on the efficiencies are statistical.
The bottom panels show the ratio of the result in data and simulation, with statistical and the combination of statistical and systematic uncertainties.
}
\label{fig:PU_iso_2}
\end{figure*}

\FloatBarrier

\subsection{Large Radius Tracking muons efficiency measurement}
\label{ssec:LRTeff}

The efficiency measurement for the \medium WP for LRT muons, introduced in Section~\ref{subsec:LRTreco}, is performed using a modified version of Equation~\ref{eq:effX6}, in which the term $\effi{\text{ID}|\text{MS}}$ is replaced by a $\effi{\text{IDLRT}|\text{MS}}$ term, which is measured using $K_s\to\pi\pi$ decays as in Ref.~\cite{IDTR-2021-03}. The other terms of the efficiency calculation are shown in Figure~\ref{fig:unfolded_eff_sys_22_23}; they are found to be consistent for LRT muons and for standard muons. The tracking uncertainties in LRT tracks discussed in Ref.~\cite{IDTR-2021-03} are added in quadrature with those shown in Figure~\ref{fig:unfolded_eff_sys_22_23}.

\begin{figure*}[th]
\centering

\begin{subfigure}[b]{0.45\linewidth}
\centering
\includegraphics[width=\linewidth]{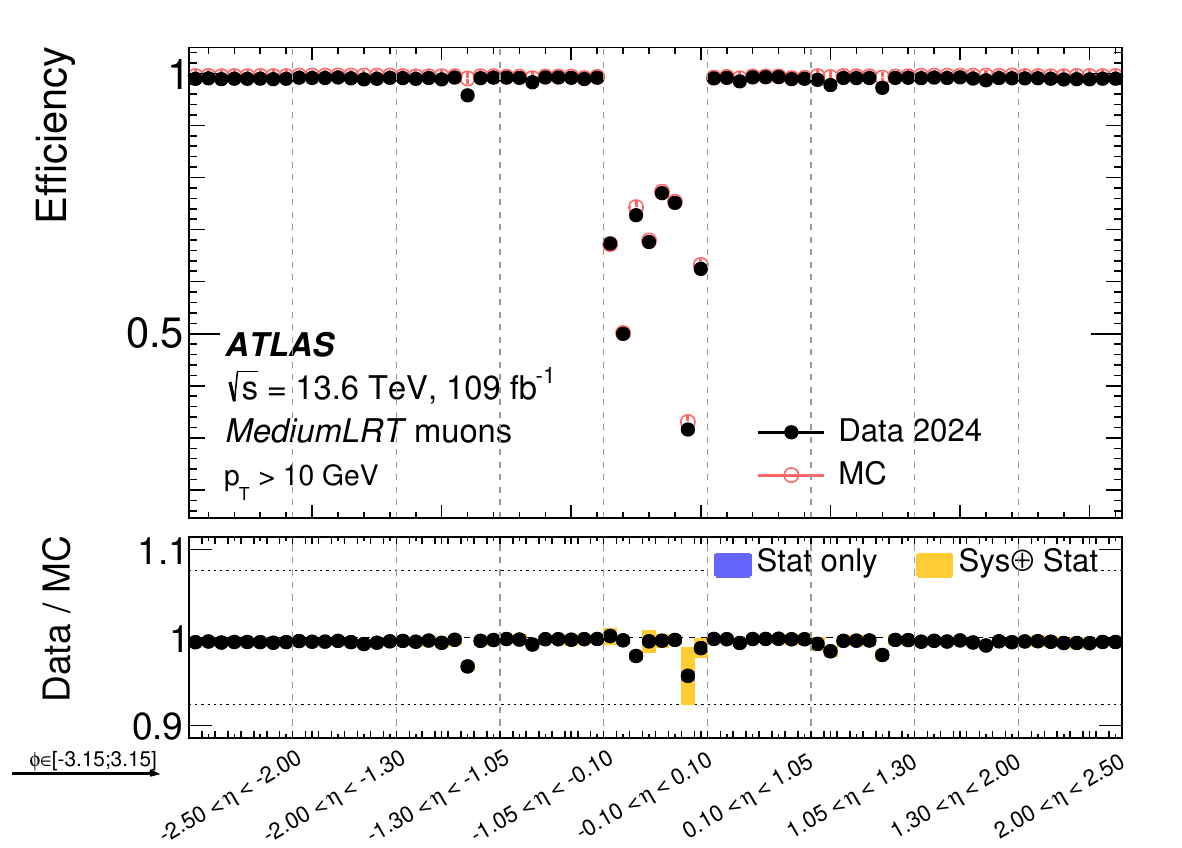}
\caption{}
\label{fig:unfolded_eff_2024}
\end{subfigure}
\hfill
\begin{subfigure}[b]{0.45\linewidth}
\centering
\includegraphics[width=\linewidth]{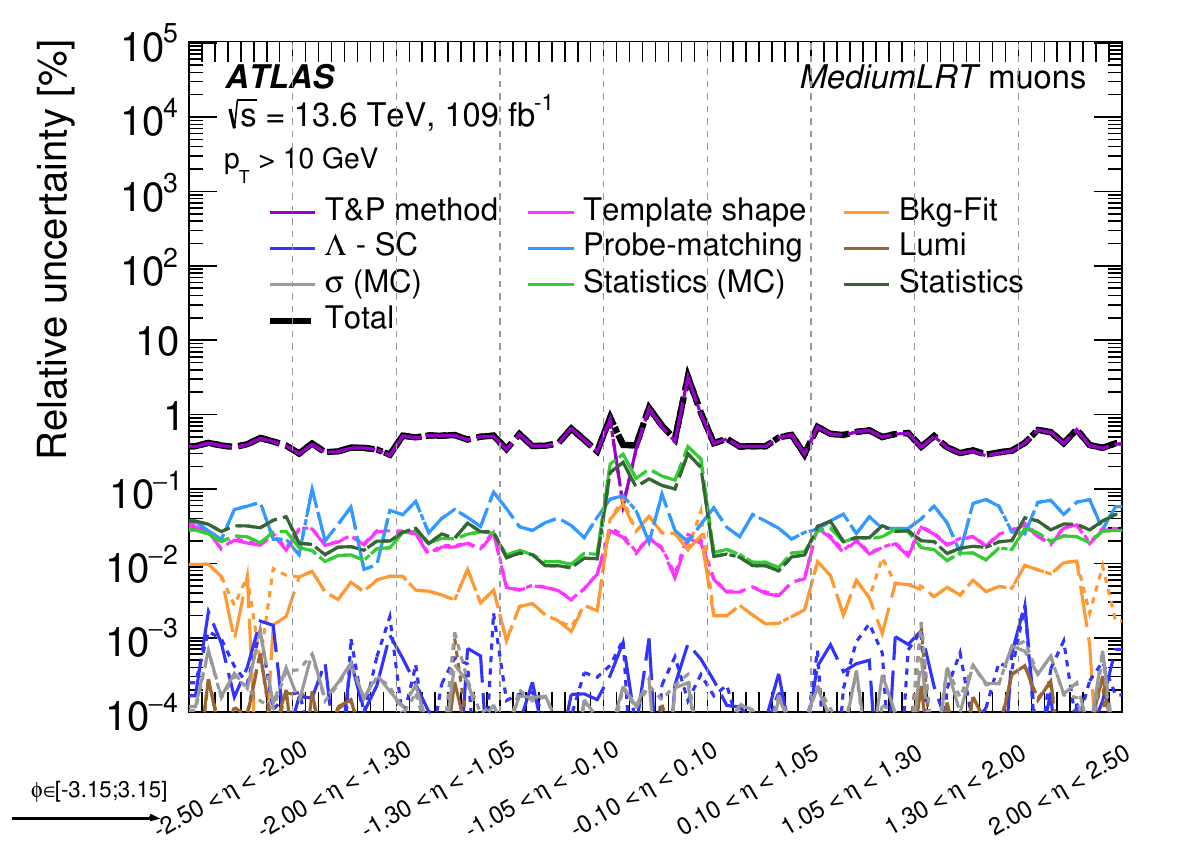}
\caption{}
\label{fig:unfolded_sys_2024}
\end{subfigure}
\caption{LRT \medium MS extension efficiencies for muons with transverse momentum \pt$>$\SI{10}{\GeV} \subref{fig:unfolded_eff_2024}, and decomposition of the associated uncertainties \subref{fig:unfolded_sys_2024} as functions of $\eta$ and $\phi$ of the muons, with data collected in  2024. Filled markers indicate the efficiency measured in data while open markers indicate the prediction by the simulation. The errors on the efficiencies are statistical. The bottom panels show the ratio of the result in data and simulation, with statistical and the combination of statistical and systematic uncertainties.
The lines connecting the points in the plots on the right are drawn to guide the eye only and do not represent an interpolation between bins. The solid/dashed lines are the up/down variations.}
\label{fig:unfolded_eff_sys_22_23}
\end{figure*}

\FloatBarrier

\subsection{MS muons at high $\eta$}
\label{ssec:highetaEff}

The ID acceptance is limited to $|\eta| \leq 2.5$, and therefore the standard tag-and-probe strategy based on ID tracks (Section~\ref{ssec:recoEff}) cannot be applied to calibrate the \loose\ and \medium\ WPs for muons reconstructed in the forward region, $2.5<|\eta|<2.7$, where SA and SiF muons are included in these WPs. The corresponding efficiency scale factor is instead obtained with a double-ratio method.

The measurement uses \Zmm candidates selected as in Section~\ref{ssec:recoEff}, requiring an isolated tag muon in the central detector and an opposite-charge muon candidate as the second leg that satisfies the WP that is being calibrated. The second leg is required to lie either in the forward region or in a reference region close to the edge of the ID acceptance, $2.2<|\eta| \leq 2.5$. The event counts are evaluated in bins of $\phi$ and separately for the two endcaps, after subtracting the expected background contributions based on simulation. Let $N^{\mathrm{data}}$ and $N^{\mathrm{MC}}$ denote the resulting background-subtracted counts in data and simulation, respectively. The forward scale factor is obtained from the double-ratio, where the subscripts refer to the forward and reference regions defined above, respectively:
\begin{equation}
\label{eq:doubleratio}
SF_{\mathrm{WP}}^{\mathrm{fwd}}
=
SF_{\mathrm{WP}}^{\mathrm{ref}}\,
\frac{N_{\mathrm{fwd}}^{\mathrm{data}}/N_{\mathrm{fwd}}^{\mathrm{MC}}}{N_{\mathrm{ref}}^{\mathrm{data}}/N_{\mathrm{ref}}^{\mathrm{MC}}} \; .
\end{equation}
This expression follows from the definition $SF_{\mathrm{WP}}\equiv\epsilon_{\mathrm{WP}}^{\mathrm{data}}/\epsilon_{\mathrm{WP}}^{\mathrm{MC}}$ by writing $\epsilon_{\mathrm{WP}}= N/N_{\mathrm{true}}$ in each region and assuming that the relative population of the forward and reference regions is well modelled by the simulation, such that
\begin{equation}
\left(\frac{N_{\mathrm{true}}^{\mathrm{fwd}}}{N_{\mathrm{true}}^{\mathrm{ref}}}\right)_{\mathrm{data}}=
\left(\frac{N_{\mathrm{true}}^{\mathrm{fwd}}}{N_{\mathrm{true}}^{\mathrm{ref}}}\right)_{\mathrm{MC}}.
\end{equation}
This assumption removes the dependence on the (unobservable) $N_{\mathrm{true}}$ in the double ratio.

Systematic uncertainties specific to the double-ratio method are evaluated by repeating the extraction with modified selection requirements. These include variations of the tag selection (\pt\ and isolation criteria), alternative definitions of the reference $|\eta|$ region, and variations of the probe requirements in the reference region (impact-parameter and isolation selections). The resulting differences from the nominal scale factor are taken as systematic uncertainties. In addition, the statistical and total systematic uncertainties of $SF_{\mathrm{WP}}^{\mathrm{ref}}$ are propagated to $SF_{\mathrm{WP}}^{\mathrm{fwd}}$ through the prefactor in Equation~\ref{eq:doubleratio}. The resulting measurement is shown in Figure~\ref{fig:doubleratio_newbinning}. The uncertainty is dominated by the statistical precision and by the choice of the reference region used in the denominator of the double-ratio; both contributions reach a few percent.
The reduced efficiency in 2022 due to the commissioning activity for the NSWs is particularly significant for the SA and SiF muons.
The limited regions where the number of selected events in data is significantly higher than in simulation are due to a mismodelled region in simulated events, while the behaviour in data is not problematic.
The degradation observed in 2024 relative to 2023 is due to high-voltage instabilities in the sTGC small-radius modules.

\begin{figure*}[th]
\centering
\begin{subfigure}[b]{0.45\linewidth}
\centering
\includegraphics[width=\linewidth]{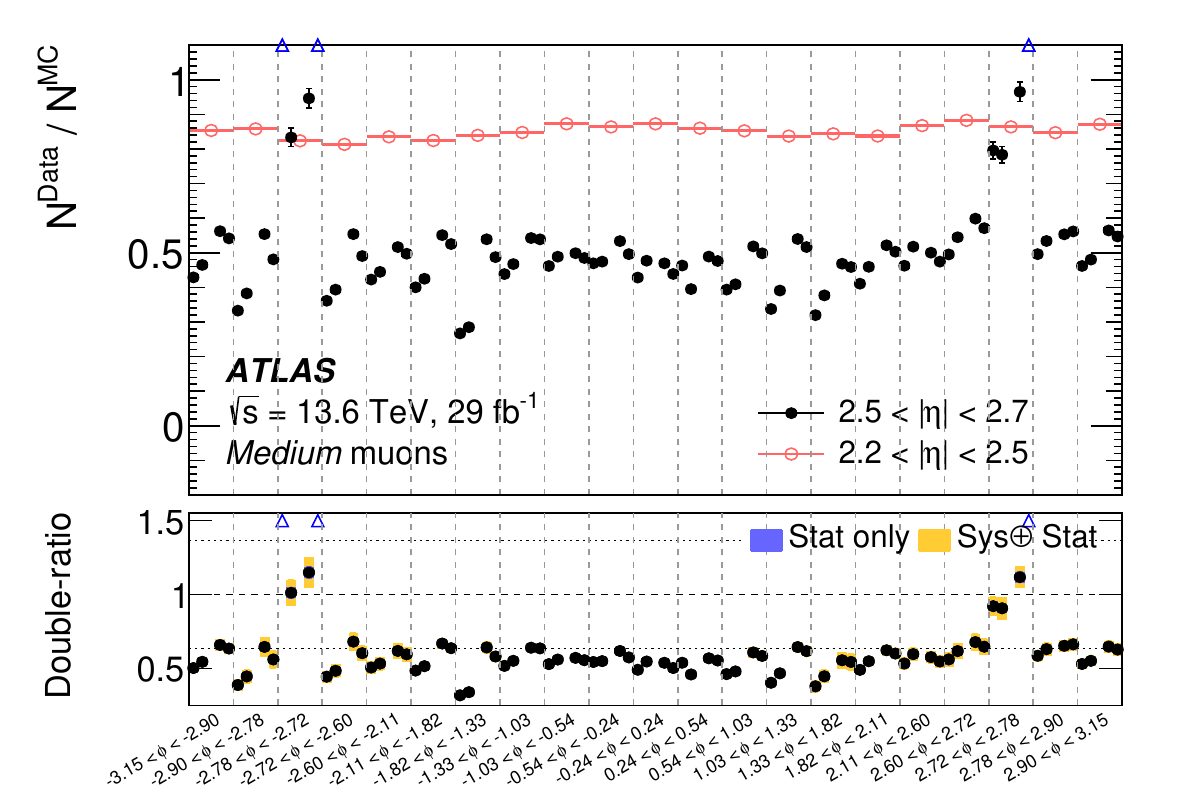}
\end{subfigure}
\hfill
\begin{subfigure}[b]{0.45\linewidth}
\centering
\includegraphics[width=\linewidth]{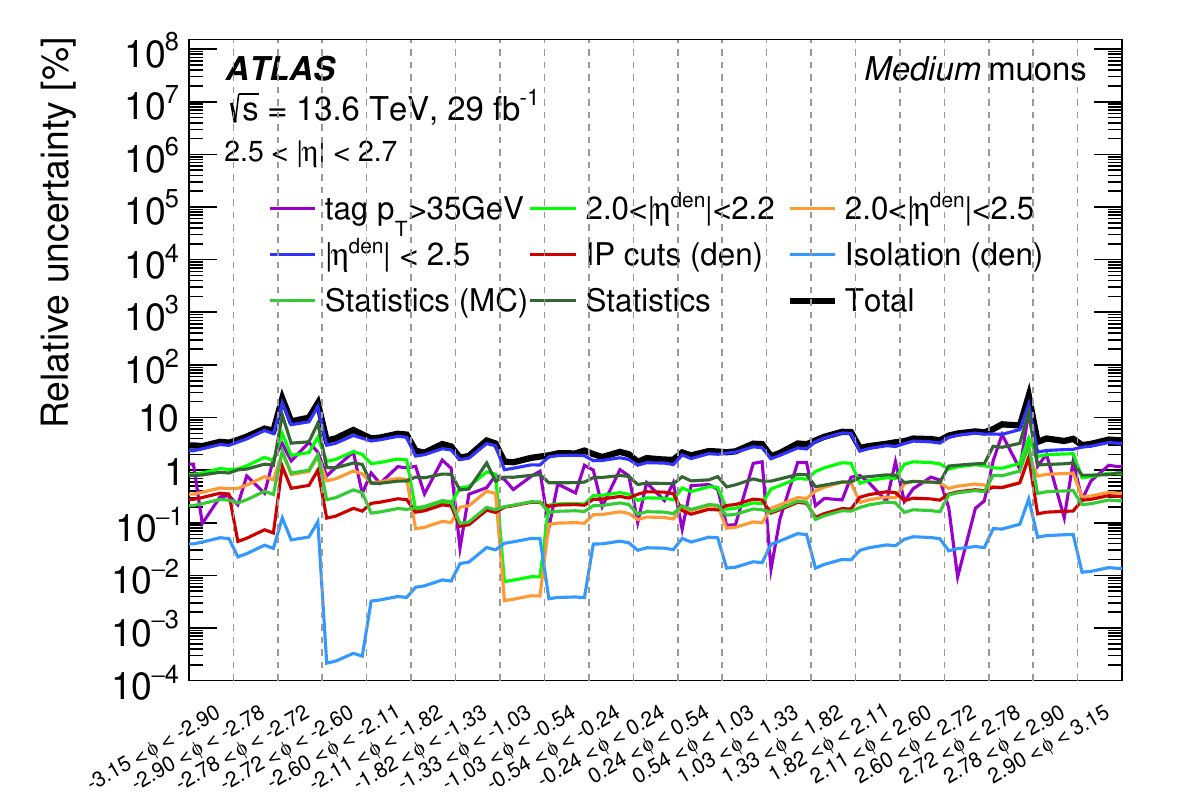}
\end{subfigure}
\vskip\baselineskip
\begin{subfigure}[b]{0.45\linewidth}
\centering
\includegraphics[width=\linewidth]{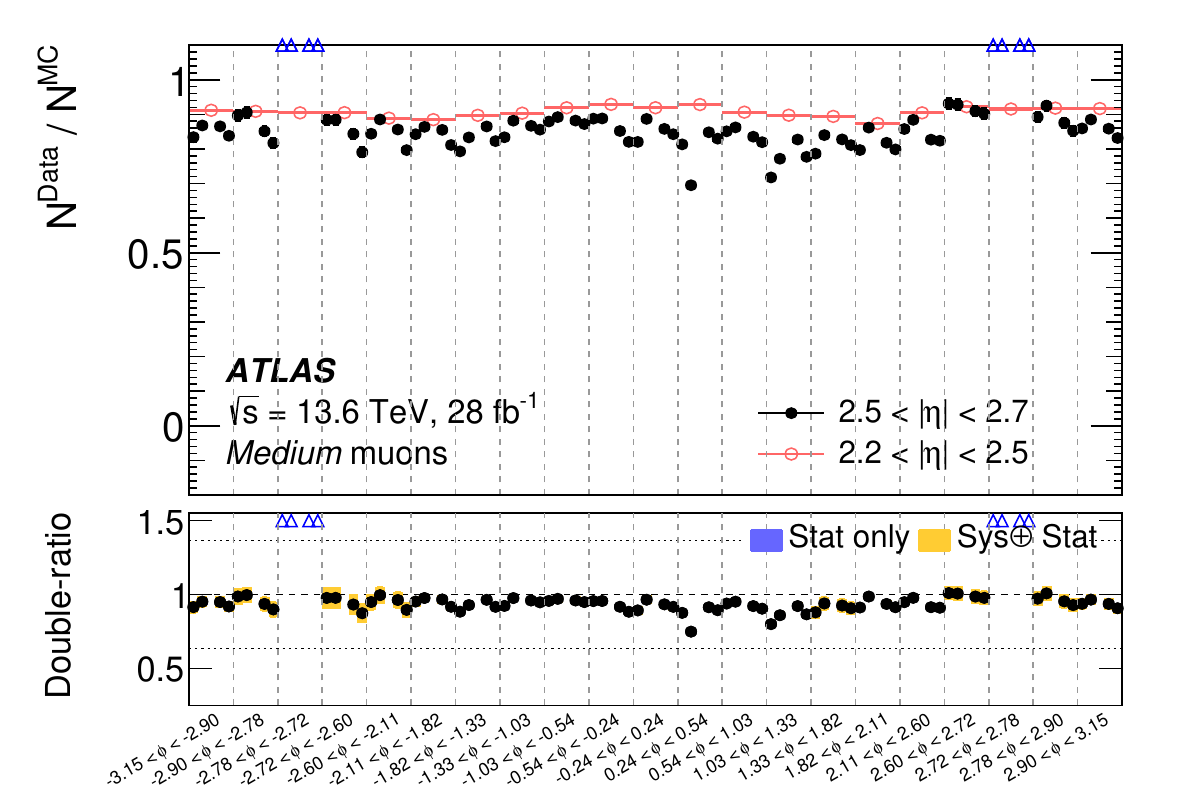}
\end{subfigure}
\hfill
\begin{subfigure}[b]{0.45\linewidth}
\centering
\includegraphics[width=\linewidth]{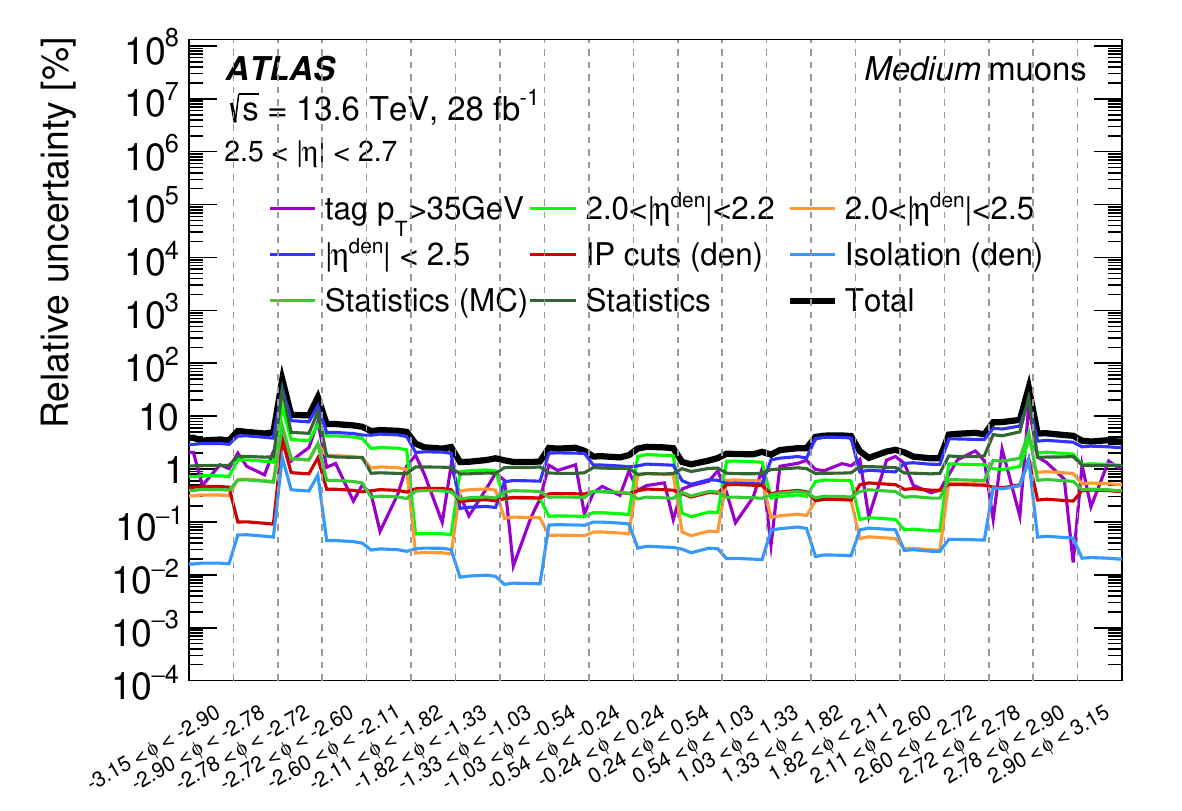}
\end{subfigure}
\vskip\baselineskip

\begin{subfigure}[b]{0.45\linewidth}
\centering
\includegraphics[width=\linewidth]{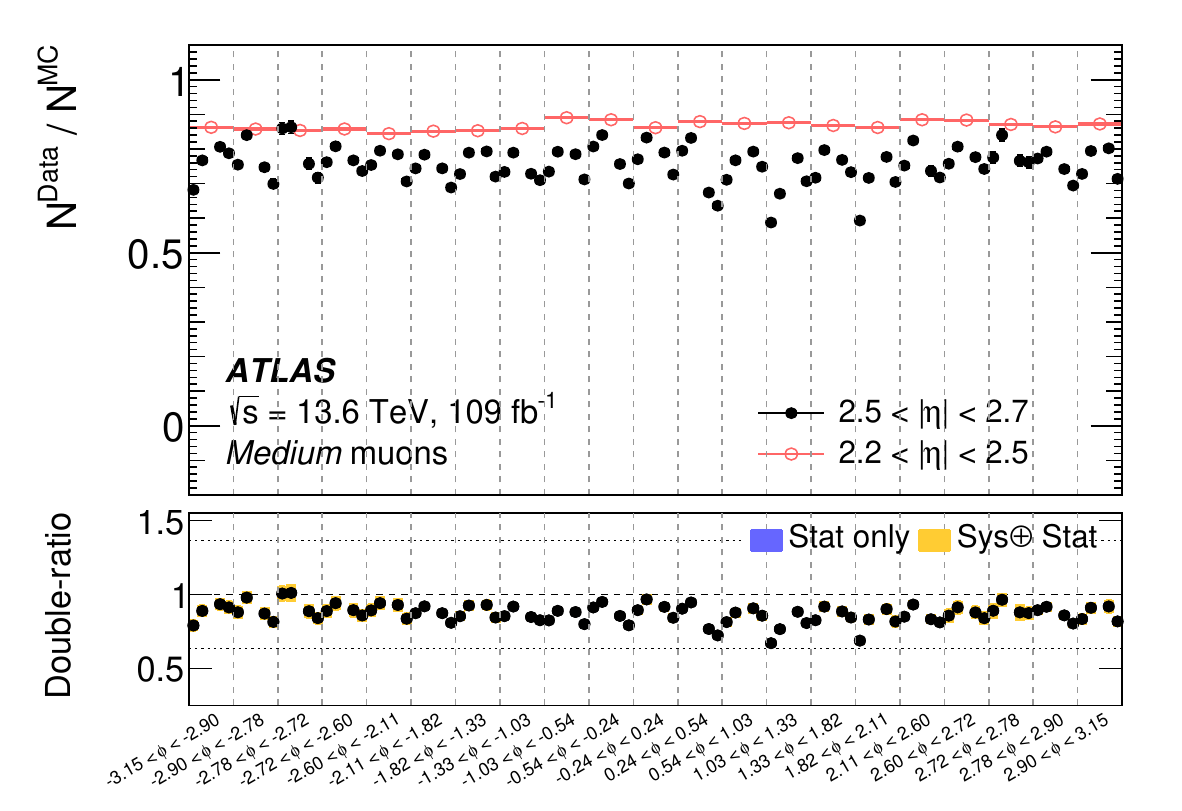}
\end{subfigure}
\hfill
\begin{subfigure}[b]{0.45\linewidth}
\centering
\includegraphics[width=\linewidth]{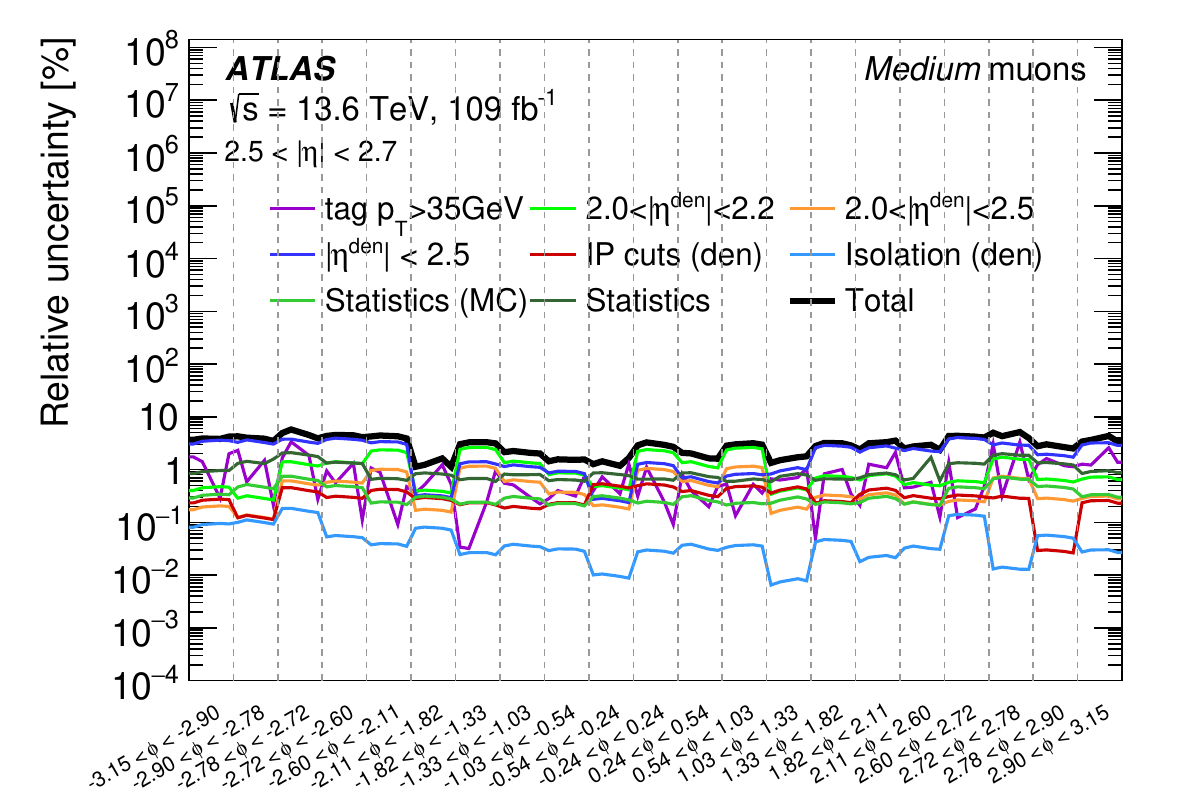}
\end{subfigure}
\caption{Ratio of the number of \medium muons measured in data and simulation at high $\eta$ for the \Zmm process (left), and associated uncertainties (right), in 2022 (top), 2023 (middle) and 2024 (bottom). In the left plots, the filled points correspond to four high-$\eta$ intervals, $-2.7<\eta<-2.6$, $-2.6<\eta<-2.5$, $2.5<\eta<2.6$, and $2.6<\eta<2.7$, while the open points correspond to the single control region $2.2<|\eta|<2.5$. The lower panels show the double ratio of the data-to-simulation ratios measured in the forward and control regions. The limited regions where the number of selected events in data is significantly higher than in simulation are due to mismodelling in the simulation, while no anomalous behaviour is observed in data. The double-ratio systematic uncertainties in the right plots are shown for the same four high-$\eta$ intervals as the filled points. In the right plots, ``den'' denotes the contribution to the systematic uncertainty from the denominator of the double-ratio. The lines connecting the points in the plots on the right are drawn to guide the eye only and do not represent an interpolation between bins.}
\label{fig:doubleratio_newbinning}
\end{figure*}


\FloatBarrier
\section{Muon momentum performance}
\label{sec:momentum}

In this section, the muon momentum calibration and performance studies are presented. Corrections arising from potential charge-dependent momentum bias related to the knowledge of the detector geometry, studied using  \Zmm decays and applied to real data, are discussed in \refS{sec:sag}. Then, a calibration procedure defined and applied to simulated data to match the performance measured in real data is discussed in \refS{sec:momres}. The muon momentum scale and resolution are studied using \Jmm and \Zmm decays in data and simulated samples. The methods used for this procedure are the same as detailed in Ref.~\cite{MUON-2022-01}.

\subsection{Charge-dependent momentum scale calibration in data}
\label{sec:sag}
Even after alignment procedures, residual effects from both the ID and MS subdetectors  could still bias the muon momentum measurements. The ID alignment, based on global $\chi^{2}$ minimisation of track-hit residuals~\cite{IDTR-2019-05}, may leave {\textit{weak modes}} (i.e. detector deformations) not fully corrected. These are periodically studied and updated, but residual misalignments still limit precision, motivating the following study. MS alignment is less sensitive to charge-dependent biases, but residual effects remain due to limited precision. An optical system tracks muon chamber positions and compensates for variations during data taking. However, factors like detector access and construction tolerances limit its accuracy. Dedicated toroid-off runs help improve alignment, reaching tens of micrometres in sagitta precision, though uncertainties up to 120~$\mu$m  persist as shown in Section~\ref{subsec:ali}, causing charge-dependent effects in MS reconstruction.

Muon momentum precision can be improved with a correction procedure that accounts for these effects, which otherwise would degrade the resolution. The charge-dependent bias effect on the transverse momentum can be parameterised as follows:
\begin{align}
\pT^{\text{corr}} = \pT^{\text{reco}} (1+q \pT^{\text{reco}} \delta_s),
\label{eq:SagittaCorr}
\end{align}
where $\pT^{\text{corr}}$ and $\pT^{\text{reco}}$ are the corrected and uncorrected transverse momentum of the muon respectively,
$q$ its charge in electron units ($\pm1$) and $\delta_s$ is the strength of the bias (in units of $\pT^{-1}$).

The experimental charge-dependent bias (called sagitta bias hereafter) is determined using \Zmm events and the \emph{VarMin} method
as introduced in Ref.~\cite{MUON-2022-01}. This approach involves finding the value of $\delta_s$ that minimises the variance of the reconstructed $m_{\mu\mu}$ distribution from \Zmm decays.  Events are selected  by single-lepton triggers  that contain a well-identified, isolated muon with transverse momentum above 24~\GeV, or muons with \pt above 50~\GeV without any isolation requirement. Then, the selected events must include a leading muon candidate with transverse momentum \pT $\geq 25$~\GeV and a subleading muon candidate with \pT $\geq 15$~\GeV. Both muons are required to be in the pseudorapidity region of $|\eta| \leq 2.5 $ and the cosine of the opening angle between them, cos($\alpha_{\mu\mu}$), must be less than 0.99. Additionally, the dimuon invariant mass must fall within the window $ 75 \leq m_{\mu\mu} \leq 105$~\GeV.

The sagitta bias is not uniform across the full detector coverage. It can have local variations and the  $\delta_s$  value may differ from one region of the detector to another. Therefore,  $\delta_s$  is computed by splitting the detector coverage in 32×32 pseudorapidity-azimuthal angle ($\eta, \phi$) cells in \runthree.

The sagitta bias calculation method also relies on the assumption that the kinematic properties of positively and negatively charged muon candidates produced in \Zmm decays are symmetric. Beyond the small asymmetry induced by the weak mixing angle, this symmetry is further broken by detector acceptance effects and the selection criteria applied to the muon pairs, which restrict the accessible phase-space. The impact of these acceptance and kinematic limitations can be evaluated by applying the same procedure to events simulated with an ideally aligned detector, yielding a residual bias term $\delta_{s}^{\mathrm{MC}}$. The bias measured in data is then corrected by subtracting the corresponding value obtained from simulation to define the final correction.

The  $\delta_s$ is computed independently for the various types of tracks (CB, ID and MS). Figure~\ref{fig:sag_before} shows the measured sagitta corrections evaluated on CB momenta for all three years of \runthree data-taking (2022, 2023, 2024), with biases up to 0.6~\TeV$^{-1}$.
Given the large number of degrees of freedom induced by the dependence of the biases on $\eta$ and $\phi$, an iterative approach is chosen. In this study, five iterations are performed in total and are sufficient, as the calculation of $\delta_s$ with the \emph{VarMin} method converges very quickly. At each iteration the values of  $\delta_{s}(\eta, \phi)$ obtained from the previous iteration are used as an input to the \pT of the next. The biases are re-evaluated after the application of the corrections and the results are shown in Figure~\ref{fig:sag_after} for CB track momenta where the residual  $\delta_{s}$ is reduced to less than 0.002~\TeV$^{-1}$ in most of the regions.

The evaluation of the uncertainties follows the \runtwo procedure~\cite{MUON-2022-01} and includes two independent components: the statistical uncertainty in the data sample and the residual discrepancy between data and simulation. The latter comprises three contributions: the local residual bias, the global residual bias, and the high-\pT extrapolation, which are treated as independent (uncorrelated) variations.

A complementary method for calculating the sagitta bias, namely the \emph{qDeltaM} method~\cite{MUON-2022-01}, is used to validate the corrections.
This method, which approximates the average \pT of the muon as half of the dimuon pair invariant mass is based on the following equation:
\begin{align}
\delta_s (\eta,~\phi) = 4\cdot \frac{q (\mmumu(\eta,~\phi) - \langle\mmumu\rangle)}{\langle\mmumu\rangle^2}
\label{eq:qDeltaM}
\end{align}
where $\mmumu(\eta,\phi)$ is the average dimuon invariant mass in each $(\eta,\phi)$ bin, and $\langle\mmumu\rangle$ is the average dimuon invariant mass over all $(\eta,\phi)$ bins.

The \emph{VarMin} sagitta bias corrections are validated by using them as input to the \emph{qDeltaM} method.
This validation provides two contributions to the uncertainty in $\delta_s$.
First, the statistical uncertainty is taken from the \emph{qDeltaM} results, yielding 0.008~$\TeV^{-1}$ for the 2022 and 2023 data, and 0.005~$\TeV^{-1}$ for the 2024 data.
Second, the value of  $\delta_s$  obtained in the final iteration of \emph{qDeltaM} is used to estimate the local residual $\delta_s$ bias systematic uncertainty, which ranges from 4$\times 10^{-3}$ to 8$\times10^{-2}$~\TeV$^{-1}$.
Because the correction method has different sensitivities to global effects and local inhomogeneities, an additional uncertainty in the global bias is evaluated separately. The global residual bias is estimated by using the ratio of events with positive and negative leading muons. In the \runtwo results, a clear global shift between data and simulation is observed. Based on this shift, a global uncertainty of 0.02~\TeV$^{-1}$ is applied. The same uncertainty is also used for \runthree.
Finally the last source of systematic uncertainty comes from the extrapolation to momenta outside the phase-space region covered by \Zmm decays and is applied for high-\pT muons as a function of $\eta$ and \pT.  The high-\pT effects are observed in the endcap region and require an additional uncertainty $\delta_{s}^{\text{extra}}$ that is applied using the same approach as in \runtwo:
\begin{align}
\delta_{s}^{\text{extra}} = |\pT^{\mu} - \pT^0 | \times f_{\text{ex}},
\label{eq_deltasextra}
\end{align}
where $\pT^0 = $ \SI{45}{\GeV}, and $f_{\text{ex}}$ is the uncertainty factor as a function of $\eta$. If a muon has a \pT higher than \SI{450}{\GeV}, $\pT^{\mu}$ is set to \SI{450}{\GeV} in Equation~\ref{eq_deltasextra}.

\begin{figure*}[th]
\centering
\begin{subfigure}[b]{0.32\linewidth}
\includegraphics[width=\linewidth]{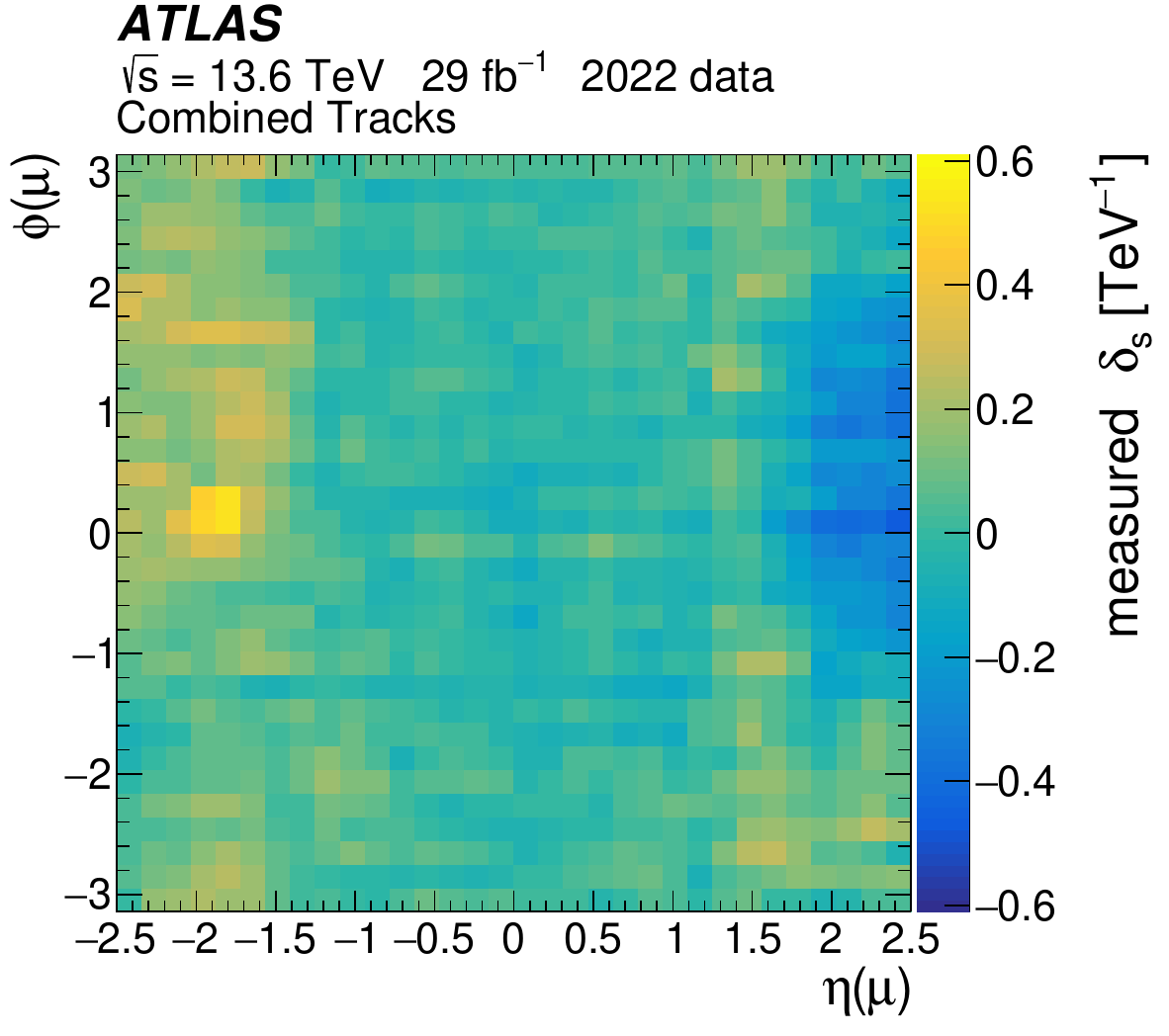}
\caption{}
\label{fig:sag_before_22}
\end{subfigure}
\begin{subfigure}[b]{0.32\linewidth}
\includegraphics[width=\linewidth]{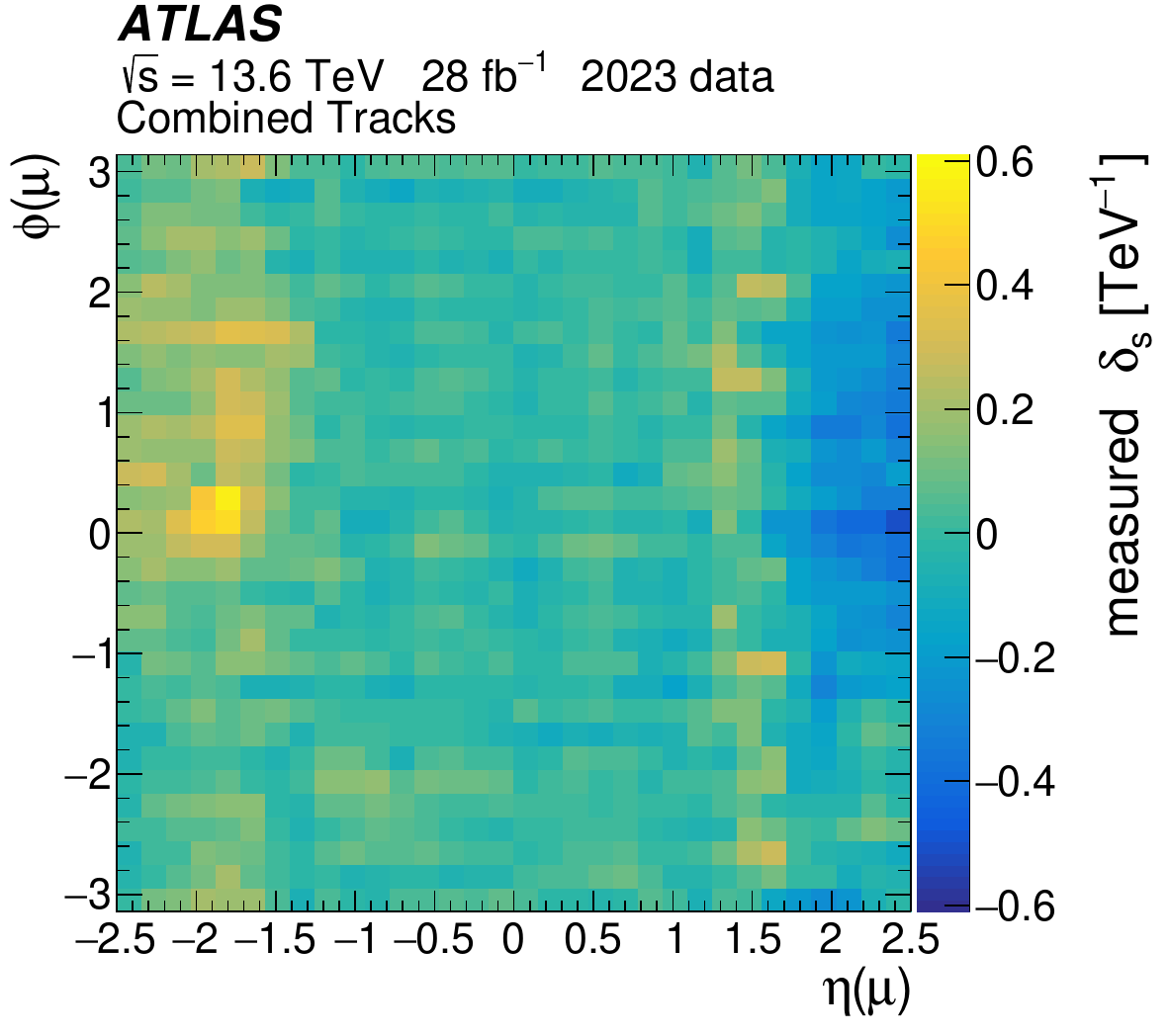}
\caption{}
\label{fig:sag_before_23}
\end{subfigure}
\begin{subfigure}[b]{0.32\linewidth}
\includegraphics[width=\linewidth]{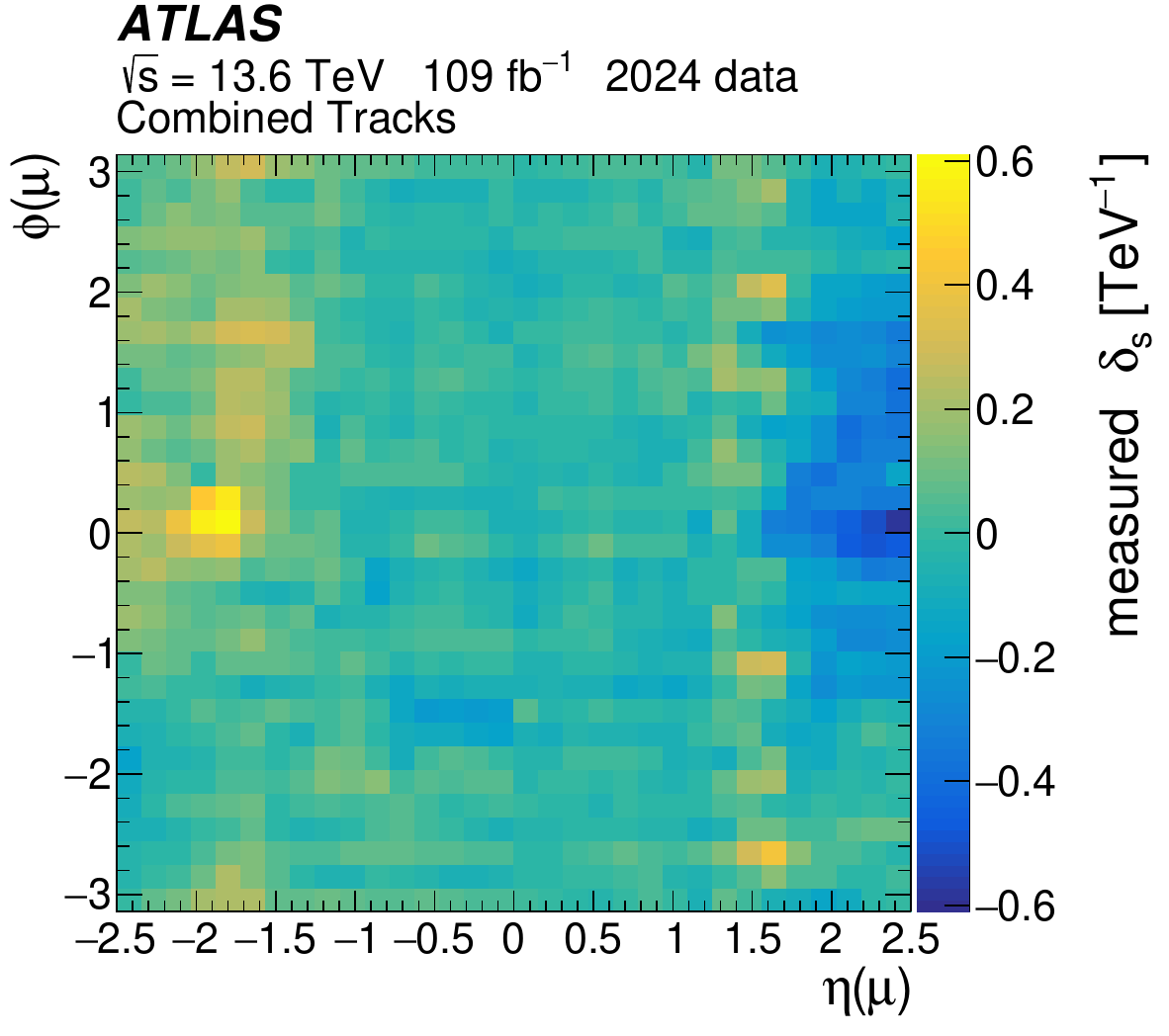}
\caption{}
\label{fig:sag_before_24}
\end{subfigure}
\caption{Charge-dependent biases on the muon \pt as evaluated on data for CB momenta after alignment and before applying the dedicated corrections. The biases are shown separately for the three data-taking periods: 2022 \subref{fig:sag_before_22}, 2023 \subref{fig:sag_before_23}, and 2024 \subref{fig:sag_before_24}. The bias is defined in Equation~\ref{eq:SagittaCorr}.}
\label{fig:sag_before}
\end{figure*}

\begin{figure*}[th]
\centering
\begin{subfigure}[b]{0.32\linewidth}
\includegraphics[width=\linewidth]{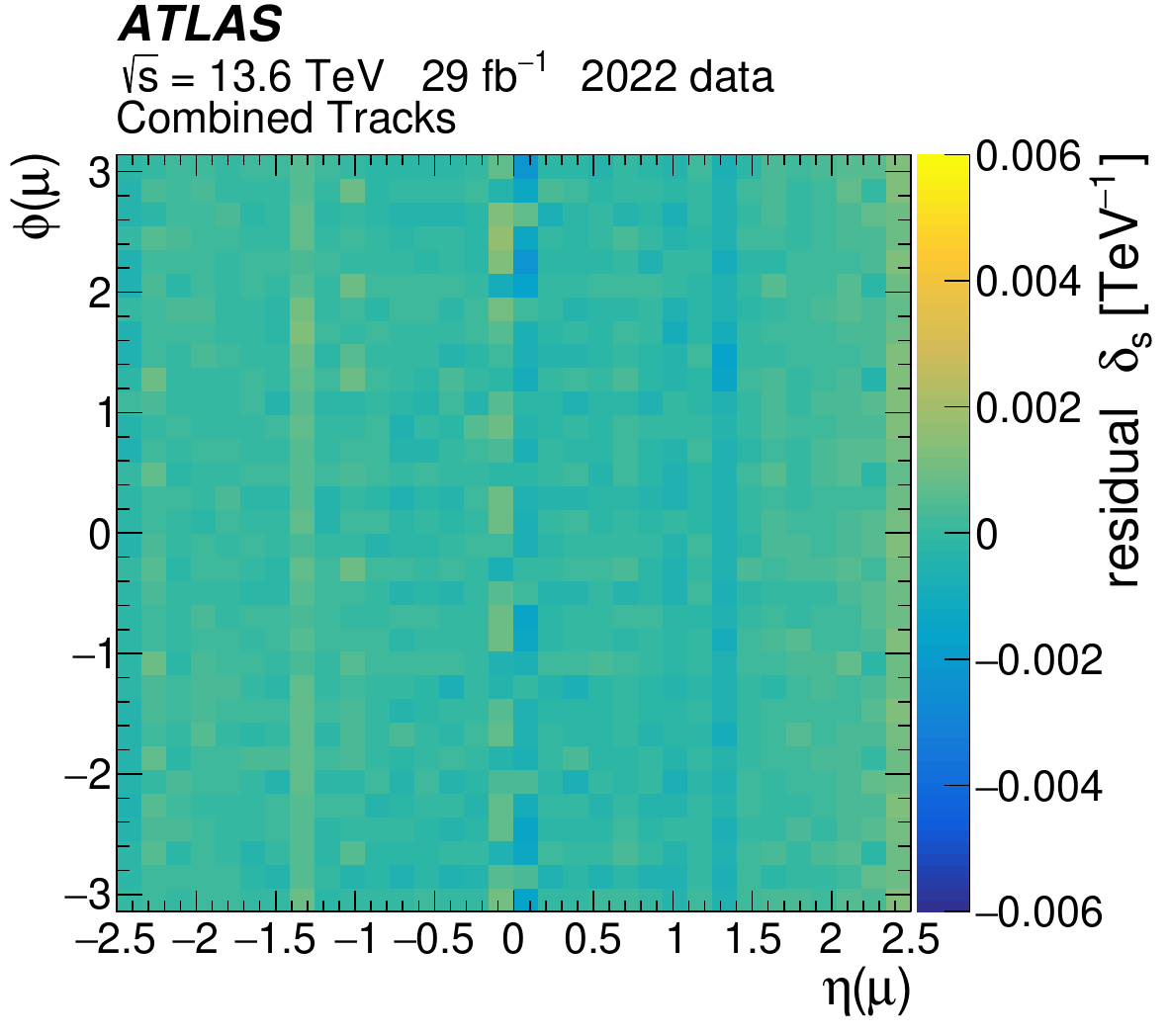}
\caption{}
\label{fig:sag_after_22}
\end{subfigure}
\begin{subfigure}[b]{0.32\linewidth}
\includegraphics[width=\linewidth]{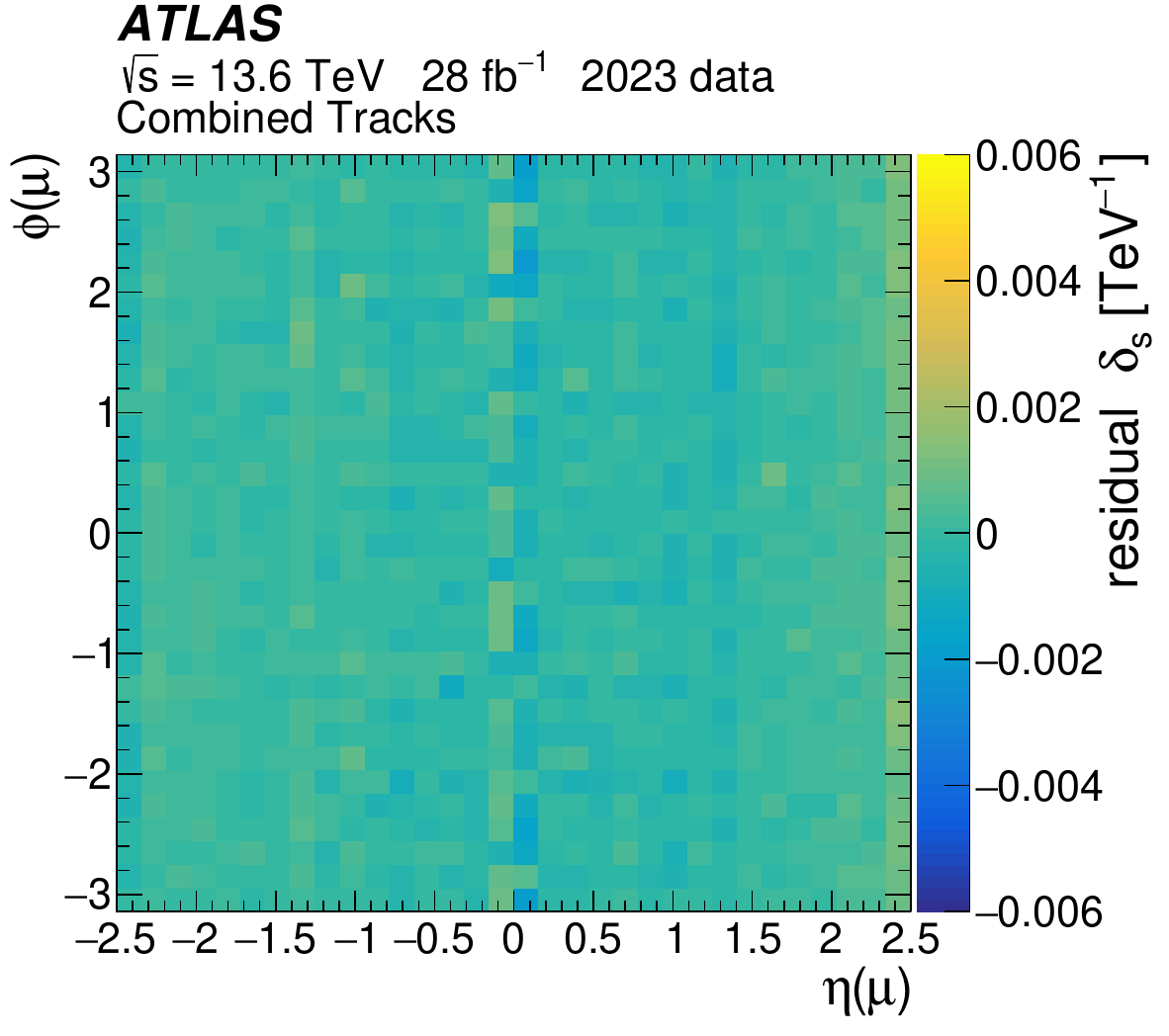}
\caption{}
\label{fig:sag_after_23}
\end{subfigure}
\begin{subfigure}[b]{0.32\linewidth}
\includegraphics[width=\linewidth]{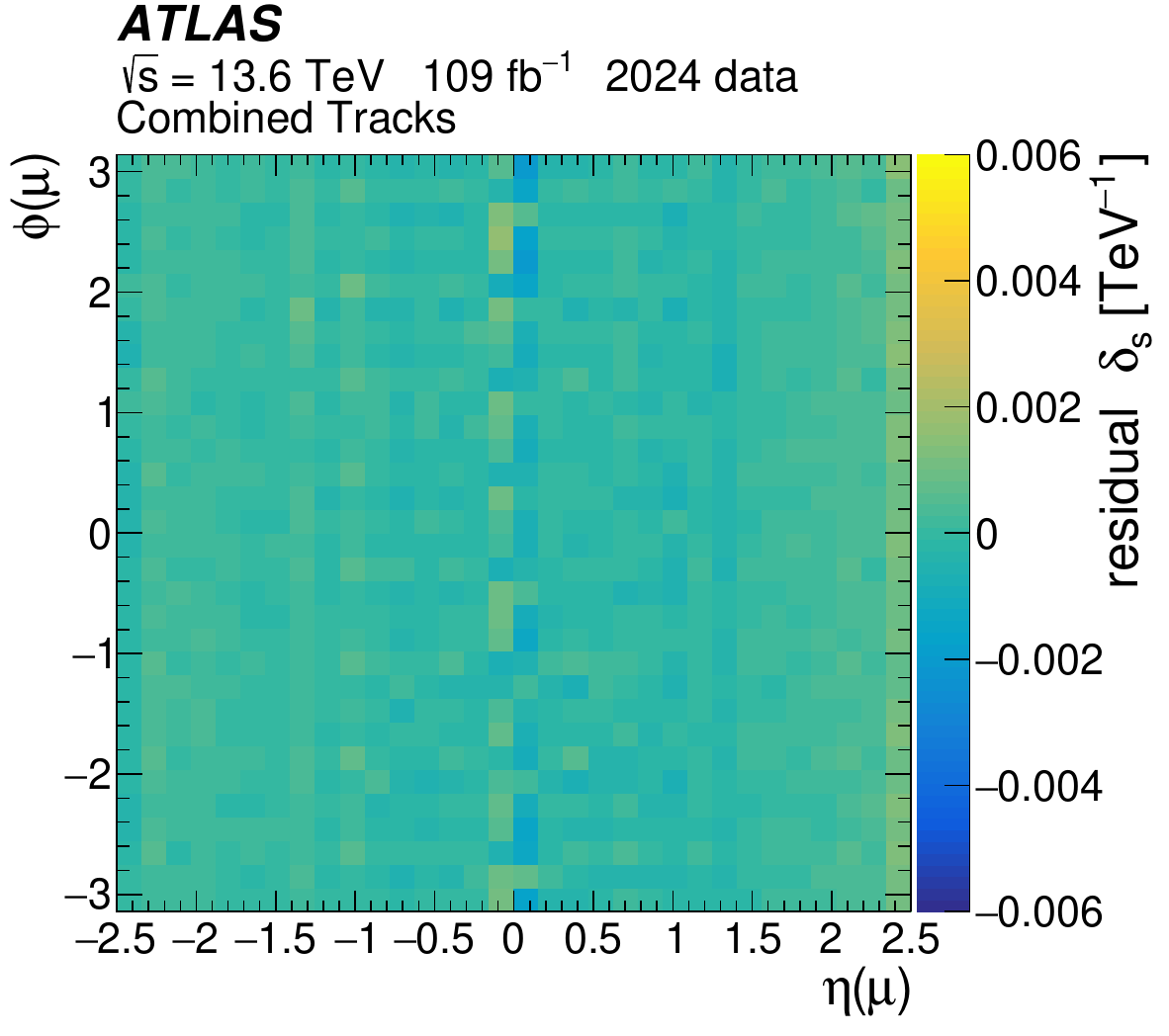}
\caption{}
\label{fig:sag_after_24}
\end{subfigure}
\caption{Residual charge-dependent biases on the muon \pt as evaluated on data for CB momenta after alignment and after application of the correction procedure.  The residual biases are shown separately for the three data-taking periods: 2022 \subref{fig:sag_after_22}, 2023 \subref{fig:sag_after_23}, and 2024 \subref{fig:sag_after_24}. The bias is defined in Equation~\ref{eq:SagittaCorr}.}
\label{fig:sag_after}
\end{figure*}

\subsection{Muon momentum calibration procedure in simulation}
\label{sec:momres}
The muon momentum calibration discussed in this section is the procedure used to determine the corrections that must be applied to the reconstructed muon transverse momentum in simulation so that it matches the corresponding measurements in data. This calibration is carried out after applying the charge-dependent bias correction described in the previous section. The transverse momenta of the ID and MS tracks associated with a CB muon -- denoted by $\pt^{\mathrm{ID}}$ and $\pt^{\mathrm{MS}}$ respectively -- are used in addition to the transverse momentum for the combined track denoted by $\pt^{\mathrm{CB}}$. The calibration is provided for all muon categories, with ST and CT  muons calibrated using ID tracks, and SA muons calibrated using MS tracks. All formulas below are written in terms of CB muons, although they are equally valid for ID and MS categories.
Reported results are extracted using CB muons.

The corrected transverse momentum of a CB muon $\pt^{\textrm{Cor,CB}}$, after applying the calibration procedure, is described as:
\begin{eqnarray}\label{eq:pt_cor}
\pt^{\textrm{Cor,CB}} &=&  \frac{\pt^{\textrm{MC,CB}} + \sum\limits^{1}_{n=0} s^\mathrm{CB}_{n}(\eta,\phi)\left(\pt^{\textrm{MC,CB}}\right)^{n}}{1+\sum\limits^{2}_{m=0} \Delta r^\mathrm{CB}_{m}(\eta,\phi)\left(\pt^{\textrm{MC,CB}}\right)^{m-1}g_{m}},
\end{eqnarray}
where  $\pt^{\textrm{MC,CB}}$ is the uncorrected transverse momentum in simulation, $g_{m}$ are normally distributed random variables with zero mean and unit width,
and the terms  $\Delta r_{m}^{\textrm{CB}}(\eta,\phi)$ and $s_n^{\textrm{CB}}(\eta, \phi)$ describe the momentum resolution smearing and scale corrections respectively, applied in a specific ($\eta$, $\phi$) detector region. A possible $s_2^{\textrm{CB}}(\eta, \phi)$ term in the numerator is neglected because it would model effects already corrected in data with the procedure described in \refS{sec:sag}.

The corrections described in Equation~\ref{eq:pt_cor}  are defined within $(\eta, \phi)$  regions of the detector that are uniform in terms of detector technology and performance.  All corrections are defined in 18 pseudorapidity regions. For CB muons, the corrections are further divided into two $\phi$ bins that distinguish between the two types of MS sectors: small sectors, which contain the magnet coils, and large sectors, which lie between the coils. Since the small and large MS sectors rely on different alignment procedures and span regions of the detector with different material distributions, they show distinct scale and resolution characteristics.

The $n=0$ term of Equation \ref{eq:pt_cor} introduces a \pt-independent additive shift, while the $n=1$ term introduces a multiplicative rescaling corresponding to a \pt-independent relative correction.
The term  $s_1^\mathrm{CB}(\eta, \phi)$ accounts for inaccuracies in the modelling of the magnetic-field integral and in the detector dimensions perpendicular to the magnetic field. The term  $s^\mathrm{CB}_0(\eta, \phi)$ captures the impact of imperfect simulation of the energy loss in the calorimeter and in the material between the interaction point and the muon’s exit from the MS.

The denominator of Equation~\ref{eq:pt_cor} describes the momentum smearing that broadens the relative \pt\ resolution in simulation, $\sigma(\pt)/ \pt$, to properly describe the data. The corrections to the resolution assume that the relative \pt\ resolution can be parameterised as follows:
\begin{equation}\label{eq:qoverpt_reso}
\frac{ \sigma(\pt)}{\pt} = r_0/\pt \oplus r_1 \oplus r_2\cdot \pt\textrm{,}
\end{equation}

with $\oplus$ denoting a sum in quadrature. In Equation~\ref{eq:qoverpt_reso}, the first term ($r_0$) mainly accounts for fluctuations of the energy loss in the traversed material;
the second term ($r_1$) mainly accounts for multiple scattering, uncertainties related to, and inhomogeneities in, the modelling of the local magnetic field, and length-scale radial expansions of the detector layers; and the third term ($r_2$) mainly describes intrinsic resolution effects caused by the spatial resolution of the hit measurements and residual misalignments between the different detector elements. The energy loss term has a negligible impact on the muon resolution in the momentum range considered, and therefore $\Delta r^\mathrm{CB}_{0}$ is set to zero.

\subsubsection{Determination of muon transverse momentum calibration constants}
\label{sec:corr_extract}

The CB correction parameters in Equation ~\ref{eq:pt_cor} are determined from data by fitting the dimuon invariant-mass ($m_{\mu\mu}$) spectra of $\Jmm$ and $\Zmm$ candidates.
Muons are assigned to $\eta, \phi$ regions of fit (ROFs), defined separately for the ID and MS, and  $\Delta r^\mathrm{CB}_{0}$ is fixed to zero.
For each ROF, one muon must lie in the ROF while the second is unrestricted. To increase sensitivity to \pT-dependent effects, events are split into  \pT-based categories: for
$\Jmm$, the two bins of the subleading-muon transverse momentum are $6.25 < \pt^{\textrm{CB,sublead}} < 9~\GeV$ and $\pt^{\textrm{CB,sublead}} > 9~\GeV$; for $\Zmm$, the two bins of the leading-muon momentum are $ 20< \pt^{\textrm{CB,lead}} < 50~\GeV$ and $\pt^{\textrm{CB,lead}}> 50~\GeV$. The $\Zmm$  selection is very pure, and single-muon \pT mismodelling is negligible. Remaining discrepancies in reconstructed $Z$-boson kinematics are attributed to theory and PDF uncertainties; therefore, additional event weights derived from 2D $\eta$-\pT maps (generator-dependent, with associated systematic uncertainties) are applied.

Templates for   $m_{\mu\mu}^{\textrm{CB}}$ are built from simulated $\Jmm$ and $\Zmm$  samples. Backgrounds are estimated first: for  $\Zmm$, the small background (~0.1\%) is taken from simulation, while for $\Jmm$  the larger non-resonant background (up to 15\%) is extracted with a data-driven fit using a Crystal Ball function for the signal and an exponential function for the background. This background model is then combined with the simulated signal templates. Scale and smearing parameters are obtained through a multi-stage fit. The scale and smearing parameters are first estimated with a two-step random-walk search, using the means and widths of the mass spectra and then a binned $\chi^2$. Signal templates are generated around the resulting parameter values and interpolated using moment morphing. The parameters are then determined with a full binned-$\chi^2$ fit to the mass spectra. This fit is repeated for 20 iterations, updating the calibration of the second muon with the results of the previous iteration; the final parameter values are the average of the last five iterations.

Systematic uncertainties in the scale and smearing parameters are derived by repeating the CB fits with different fit-procedure variations applied at each iteration. These variations include:
\begin{itemize}
\item \jpsi only and \Z only fit: the correction fit is repeated using only the \Jmm or \Zmm event candidates. Because of the limited statistical power of this configuration, only the $\Delta s_{1}$ parameter is left free in the fit, with the resolution parameters and $\Delta s_{0}$ correction term fixed to nominal values. The resulting uncertainty accounts for the uncertainty in extrapolating between low and high \pt regimes.
\item \Z \pt reweighting: new templates of $m_{\mu\mu}$ are generated for the \Zmm sample using a different scheme of \Z kinematics reweighing. For this systematic uncertainty, correction parameters are derived without kinematic reweighing and with \Sherpa -derived reweighing. This covers the theory level uncertainty when deriving correction parameters.
\item \jpsi and \Z \pt template range: the \pt range of the \jpsi and \Z  templates are varied. For \jpsi, the two nominal \pt templates are $6.3~\GeV \leq p_{T}^{J/\psi, \mathrm{nom}} < 9~\GeV$ and $9~\GeV \leq p_{T}^{J/\psi, \mathrm{nom}} \leq 20~\GeV$. For Z, the two templates are $20~\GeV \leq p_{T}^{Z, \mathrm{nom}} < 50~\GeV$ and $50~\GeV \leq p_{T}^{Z, \mathrm{nom}} \leq 300~\GeV$. The boundary between the two templates for \jpsi is varied from $9$ to $12$ and $8$~\GeV, while for \Z it is varied from $50$ to $40$ and $80$~\GeV. These variations preserve the available sample size and cover a possible \pt dependence as a systematic uncertainty.
\item Mass binning of \jpsi and \Z: the number of bins for the $m_{\mu\mu}$ templates are reduced from 200 to 150 for \Z, and from 90 to 60 for \jpsi. This systematic covers for any binning effect in generating templates.
\item \Z  mass window: new templates of $m_{\mu\mu}$ are generated for the \Zmm sample after a variation of the $M_{Z}$ window selection of $\pm10$~\GeV, i.e. using $75 < m_{\mu\mu} < 115$~\GeV. The region farther from the $M_{Z}$ peak is more sensitive to initial-state radiation (ISR) and final-state radiation (FSR) contributions, the running electromagnetic coupling $\alpha_{\mathrm{EM}}(m_Z)$ and other specific choices of the MC generators used in the \Zmm simulation.
\item \jpsi mass window: new templates of $m_{\mu\mu}$ are generated for the \Jmm sample after a variation of the $M_{J/\psi}$ window selection, i.e. using $2.75 < m_{\mu\mu} < 3.4$~\GeV. The region farther from the $M_{J/\psi}$ peak is more sensitive to the shape variation of the combinatorial background, and the specific choices of the MC generators used in the \Jmm simulation.
\item \jpsi background: new $m_{\mu\mu}$ templates are generated for \Jmm samples using a background parameterisation different from the exponential function. For this systematic uncertainty, background parameterisations including a combination of two Crystal Ball functions, and a Chebyshev function are used.
\item Statistical variation: the standard deviation of the last five iterations of each calibration is used as an extra uncertainty for each calibration parameter. This captures any instabilities in the fit, and the correlations between different parameters.
\end{itemize}
Following the strategy adopted in the \runtwo analysis~\cite{MUON-2022-01}, systematic uncertainties are evaluated separately for each calibration parameter and detector region. Since the variations can have substantial overlap, the largest positive and the largest negative deviations from the nominal parameter value are taken as the upward and downward systematic uncertainties, respectively.

The calibration parameters obtained from the fits and the corresponding uncertainties are summarised in Table~\ref{tab:22_24_scale_smearing_regions}.
They are averaged over all $\eta$ and $\phi$ regions (inclusive) and barrel and endcap regions ($|\eta| < 1.05$ and $|\eta| > 1.05$), with each region assigned a weight proportional to its $\eta/\phi$ width and to the corresponding year luminosity. All sources of uncertainties are evaluated by varying the parameters of the template fit. The sums in quadrature of the statistical and systematic uncertainties are shown, with the latter dominating in the smearing parameters.

\begin{table}[]
\setlength\extrarowheight{5pt}
\centering
\begin{tabular}{||l||c|c|c|c|c|}
\hline
\multicolumn{5}{||c|}{CB momentum resolution and scale corrections -- 2022--2024} \\
\hline
\hline
&$s_{0}$ [\MeV] &$s_{1}$$\cdot 10^{-3}$ &$\Delta r_{1}$$\cdot 10^{-3}$ &$\Delta r_{2}$ [\TeV$^{-1}$] \\
\hline
Inclusive & $7^{+10}_{-4}$ & $-0.21^{+0.81}_{-0.53}$ & $10.0^{+1.8}_{-2.7}$ & $0.24^{+0.04}_{-0.12}$ \\
$|\eta| < 1.05$ (large) & $-3.8^{+5.9}_{-1.4}$ & $0.45^{+0.25}_{-0.37}$ & $7.5^{+0.8}_{-2.5}$ & $0.144^{+0.035}_{-0.065}$ \\
$|\eta| < 1.05$ (small) & $6.7^{+5.4}_{-2.0}$ & $-0.99^{+0.50}_{-0.36}$ & $7.7^{+0.7}_{-2.2}$ & $0.163^{+0.026}_{-0.072}$ \\
$|\eta| \geq 1.05$ (large) & $14^{+13}_{-7}$ & $-0.3^{+1.3}_{-0.6}$ & $11.6^{+3.1}_{-3.0}$ & $0.30^{+0.04}_{-0.20}$ \\
$|\eta| \geq 1.05$ (small) & $6^{+14}_{-4}$ & $0.00^{+0.82}_{-0.68}$ & $11.9^{+1.5}_{-2.6}$ & $0.300^{+0.068}_{-0.096}$ \\
\hline
\end{tabular}
\caption{Summary of the average CB momentum resolution and scale corrections inclusively and separately for small and large MS sectors over barrel and endcap regions for the years 2022 to 2024. The corrections are derived in 18 pseudorapidity regions and averaged, with each region assigned a weight proportional to its $\eta$ width and to the integrated luminosity of each year. The energy loss term $\Delta r_{0}$ is negligible and therefore fixed to zero in the fit for all $\eta$. The uncertainties represent the sum in quadrature of the statistical and systematic uncertainties.}
\label{tab:22_24_scale_smearing_regions}
\end{table}

\subsubsection{Performance of muon momentum calibration}

The invariant mass distributions for the $\Jmm$ and $\Zmm$ candidates are shown in Figure~\ref{fig:JpsiZ_InvMass}  and compared with corrected simulation. The line shapes of the two resonances in simulation agree with the data within the systematic uncertainties, demonstrating the overall effectiveness of the \pT calibration. A small residual difference between data and the corrected simulation is visible in the $\Jmm$ invariant mass distribution; it is covered by the systematic uncertainties associated with the momentum corrections.
Figures~\ref{fig:Jpsi_scaleRes} and~\ref{fig:Z_scaleRes} show the position of the mean value of the invariant mass distribution, $m_{\mu\mu}$, and the dimuon mass resolution $\sigma(m_{\mu\mu})$, obtained from the fits to the  \Z and  \jpsi samples as a function of the pseudorapidity of the highest ~\pT muon  and of the highest ~\pT itself for each decay. The distributions are shown for the three years of data taking from 2022 to 2024 combined and the corrected simulation, with the ratios of the two in the lower panels. The simulation is in good agreement with the data.

The uncertainty bands in Figures~\ref{fig:Jpsi_scaleRes} and~\ref{fig:Z_scaleRes} provide an estimate of the precision of the momentum calibration in the kinematic regions probed by the two resonances. For a dimuon pair with comparable muon momentum uncertainties, the relative uncertainty in the fitted mass scale is approximately the single-muon scale uncertainty multiplied by $\sqrt{2}$. The single muon relative uncertainties in the momentum scale therefore correspond to a 0.1\% in the \Zmm sample and 0.2\% in the \Jmm sample. Similarly, for muons with comparable momentum resolutions, the relative dimuon mass resolution is approximately the single-muon relative momentum resolution divided by $\sqrt{2}$. The single muon relative uncertainties in the momentum resolution therefore correspond approximately to 4\% for \Zmm and about 5\% for \Jmm events in most of the kinematic regime.

The relative dimuon mass resolution $\frac{\sigma_{\mu\mu}}{m_{\mu\mu}}$ is roughly proportional to the average muon momentum, enabling a direct comparison of the momentum resolution functions extracted from \jpsi and \Z decays. To remove the correlation between $m_{\mu\mu}$ resolution and muon \pT, a modified transverse momentum is defined as
$p_T^{*} = \hat{m}\,\sqrt{\frac{\sin\theta_1\,\sin\theta_2}{2(1 - \cos\alpha_{12})}}$ where $\hat{m}$ is set to the known mass of the \Z, or \jpsi. Here, $\theta_{1,2}$ are the muon polar angles and $\alpha_{12}$ is their opening angle. The relative mass resolutions measured in data and calibrated simulation for $\Jmm$ and $\Zmm$ are shown in Figure~\ref{fig:pTstar}. For the $\Zmm$ sample, the data tend to have a smaller resolution than the simulation as $p_{\mathrm T}^{*}$ increases, with differences covered by the systematic uncertainties. For the $\Jmm$ sample, the data and simulation agree across the range shown.

\begin{figure*}[th]
\centering
\begin{subfigure}[b]{0.49\linewidth}
\includegraphics[width=\linewidth]{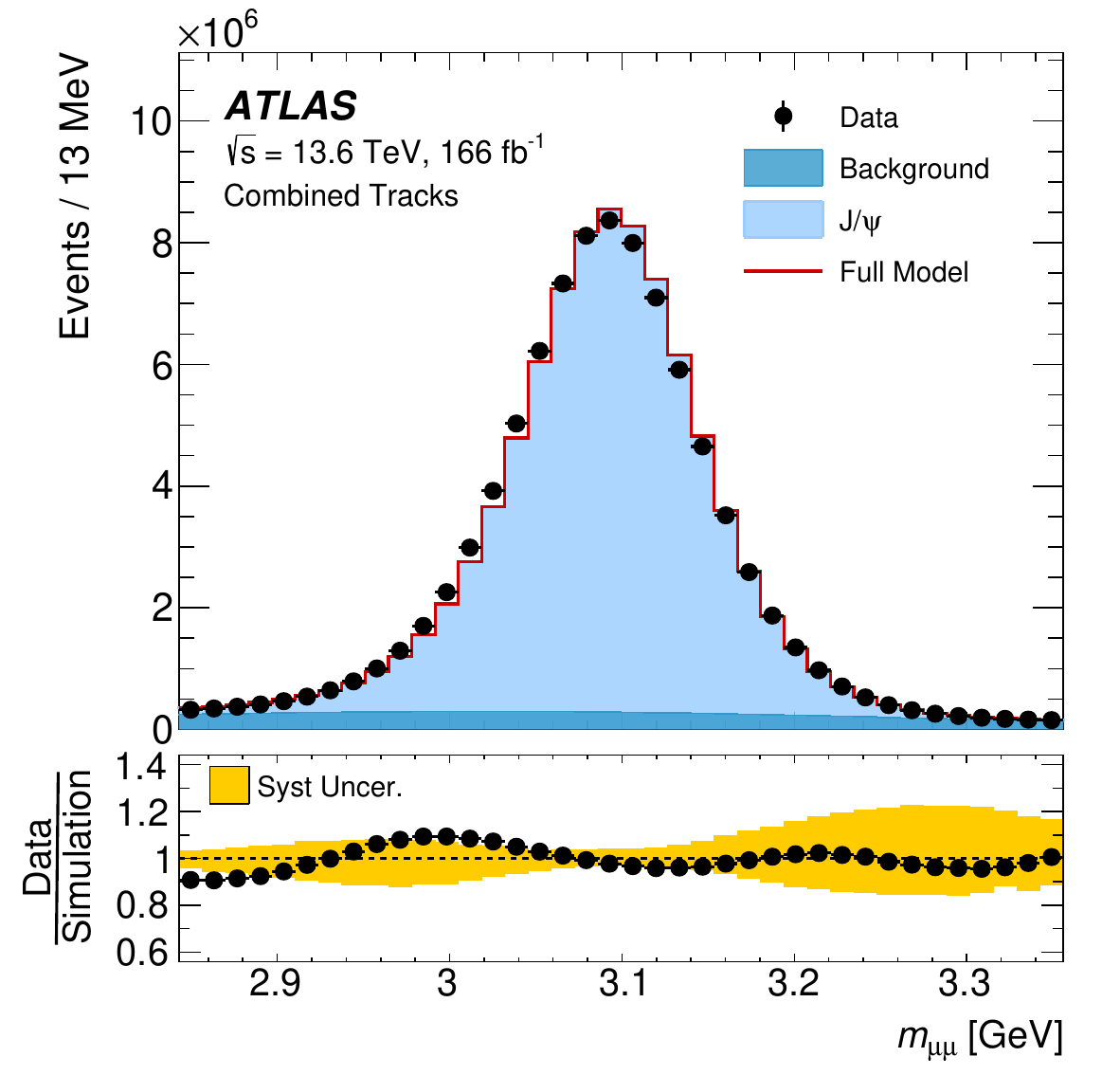}
\caption{}
\label{fig:J_CB_mass}
\end{subfigure}
\begin{subfigure}[b]{0.49\linewidth}
\includegraphics[width=\linewidth]{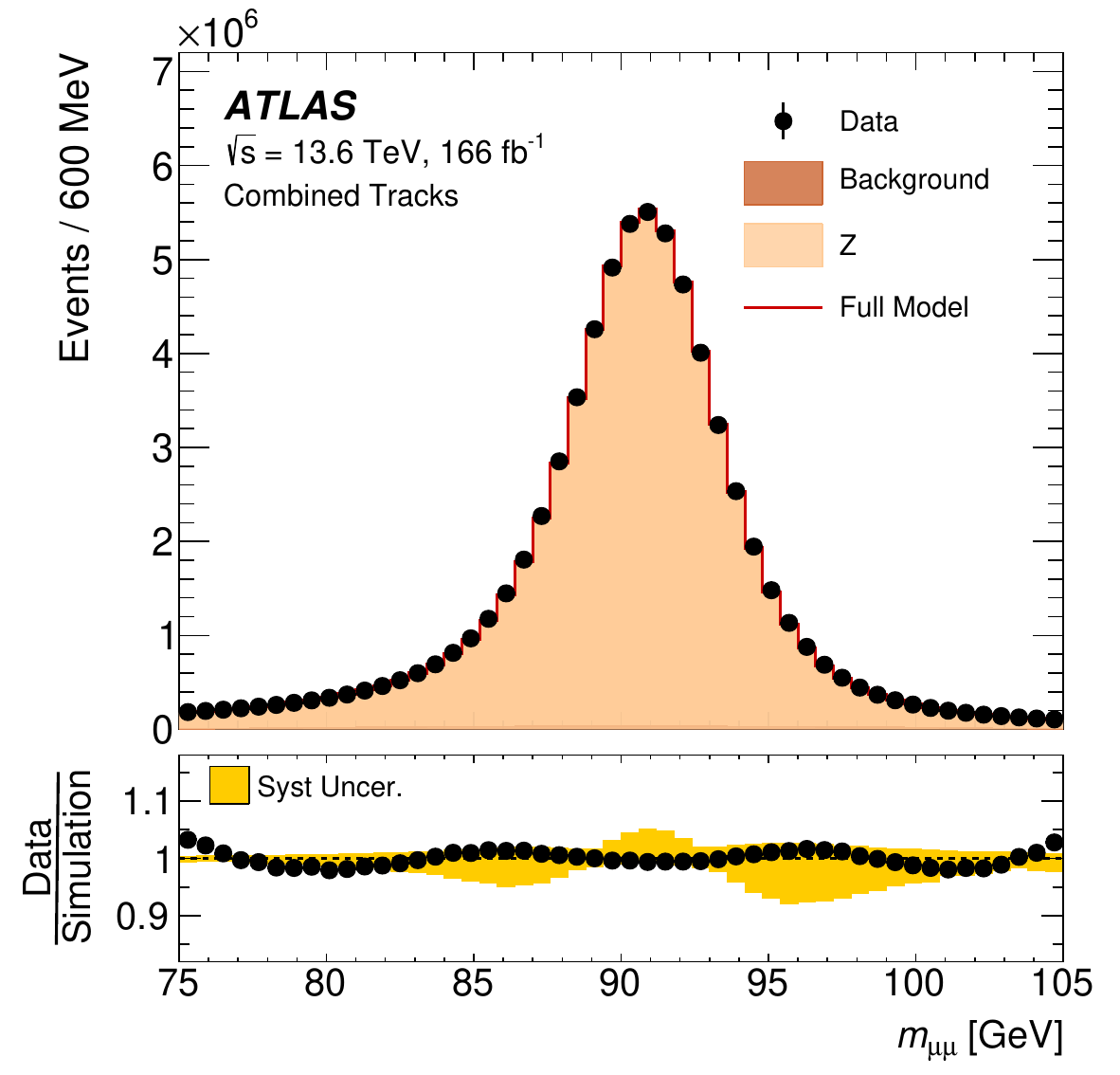}
\caption{}
\label{fig:Z_CB_mass}
\end{subfigure}
\caption{ Dimuon invariant mass distribution of \subref{fig:J_CB_mass} \Jmm and \subref{fig:Z_CB_mass} \Zmm candidate events reconstructed with CB muons. The upper panels show the invariant mass distribution for data and for the signal simulation plus the background estimate. The points show the data. The continuous line corresponds to the simulation with the MC
momentum corrections applied. Background estimates are added to the signal simulation. The lower panels show the ratios of the data to the MC simulation. The bands in the ratio panel represent the effect of the systematic uncertainties in the MC momentum corrections. In the \Z sample, the MC background samples are added to the signal sample according to
their expected cross-sections. In the \Jpsi sample, the background is estimated from a fit to the data as described in the text. The sum of background and signal MC distributions is normalised to the data.}
\label{fig:JpsiZ_InvMass}
\end{figure*}

\begin{figure*}[th]
\centering
\begin{subfigure}[b]{0.49\linewidth}
\includegraphics[width=\linewidth]{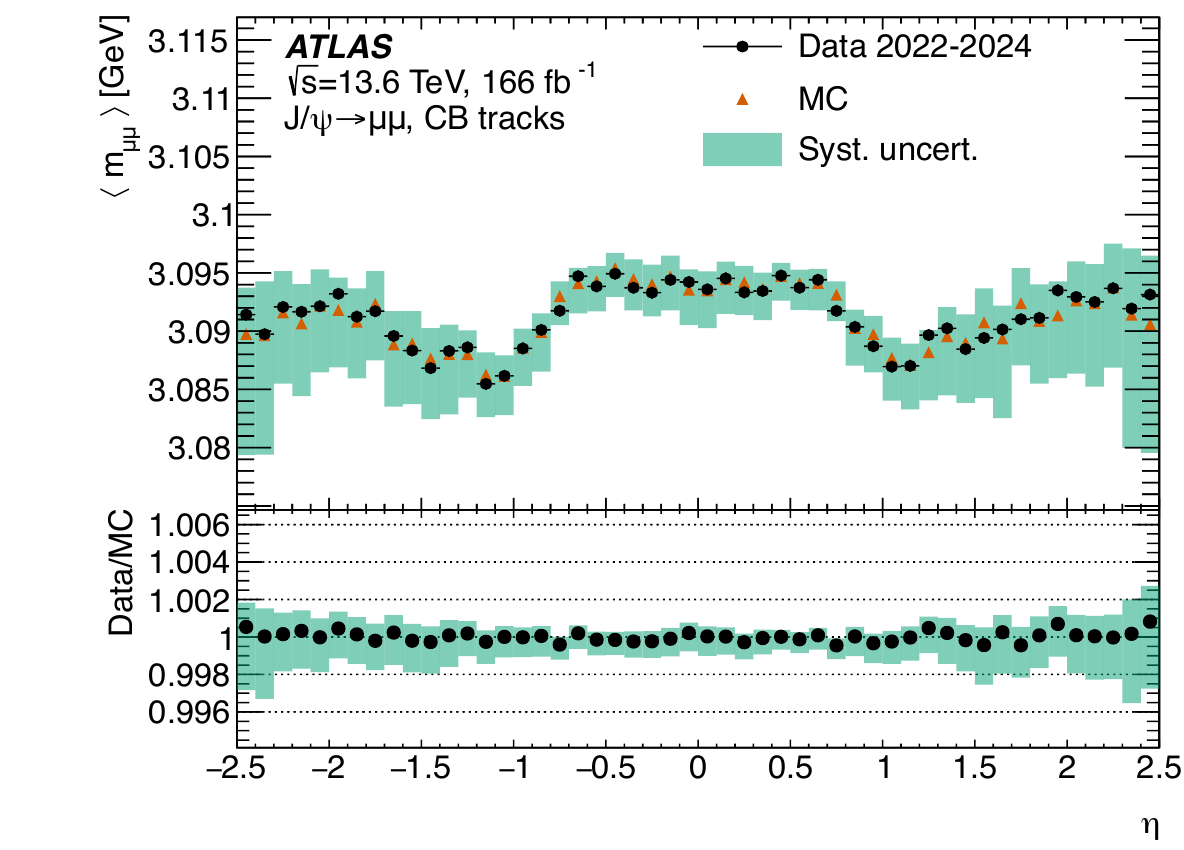}
\caption{}
\label{fig:Jmm_mass_eta}
\end{subfigure}
\begin{subfigure}[b]{0.49\linewidth}
\includegraphics[width=\linewidth]{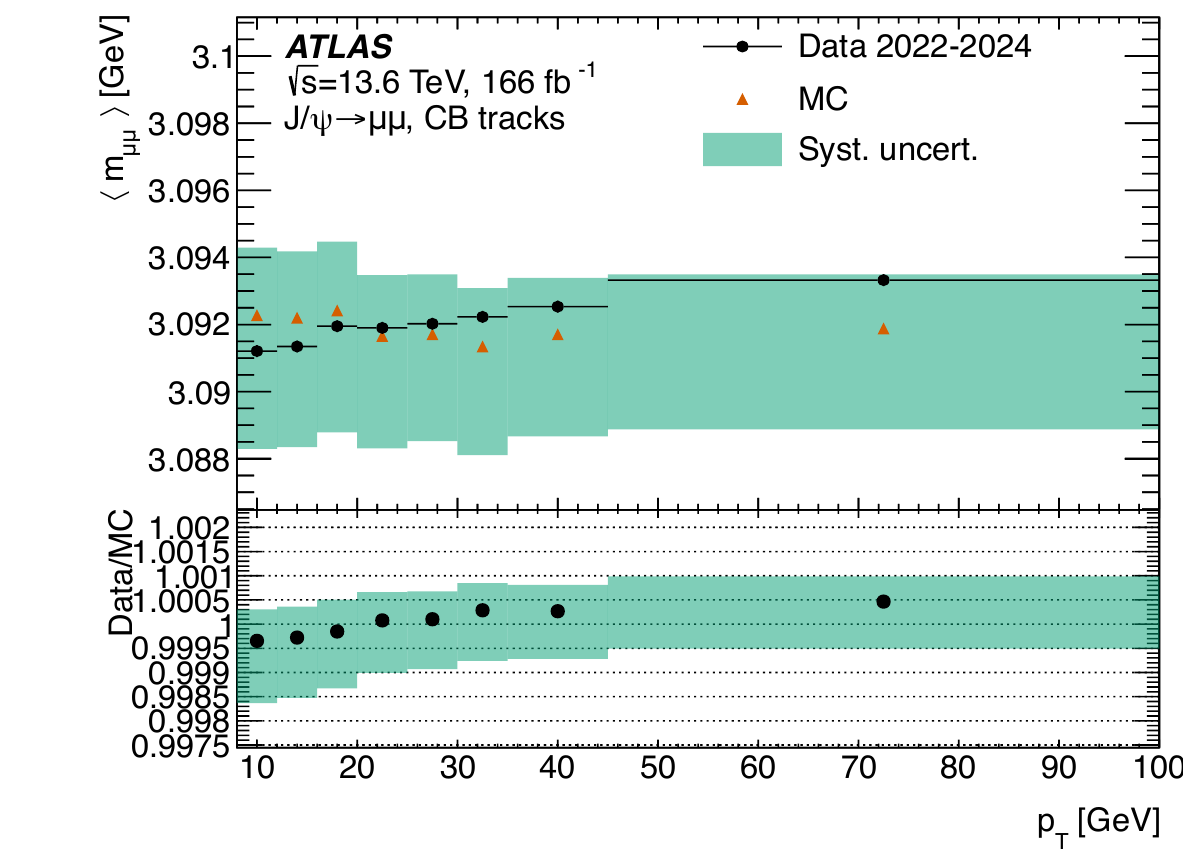}
\caption{}
\label{fig:Jmm_mass_pt}
\end{subfigure}
\begin{subfigure}[b]{0.49\linewidth}
\includegraphics[width=\linewidth]{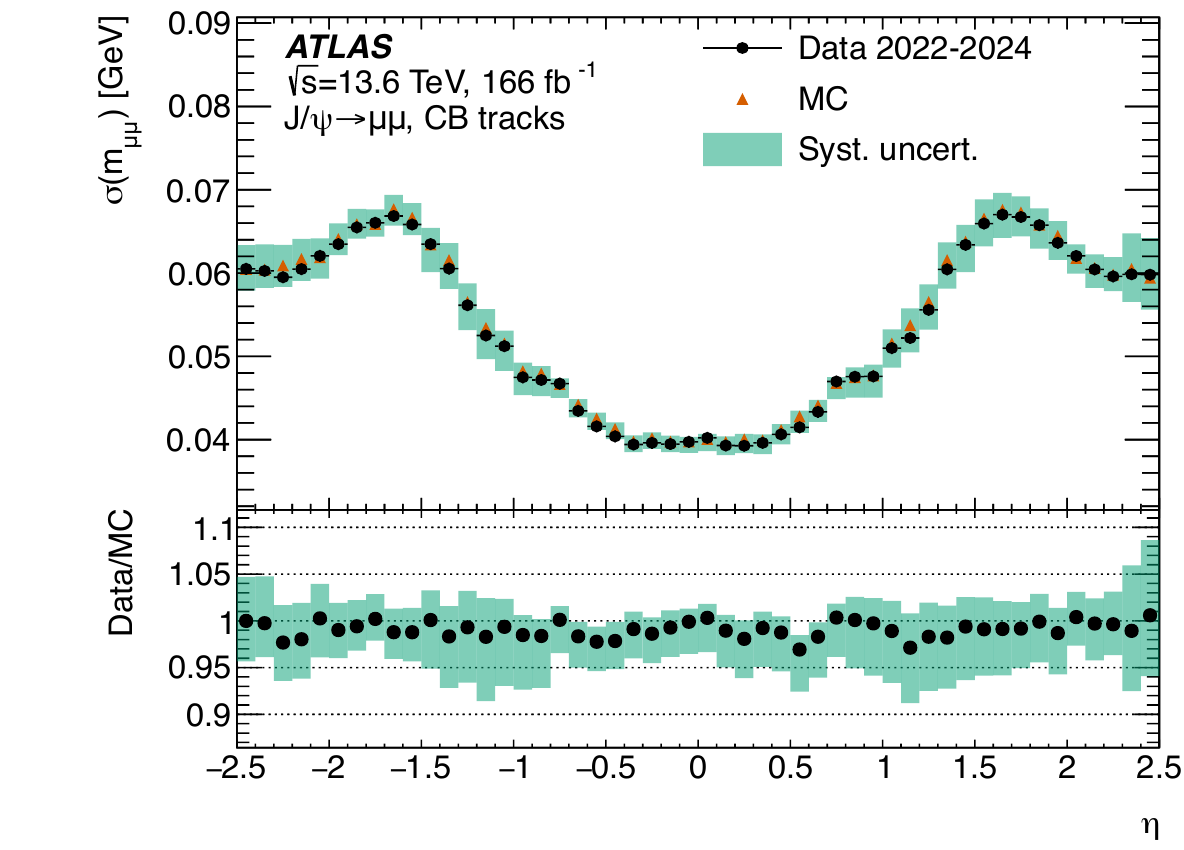}
\caption{}
\label{fig:Jmm_resolution_eta}
\end{subfigure}
\begin{subfigure}[b]{0.49\linewidth}
\includegraphics[width=\linewidth]{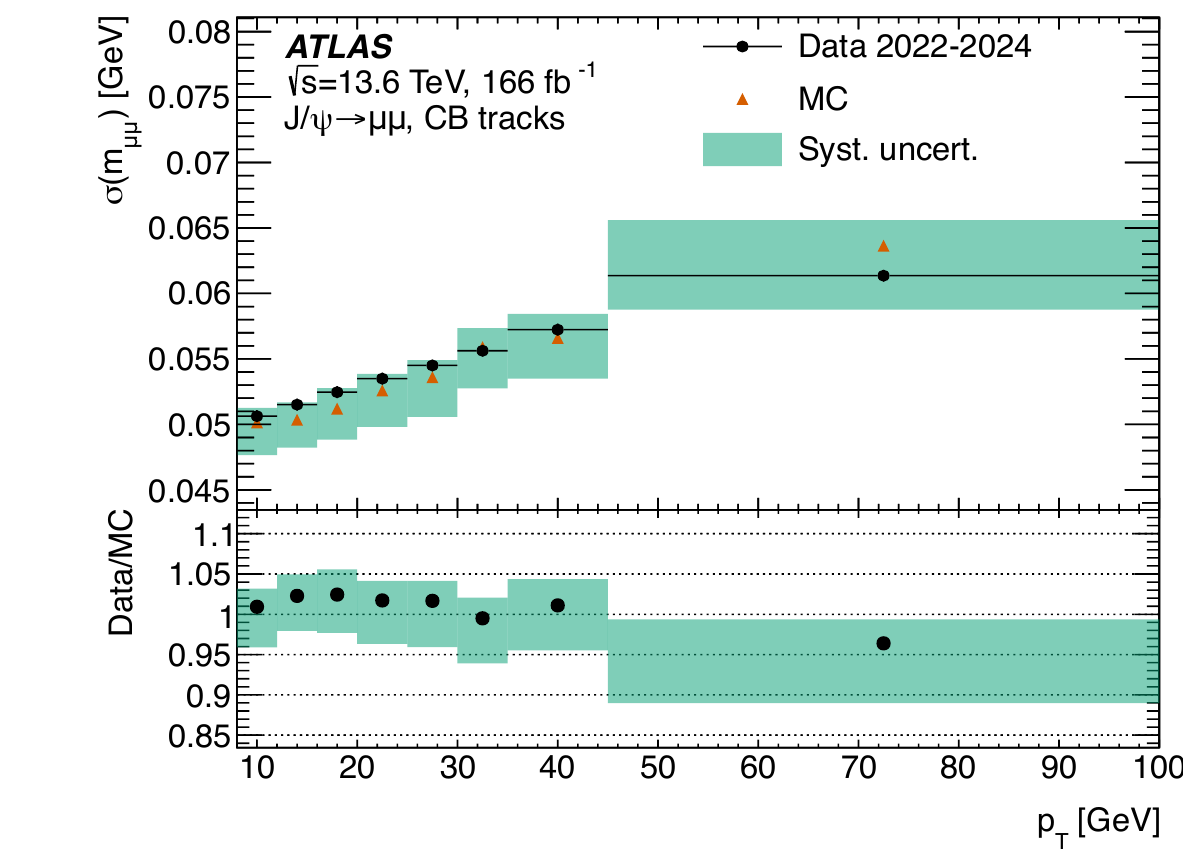}
\caption{}
\label{fig:Jmm_resolution_pt}
\end{subfigure}
\caption{Fitted mean mass \subrefs{fig:Jmm_mass_eta, fig:Jmm_mass_pt} and resolution \subrefs{fig:Jmm_resolution_eta, fig:Jmm_resolution_pt} of the dimuon system for CB muons in \Jmm events from 2022, 2023 and 2024 data and corrected simulation as a function of the pseudorapidity \subrefs{fig:Jmm_mass_eta, fig:Jmm_resolution_eta} and \pt \subrefs{fig:Jmm_mass_pt, fig:Jmm_resolution_pt} of the highest-\pt muon.
In each subfigure, the upper panel shows the comparison between data and corrected simulation, while the lower panel shows the corresponding data-to-simulation ratio.
The error bars represent the statistical uncertainty; the shaded bands represent the systematic uncertainty in the correction and the systematic uncertainty in the extraction method added in quadrature. Events from each year are weighted according to the corresponding luminosity.}
\label{fig:Jpsi_scaleRes}
\end{figure*}

\begin{figure*}[th]
\centering
\begin{subfigure}[b]{0.49\linewidth}
\includegraphics[width=\linewidth]{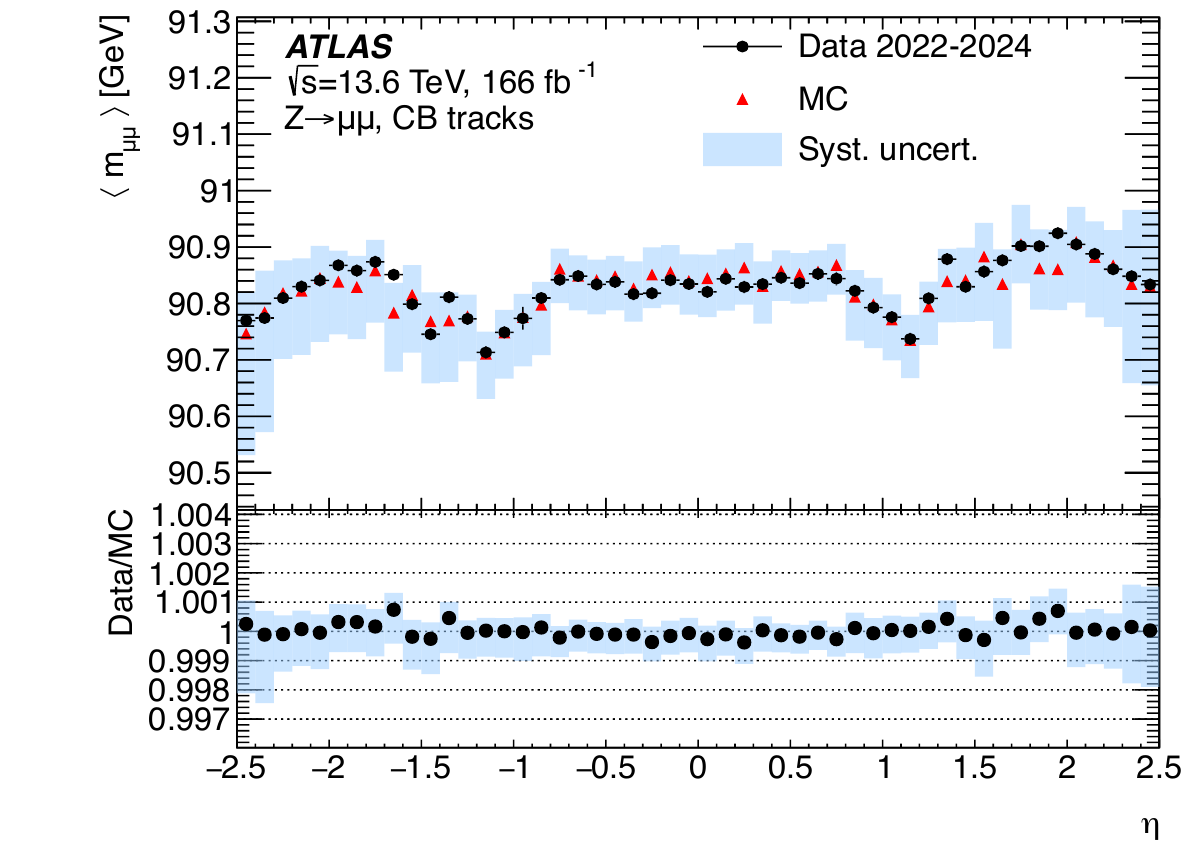}
\caption{}
\label{fig:Zmm_mass_eta}
\end{subfigure}
\begin{subfigure}[b]{0.49\linewidth}
\includegraphics[width=\linewidth]{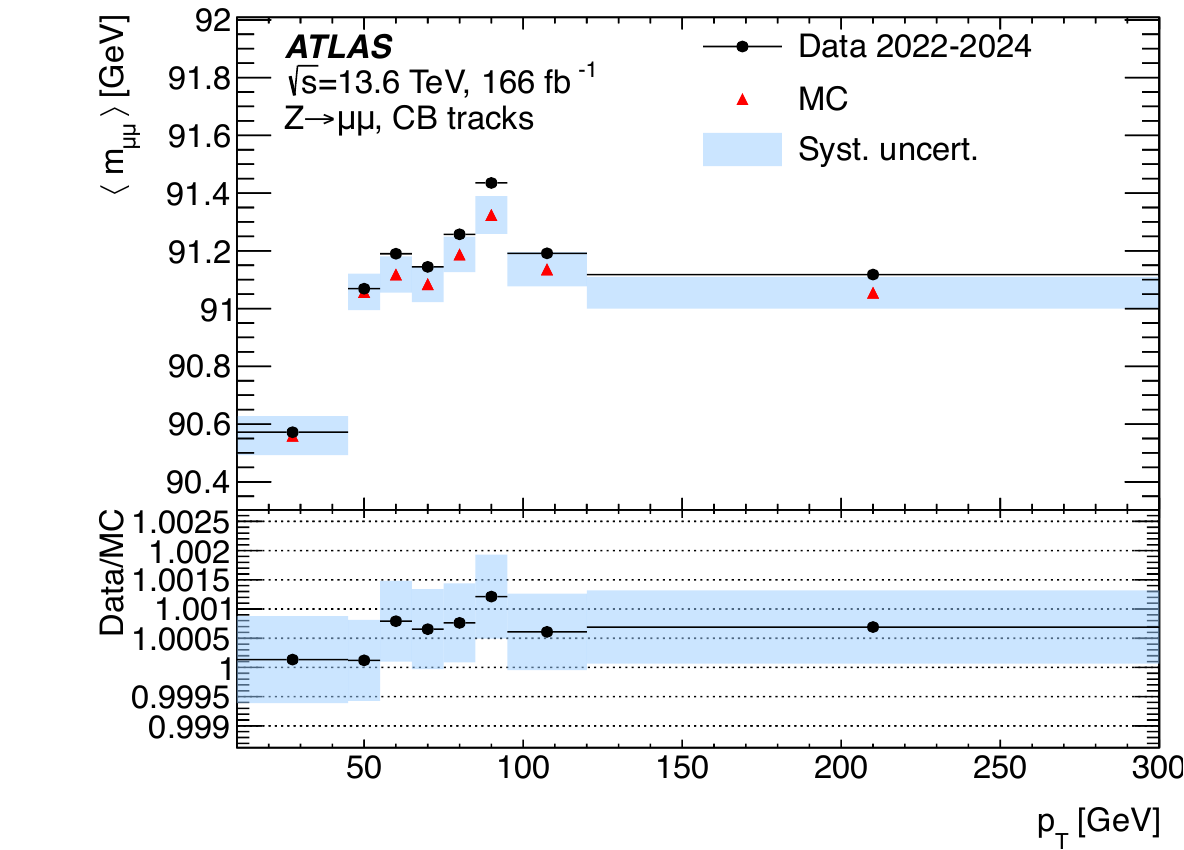}
\caption{}
\label{fig:Zmm_mass_pt}
\end{subfigure}
\begin{subfigure}[b]{0.49\linewidth}
\includegraphics[width=\linewidth]{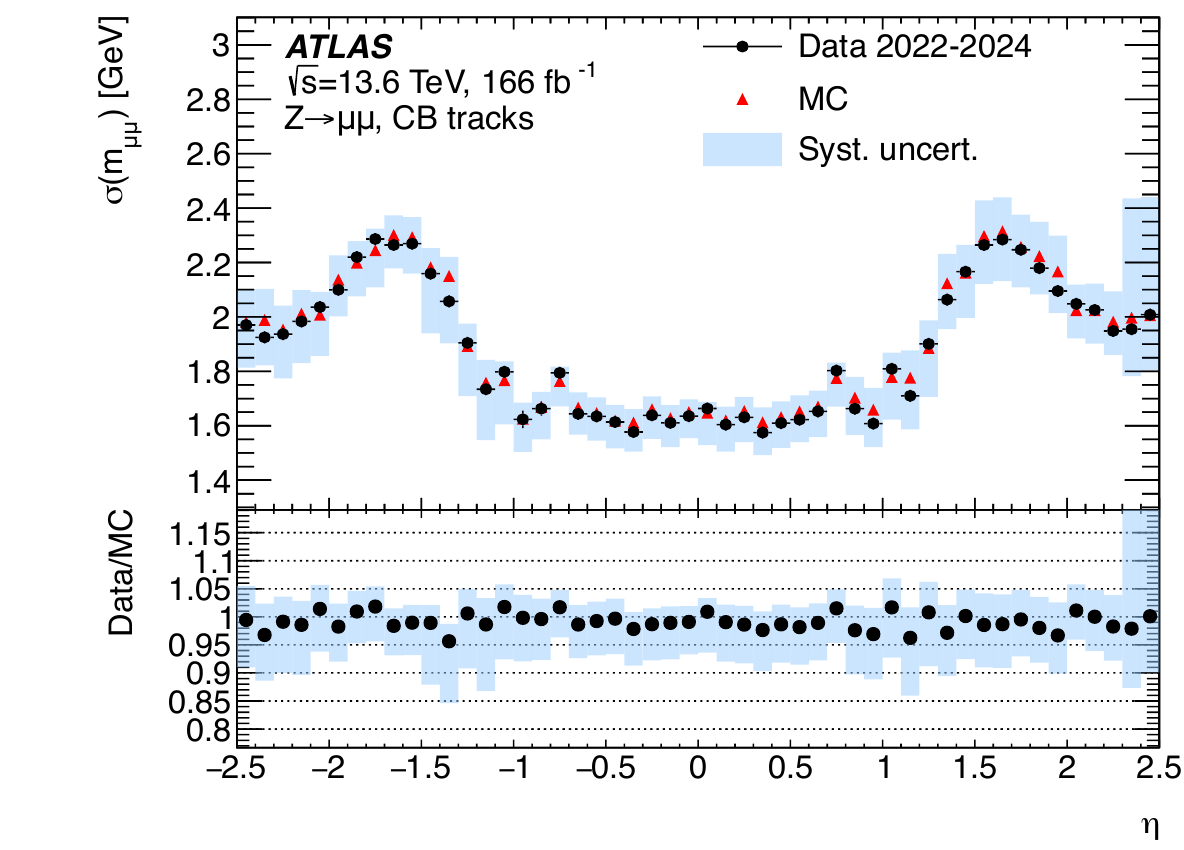}
\caption{}
\label{fig:Zmm_resolution_eta}
\end{subfigure}
\begin{subfigure}[b]{0.49\linewidth}
\includegraphics[width=\linewidth]{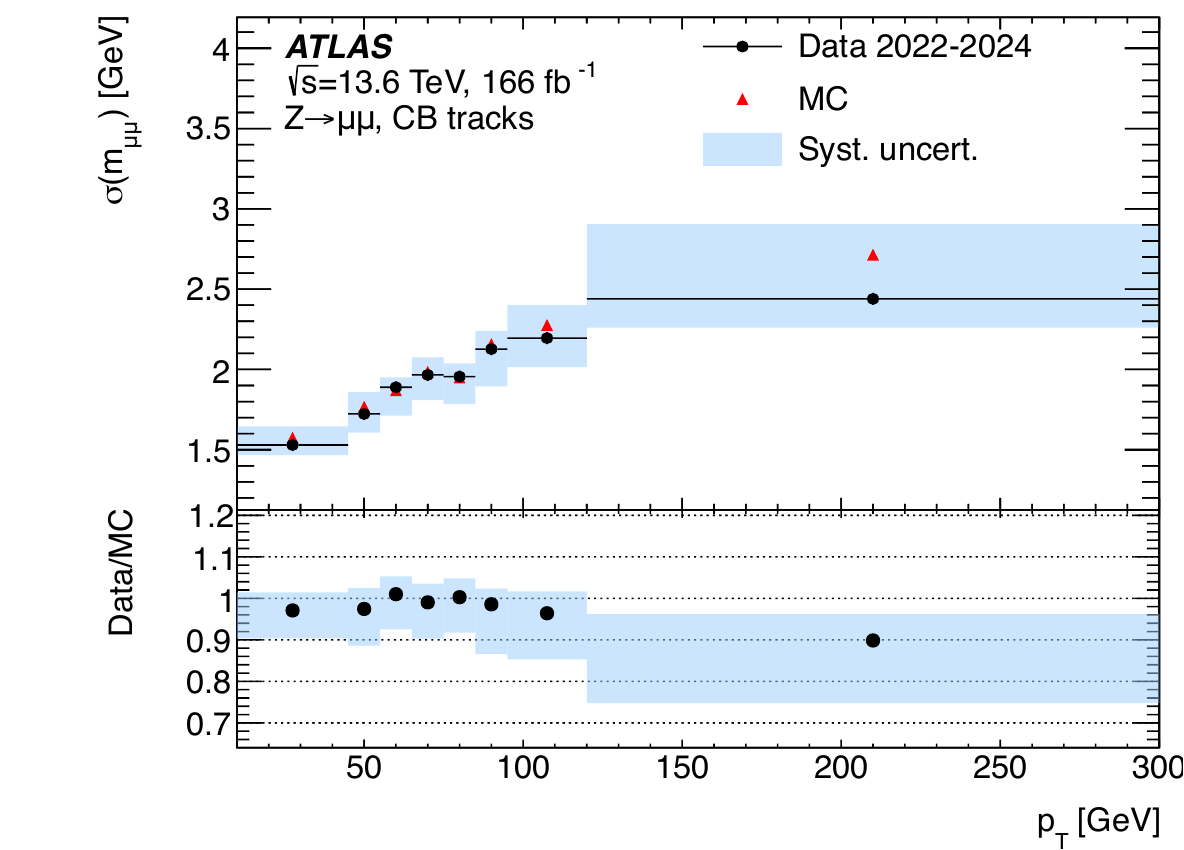}
\caption{}
\label{fig:Zmm_resolution_pt}
\end{subfigure}
\caption{  Fitted mean mass \subrefs{fig:Zmm_mass_eta, fig:Zmm_mass_pt} and resolution \subrefs{fig:Zmm_resolution_eta, fig:Zmm_resolution_pt} of the dimuon system for CB muons in \Zmm events from 2022, 2023 and 2024 data and corrected simulation as a function of the pseudorapidity \subrefs{fig:Zmm_mass_eta, fig:Zmm_resolution_eta} and \pt \subrefs{fig:Zmm_mass_pt, fig:Zmm_resolution_pt} of the highest-\pt muon.
In each subfigure, the upper panel shows the comparison between data and corrected simulation, while the lower panel shows the corresponding data-to-simulation ratio.
The error bars represent the statistical uncertainty; the shaded bands represent the systematic uncertainty in the correction and the systematic uncertainty in the extraction method added in quadrature. Events from each year are weighted according to the corresponding luminosity.}
\label{fig:Z_scaleRes}
\end{figure*}

\begin{figure*}[th]
\centering
\includegraphics[width=0.80\linewidth]{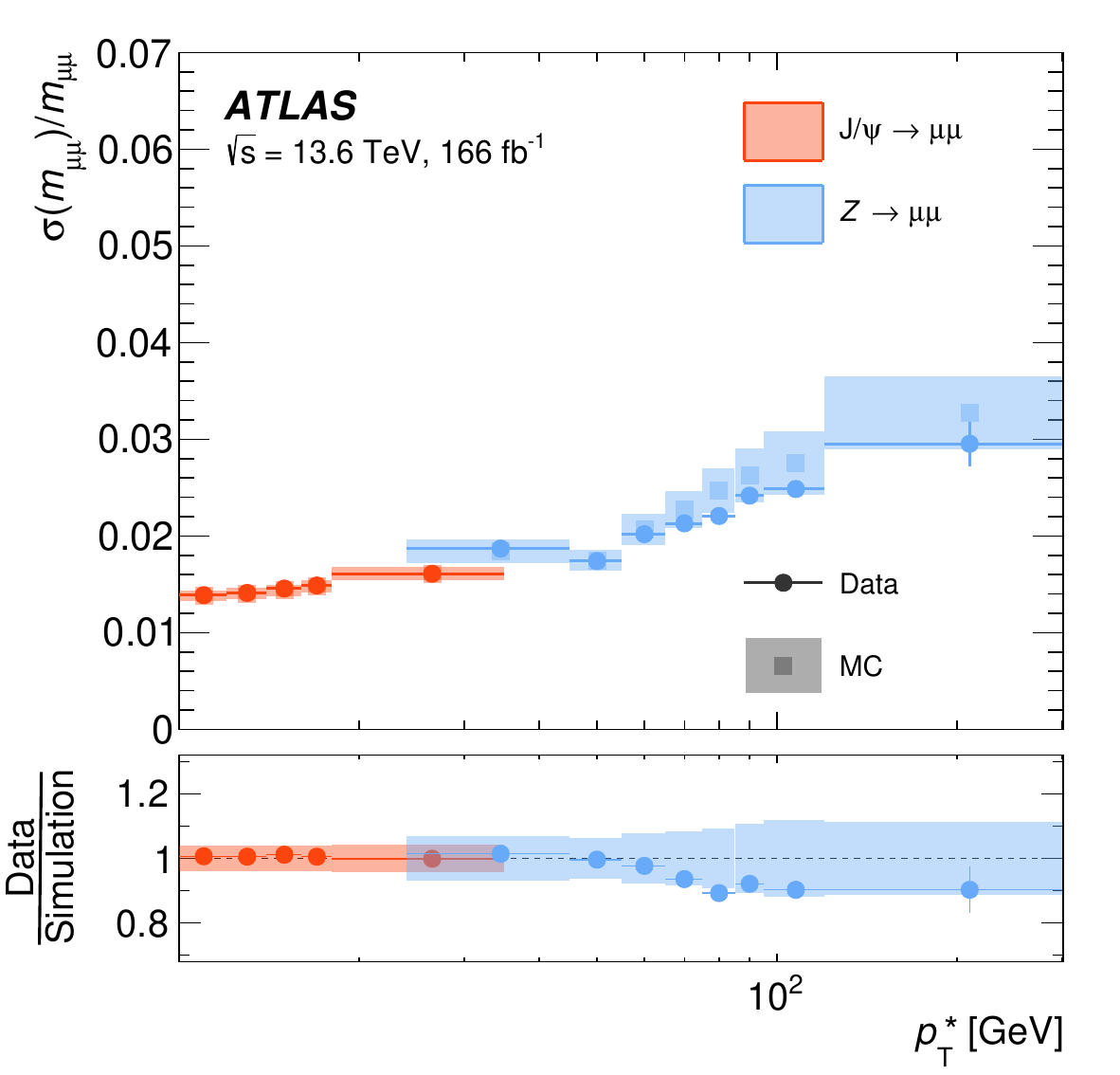}
\caption{The upper panel shows the dimuon invariant mass resolution divided by the dimuon invariant mass for CB muons, as measured in \Jmm and \Zmm events for data and corrected simulation, as a function of the \ptstar variable defined in the text. The lower panel shows the ratio of the data to simulation. The error bars represent the statistical uncertainty, while  the  bands represent the systematic uncertainties.}
\label{fig:pTstar}
\end{figure*}


\FloatBarrier
\section{Impact of muon performance in physics analyses}
\label{sec:implementation}

In this section, a brief overview of the impact of the developments and measurements of the muon performance described in the previous sections is presented for some benchmark cases of physics analyses in ATLAS\@. In Section~\ref{sec7:V} typical use  cases for muons originating from resonances are presented, whereas in Section~\ref{sec7:Higgs} the impact of the \loose WP is discussed in the context of Higgs boson measurements. In Section~\ref{sec7:SMT} the usage of the \tight WP for the identification of soft muons inside jets is shown and in Section~\ref{sec7:resonance} an example of the usage of high \pt muons for heavy resonance searches is described. The usage of LRT muons for long-lived-particle searches is presented in Section~\ref{sec7:LRT} while  in Section~\ref{sec7:chargeAsymm}, the impact of sagitta bias corrections for the data is discussed in the context of high-precision forward--backward asymmetry measurements.
\subsection{Muons originating from resonances}\label{sec7:V}

Muon candidates reconstructed as discussed in Section~\ref{sec:muon_types} already form a clean sample, as illustrated in Figure~\ref{fig:invMass}, which shows the dimuon invariant mass distribution over a wide mass range with several clearly visible resonant structures.
No event selection is applied in this data sample, except for requiring that the event satisfies at least one single-muon trigger and contains two oppositely charged CB muons. In particular, no additional quality or physics selection is imposed. The integrated luminosity corresponding to this data sample is larger than that quoted for other results, because this inclusive result uses all data recorded by ATLAS, without any specific data quality requirement ($L_{int}^{2022 + 2023 + 2024} = 35 + 29 + 116$~\ifb $= 180$~\ifb).

\begin{figure*}[th]
\centering
\includegraphics[width=0.8\linewidth]{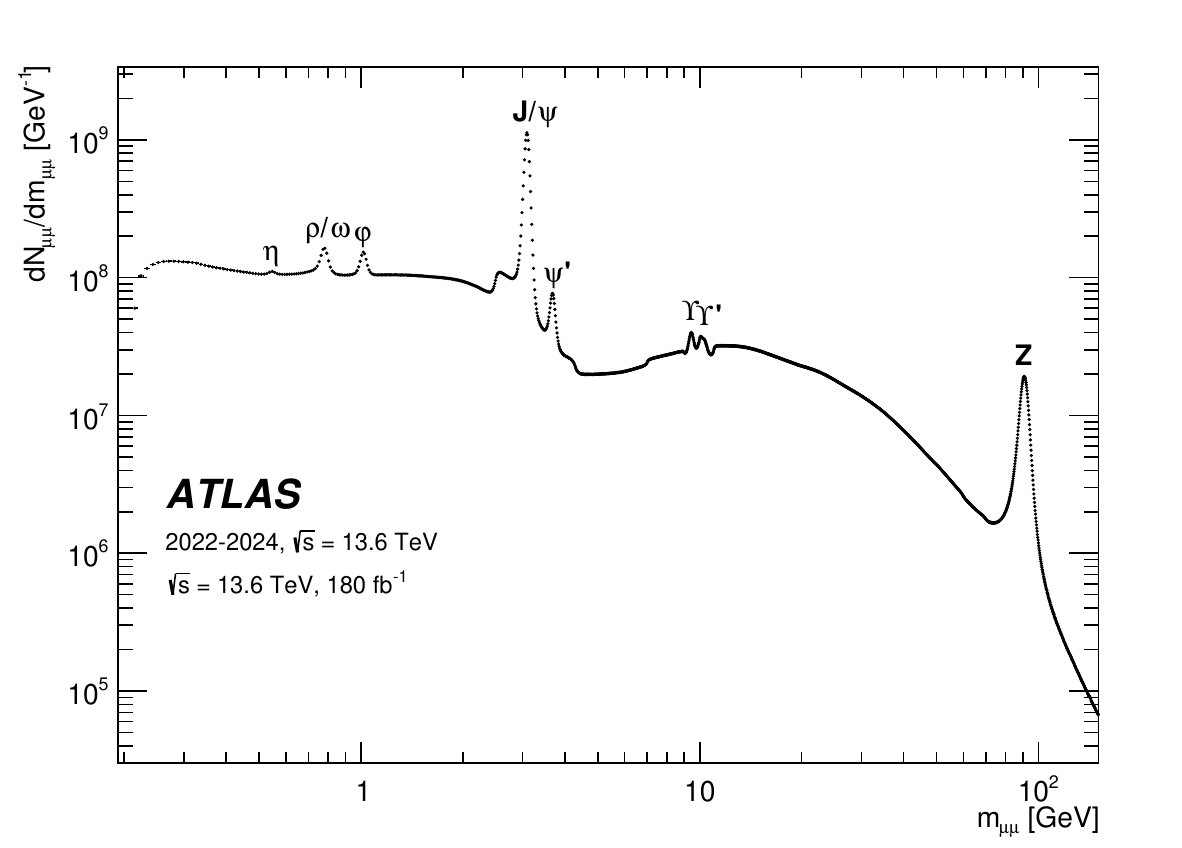}
\caption{Reconstructed invariant mass $m_{\mu\mu}$ distribution of opposite-sign CB track muon candidate pairs. The number of events is scaled by the bin width. Only statistical uncertainties are considered; they are smaller than the size of the markers.}
\label{fig:invMass}
\end{figure*}

However, analyses targeting prompt muons originating from the decay of $W$ or $Z$ bosons typically use the \medium WP, together with \ttva requirements and isolation criteria.
Figure~\ref{fig:eff_medium_iso_loose_ttva_pt_eta_comparison} shows the effect of the subsequent application of baseline identification, isolation and \ttva criteria. Figure~\ref{fig:eff_lead_pt_eta_ID_comparison_calibrated_vs_uncalibrated} compares the identification efficiency for the \loose, \medium and \tight WPs\@. For these figures, events are selected by requiring at least two generator-level muons in the event, and the leading generator-level muon to have $|\eta|<2.7$ and \pT$>26$~\GeV, to avoid folding in the inefficiencies arising from the reconstructed hard-scatter vertex selection at low momenta. The second requirement reflects what the typical analyses are selecting by applying the available single-muon triggers. Figure~\ref{fig:eff_medium_iso_loose_ttva_pt_eta_comparison} shows calibrated efficiencies, after applying the SFs presented in Section~\ref{sec:eff}, while Figure~\ref{fig:eff_lead_pt_eta_ID_comparison_calibrated_vs_uncalibrated} shows the difference between uncalibrated and calibrated efficiencies. For most of the phase space of analyses interested in measuring decays of massive vector bosons, i.e. \pt above 15~\gev, the overall efficiency ranges between 80\% and 98\%.

\begin{figure*}[th]
\centering
\begin{subfigure}[b]{0.49\linewidth}
\includegraphics[width=\linewidth]{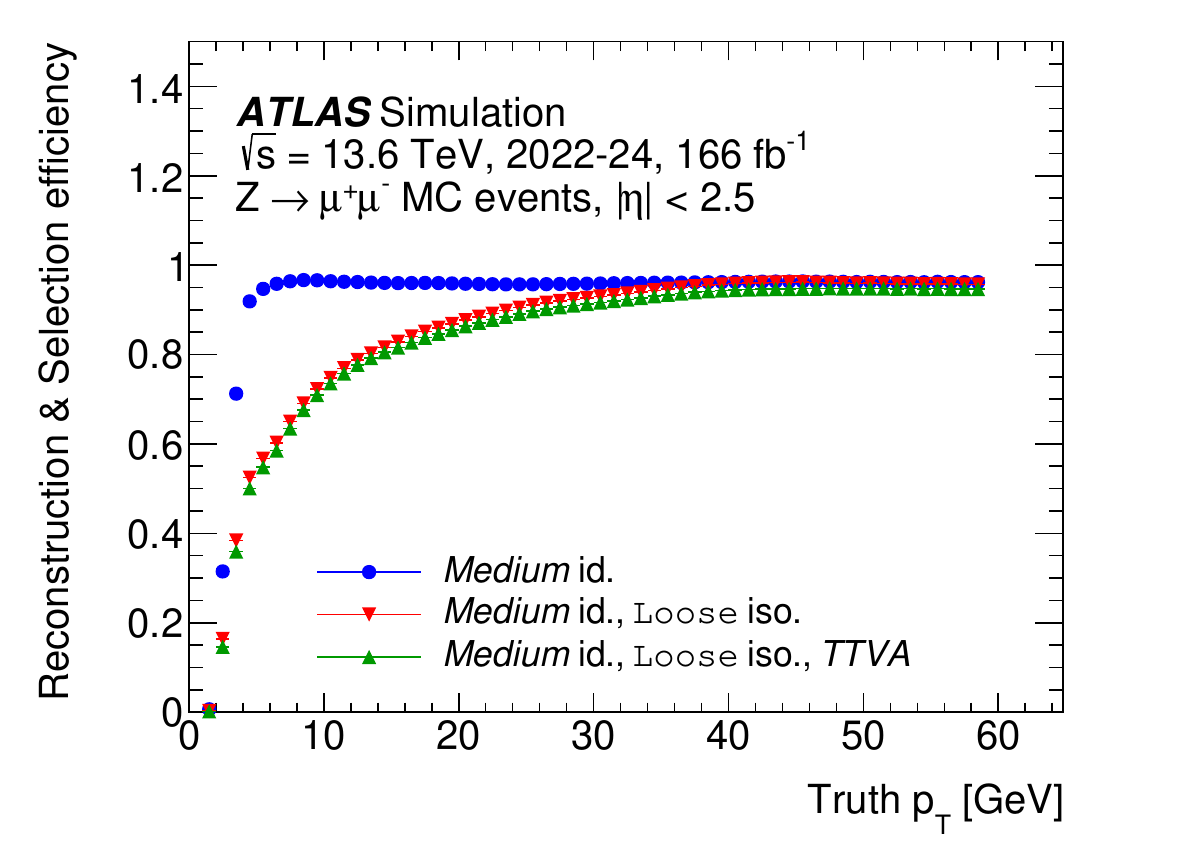}
\caption{}
\label{fig:eff_medium_iso_loose_ttva_pt_comparison}
\end{subfigure}
\begin{subfigure}[b]{0.49\linewidth}
\includegraphics[width=\linewidth]{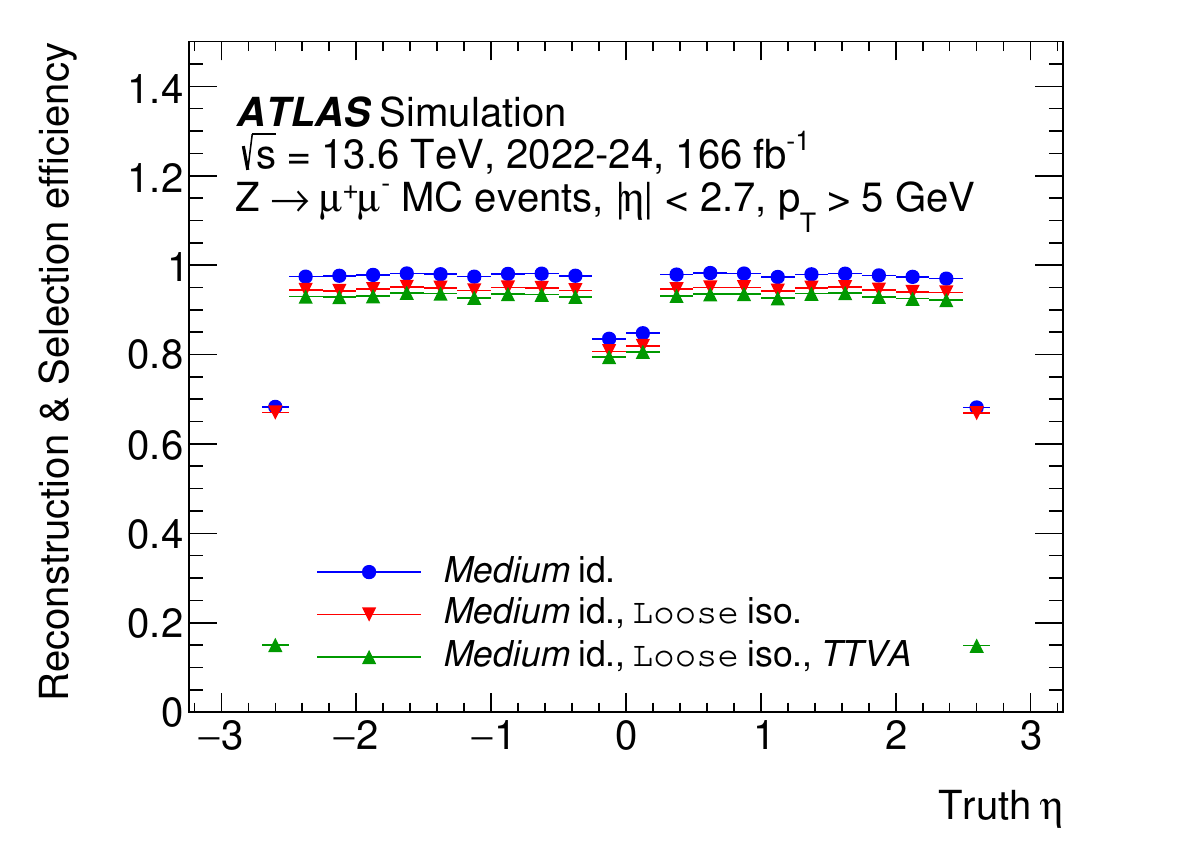}
\caption{}
\label{fig:eff_medium_iso_loose_ttva_eta_comparison}
\end{subfigure}
\caption{Reconstruction and selection efficiency for the subleading muon in \Zmm MC events, as a function of the generator-level muon \pT \subref{fig:eff_medium_iso_loose_ttva_pt_comparison} and $\eta$ \subref{fig:eff_medium_iso_loose_ttva_eta_comparison}, for the \medium identification WP, \isoLoose\ isolation WP and \ttva criteria applied incrementally, for 2022--2024 data-taking conditions. Events are selected by requiring at least two generator-level muons in the event, and the leading generator-level muon to have $|\eta|<2.7$ and \pT$>26$~\GeV, to minimise the effect of inefficiencies arising from the reconstructed hard-scatter vertex selection, potentially folding in. This selection is effectively mimicking what analyses are obtaining by applying the typical single-muon trigger requirements. Calibrated efficiencies, corrected with the SFs derived in Section~\ref{sec:eff}, are shown. In \subref{fig:eff_medium_iso_loose_ttva_pt_comparison}, below 5~\GeV, the efficiency is left uncalibrated as the SFs are not available in this region for the \medium WP\@. In \subref{fig:eff_medium_iso_loose_ttva_eta_comparison}, \pT$>5$~\GeV is required so to include only muons with available efficiency calibrations.}
\label{fig:eff_medium_iso_loose_ttva_pt_eta_comparison}
\end{figure*}

\begin{figure*}[th]
\centering
\begin{subfigure}[b]{0.49\linewidth}
\includegraphics[width=\linewidth]{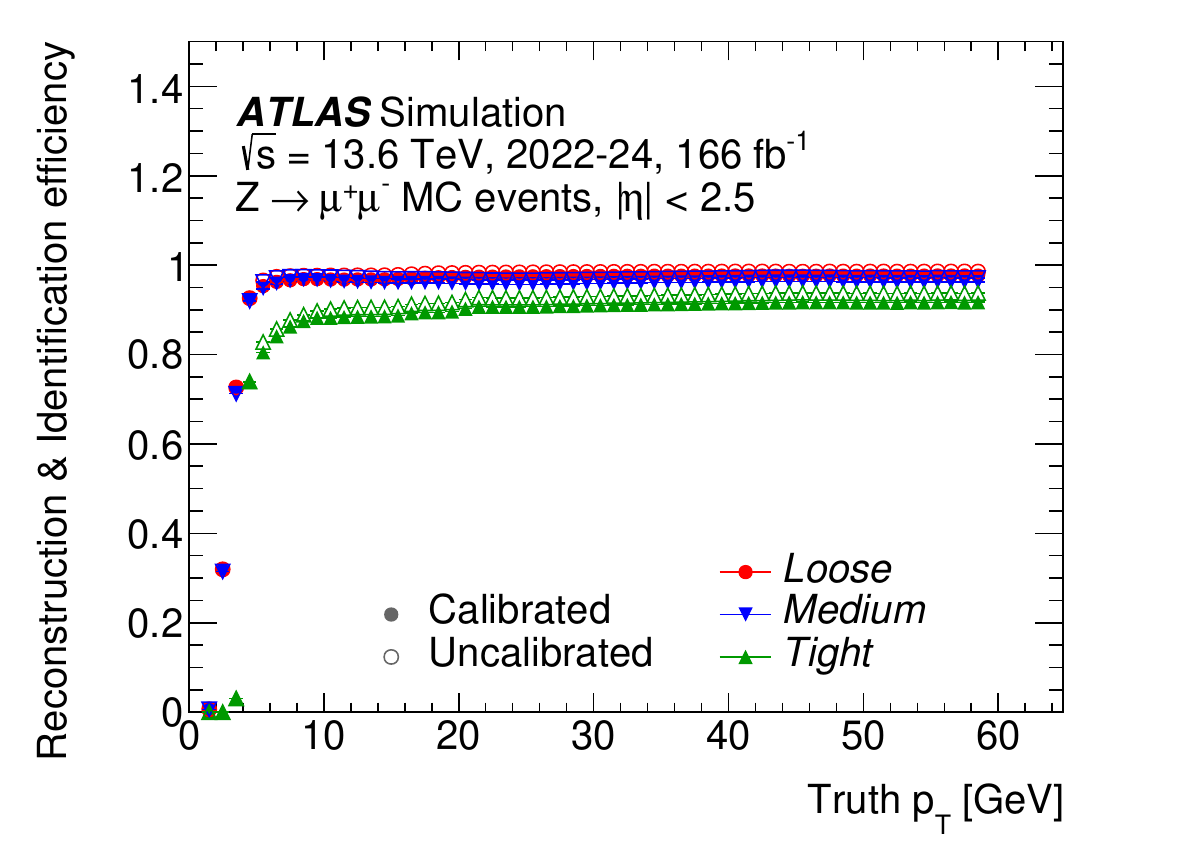}
\caption{}
\label{fig:eff_lead_pt_ID_comparison_calibrated_vs_uncalibrated}
\end{subfigure}
\begin{subfigure}[b]{0.49\linewidth}
\includegraphics[width=\linewidth]{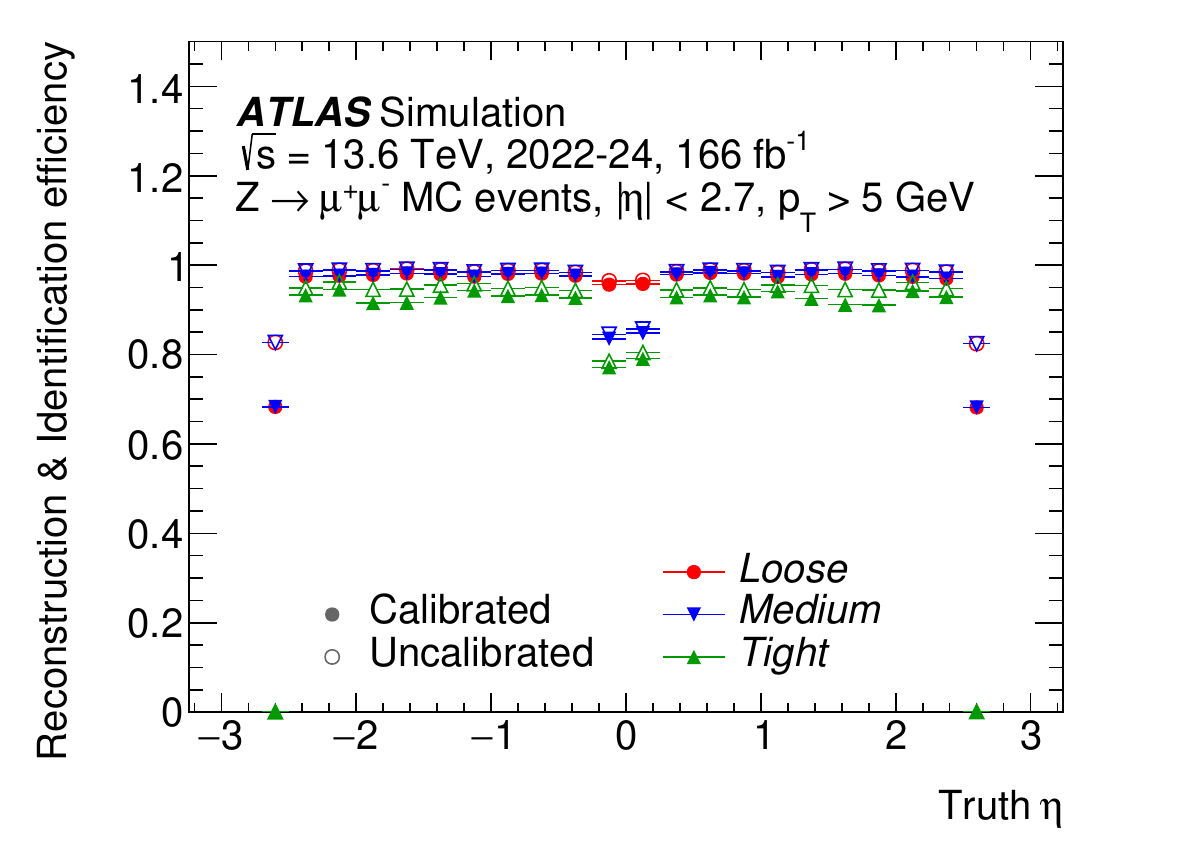}
\caption{}
\label{fig:eff_lead_eta_ID_comparison_calibrated_vs_uncalibrated}
\end{subfigure}
\caption{Reconstruction and identification efficiency for the subleading muon in \Zmm MC events, as a function of the generator-level muon \pT \subref{fig:eff_lead_pt_ID_comparison_calibrated_vs_uncalibrated} and $\eta$ \subref{fig:eff_lead_eta_ID_comparison_calibrated_vs_uncalibrated}, for the \loose, \medium  and \tight WPs, for 2022--2024 data-taking conditions. Events are selected by requiring at least two generator-level muons in the event, and the leading generator-level muon to have $|\eta|<2.7$ and \pT$>26$~\GeV, to minimise the effect of inefficiencies arising from the reconstructed hard-scatter vertex selection, potentially folding in. This selection is effectively mimicking what analyses are obtaining by applying the typical single-muon trigger requirements.  Uncalibrated and calibrated efficiencies are shown with open and filled markers respectively. In \subref{fig:eff_lead_pt_ID_comparison_calibrated_vs_uncalibrated}, below 5~\GeV, only uncalibrated efficiencies are available for the \medium WP\@. In \subref{fig:eff_lead_eta_ID_comparison_calibrated_vs_uncalibrated}, \pT$>5$~\GeV is required so to include only muons with available efficiency calibrations.}
\label{fig:eff_lead_pt_eta_ID_comparison_calibrated_vs_uncalibrated}
\end{figure*}

\subsection{Higgs boson decays into a pair of muons}\label{sec7:Higgs}
The direct decay of the Higgs boson into two oppositely charged muons, \Hmpmm, is a rare but particularly interesting signature, since it is experimentally the most sensitive probe of the Higgs boson couplings to second-generation fermions at the LHC\@. In the recent ATLAS publication~\cite{HIGP-2025-20}, which provided evidence of this decay, the \runthree data  were used and combined with the \runtwo results. The selection of muons for the \runthree period satisfied the \loose WP and the \ttva criteria defined in Section~\ref{sec:muonreco}, and required $p_{\mathrm{T}} > 5$~\GeV\ and pseudorapidity $|\eta| < 2.5$.
Events with candidate \Hmpmm decays are selected if they contain at least two oppositely charged muons, and a final-state radiation correction procedure ~\cite{EGAM-2021-01,EGAM-2021-02}, is applied for events with photon candidates close to the selected muons. In events with more than two muons, the dilepton invariant mass is calculated and the pair giving the mass closest to that of the Higgs boson, is selected. The dimuon invariant mass $m_{\mu\mu}$ distribution for the Higgs boson signal is modelled using a double-sided Crystal Ball probability density function.
If the muon selection is extended up to $|\eta| \leq 2.7$ to include also SA muons, the gain in acceptance varies from $2\%$ to $4\%$ depending on the Higgs boson production mode: gluon--gluon fusion (ggF), vector-boson fusion (VBF), associated vector-boson (VH), or associated top-quark-pair (ttH).
Figure~\ref{fig:HmumuSignalMass} shows the invariant mass distribution of the dimuon system in simulation for these Higgs boson production modes and for the three years 2022--2024, comparing two cases: the nominal muon selection extending up to $|\eta| < 2.5$, as in Ref.~\cite{HIGP-2024-11}, and an extended selection up to $|\eta| < 2.7$. When fitted with a double-sided Crystal Ball function, similar results are observed for the two cases. The width of the Gaussian core of this fit, parametrising the $m_{\mu\mu}$ resolution, is shown in Figure~\ref{fig:HmumusigmaCBvspT} as a function of the leading $p_{\mathrm{T}}$ of the muon in the dimuon system, and varies from $2.6$ to $3.7$~\GeV.

\begin{figure*}[th]
\centering
\begin{subfigure}[b]{0.50\linewidth}
\includegraphics[width=\linewidth]{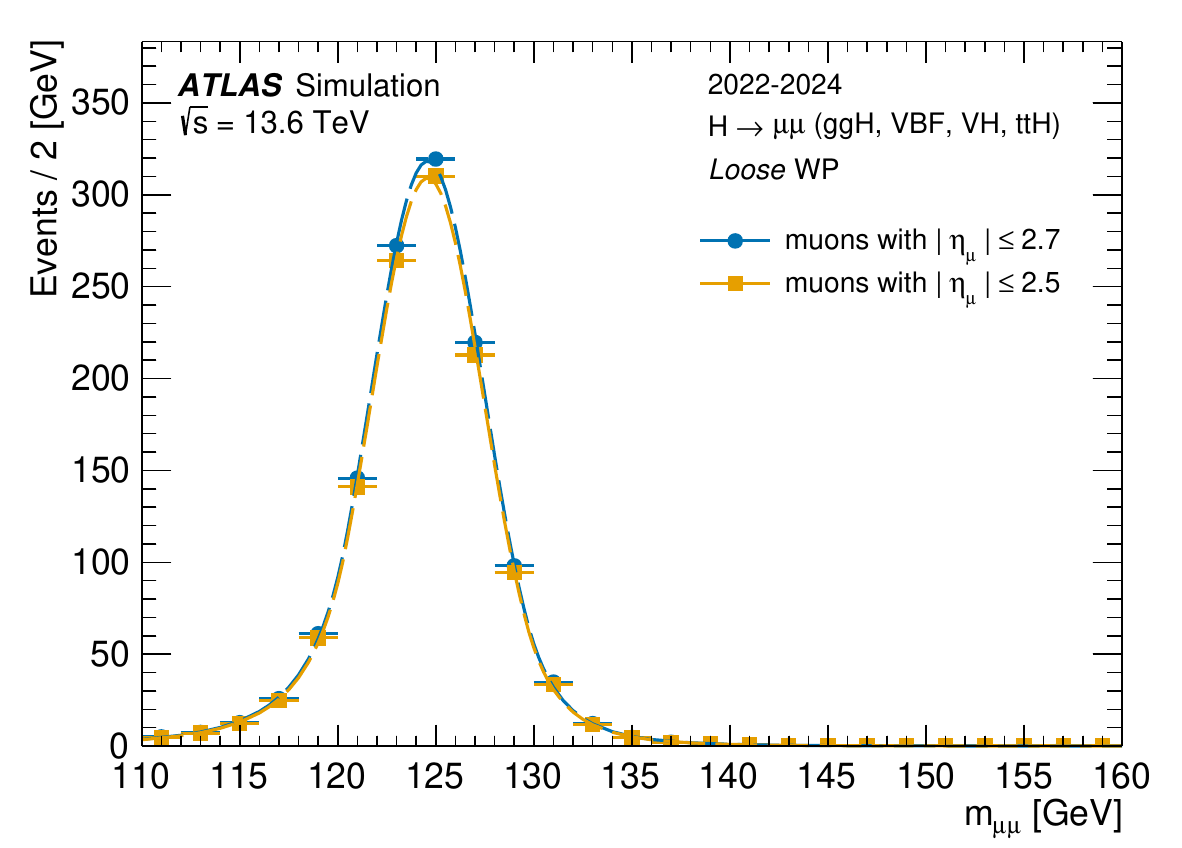}
\caption{}
\label{fig:HmumuSignalMass}
\end{subfigure}
\begin{subfigure}[b]{0.48\linewidth}
\includegraphics[width=\linewidth]{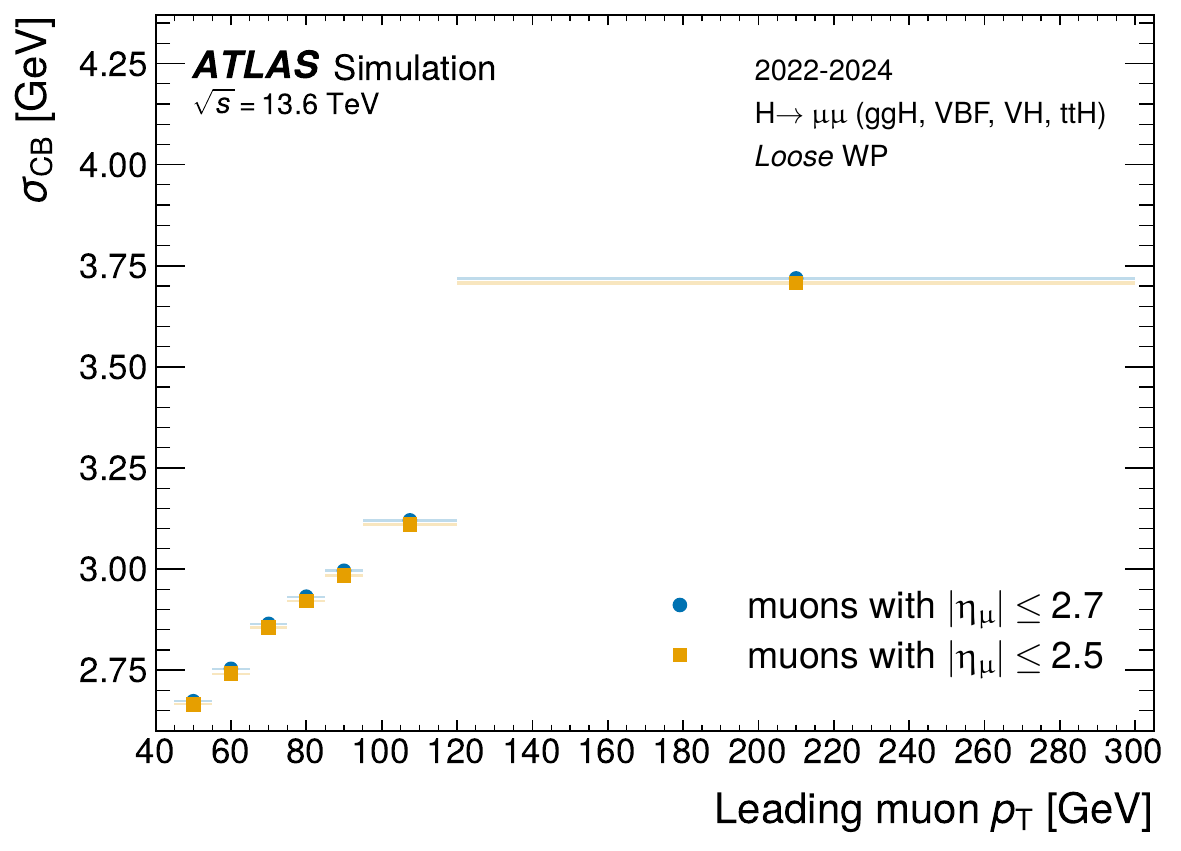}
\caption{}
\label{fig:HmumusigmaCBvspT}
\end{subfigure}
\caption{\subref{fig:HmumuSignalMass} Dimuon invariant mass distribution in simulation for ggF, VBF, VH and ttH Higgs boson production modes for the three  years 2022--2024 for the \loose WP selection extending up to $|\eta| < 2.5$ (squared markers) and an extended selection up to $|\eta| < 2.7$ (circled markers), with the latter using SA muons. The invariant mass distribution is fitted with a double-sided Crystal Ball function. The $\sigma$ using muons up to $|\eta| = 2.5$ is $2.880 \pm 0.001$~\GeV while including the muons up to $|\eta| = 2.7$ is $2.888 \pm 0.001$~\GeV. \subref{fig:HmumusigmaCBvspT} Width of the Gaussian core of the double-sided Crystal Ball fit as a function of the leading \pt of the muon in the dimuon system for the two selections.}
\label{fig:HmumuRes}
\end{figure*}

\subsection{Performance of Soft Muon Tagging}\label{sec7:SMT}

Soft muon tagging (SMT) is a technique designed to identify hadronic jets containing a soft muon originating from the decay of HF hadrons. This approach can enhance or complement standard jet-based flavour-tagging methods~\cite{FTAG-2023-05}, and in some analyses the SMT muon itself constitutes an object of direct interest~\cite{STDM-2012-14,TOPQ-2016-07,TOPQ-2017-17}. The transverse momentum spectrum of SMT muons peaks at low values, where the background contribution from muons originating from LF hadron decays becomes substantial. To suppress this background, dedicated identification working points, such as the \tight\ requirement, are typically applied for the soft-muon selection. Figure~\ref{fig:smt3} shows the \pt distribution of SMT muons with $\pt>4$~\gev\ matched to a hadronic jet within $\Delta R<0.4$ in a simulated \ttbar sample. Events are selected by requiring exactly one lepton matched to a trigger with $\pt>28~\GeV$, at least four jets with $\pt>25~\GeV$, missing transverse momentum $\met>30~\GeV$, and a transverse mass of the lepton--$\met$ system $m_{\mathrm{T}}^{W}>30~\GeV$. The background due to muons originating from LF hadron decays is significant at low \pt when using the \medium WP\@. The \tight WP significantly improves the background rejection, with a modest price in signal efficiency.

\begin{figure*}[th]
\centering
\begin{subfigure}[b]{0.49\linewidth}
\includegraphics[width=\linewidth]{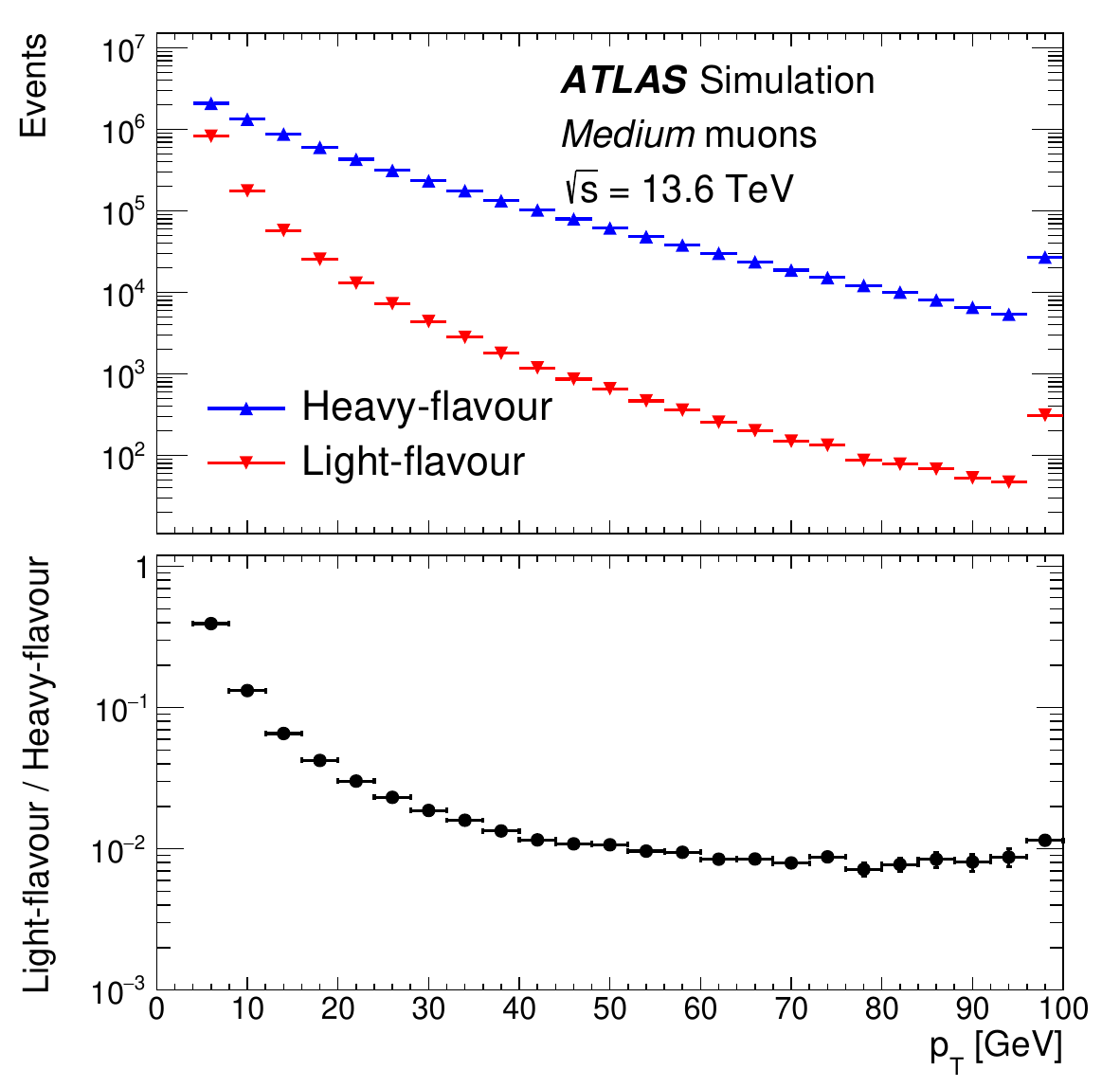}
\caption{}
\label{fig:smt3a}
\end{subfigure}
\begin{subfigure}[b]{0.49\linewidth}
\includegraphics[width=\linewidth]{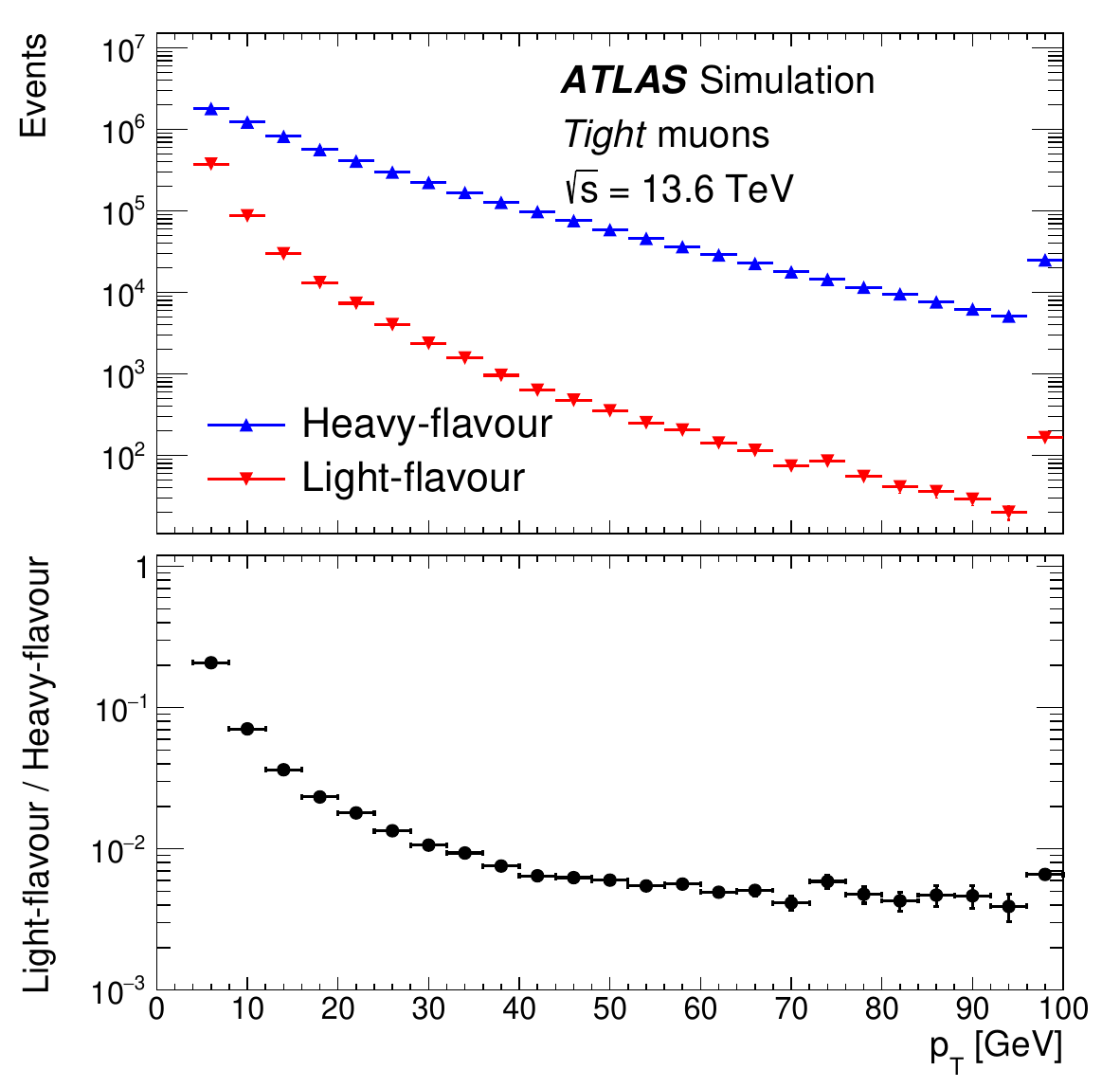}
\caption{}
\label{fig:smt3b}
\end{subfigure}
\caption{
\pt{}  distribution for SMT muons originating from heavy-flavour and light-flavour hadrons satisfying the \medium WP \subref{fig:smt3a} and the \tight WP \subref{fig:smt3b} in simulated semileptonic \ttbar events. The last bin of the distributions contains the overflow. The bottom panels show the ratio of the light-flavour and heavy-flavour distributions.
}
\label{fig:smt3}
\end{figure*}

The ML-based WP \tightNN introduced in Section~\ref{ssec:tightNNWP} represents an improvement for analyses particularly sensitive to the LF hadron decay background.
Figure~\ref{fig:smt80} shows a comparison of the signal and background efficiencies of the \tight and \tightNN WPs relative to the \medium WP on a test sample, i.e. the number of SMT muons satisfying the \tight (\tightNN) WP divided by the number of SMT muons satisfying the \medium WP\@. The rejection of the LF hadrons originated background is significantly improved for the \tightNN WP\@.

\begin{figure*}[th]
\centering
\begin{subfigure}[b]{0.49\linewidth}
\includegraphics[width=\linewidth]{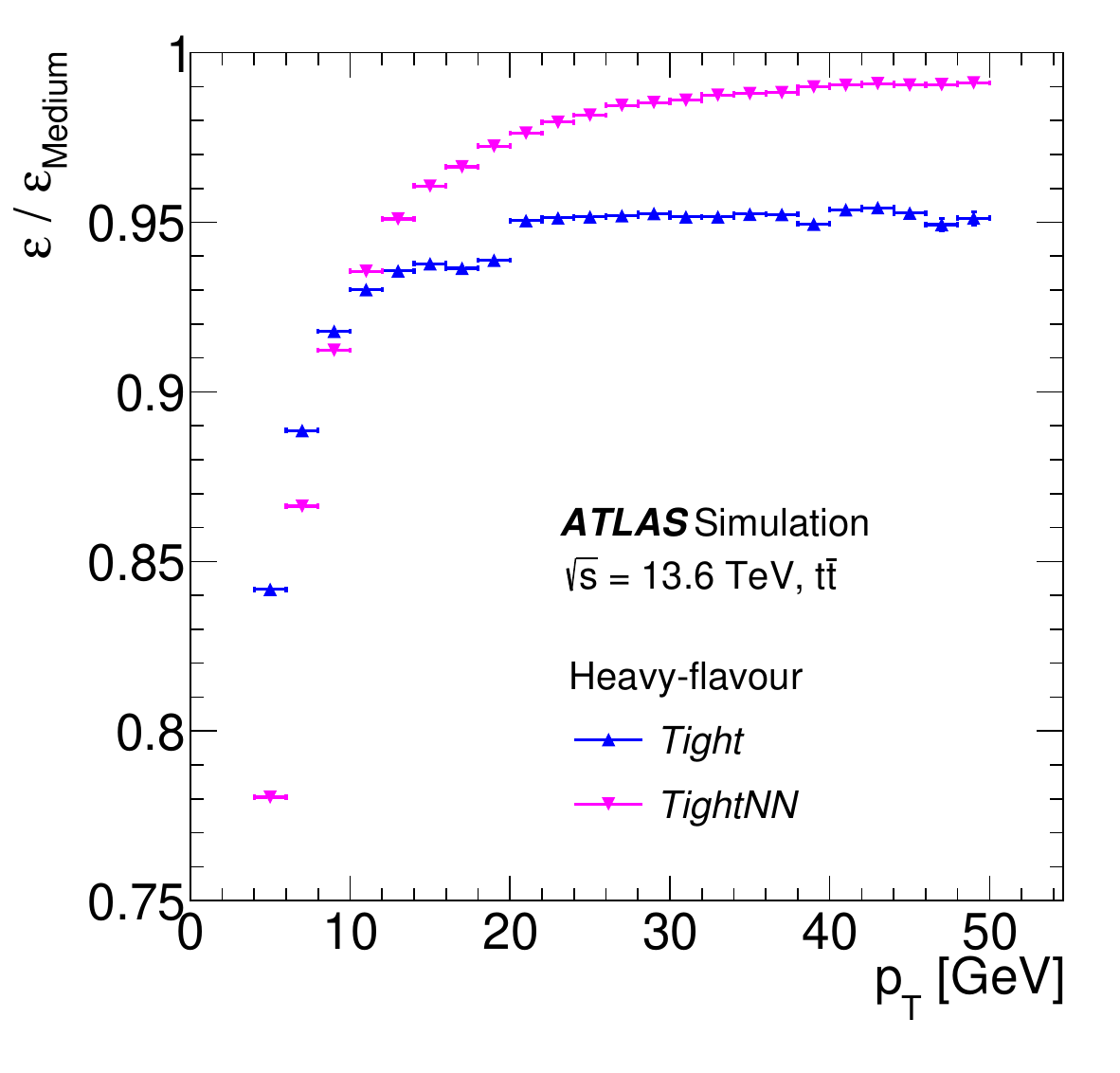}
\caption{}
\label{fig:smt80a_eff}
\end{subfigure}
\begin{subfigure}[b]{0.49\linewidth}
\includegraphics[width=\linewidth]{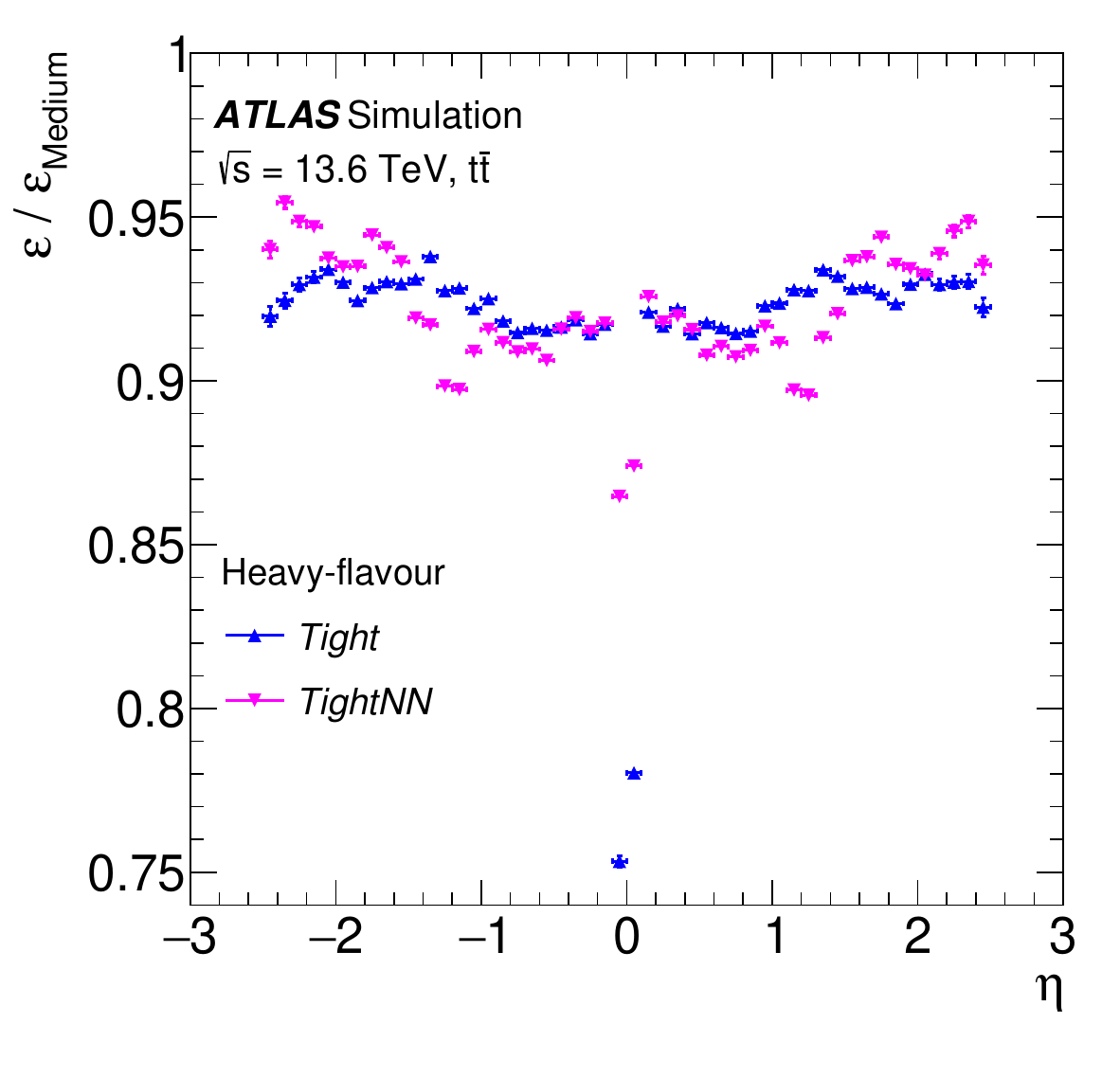}
\caption{}
\label{fig:smt80b_eff}
\end{subfigure}
\begin{subfigure}[b]{0.49\linewidth}
\includegraphics[width=\linewidth]{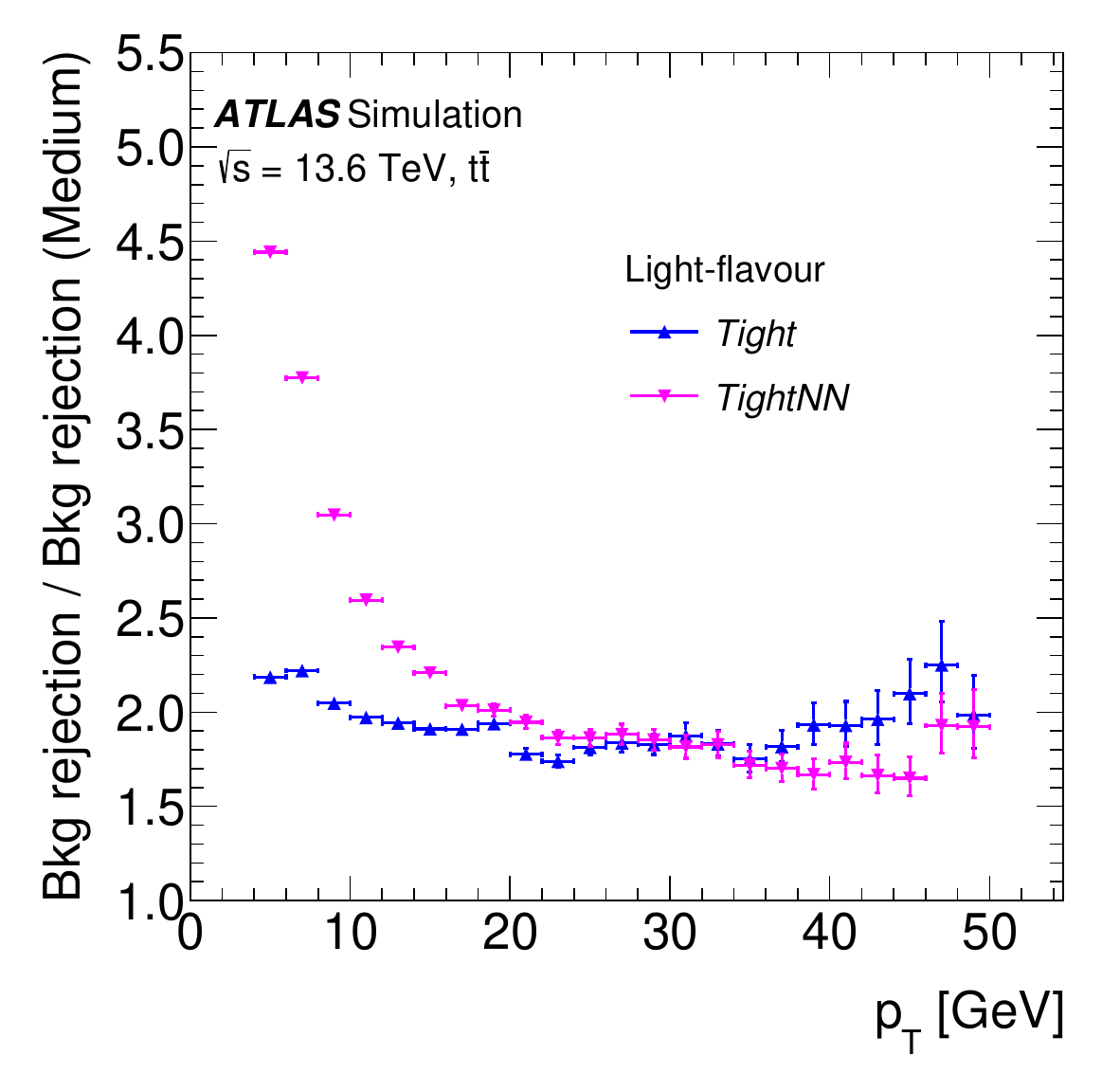}
\caption{}
\label{fig:smt80a_bkg}
\end{subfigure}
\begin{subfigure}[b]{0.49\linewidth}
\includegraphics[width=\linewidth]{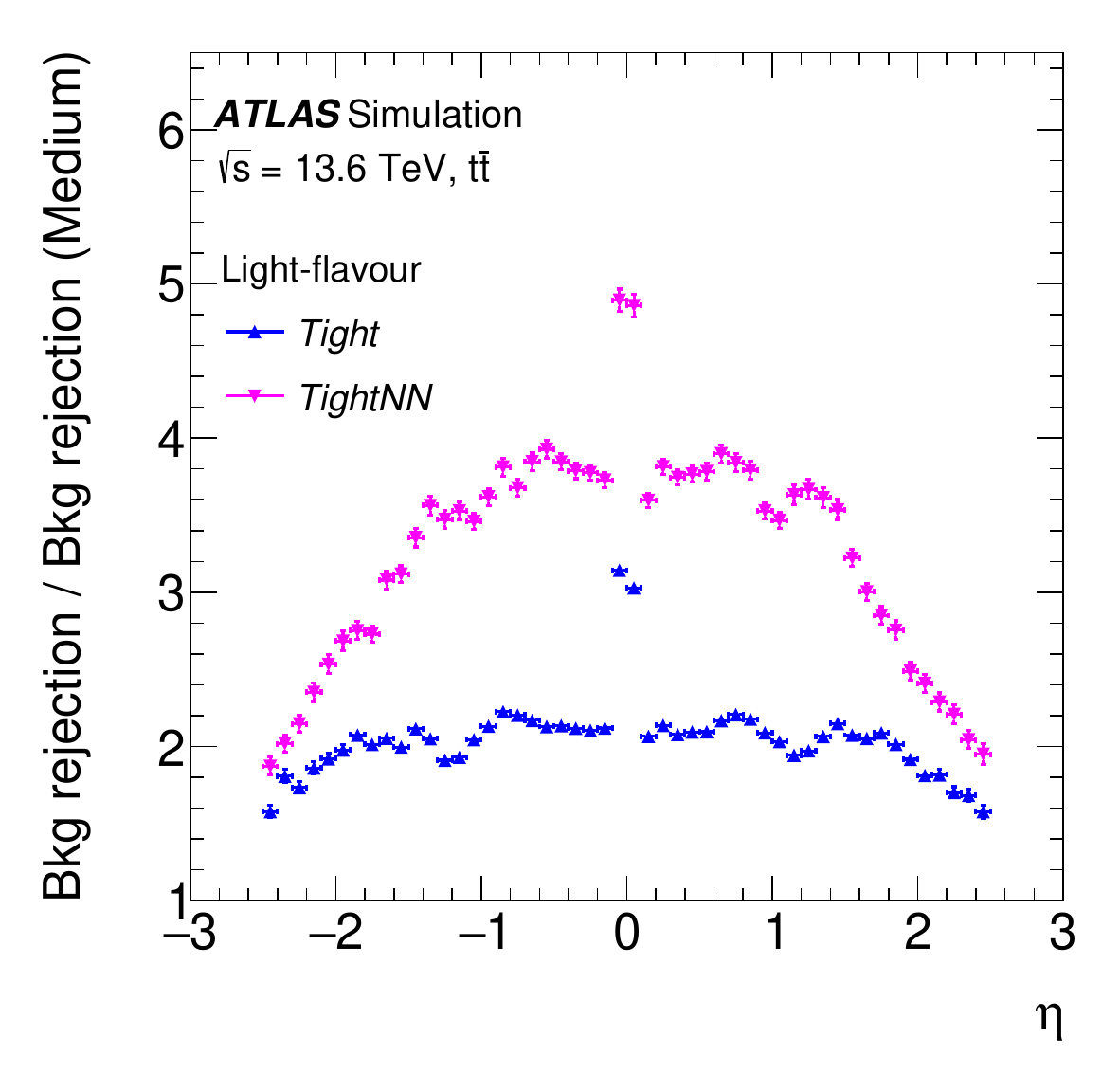}
\caption{}
\label{fig:smt80b_bkg}
\end{subfigure}
\caption{
Signal efficiency evaluated on muons originating from heavy-flavour hadrons (\subref{fig:smt80a_eff}, \subref{fig:smt80b_eff}) and background rejection evaluated on muons originated by light-flavour hadrons (\subref{fig:smt80a_bkg}, \subref{fig:smt80b_bkg}),  for the \tightNN  WP based on a Deep Neural Network algorithm, as a function of the transverse momentum (left) and pseudorapidity (right) of the muons. The performance shown in the figures is evaluated on a test sample of $t\bar{t}$ events. The performance is evaluated relative to the \medium WP and compared with the cut-based \tight WP\@.
}
\label{fig:smt80}
\end{figure*}

\subsection{High \pt muon measurements and searches}\label{sec7:resonance}

The \highPt WP introduced in Section~\ref{subsec:pid} is of crucial importance for measurements and searches interested in muons with high transverse momentum. The very strict cuts applied by this WP ensure a significant improvement in the resulting resolution, paying a significant price in efficiency, and even more importantly allow for a more robust rejection of possible pathological reconstructed muon candidates in data, difficult to model in simulation. Figure~\ref{fig:MediumvsHighPt_res__misalign} shows the impact of using the \highPt WP on the single-muon resolution obtained on $Z\rightarrow \mu\mu$ and $Z'\rightarrow \mu\mu$ simulated samples that use a realistic misalignment of the muon spectrometer, corresponding to data-taking conditions of 2024. While the impact would be much less relevant when assuming an ideal alignment, in a realistic case the improvement is clear.

\begin{figure*}[th]
\centering
\begin{subfigure}[b]{0.49\linewidth}
\includegraphics[width=\linewidth]{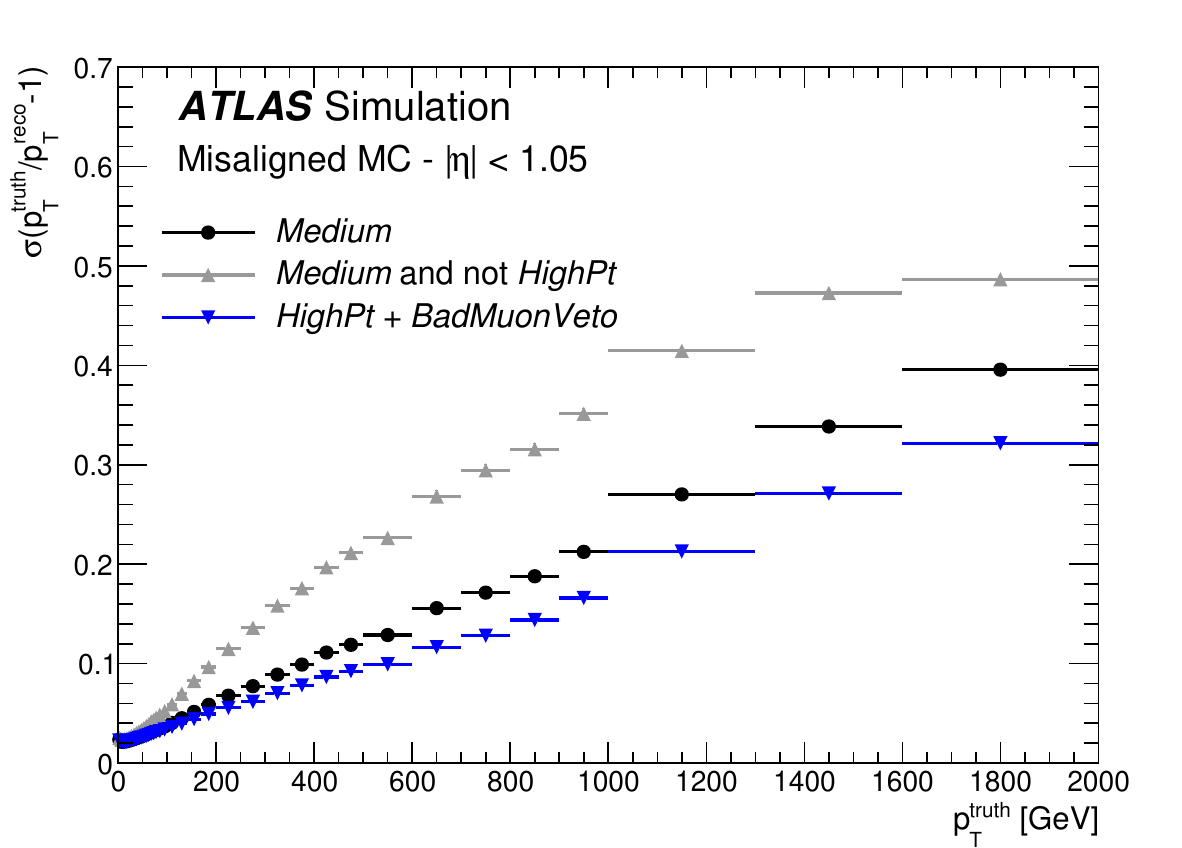}
\caption{}
\label{fig:MediumvsHighPt_res_Inclusive_misalign_Barrel}
\end{subfigure}
\begin{subfigure}[b]{0.49\linewidth}
\includegraphics[width=\linewidth]{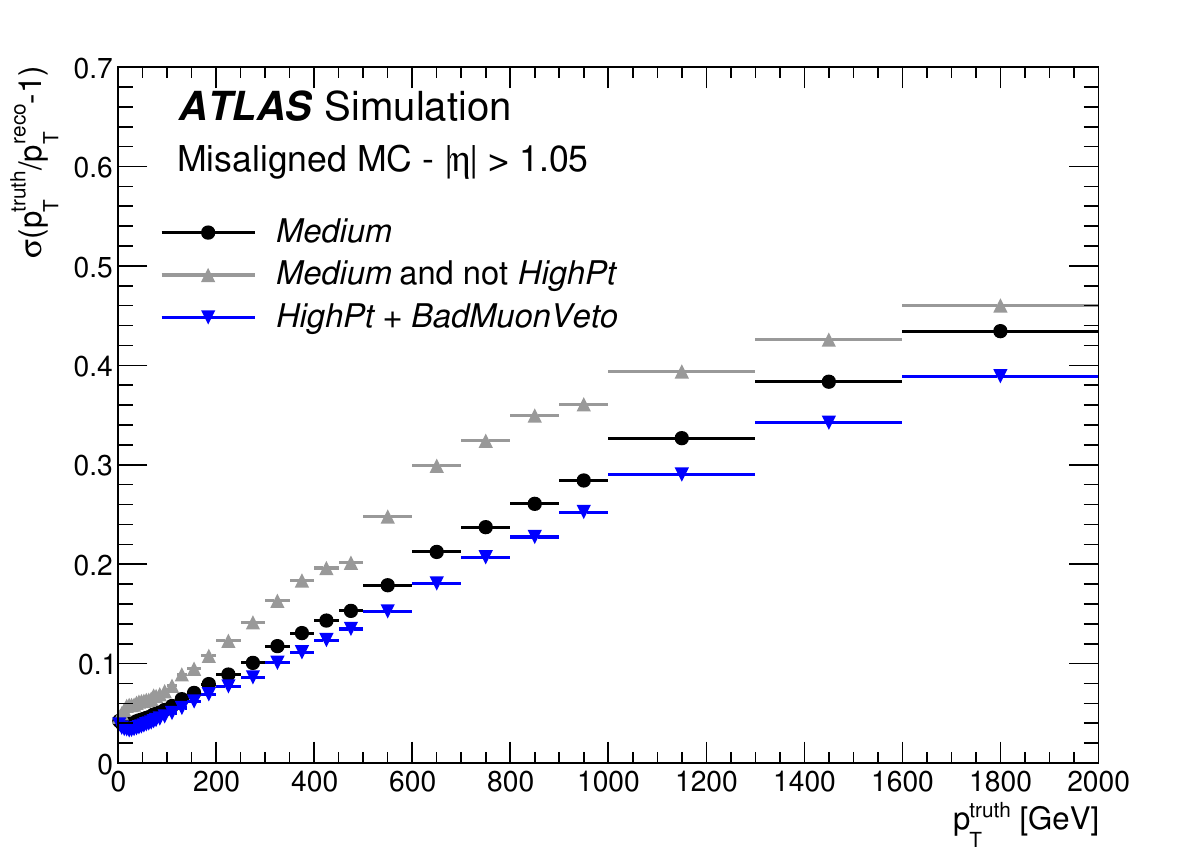}
\caption{}
\label{fig:MediumvsHighPt_res_Inclusive_misalign_Endcaps}
\end{subfigure}
\caption{Muon $1/\pt$ resolution, $\sigma(\pt^{\mathrm{gen}}/\pt^{\mathrm{reco}}-1)$, in the barrel \subref{fig:MediumvsHighPt_res_Inclusive_misalign_Barrel} and endcap  \subref{fig:MediumvsHighPt_res_Inclusive_misalign_Endcaps} region of the muon spectrometer as a function of the transverse momentum of muons. The results are shown separately for muons satisfying the \medium (dots), \highPt (downward-pointing triangles) WPs and for the muons satisfying the \medium but not the \highPt WP (upward-pointing triangles). The resolutions are evaluated in MC ($Z\rightarrow \mu\mu$ and $Z'\rightarrow \mu\mu$) samples using 2024 data-taking conditions and realistic MS chamber misalignment.}
\label{fig:MediumvsHighPt_res__misalign}
\end{figure*}

\subsection{Searches for Long Lived Particles signatures}\label{sec7:LRT}

Figure~\ref{fig:PhysRef_LRT_eff_d0_medium} shows the impact of the LRT muon reconstruction introduced in Section~\ref{subsec:LRTreco} on physics searches involving tracks with large impact parameters relative to the IP, using a simulated sample of higgsino events ($m$ = 150~\GeV, $\tau$ = 0.1~ns) resulting in a displaced muon signature~\cite{EXOT-2024-21}. Muons with $\pT > 3$~\GeV and $|\eta| < 2.7$ are considered in these figures. Figure~\ref{fig:PhysRef_LRT_IDeff_d0_medium} shows the efficiency for reconstructing signal generator-level muons with an ID track satisfying the \medium WP\@. The efficiency is defined relative to all generator-level signal muons, and the merged curve is the sum of the individual standard and LRT reconstruction efficiencies. Standard muons dominate at low $|d_0|$, while LRT muons take over at large $|d_0|$ as expected. Figure~\ref{fig:PhysRef_LRT_RecoIDeff_d0_medium} shows the \medium WP identification efficiency for displaced reconstructed muons matched to generator-level muons as a function of the ID track $|d_0|$. The efficiency for each category (standard, LRT, or combined) is evaluated relative to all reconstructed muons matched to generator-level muons of the same category; thus, the combined curve represents the weighted average of the individual standard and LRT efficiencies. The \medium WP identification efficiency is close to unity across the full $|d_0|$ range. The efficiency decrease at large $|d_0|$ in Figure~\ref{fig:PhysRef_LRT_IDeff_d0_medium} is due to the reconstruction efficiency.

\begin{figure*}[th]
\centering
\begin{subfigure}[b]{0.49\linewidth}
\includegraphics[width=\linewidth]{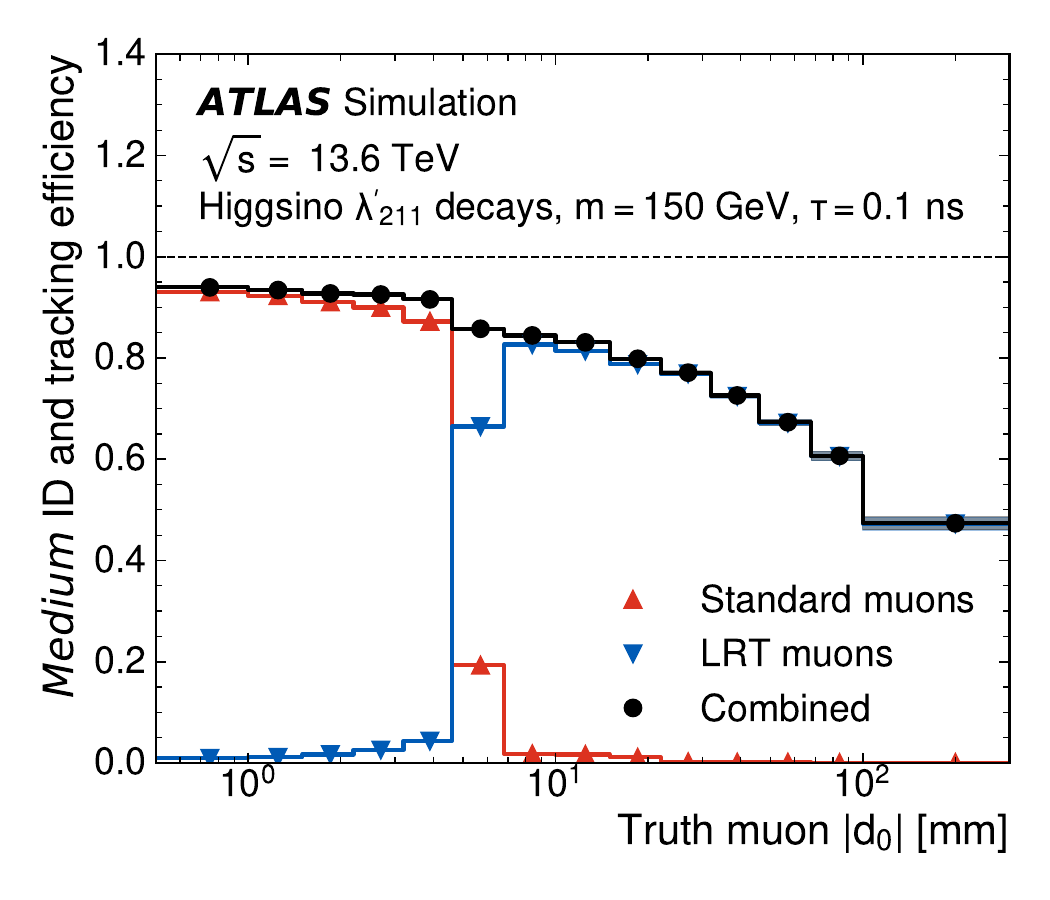}
\caption{}
\label{fig:PhysRef_LRT_IDeff_d0_medium}
\end{subfigure}
\begin{subfigure}[b]{0.49\linewidth}
\includegraphics[width=\linewidth]{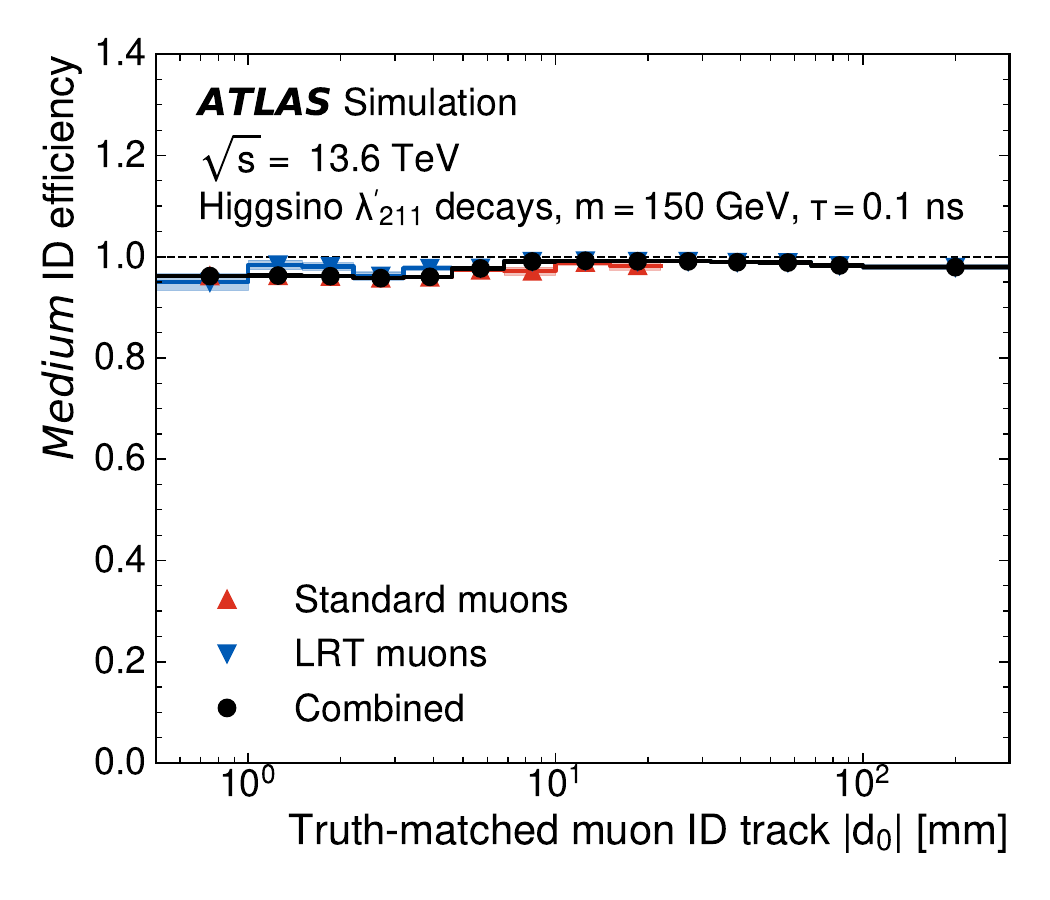}
\caption{}
\label{fig:PhysRef_LRT_RecoIDeff_d0_medium}
\end{subfigure}

\caption{Reconstruction and identification efficiency \subref{fig:PhysRef_LRT_IDeff_d0_medium} as a function of the transverse impact parameter $|d_0|$ of the generator-level muon, and identification efficiency \subref{fig:PhysRef_LRT_RecoIDeff_d0_medium} as a function of $|d_0|$ of the ID track associated with a reconstructed muon matched to a generator-level muon, for the \medium WP\@. The efficiencies are evaluated in a simulated R-parity-violating higgsino sample ($m = 150~\GeV$, $\tau = 0.1~\mathrm{ns}$) described in Ref.~\cite{EXOT-2024-21}. Muons with $\pT > 3~\GeV$ and $|\eta| < 2.7$ are considered. Only statistical uncertainties are shown.}
\label{fig:PhysRef_LRT_eff_d0_medium}
\end{figure*}

\FloatBarrier

\subsection{Precision measurements of charge asymmetries}\label{sec7:chargeAsymm}

The sagitta bias correction measured in \refS{sec:sag} is crucial for precision analyses affected by charge-dependent effects, see e.g. Ref.~\cite{CMS-SMP-22-010,STDM-2016-04}. One example of an affected observable is the forward--backward asymmetry of \Zmm events as a function of the invariant dimuon mass, which is sensitive to the effective weak mixing angle $\sin^2\theta_{\mathrm{eff}}^{\mathrm{lept}}$, as discussed in Ref.~\cite{Bodek:2012id}.
An example of the impact of the sagitta bias correction procedure is shown in Figure~\ref{fig:sagval} for the 2022 data. If the reconstructed muon tracks suffer from a non-zero sagitta bias ($\delta_{s}\neq 0$), the reconstructed transverse momentum \pT are over- or underestimated, depending on the muon’s charge and the sign of $\delta_{s}$. This \pT bias propagates to the dimuon invariant mass. Consequently, when examining the invariant-mass distribution of $\mu^{+}\mu^{-}$ events of Figure~\ref{fig:sagvala}, if either the $\mu^{+}$ or the $\mu^{-}$ falls within an ($\eta, \phi$) region affected by $\delta_{s} \neq 0$, the resulting invariant-mass distribution becomes biased. After applying the sagitta bias corrections described in Section~\ref{sec:sag} to the reconstructed muon momenta, the $\mu^{+}\mu^{-}$ invariant-mass distribution becomes consistent again, see Figure~\ref{fig:sagvalb}.

\begin{figure*}[th]
\centering
\begin{subfigure}[b]{0.49\linewidth}
\includegraphics[width=\linewidth]{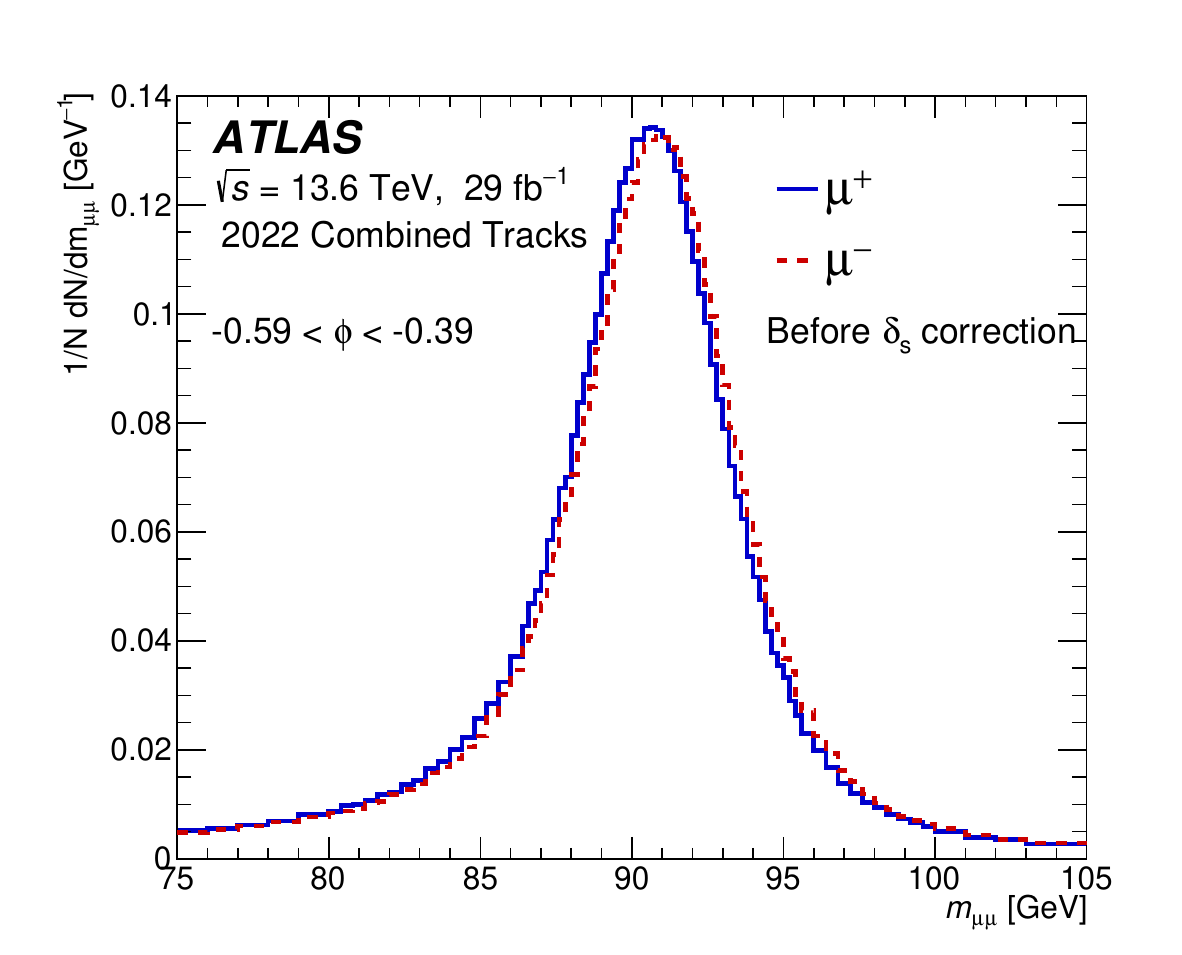}
\caption{}
\label{fig:sagvala}
\end{subfigure}
\begin{subfigure}[b]{0.49\linewidth}
\includegraphics[width=\linewidth]{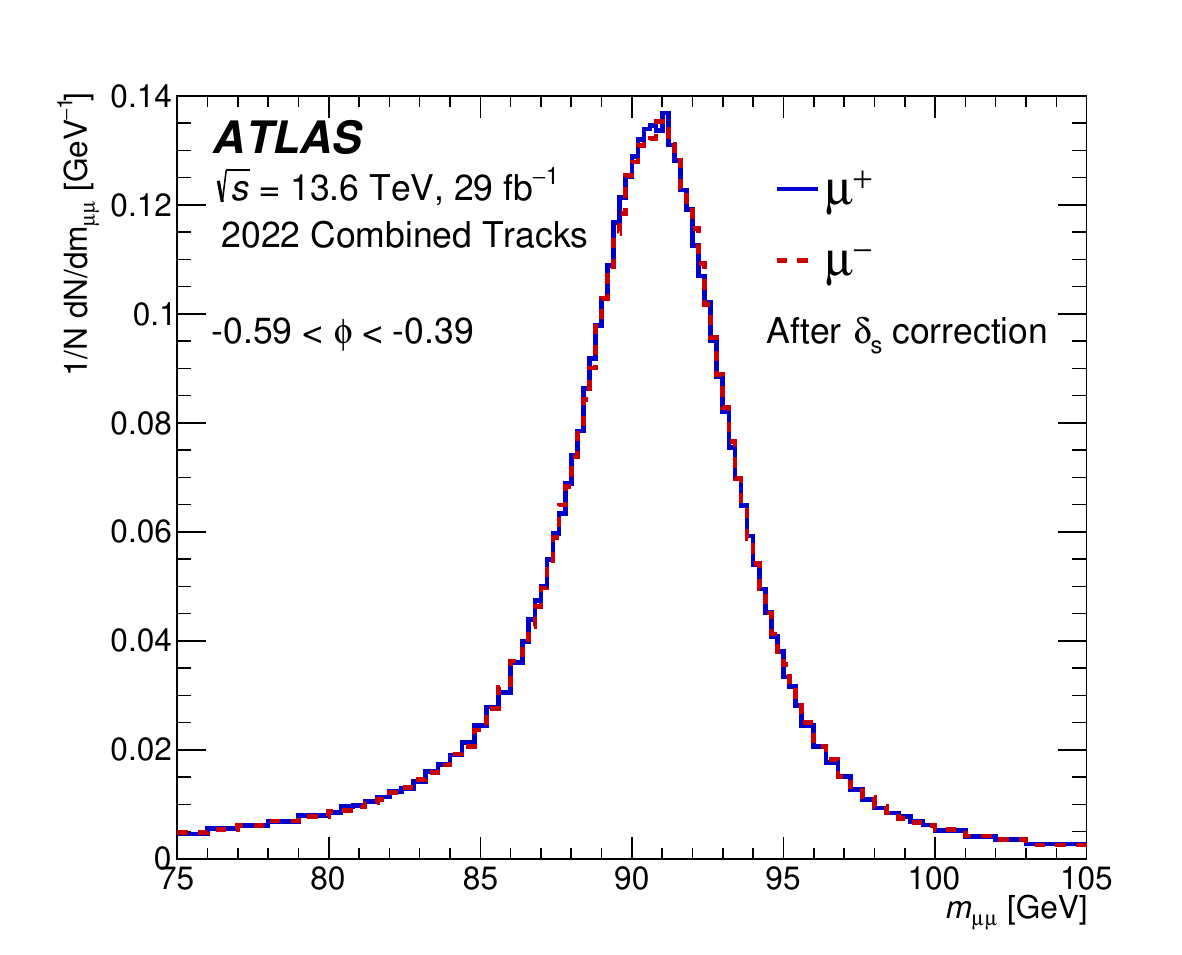}
\caption{}
\label{fig:sagvalb}
\end{subfigure}
\caption{Dimuon invariant mass distributions of \Zmm events reconstructed with CB muons and using \runthree data from the 2022 data campaign, shown separately for events where the anti-muon $\mu^{+}$ (solid line) or the muon $\mu^{-}$ (dashed line) falls within the $-0.59<\phi<-0.39$ region, affected by a significant sagitta bias $\delta_{s}$, before \subref{fig:sagvala} and after \subref{fig:sagvalb} the sagitta bias correction.}
\label{fig:sagval}
\end{figure*}


\FloatBarrier

\section{Conclusions}
\label{sec:conclusion}

A comprehensive study of the muon measurement performance of the ATLAS experiment using 166 fb\(^{-1}\) of \(pp\) collision data collected at \(\sqrt{s}=13.6\) \TeV during 2022–2024 is presented.

The muon reconstruction strategies and the sets of identification, isolation and track-to-vertex association working points developed and optimised for \runthree are discussed. The corresponding efficiencies are measured using the tag-and-probe technique applied to \Jmm and \Zmm events. The efficiency measurements are performed differentially in transverse momentum, pseudorapidity, azimuthal angle, or combinations of these variables, depending on the specific working point considered. The corresponding data-to-simulation scale factors are derived and provided for use in physics analyses. The precision of the reconstruction and identification efficiency measurements depends on the muon transverse momentum, reaching a few per-mille for $\pt \geq 15$~\GeV using \Zmm events, and is typically at the percent level at lower \pt using \Jmm events. The track-to-vertex association requirements and isolation working points are calibrated using \Zmm events, with a precision  at the level of few per-mille in the first case and at percent level for the latter.

The muon momentum performance is studied using \Jmm and \Zmm decays. Charge-dependent momentum biases arising from residual detector misalignments in data are measured and corrected, reducing the sagitta bias to below $0.002~\TeV^{-1}$ in most detector regions after the iterative correction procedure. The single muon momentum scale is determined in \Zmm (\Jmm) events with a precision of approximately 0.1\% (0.2\%), while the single muon momentum resolution is determined with a precision of 4\% (5\%) in most of the kinematic regime; corrections are derived to calibrate them in simulation. The performance achieved in \runthree is comparable to that achieved in \runtwo, despite the more demanding operating conditions, characterised by higher pile-up levels and the commissioning of the New Small Wheels in the forward region of the Muon Spectrometer.
The significant updates to the muon reconstruction algorithms and the new identification working points developed for \runthree are shown to deliver excellent performance across the full detector acceptance. Performance in data is measured to be in very good agreement with simulation predictions for most use cases.

The impact of the excellent muon performance achieved during \runthree is demonstrated through several benchmark physics analyses. This performance enables optimal exploitation of the current data-taking campaign for precision measurements requiring stringent performance and for the exploration of potential new physics signatures, paving the way towards the High-Luminosity LHC era.


%

%
\section*{Acknowledgements}
\addcontentsline{toc}{section}{\protect\numberline{}Acknowledgements}
%

%
%

%
%

We thank CERN for the very successful operation of the LHC and its injectors, as well as the support staff at
CERN and at our institutions worldwide without whom ATLAS could not be operated efficiently.

The crucial computing support from all WLCG partners is acknowledged gratefully, in particular from CERN, the ATLAS Tier-1 facilities at TRIUMF/SFU (Canada), NDGF (Denmark, Norway, Sweden), CC-IN2P3 (France), KIT/GridKA (Germany), INFN-CNAF (Italy), NL-T1 (Netherlands), PIC (Spain), RAL (UK) and BNL (USA), the Tier-2 facilities worldwide and large non-WLCG resource providers. Major contributors of computing resources are listed in Ref.~\cite{ATL-SOFT-PUB-2026-001}.

We gratefully acknowledge the support of ANPCyT, Argentina; YerPhI, Armenia; ARC, Australia; BMWFW and FWF, Austria; ANAS, Azerbaijan; CNPq and FAPESP, Brazil; NSERC, NRC and CFI, Canada; CERN; ANID, Chile; CAS, MOST, NSFC and FRFCU, China; Minciencias, Colombia; MEYS CR, Czech Republic; DNRF and DNSRC, Denmark; IN2P3-CNRS and CEA-DRF/IRFU, France; SRNSFG, Georgia; BMFTR, HGF and MPG, Germany; GSRI, Greece; RGC and Hong Kong SAR, China; ICHEP and Academy of Sciences and Humanities, Israel; INFN, Italy; MEXT and JSPS, Japan; CNRST, Morocco; NWO, Netherlands; RCN, Norway; MNiSW, Poland; FCT, Portugal; MNE/IFA, Romania; MSTDI, Serbia; MSSR, Slovakia; ARIS and MVZI, Slovenia; DSI/NRF, South Africa; MICIU/AEI, Spain; SRC and Wallenberg Foundation, Sweden; SERI, SNSF and Cantons of Bern and Geneva, Switzerland; NSTC, Taipei; TENMAK, T\"urkiye; STFC/UKRI, United Kingdom; DOE and NSF, United States of America.

Individual groups and members have received support from BCKDF, CANARIE, CRC and DRAC, Canada; CERN-CZ and PRIMUS, Czech Republic; COST, ERC, ERDF, Horizon 2020 and Marie Sk{\l}odowska-Curie Actions, European Union; Investissements d'Avenir Labex, Investissements d'Avenir Idex and ANR, France; DFG and AvH Foundation, Germany; Herakleitos, Thales and Aristeia programmes co-financed by EU-ESF and the Greek NSRF, Greece; BSF-NSF and MINERVA, Israel; NCN and NAWA, Poland; La Caixa Banking Foundation, CERCA and AGAUR programs from Generalitat de Catalunya and PROMETEO and GenT Programmes Generalitat Valenciana, Spain; G\"{o}ran Gustafssons Stiftelse, Sweden; The Royal Society and Leverhulme Trust, United Kingdom; Eric and Wendy Schmidt Fund for Strategic Innovation, United States of America.

In addition, individual members wish to acknowledge support from Chile: Agencia Nacional de Investigaci\'on y Desarrollo (ECOS 250025, FONDECYT 1230812, FONDECYT 1230987, FONDECYT 1240721, FONDECYT 1240864, FONDECYT 3240661); China: Fundamental Research Funds for the Central Universities (010-63263105), Chinese Ministry of Science and Technology (MOST-2023YFA1605700), National Natural Science Foundation of China (NSFC-W2543003, NSFC-W2543005); Czech Republic: Czech Science Foundation (GACR - 24-11373S), Ministry of Education Youth and Sports (ERC-CZ-LL2327, FORTE CZ.02.01.01/00/22\_008/0004632); EU: H2020 European Research Council (ERC - 101002463); European Union: European Research Council (BARD No. 101116429, ERC - 101219398, ERC 101089007), European Regional Development Fund (HE COFUND GA No.101081355, ERDF), Marie Sklodowska-Curie Actions (GAP-101168829); France: Agence Nationale de la Recherche (ANR-22-EDIR-0002, ANR-24-CE31-0504-01); China: Research Grants Council (GRF); Italy: Istituto Nazionale di Fisica Nucleare (LHC-MIUR - 28003/2025), Ministero dell'Università e della Ricerca (NextGenEU I53D23000820006 M4C2.1.1, SOE2024\_0000023); Japan: Japan Society for the Promotion of Science (JSPS KAKENHI  JP25H0063, JSPS KAKENHI JP22H04944, JSPS KAKENHI JP24K23939, JSPS KAKENHI JP24KK0251, JSPS KAKENHI JP25H00650, JSPS KAKENHI JP25H01291, JSPS KAKENHI JP25K01011, JSPS KAKENHI JP25K01023, JSPS KAKENHI JP25KK0047); Poland: Polish National Agency for Academic Exchange (BPN/ULM/2025/1/00241/DEC/I), Polish National Science Centre (NCN OPUS 2023/51/B/ST2/02507, NCN OPUS nr 2022/47/B/ST2/03059, UMO-2019/34/E/ST2/00393, UMO-2021/42/E/ST2/00350, UMO-2022/47/O/ST2/00148, UMO-2023/49/B/ST2/04085, UMO-2023/51/B/ST2/00920, UMO-2024/53/N/ST2/00869); Spain: Agència de Gestió d'Ajuts Universitaris i de Recerca. (AGAUR - 2023 BP 00141), Ministry of Science and Innovation (RYC2019-028510-I, RYC2020-030254-I, RYC2021-031273-I, RYC2022-038164-I); Sweden: Carl Trygger Foundation (CTS 22:2312), Swedish Research Council (VR 2021-03651, VR 2022-03845, VR 2022-04683, VR 2023-03403, VR 2023-04654, VR 2024-05311, VR 2024-05451, VR 2025-05940), Knut and Alice Wallenberg Foundation (KAW 2023.0366); United Kingdom: The Binks Trust, Royal Society (NIF-R1-231091); United States of America: U.S. Department of Energy (ECA DE-AC02-76SF00515), John Templeton Foundation (John Templeton Foundation 63206), Neubauer Family Foundation.

%
%


%
\clearpage
\appendix

\printbibliography
\clearpage
 
\begin{flushleft}
\hypersetup{urlcolor=black}
{\Large The ATLAS Collaboration}

\bigskip

\AtlasOrcid[0000-0002-6665-4934]{G.~Aad}$^\textrm{\scriptsize 102}$,
\AtlasOrcid[0000-0001-7616-1554]{E.~Aakvaag}$^\textrm{\scriptsize 18}$,
\AtlasOrcid[0000-0002-5888-2734]{B.~Abbott}$^\textrm{\scriptsize 121}$,
\AtlasOrcid[0000-0002-0287-5869]{S.~Abdelhameed}$^\textrm{\scriptsize 83b}$,
\AtlasOrcid[0000-0002-1002-1652]{K.~Abeling}$^\textrm{\scriptsize 54}$,
\AtlasOrcid[0000-0001-5763-2760]{N.J.~Abicht}$^\textrm{\scriptsize 48}$,
\AtlasOrcid[0000-0002-8496-9294]{S.H.~Abidi}$^\textrm{\scriptsize 30}$,
\AtlasOrcid[0009-0003-6578-220X]{M.~Aboelela}$^\textrm{\scriptsize 44}$,
\AtlasOrcid[0000-0002-9987-2292]{A.~Aboulhorma}$^\textrm{\scriptsize 36e}$,
\AtlasOrcid[0000-0001-5329-6640]{H.~Abramowicz}$^\textrm{\scriptsize 154}$
% ...
\bigskip
\\

% ...
$^{18}$Department for Physics and Technology, University of Bergen, Bergen; Norway.\\
% ...
$^{30}$Physics Department, Brookhaven National Laboratory, Upton NY; United States of America.\\
% ...
$^{36}$$^{(a)}$Facult\'e des Sciences Ain Chock, Universit\'e Hassan II de Casablanca;$^{(b)}$Facult\'{e} des Sciences, Universit\'{e} Ibn-Tofail, K\'{e}nitra;$^{(c)}$Facult\'e des Sciences Semlalia, Universit\'e Cadi Ayyad, LPHEA-Marrakech;$^{(d)}$LPMR, Facult\'e des Sciences, Universit\'e Mohamed Premier, Oujda;$^{(e)}$Facult\'e des sciences, Universit\'e Mohammed V, Rabat;$^{(f)}$Institute of Applied Physics, Mohammed VI Polytechnic University, Ben Guerir; Morocco.\\
% ...
$^{44}$Physics Department, Southern Methodist University, Dallas TX; United States of America.\\
% ...
$^{48}$Fakult\"{a}t Physik, Technische Universit{\"a}t Dortmund, Dortmund; Germany.\\
% ...
$^{54}$II. Physikalisches Institut, Georg-August-Universit\"{a}t G\"ottingen, G\"ottingen; Germany.\\
% ...
$^{83}$$^{(a)}$Khalifa University of Science and Technology, Abu Dhabi;$^{(b)}$New York University Abu Dhabi, Abu Dhabi;$^{(c)}$United Arab Emirates University, Al Ain;$^{(d)}$University of Sharjah, Sharjah; United Arab Emirates.\\
% ...
$^{102}$CPPM, Aix-Marseille Universit\'e, CNRS/IN2P3, Marseille; France.\\
% ...
$^{121}$Homer L. Dodge Department of Physics and Astronomy, University of Oklahoma, Norman OK; United States of America.\\
% ...
$^{154}$Raymond and Beverly Sackler School of Physics and Astronomy, Tel Aviv University, Tel Aviv; Israel.\\
% ...
$^{a}$ Also at Affiliated with an institute formerly covered by a cooperation agreement with CERN.\\
$^{b}$ Also at An-Najah National University, Nablus; Palestine.\\
$^{c}$ Also at Borough of Manhattan Community College, City University of New York, New York NY; United States of America.\\
$^{d}$ Also at Center for Interdisciplinary Research and Innovation (CIRI-AUTH), Thessaloniki; Greece.\\
$^{e}$ Also at Centre of Physics of the Universities of Minho and Porto (CF-UM-UP); Portugal.\\
$^{f}$ Also at CERN, Geneva; Switzerland.\\
% ...

\end{flushleft}


%
%

%

\end{document}